\documentclass[a4paper,11pt]{article}
\usepackage{jheppub}
\usepackage{booktabs}
\usepackage{tikz}
\usetikzlibrary{arrows.meta,decorations.pathreplacing,calc,patterns,positioning}
\usepackage{pgfplots}
\pgfplotsset{compat=1.18}
\usepackage{array,pifont}

\makeatletter
\renewcommand\section{\@startsection{section}{1}{\z@}%
  {-3.5ex \@plus -1.3ex \@minus -.7ex}{2.3ex \@plus.4ex \@minus .4ex}{\normalfont\large\bfseries\boldmath}}
\renewcommand\subsection{\@startsection{subsection}{2}{\z@}%
  {-2.3ex\@plus -1ex \@minus -.5ex}{1.2ex \@plus .3ex \@minus .3ex}{\normalfont\normalsize\bfseries\boldmath}}
\renewcommand\subsubsection{\@startsection{subsubsection}{3}{\z@}%
  {-2.3ex\@plus -1ex \@minus -.5ex}{1ex \@plus .2ex \@minus .2ex}{\normalfont\normalsize\bfseries\boldmath}}
\renewcommand\paragraph{\@startsection{paragraph}{4}{\z@}%
  {1.75ex \@plus1ex \@minus.2ex}{-1em}{\normalfont\normalsize\bfseries\boldmath}}
\let\old@l@section\l@section
\renewcommand*\l@section[2]{{\boldmath\old@l@section{#1}{#2}}}
\makeatother

\makeatletter
\renewcommand{\fps@figure}{tp}
\renewcommand{\fps@table}{tp}
\makeatother

\newcommand{\vol}{\mathrm{vol}}
\newcommand{\Dbar}[1]{\overline{\mathrm{D#1}}}
\newcommand{\cF}{\mathcal F}
\newcommand{\cT}{\mathcal T}
\newcommand{\cA}{\mathcal A}
\newcommand{\hstar}{\hat\star}
\newcommand{\veq}{\rotatebox[origin=c]{90}{$=$}}
\newcommand{\vsub}{\rotatebox[origin=c]{90}{$\subset$}}

\title{\boldmath Holographic regularization for continuous symmetries in 6d SCFTs}

\author[a]{Mufaro Chitoto,}
\author[b]{Enoch Leung}

\affiliation[a]{William H.~Miller III Department of Physics and Astronomy, Johns Hopkins University, \\ 3400 North Charles Street, Baltimore, MD 21218, U.S.A.}
\affiliation[b]{Department of Mathematical Sciences, Durham University, \\ Durham, DH1 3LE, United Kingdom}

\emailAdd{mchitot1@jhu.edu}
\emailAdd{yi-lok-enoch.leung@durham.ac.uk}

\abstract{We study the regularization of continuous symmetry operators in the 6d $(2,0)$ theory, focusing on its $\mathrm{SO}(5)_R$ R-symmetry. Since the theory admits no known local expression for its R-current in terms of elementary fields, it is not a priori clear what regularizing its symmetry operators should mean. In M-theory on $\mathrm{AdS}_7\times S^4$, this amounts to finding a finite-width bulk object that acts topologically on Wilson lines. These are realized by a family of objects, from gravitons to giant gravitons, whose charge is carried partly by motion and partly induced by the background flux, in proportions that vary across the family. The symmetry operator must then measure the total charge consistently across the entire family, which leads us to hanging D8-branes and exotic KK8-branes in IIA, unified as an M9-brane in M-theory. Both enclose a massive region, and the Freed-Witten D6-branes or KK6-branes, respectively, ending on them can be distributed in several ways. We classify and interpret these configurations as physically distinct regulators of the symmetry operator, each hosting a 6d $(1,0)$ theory on a slab bounded by interfaces to the $(2,0)$ theory on either side.}

\begin{document}
\maketitle
\flushbottom

%=====================================================================

\section{Introduction}\label{sec:intro}

In quantum field theory, a continuous global symmetry $G$ is implemented by codimension-1 topological operators $U(\theta)=\exp\big(i\,\theta^a\!\int_{M^{d-1}}\star j_a\big)$, where $\theta=\theta^aT_a\in\mathfrak g$ is a Lie algebra element and $j_a$ are the conserved Noether currents, whose topological invariance and action on charged operators follow from the Ward identities \cite{Gaiotto:2014kfa}. As written, this expression is only formal. The current is an operator-valued distribution, and expanding the exponential produces products of currents integrated over the same submanifold $M^{d-1}$, whose correlation functions are singular at coincident points. Schematically,
\begin{equation}\label{eq:Uexpand}
    \begin{gathered}
        U(\theta)=1+i\,\theta^a\!\int_{M^{d-1}}\star j_a-\frac{\theta^a\theta^b}2\int_{M^{d-1}}\!\int_{M^{d-1}}\star j_a\;\star j_b+\dots\,,\\
        \big\langle j_a^\perp(x)\,j_b^\perp(y)\big\rangle\sim\frac{\delta_{ab}}{|x-y|^{2(d-1)}}\,,
    \end{gathered}
\end{equation}
where the second line holds at short distances, with $j_a^\perp$ the component of $j_a$ normal to $M^{d-1}$, which has dimension $d-1$ since the charge $\int_{M^{d-1}}\star j_a$ is dimensionless. The second-order term then behaves as $|\theta|^2\,\vol(M^{d-1})\int d^{d-1}r\;r^{-2(d-1)}$, which diverges as $r=|x-y|\to0$. Higher-order terms similarly diverge at short distances. The operator $U(\theta)$ therefore requires a regularization. This power divergence can be absorbed into a local counterterm on $M^{d-1}$, but only after choosing a regularization.

A further, and perhaps stronger, reason for regularization comes from holography. Although the boundary theory itself has no dynamical gravity, its symmetry operators are realized in the bulk by dynamical objects of quantum gravity, which carry a finite tension and admit a finite thickness, so that a sharp $U(\theta)$ can at best arise in the limit where such an object becomes infinitely thin \cite{Bah:2024ucp}. A natural regularization is thus to smear $U(\theta)$ over a region of finite width $2\epsilon$, at the cost of topological invariance, which is recovered only in the limit $\epsilon\to0$ \cite{Calvo:2025kjh,Bah:2025vfu,Bah:2026gcf}. For discrete symmetries, which have no current and whose symmetry operators can be defined directly in terms of topological defects, the issue is less pressing. Their symmetry operators are by now routinely realized by branes at the conformal (or asymptotic) boundary in holography (or geometric engineering) \cite{Apruzzi:2022rei,GarciaEtxebarria:2022vzq,Heckman:2022muc,Heckman:2022xgu,Etheredge:2023ler,Dierigl:2023jdp,Bah:2023ymy,Apruzzi:2023uma,Cvetic:2023pgm,Baume:2023kkf,Yu:2023nyn,DelZotto:2024tae,Hu:2024zvz,Argurio:2024oym,Zhang:2024oas,Braeger:2024jcj,Franco:2024mxa,Gutperle:2024vyp,Knighton:2024noc,Bergman:2024its,Bonetti:2024etn,Christensen:2024fiq}. In contrast, the string-theoretic mechanisms by which the continuous parameter $\theta$ can be realized, and how the regularization is implemented, are inevitable questions that need to be addressed for continuous symmetries.

Recently, two main realizations of continuous symmetry operators in holography have been proposed. In the first, $\theta$ is set by the tachyon profile of a non-BPS brane \cite{Bergman:2024aly,Calvo:2025usj,Mignosa:2026mgf}, or by a fluxbrane \cite{Cvetic:2023plv,Najjar:2025htp}, localized at the conformal boundary. In the second, $\theta$ arises from the holonomy of the worldvolume gauge field of a brane hanging from the boundary, whose two legs end on the boundary at a separation $2\epsilon$ \cite{Calvo:2025kjh,Bah:2025vfu,Bah:2026gcf}. These two realizations are in fact related, since a hanging brane approaches a non-BPS brane in the zero-width limit \cite{Bergman:2024aly,Calvo:2025kjh}, and the hanging brane provides precisely the thickening regularization described above. We constructed in previous work the hanging branes realizing the $\mathrm{SO}(6)_R$ R-symmetry in $\mathrm{AdS}_5\times S^5$ \cite{Bah:2025vfu}, and more generally non-Abelian symmetries in backgrounds whose internal space is a regular Sasaki-Einstein manifold, together with the branes realizing the charged operators \cite{Bah:2026gcf}.

In this paper, we turn our attention to the 6d $(2,0)$ superconformal field theory (SCFT) of type $A_{N-1}$, dual to M-theory on $\mathrm{AdS}_7\times S^4$ \cite{Maldacena:1997re}, and its $\mathrm{SO}(5)_R$ R-symmetry. The $(2,0)$ theory has no known Lagrangian description, and comparatively little is known about it directly from the field theory side. In particular, there is no local expression for the R-current in terms of elementary fields, from which a regularization of $U(\theta)$ could be written down. This raises the question of what regularizing the symmetry operator should even mean in such a strongly coupled theory.

We adopt the perspective that it suffices to characterize a symmetry operator by its topological action on charged operators, which holography makes available, and that a regularized operator is any object of finite width reproducing this action. As alluded to earlier, holography provides such an object, namely, the hanging brane. Crucially, we will see that its finite-width avatar has a concrete physical meaning in the dual theory.

Along with the conceptual subtlety above comes a technical challenge. The constructions of \cite{Bah:2025vfu,Bah:2026gcf} rely on a free $\mathrm{U}(1)$ action on the internal space, generated by the Reeb vector of a regular Sasaki-Einstein manifold, which makes it a circle bundle over a smooth K\"ahler-Einstein base, with no localized sources from fixed points. However, no such action exists on $S^4$. Every rotation of $\mathbb R^5$ leaves an axis fixed, and hence fixes the two points where this axis meets $S^4$. Reducing M-theory along the circle generated by $\xi=J_{12}+J_{34}\in\mathfrak{so}(5)$ gives a IIA frame with a D6-brane and a $\overline{\rm D6}$-brane at the fixed points, which is strongly coupled away from them, and in which only the centralizer $\mathrm{U}(2)\subset\mathrm{SO}(5)$ of $\mathrm{U}(1)_\xi$ is manifest.

In fact, the M-theory and IIA descriptions are complementary. The charged operators, which correspond to gravitons and M2 giant gravitons, are under control in M-theory, whereas the symmetry operators, which are realized by hanging D8-branes and exotic KK8-branes, are defined in IIA. In both cases, the same 11d object descends to different IIA objects, depending on how it sits relative to the M-theory circle. For the charged operators, momentum along the circle becomes D0 charge, while an M2 becomes an F1 if it wraps the circle and a D2 otherwise. For the symmetry operators, the D8 and the KK8 share a common 11d origin, the M9-brane, which reduces to either of them depending on its Killing vector, but exists only within a non-covariant massive 11d supergravity \cite{Bergshoeff:1997ak,Bergshoeff:1998bs}. Much of this paper is concerned with keeping track of the charges and couplings across the M-theory/IIA duality. This complication turns out to be useful, since comparing the two descriptions is what reveals the mechanism behind the charge measurement.

\paragraph{Summary of results.}

Our strategy is to map out the entire family of charged operators as a function of their $\mathrm{U}(1)_\xi$ charge $q$, rather than one member at a time. In M-theory, the members are related by the giant graviton expansion \cite{McGreevy:2000cw,Grisaru:2000zn,Hashimoto:2000zp,Janssen:2002cf}, through which $q$ gravitons orbiting $S^4$ puff up via the Myers effect \cite{Myers:1999ps} into an M2 giant graviton, whose size grows with $q$ until it becomes a static maximal M2 at $q=N$. In IIA, the same family realizes a non-trivial sequence of brane types, from $q$ D0s at small $q$, through a D2 bubble carrying dissolved D0 charge \cite{Das:2000ab}, to an F1 localized along an arc at $q=N$.

This organizing principle is reminiscent of a familiar quantum-mechanical example. Consider a particle of mass $m$ and charge $e$ moving on a ring of radius $R$, threaded by a magnetic flux $\Phi_B$, with Lagrangian
\begin{equation}\label{eq:toy}
    L=\frac m2\,R^2\dot\varphi^2+\frac{e\Phi_B}{2\pi}\,\dot\varphi\,,\qquad p_\varphi=\frac{\partial L}{\partial\dot\varphi}=mR^2\dot\varphi+\frac{e\Phi_B}{2\pi}\,.
\end{equation}
Rotations around the origin are generated not by the kinetic momentum $mR^2\dot\varphi$ alone, but by the canonical momentum $p_\varphi$, which is conjugate to the angle $\varphi\sim\varphi+2\pi$ and is quantized. Neither the kinetic momentum nor the flux contribution $e\Phi_B/2\pi$ is quantized by itself. As $\Phi_B$ varies, the two shares are redistributed while their sum stays fixed.

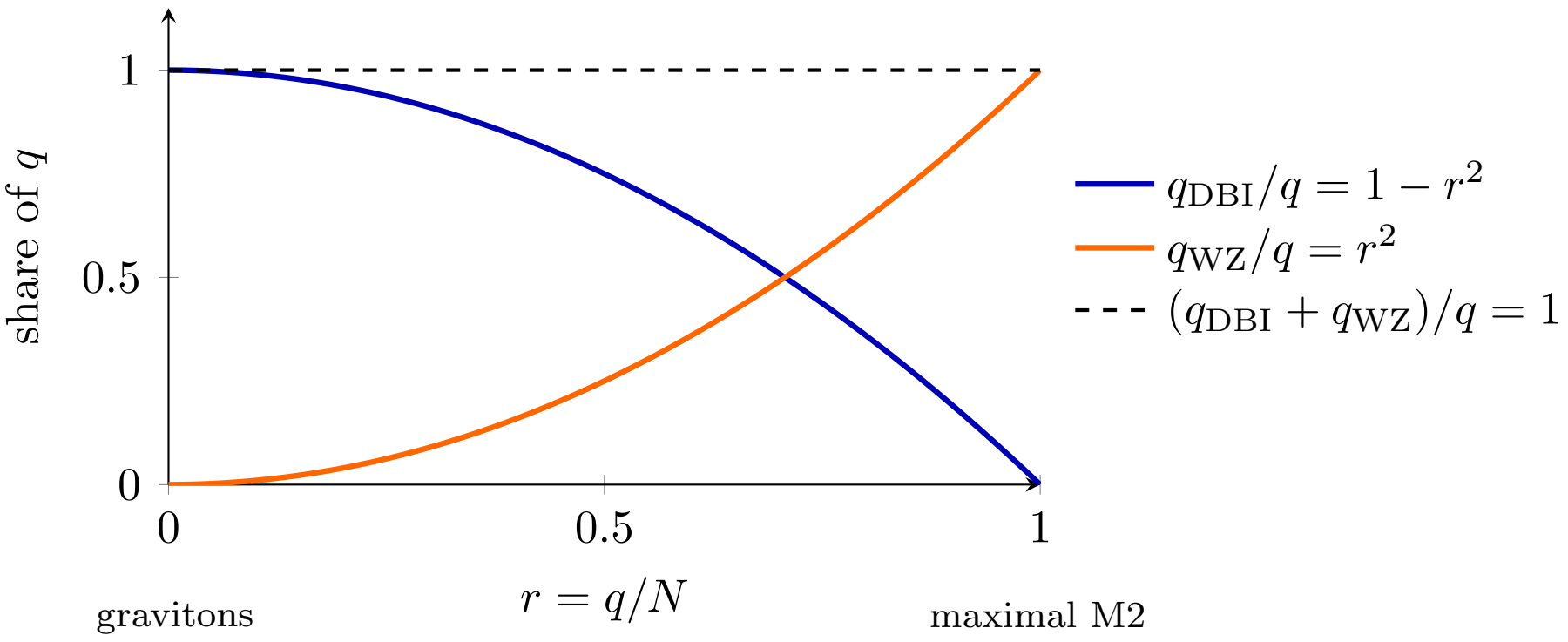
\begin{figure}[t!]
\centering
\begin{tikzpicture}
\begin{axis}[width=8.2cm,height=5.2cm,xmin=0,xmax=1,ymin=0,ymax=1.15,
  xlabel={$r=q/N$},ylabel={share of $q$},
  xtick={0,0.5,1},ytick={0,0.5,1},
  axis lines=left,tick label style={font=\small},label style={font=\small},
  legend style={font=\small,draw=none,fill=none,at={(1.02,0.5)},anchor=west},legend cell align=left]
\addplot[very thick,blue!70!black,domain=0:1,samples=60] {1-x^2};
\addlegendentry{$q_{\rm DBI}/q=1-r^2$}
\addplot[very thick,orange!80!red,domain=0:1,samples=60] {x^2};
\addlegendentry{$q_{\rm WZ}/q=r^2$}
\addplot[thick,dashed,black,domain=0:1] {1};
\addlegendentry{$(q_{\rm DBI}+q_{\rm WZ})/q=1$}
\end{axis}
\node[below,font=\scriptsize,align=center] at (0.05,-0.75) {gravitons};
\node[below,font=\scriptsize,align=center] at (6.6,-0.75) {maximal M2};
\end{tikzpicture}
\caption{Two shares of the charge along the family of giant gravitons in section~\ref{sec:myers}, normalized by $q$. The share carried by the motion, $q_{\rm DBI}$, decreases from all of $q$ near the point-like gravitons to zero at the maximal M2, while the share induced by the Wess-Zumino coupling, $q_{\rm WZ}$, does the opposite. Only their sum gives a conserved charge, which is what a symmetry operator has to measure.}
\label{fig:teaser}
\end{figure}

The M2 giant graviton is an analog of this. Its angular momentum consists of a kinetic share from the Dirac-Born-Infeld action, and an induced share from its Wess-Zumino coupling to the flux it encloses. Along the family, the fraction of the charge carried by the induced share grows from zero for a point-like graviton to one for the maximal M2, while that carried by the kinetic share falls from one to zero (see figure~\ref{fig:teaser}). An analogous split occurs on the side of the symmetry operator. In 7d gauged supergravity, the gauge coupling of the $\mathrm{SO}(5)$ gauge field, which provides the normalization of the Gauss's law operator, receives contributions from both the Einstein-Hilbert term and the kinetic term of the M-theory 4-form flux $G_4$. This is because the gauge field enters both the metric and the equivariant completion of $G_4$. A correct symmetry operator must therefore measure the sum of the two shares of the charge, and not either share alone.

Similar previous work, including ours, primarily studied the measurement on individual members of such families, specifically the point-like gravitons at one end \cite{Mignosa:2026mgf}, or the maximal branes at the other \cite{Bah:2025vfu,Mignosa:2026mgf,Bah:2026gcf}. Here we consider the family as a whole. In IIA the two ends (i.e.~D0s and F1) are very different in nature, so it is not a priori obvious whether a single object measures the charges of all members, and by what mechanism. As we will show, the D0s are measured through brane creation via the Hanany-Witten effect \cite{Hanany:1996ie,Danielsson:1997wq,Bachas:1997kn}, while the charge of the F1 is induced entirely by the $H_3$ flux, with no brane created. The goal is to identify a single object that tracks how the two shares trade off with each other across the entire family, and reproduces the quantized charge without any fine-tuning.

This object turns out to be the hanging D8. Its Wess-Zumino action contains two couplings to the 7d gauge field, one measuring the dissolved D0 charge and the other the charge induced by $H_3$, with a relative coefficient fixed by worldvolume gauge invariance. These two terms reproduce, respectively, the Einstein-Hilbert and the flux contributions to the 7d gauge coupling, so that the hanging D8 realizes the symmetry operator of $\mathrm{U}(1)_\xi$ exactly. The $\mathrm{SU}(2)_R$ sector is measured similarly in the same IIA frame by a hanging KK8. Moreover, the D8 and the KK8 can be understood coherently as two reductions of a single hanging M9, which in M-theory realizes the symmetry operator for any Killing vector $\zeta\in\mathfrak{so}(5)$ with closed orbits.

A crucial difference from the regular Sasaki-Einstein cases is that $H_3$ pulls back non-trivially to the hanging D8, so that $N$ additional D6s must end on it to cancel the Freed-Witten anomaly \cite{Freed:1999vc}. Since the D8 is a domain wall for the Romans mass $G_0$, the region it encloses becomes a supersymmetric $\mathrm{AdS}_7$ vacuum of massive IIA \cite{Apruzzi:2013yva,Gaiotto:2014lca,Cremonesi:2015bld}, which is dual to a 6d $(1,0)$ SCFT with a linear quiver. More surprisingly, there exist multiple such vacua, which differ in how the Freed-Witten D6s are distributed between the two poles of the internal space. We provide a classification of these interior solutions as a function of $N$, $G_0$, and the order $k$ of the orbifold in general $\mathrm{AdS}_7\times S^4/\mathbb Z_k$ setups. Different solutions carry different physical data, and are distinguished by their Weyl anomaly.

\begin{figure}[t!]
\centering
\begin{tikzpicture}[scale=0.85]
% (a) sharp operator
\begin{scope}
\draw[thick] (0.3,0) -- (5.7,0) -- (7.3,1.6) -- (1.9,1.6) -- cycle;
\draw[very thick,violet] (3.0,0) -- (4.6,1.6);
\node[violet,right] at (4.4,1.15) {\small $U(\theta)$};
\node[rotate=45] at (3.4,1.05) {\scriptsize $M^5$};
\fill[gray!70!black] (2.2,0.95) circle (0.06);
\node[right] at (2.25,1.0) {\small $\mathcal O$};
\node at (1.7,0.4) {\small $(2,0)$};
\node at (5.15,0.42) {\small $(2,0)$};
\node at (3.4,-0.5) {\small (a)};
\end{scope}
% arrow between panels
\draw[-{Stealth},thick] (6.9,0.8) -- (8.9,0.8) node[midway,above] {\scriptsize regularize};
% (b) slab
\begin{scope}[xshift=8.2cm]
\fill[violet!12] (2.2,0) -- (3.8,0) -- (5.4,1.6) -- (3.8,1.6) -- cycle;
\draw[thick] (0.3,0) -- (5.7,0) -- (7.3,1.6) -- (1.9,1.6) -- cycle;
\draw[very thick,violet] (2.2,0) -- (3.8,1.6);
\draw[very thick,violet] (3.8,0) -- (5.4,1.6);
\node at (4.2,1.15) {\small $(1,0)_\nu$};
\draw[{Stealth}-{Stealth}] (2.5,0.3) -- (4.1,0.3) node[midway,above] {\scriptsize $2\epsilon$};
\fill[gray!70!black] (2.2,0.95) circle (0.06);
\node[right] at (2.25,1.0) {\small $\mathcal O$};
\node at (1.7,0.4) {\small $(2,0)$};
\node at (5.15,0.42) {\small $(2,0)$};
\node at (3.4,-0.5) {\small (b)};
\end{scope}
\end{tikzpicture}
\caption{Regularization of a symmetry operator in the 6d $(2,0)$ theory, with one direction of $M^5$ shown. (a) The sharp operator $U(\theta)$ on $M^5$, which acts on the local operator $\mathcal O$ when swept past it. (b) The regularized operator, in which the $(2,0)$ theory on the slab $[-\epsilon,\epsilon]\times M^5$ is replaced by a 6d $(1,0)$ theory, bounded by two interfaces. The label $\nu$ distinguishes several possible slab theories with different quivers (see section~\ref{sec:FWD6}).}
\label{fig:slab}
\end{figure}
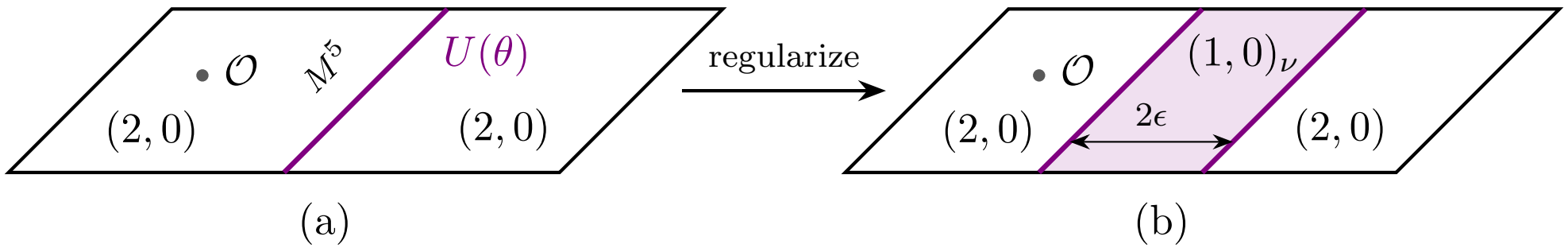

The regularized symmetry operator is therefore a slab of a $(1,0)$ SCFT inside the $(2,0)$ theory, bounded by two interfaces (see figure~\ref{fig:slab}). We show that the interfaces are neither topological nor supersymmetric, although the charge measurement itself is topological. Unlike in previous constructions, the regulator is a physical theory distinct from the one outside it, with its own observables, which demonstrates that the regularization is more than just a mathematical device. For $k=1$, its IIA description is furthermore weakly coupled, in contrast with that of the $(2,0)$ theory outside.

\textit{Note added: While this paper was being finalized, the thesis \cite{3215775} appeared, which has some minor overlap with our results.}

%=====================================================================

\section{M-theory on $\mathrm{AdS}_7 \times S^4$ and its IIA frames}\label{sec:setup}

The near-horizon geometry of $N$ M5-branes in M-theory is $\mathrm{AdS}_7 \times S^4$, whose metric is given by
\begin{equation}
 \label{eq:bg11}   ds_{11}^2=L^2ds^2_{AdS_7}+L^2_{S^4}ds^2_{S^4} \, , \quad G_4=NV_4 \, ,  \quad L=2L_{S^4} \, , \quad  L_{S^4}^3=\pi N
\end{equation}
with $\int_{S^4} V_4=1$.\footnote{We work in the conventions where the string length $\ell_s$ and the Planck length $\ell_P$ are both set to $1$. The string coupling $g_s$ is absorbed into the definition of the dilaton $e^\Phi$. Additionally, the 11d fluxes are normalized such that $\int G_4\in \mathbb{Z}$ and $G_7=(2\pi)^{-3}\star_{11}G_4$.} It is dual to the 6d $(2,0)$ superconformal field theory (SCFT) of type $A_{N-1}$ \cite{Maldacena:1997re} with an $\mathrm{SO}(5)$ R-symmetry coming from the $S^4$ isometry group. We parametrize the $S^4 \subset \mathbb{R}^5$ by $y^ay_a=1$ with $a=1,\dots,5$. 

In gauged supergravity, we covariantize $dy^a \mapsto Dy^a=dy^a-A^{ab}y_b$ with $A^{ab}$ an $\mathrm{SO}(5)$ gauge field of field strength $F=dA+A\wedge A$. The equivariant completion of $G_4$ is then
\begin{equation}\label{eq:G4gauged}
    G_4=N(V_4)^g+\frac{N}{2}\,\frac{F^{ab}}{2\pi}\wedge(\omega_{ab})^g-\frac{N}{16}\,\epsilon_{abcde}\,\frac{F^{ab}}{2\pi}\wedge\frac{F^{cd}}{2\pi}\,y^e\,,
\end{equation}
where $(\cdot)^g$ denotes the replacement $dy^a \mapsto Dy^a$ and $\omega_{ab}=\frac1{8\pi}\epsilon_{abcde}y^cdy^d\wedge dy^e$ \cite{Harvey:1998bx,Bah:2018jrv,Bah:2019jts}. We work to first order in $A$, so only the term linear in $F$ enters the symmetry operators.

The low-energy 7d effective action in $\mathrm{AdS}_7$ contains
\begin{equation}\label{eq:S7}
    S\supset\int\bigg[-\frac{1}{4}\,\tau\,F_{ab}\wedge\star_7F^{ab}+\pi N\,c_3\wedge dc_3+\frac{2\pi N^3}{24}\,{\rm CS}_7(F)\bigg]\,,
\end{equation}
where $c_3$ is the 3-form obtained from $C_3$ with all three legs along $\mathrm{AdS}_7$ \cite{Witten:1998wy}, and
$d\,{\rm CS}_7(F)=p_2(F)=\frac{1}{128\pi^4}\big[(\mathrm{tr}F^2)^2-2\,\mathrm{tr}F^4\big]$. Both Chern-Simons terms come from the 11d term $\tfrac{2\pi}6\int C_3\wedge G_4\wedge G_4$. The coupling $\tau$ receives a contribution from the Einstein-Hilbert action and from the kinetic term of the $G_4$ flux, i.e.~$\tau=\tau_{\rm EH}+\tau_{\rm flux}$ with (see appendix~\ref{app:gaugedred})
\begin{equation}\label{eq:tau}
    \tau_{\rm EH}=\frac25\,\frac{L_{S^4}^2}{16\pi G_{\rm N}^{(7)}}\,,\qquad \tau_{\rm flux}=\frac32\,\tau_{\rm EH}\,,\qquad \tau=\frac{L_{S^4}^2}{16\pi G_{\rm N}^{(7)}}=\frac{N^3}{12\pi^3L^3}\,.
\end{equation}

Local operators $\mathcal{O}(x)$ of the dual CFT that are charged under $\mathrm{SO}(5)_R$ transform in irreps $R$. The bulk counterpart of such an operator is the endpoint of a Wilson line of $A$,
\begin{equation}\label{eq:WR}
    W_R(M^1)=\mathrm{Tr}_R\,P\exp\Big(\frac i2\int_{M^1}A^{ab}J_{ab}\Big)\,,
\end{equation}
where $M^1\subset\mathrm{AdS}_7$ ends on the conformal boundary at the insertion point $x$, and $J_{ab}$ are the generators of $\mathfrak{so}(5)$ in $R$. For $\mathrm{SO}(5)_R$ to be a global symmetry of the boundary theory, the boundary value of $A$ must be a fixed background source for the R-current $j_{ab}$. We therefore impose the Dirichlet condition $A|_{\partial\mathrm{AdS}_7}=0$ \cite{Witten:1998qj}. Near the boundary, the Chern-Simons term ${\rm CS}_7(F)$ in \eqref{eq:S7} then vanishes. The remaining kinetic term of $A$ gives the equation of motion (away from charged sources),
\begin{equation}
    d\star_7F_{ab}=0\,,
\end{equation}
namely, Gauss's law for the $\mathrm{SO}(5)$ gauge field.

For any group element $g=\exp(\theta)\in\mathrm{SO}(5)$ with $\theta\in\mathfrak{so}(5)$, one can therefore define operators
\begin{equation}\label{eq:Ugen}
    U(\theta;M^5)=\exp\bigg(\frac i2\,\theta^{ab}\,\tau\int_{M^5}\star_7F_{ab}\bigg)
\end{equation}
on any closed 5-manifold $M^5$ near the boundary. By Gauss's law, $U(\theta;M^5)$ is topological, i.e.~invariant under deformations of $M^5$ that do not cross charged sources, and at the boundary it becomes the R-symmetry operator. Sweeping $U(\theta;M^5)$ past the local operator $\mathcal{O}(x)$ attached to $W_R(M^1)$ acts on it by $g$ in $R$. Since this action depends on $\theta$ only through $g$, we also write $U_g(M^5)$ for $U(\theta;M^5)$ when we want to emphasize the group element.

\subsection{Reduction along an M-theory circle}\label{sec:IIA}

The primary motivation of our work is to explicitly construct in the bulk the operators charged under $\mathrm{SO}(5)_R$ and the symmetry operators which measure such charges. As we will argue in section~\ref{sec:control}, in M-theory the charged objects are completely well-defined, whereas the symmetry operators lack a robust description. Our strategy is to gain a better control of the symmetry operators by reducing along an M-theory circle and studying their descendants in Type IIA string theory, where we can adapt the techniques developed in \cite{Bah:2025vfu,Bah:2026gcf}. Doing so will allow us to infer how the charged operators and symmetry operators interact and behave under M-theory/IIA duality.

Let us write $S^4 \subset \mathbb{R}^5 \cong \mathbb{C}^2 \oplus \mathbb{R}$ with coordinates $(z_1,z_2,y^5)$, where $z_1=y^1+iy^2$, $z_2=y^3+iy^4$. The $\mathrm{SO}(4) \cong (\mathrm{SU}(2)_L\times\mathrm{SU}(2)_R)/\mathbb{Z}_2$ subgroup of $\mathrm{SO}(5)_R$ acts on $\mathbb C^2$ by rotation. To see this more explicitly, we denote the generator for the rotation on the plane $(y^a,y^b)$ by $J_{ab}=y_a\partial_b-y_b\partial_a$.\footnote{We define $J_{ab}$ such that it rotates $y^a$ into $y^b$, and $(J_{ab})_{cd}=\delta_{ad}\delta_{bc}-\delta_{ac}\delta_{bd}$, then $[J_{ab},J_{ac}]=J_{bc}$.} We will reduce M-theory on the circle generated by $ \xi=J_{12}+J_{34}$, where\footnote{Whenever the context is ambiguous, we use $\exp: \mathfrak{g} \to G$ to denote the exponential map, to distinguish it from a phase $e^{i\theta}$.}
\begin{equation}
\label{eq:xi}
    \exp(\theta\xi): (z_1,z_2,y^5)\mapsto(e^{i\theta}z_1, e^{i\theta}z_2, y^5)\,. 
\end{equation}
This action by $\mathrm{U}(1)_\xi\subset \mathrm{SU}(2)_L$ admits fixed points at $(z_1,z_2,y^5)=(0,0,\pm1)$, which correspond to the poles of $S^4$. Upon reduction along $\xi$, the resulting IIA theory retains gauge fields only in the centralizer $(\mathrm{U}(1)_\xi\times\mathrm{SU}(2)_R)/\mathbb{Z}_2$ of $\mathrm{U}(1)_\xi \subset \mathrm{SO}(5)_R$, hereafter labeled respectively as $A^\xi$ and $A^i$, such that
\begin{equation}
    Dz = dz + i(A^\xi + \tfrac{1}{2} A^i \sigma_i) z \, , \qquad Dy^5 = dy^5 \, ,
\end{equation}
with $\sigma_i$ the Pauli matrices.

Since $S^4 \cong \Sigma S^3$ is the suspension of $S^3$, away from the poles, $S^4$ takes the form of a product $(-1,1)_\mu \times S^3$. At fixed $\mu$, $S^3_\mu$ has radius $\sqrt{1-\mu^2}$ with $\mu = y^5$, and on which $\mathrm{U}(1)_\xi$ acts freely via the Hopf fibration
\begin{equation}
    S^1_\xi \hookrightarrow S^3_\mu \to S^2_\mu \, .
\end{equation}
It is then useful to re-parametrize $S^4$ by
\begin{equation}
\label{eq:adapted}
    (z_1,z_2) = \sqrt{1-\mu^2} \, e^{i\phi} \big(\!\cos\tfrac{\alpha}{2},\sin\tfrac{\alpha}{2}\,e^{i\beta}\big) \, , \qquad y^5 = \mu \, , \qquad \xi=\partial_\phi \, ,
\end{equation}
where $\phi,\beta\in[0,2\pi)$, $\alpha\in[0,\pi]$, and $\mu\in[-1,1]$, so its (gauged) metric becomes
\begin{equation}\label{eq:Hopfgauged}
    \begin{gathered}
        ds^2(S^4) = \frac{d\mu^2}{1-\mu^2} + (1-\mu^2) \, ds^2(S^3_\mu) \, , \qquad ds^2(S^3_\mu) = \tfrac{1}{4} |Dn|^2 + D\phi^2 \, , \\ Dn = dn - A \times n \, , \qquad D\phi = d\phi + \mathcal{A} + A^\xi + \tfrac{1}{2} n_i A^i \, , \qquad \mathcal{A} = \tfrac{1}{2} (1 - \cos\alpha) \, d\beta \, .
    \end{gathered}
\end{equation}
In the above, $n = (\sin\alpha\cos\beta,\sin\alpha\sin\beta,\cos\alpha)$ is a unit vector on the unit $S^2$, with components $n_i = \bar{z} \sigma_i z / (1-\mu^2)$ and $(A \times n)_i = \epsilon_{ij}^{\phantom{ij}k} A^j n_k$. The Hopf connection $\mathcal{A}$ is defined such that $d\mathcal{A} = \tfrac{1}{2} \mathrm{vol}(S^2)$ with $\int_{S^2_\mu} d\mathcal{A} = 2\pi$ for any $\mu$. Note that $S^1_\xi$ is acted on by both $\mathrm{U}(1)_\xi$ and $\mathrm{SU}(2)_R$, while the base $S^2_\mu$ is acted on by $\mathrm{SU}(2)_R$ only.

\begin{figure}[t!]
\centering
\begin{tikzpicture}[scale=1.15]
\fill[violet!6] (0,1.6) .. controls (1.15,1.0) and (1.15,-1.0) .. (0,-1.6) .. controls (-1.15,-1.0) and (-1.15,1.0) .. (0,1.6);
\draw[thick] (0,1.6) .. controls (1.15,1.0) and (1.15,-1.0) .. (0,-1.6) .. controls (-1.15,-1.0) and (-1.15,1.0) .. (0,1.6);
\draw[dashed,gray] (0,0.85) ellipse (0.66 and 0.09);
\draw[dashed,gray] (0,0) ellipse (0.86 and 0.13);
\draw[dashed,gray] (0,-0.85) ellipse (0.66 and 0.09);
\fill[orange!80!red] (0,1.6) circle (0.07);
\draw[orange!80!red,thick,fill=white] (0,-1.6) circle (0.07);
\node[right] at (0.15,1.72) {\small $N$: $\mu=+1$, background D6 ($+1$)};
\node[right] at (0.15,-1.72) {\small $S$: $\mu=-1$, background $\overline{\rm D6}$ ($-1$)};
\node[right] at (0.95,0) {\small $S^2_\mu$, $\displaystyle\int_{S^2_\mu}G_2=1$};
\draw[-{Stealth},gray] (-1.25,-1.1) -- (-1.25,1.1) node[midway,left] {\small $\mu$};
\end{tikzpicture}
\caption{The internal space $M^3= S^4/S^1_\xi$ of the IIA background, which is an $S^2$-fibration over $[-1,+1]_\mu$. Each horizontal slice is a fiber $S^2_\mu$, thought of as a balloon flattened into the horizontal plane, with its rim shown as a dashed ellipse. The background D6 and $\overline{\rm D6}$ sit at the poles where $S^1_\xi$ and $S^2_\mu$ both shrink.}
\label{fig:M3}
\end{figure}
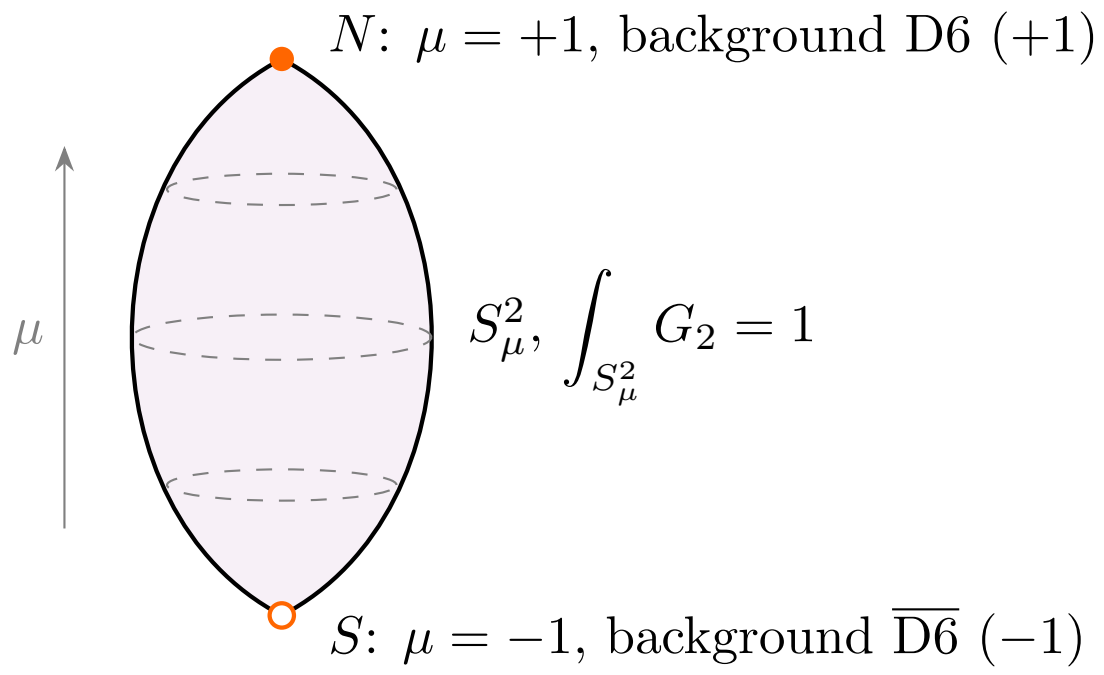

Reducing along $\xi$ lands us in the IIA theory on $\mathrm{AdS}_7 \times M^3$, where
\begin{equation}\label{eq:M3}
    M^3 = S^4/S^1_\xi \cong \Sigma S^2 \cong S^3 \, .
\end{equation}
Similarly to before, away from the poles, $M^3$ takes the form of a product $(-1,1)_\mu \times S^2$ (see figure~\ref{fig:M3}). Using the standard Kaluza-Klein metric ansatz $ds^2_{11}=e^{-2\Phi/3}ds^2_{10}+e^{4\Phi/3}(d\phi+2\pi C_1)^2$, the reduction gives the 10d metric in the IIA frame,
\begin{equation}\label{eq:IIA}
    \begin{gathered}
        ds^2_{10} =\pi N\sqrt{1-\mu^2}\bigg[4\,ds^2(\mathrm{AdS}_7)+\frac{d\mu^2}{1-\mu^2}+\frac{1}{4} \, (1-\mu^2)\,|Dn|^2\bigg]\,,\\
        e^\Phi =\sqrt{\pi N}\,(1-\mu^2)^{3/4}\,,\qquad H_3=-\frac{3N}{16\pi}\,(1-\mu^2)\,d\mu\wedge\vol(S^2)\,,\\ G_2 =\frac{1}{4\pi}\,\vol(S^2)\,,\qquad \qquad 2\pi C_1=\mathcal A + A^\xi + \tfrac{1}{2}n_iA^i\,,
    \end{gathered}
\end{equation}
with $G_0=G_4=0$. For simplicity, we write $H_3$ and $G_2$ with the gauge fields $(A^\xi,A^i)$ switched off. It suffices to make use of $\int_{M^3}H_3=N$ and $\int_{S^2_\mu}G_2=1$ for the rest of this work.\footnote{We orient $M^3$ by $-d\mu\wedge\vol(S^2)$ and $S^4$ by $-d\phi\wedge d\mu\wedge\vol(S^2)$. The 11d 4-form of \eqref{eq:bg11} reduces to IIA fields as $G_4+D\phi\wedge H_3/2\pi$, then $\int_{M^3}H_3=N$ and $dD\phi=2\pi G_2$, such that $dG_4=-H_3\wedge G_2$.}

\paragraph{The $\mathbb Z_k$ orbifold.} 

Let $\mathbb Z_k \subset \mathrm{U}(1)_\xi$ act as $(z_1,z_2)\mapsto e^{2\pi i/k}(z_1,z_2)$, forming $\mathbb C^2/\mathbb Z_k$ singularities at the poles. The dual theory is the 6d $(1,0)$ theory with linear quiver $[\mathrm{SU}(k)]-\mathrm{SU}(k)^{N-1}-[\mathrm{SU}(k)]$ \cite{Hanany:1997gh,Brunner:1997gf,DelZotto:2014hpa}, while the massless IIA solutions are those of \cite{Apruzzi:2013yva} (see also \cite{Gaiotto:2014lca}). With $N$ units of $G_4$ on the quotient, the covering flux is $Nk$ and $L_{S^4}^3=\pi Nk$. Reducing along $\xi/\mathbb Z_k$, with $\phi'=k\phi\sim\phi'+2\pi$, gives the $k>1$ generalization of \eqref{eq:IIA},
\begin{equation}\label{eq:IIAk}
    \begin{gathered}
        ds^2_{10}=\pi N\sqrt{1-\mu^2}\bigg[4\,ds^2(\mathrm{AdS}_7)+\frac{d\mu^2}{1-\mu^2}+\frac{1}{4}\,(1-\mu^2)\,ds^2(S^2)\bigg]\,,\\
        e^\Phi=\frac{\sqrt{\pi N}}{k}\,(1-\mu^2)^{3/4}\,,\qquad G_2=\frac{k}{4\pi}\,\vol(S^2)\,,
    \end{gathered}
\end{equation}
with $H_3$ as in \eqref{eq:IIA}. We will hereafter work with $k=1$ unless otherwise specified. Section~\ref{sec:orbifold} collects what changes for $k>1$.

\subsection{Background D6s}\label{sec:bgD6}

In the IIA background, there is a D6-brane and an $\overline{\mathrm{D6}}$-brane sitting respectively at the north and south poles of $M^3$. This can be seen from \eqref{eq:IIA} by integrating the Bianchi identity $dG_2 = -H_3 G_0 + j_{\rm D6}$ on a small ball $B^3_p \subset M^3$ around either pole $p$, where $\partial B^3_p = S^2_p$ is oriented by the outward normal, i.e.
\begin{equation}
    \int_{B^3_{N/S}} dG_2 = \int_{S^2_{N/S}} G_2 = \pm 1 \, ,
\end{equation}
from which we infer $j_{\rm D6} = \delta_3(N)-\delta_3(S)$. In other words, there is a unit Dirac monopole at the north (resp.~south) pole magnetically sourced by a D6 (resp.~$\Dbar6$).\footnote{For the orbifold \eqref{eq:IIAk}, there are $k$ D6s and $k$ $\Dbar6$s at the poles respectively. The $\mathbb{Z}_k$ action singles out an M-theory circle, so they become physical branes localized at the orbifold singularities carrying the $\mathrm{SU}(k)_N \times \mathrm{SU}(k)_S$ flavor symmetry.} We will refer to them as \emph{background D6s}. As a sanity check, expanding \eqref{eq:IIA} near $\mu=\pm1$ recovers the near-core geometry of a D6,
\begin{equation}
    ds^2_{10} \simeq H^{-1/2} 4\pi N ds^2(\mathrm{AdS}_7) + H^{1/2} \big[dr^2 + r^2 ds^2(S^2)\big] \, , \quad e^\Phi \simeq g_s H^{-3/4} \, , \quad H = \frac{R}{r} \, ,
\end{equation}
with $g_s = \sqrt{\pi N}$, $R=\tfrac{1}{2}g_s$, and $r=g_s(1\mp\mu)$.

The background D6s are physical branes only in a given IIA frame. In the 11d geometry, there are no branes at these poles. Near $\mu=\pm1$, the $S^4$ metric \eqref{eq:Hopfgauged} with the gauge fields switched off is
\begin{equation}
ds^2(S^4)\simeq\frac{1}{2(1\mp\mu)}\Big[d\mu^2+(1\mp\mu)^2|dn|^2\Big]+2(1\mp\mu)\,(d\phi+\cA)^2 \, .
\end{equation}
The bracket gives the flat metric of $\mathbb R^3$ in spherical coordinates, with radius $1\mp\mu$, so near each pole $S^4$ is a circle over $\mathbb R^3$ that shrinks at $\mu=\pm1$. This is the core of a smooth Taub-NUT space \cite{Gibbons:1978tef}.

\subsection{Manifest symmetries and IIA frames}\label{sec:frames}

In a given IIA frame, only the $\mathrm{U}(2) \cong (\mathrm{U}(1)_\xi\times\mathrm{SU}(2)_R)/\mathbb{Z}_2$ subgroup is manifest, i.e.~it is the centralizer of $\mathrm{U}(1)_\xi$. Let us briefly review how $\mathrm{SO}(5)$ irreps decompose under $\mathrm{U}(1)_\xi\times\mathrm{SU}(2)_R$. Two representations are of interest. One of them is the vector $\mathbf{5}$, in which the embedding coordinates $y^a$ transform, generates all $\mathrm{SO}(5)$ irreps by tensor products, and hence those of the charged operators. The other is the adjoint $\mathbf{10}=\mathfrak{so}(5)$ is spanned by the symmetry generators $J_{ab}$, to which the 7d gauge fields couple through $A=\tfrac{1}{2}A^{ab}J_{ab}$.

Under $\mathrm{U}(1)_\xi\times\mathrm{SU}(2)_R$, $y^5$ is invariant, $(z_1,z_2)$ is a doublet on which $\exp(\theta\xi)$ acts as $e^{i\theta}$, and $(\bar z_1,\bar z_2)$ is the conjugate doublet, then
\begin{equation}\label{eq:branching5}
\mathbf5\to\mathbf1_0\oplus\mathbf2_{+1}\oplus\mathbf2_{-1}\,,
\end{equation}
where $\mathbf d_c$ is the $d$-dimensional irrep of $\mathrm{SU}(2)_R$, of spin $\tfrac{d-1}2$, with $\mathrm{U}(1)_\xi$ charge $c$, i.e.~$\exp(\theta\xi)$ acts on it as $e^{ic\theta}$. The adjoint is the antisymmetric product of two vectors, so its charges are sums of two charges in \eqref{eq:branching5}. A doublet with its conjugate gives $\mathbf{2}_{+1}\otimes\mathbf{2}_{-1}=\mathbf1_0\oplus\mathbf3_0$, which are the lines spanned by $\xi$ and $\mathfrak{su}(2)_R$ respectively. Two doublets of the same charge give $\mathbf{2}_{\pm1}\otimes \mathbf{2}_{\pm 1}=\mathbf1_{\pm2}\oplus \mathbf{3}_{\pm 2}$, of which only the antisymmetric part $\mathbf{1}_{\pm 2}$ lies in the adjoint, and the singlet with a doublet gives $\mathbf{1}_{0}\otimes\mathbf{2}_{\pm 1}=\mathbf2_{\pm1}$, then
\begin{equation}\label{eq:branching}
\mathbf{10}\to\mathbf1_0\oplus\mathbf3_0\oplus\mathbf1_{\pm2}\oplus\mathbf2_{\pm1}\,,
\end{equation}
with $\mathbf d_{\pm c}=\mathbf d_{+c}\oplus\mathbf d_{-c}$.

We write $j=\tfrac{d-1}{2}$ for the $\mathrm{SU}(2)_R$ spin of $\mathbf{d}_c$. In \eqref{eq:branching5}, $c$ is odd exactly when $j$ is a half-integer. This stems from the fact that $(\exp(\pi\xi),-1) \in \mathrm{U}(1)_\xi\times\mathrm{SU}(2)_R$ acts trivially on $(y^5,z_{1,2}) \mapsto (y^5,(-1)(-1)z_{1,2}) \in \mathbb{R} \oplus \mathbb{C}^2$, so it is the identity in $\mathrm{SO}(5)$ and gives rise to the quotient in $\mathrm{U}(2)\cong(\mathrm{U}(1)_\xi\times\mathrm{SU}(2)_R)/\mathbb{Z}_2$. It follows that $(-1)^{c+2j}=1$ for every $\mathrm{SO}(5)$ irrep.

A field on which $\exp(\theta\xi)$ acts as $e^{ic\theta}$ depends on $\phi$, the coordinate along the circle generated by $\xi=\partial_\phi$, as $e^{ic\phi}$. It therefore carries $c$ units of momentum along the M-theory circle, which in IIA is D0 charge (see table~\ref{tab:dict}), and only fields with $c=0$ are fields of IIA supergravity.\footnote{States with $c \neq 0$ remain visible as the D0 charge of branes, but generators that change $c$ do not act manifestly.} Applied to \eqref{eq:branching}, this sorts the $\mathrm{SO}(5)$ generators into
\begin{itemize}
    \item $\mathbf{1}_0$, which generates a Ramond-Ramond symmetry $\mathrm{U}(1)_\xi$, with charge the D0 charge via $2\pi C_1\supset A^\xi$ by \eqref{eq:IIA};
    \item $\mathbf{3}_0$, which generates $\mathrm{SU}(2)_R$, acting on all fibers $S^2_\mu$ through $\mathrm{SO}(3)_R$, with charge the KK momentum along the Killing vectors of $S^2_\mu$ via $Dn=dn-A\times n$, together with the moment map $\tfrac{1}{2}n_i$ on objects with D0 charge via $2\pi C_1\supset\tfrac{1}{2}n_iA^i$;
    \item $\mathbf{1}_{\pm2}$ and $\mathbf{2}_{\pm1}$, which respectively span the tangent spaces of $\mathrm{SU}(2)_L/\mathrm{U}(1)_\xi\cong S^2$ and $\mathrm{SO}(5)/\mathrm{SO}(4)\cong S^4$, and together that of the space of IIA frames $\mathrm{SO}(5)/\mathrm{U}(2)\cong\mathbb{CP}^3$, so they rotate the IIA frame. They carry non-zero D0 charge as massless KK modes proportional respectively to $e^{\pm2i\phi}$ and $e^{\pm i\phi}$, which do not belong to the $\xi$-invariant spectrum of IIA supergravity fields.
\end{itemize}

\begin{table}[t!]
\centering\small
\begin{tabular}{@{}ll@{}}
\toprule
M-theory & IIA along $\xi$\\
\midrule
M2 containing the $\xi$-orbits/transverse to them & F1/D2\\
M5 containing the $\xi$-orbits/transverse to them & D4/NS5\\
KK monopole with Taub-NUT direction $\xi$ & D6\\
KK monopole with Taub-NUT direction $\ne\xi$, containing/transverse to $\xi$ & KK5/KK6\\
Momentum along $\xi$ & D0\\
Fixed points of $\xi$ & Background D6, $\overline{\rm D6}$\\
M9 with Killing direction $\xi$ & D8\\
M9 with Killing direction $\zeta\neq\xi$, containing/transverse to $\xi$ & KK8/NS9\\
\bottomrule
\end{tabular}
\caption{Dictionary for various M-theory objects after reduction along $\xi$. The KK5 is the standard IIA KK monopole \cite{Bergshoeff:1998ef}, whereas the KK6, KK8, and NS9 are the exotic branes of \cite{Eyras:1999at,Sato:2000mw}.}
\label{tab:dict}
\end{table}

Table~\ref{tab:dict} presents a dictionary for various M-theory objects in terms of their IIA descendants after reduction along $\xi$. Switching between IIA frames amounts in 11d to picking a different $\xi'$ to reduce along, e.g.~we can rotate $\xi \mapsto g \xi g^{-1}$ with some $g \in \mathrm{SO}(5)$. Particularly, the background D6 and $\Dbar6$ are moved to the new poles $g \cdot N$ and $g \cdot S$ respectively. One may naturally ask whether we need multiple IIA frames to ``see'' the entire $\mathrm{SO}(5)$. The answer is yes and no.

\paragraph{\boldmath Yes if we want to construct all $\mathrm{SO}(5)$ symmetry operators.}

A choice of IIA frame is specified by two pieces of data:
\begin{itemize}
    \item a choice of rotation axis through $S^4$ (equivalently, a split $\mathbb{R}^4 \oplus \mathbb{R} \subset \mathbb{R}^5$), which fixes a subgroup $\mathrm{SO}(4) \cong (\mathrm{SU}(2)_L \times \mathrm{SU}(2)_R)/\mathbb{Z}_2$ of $\mathrm{SO}(5)$;\footnote{In our construction so far, this amounts to singling out $y^5$ from $y^{1,2,3,4}$, invariant under the $\mathrm{SO}(4)$.}
    \item a choice of embedding $\mathrm{U}(1)_\xi \subset \mathrm{SU}(2)_L$ (without loss of generality), generated by $\xi = J_{12}+J_{34}$.
\end{itemize}
As alluded to earlier, the available symmetry generators in this IIA frame generate the centralizer $(\mathrm{U}(1)_\xi \times \mathrm{SU}(2)_R)/\mathbb{Z}_2$.

\begin{table}[t!]
\centering\small
\begin{tabular}{@{}llll@{}}
\toprule
Frame & Ramond-Ramond & Geometric & Invisible\\
\midrule
$\xi$ & $\mathrm{U}(1)_\xi\subset \mathrm{SU}(2)_L$ & $\mathrm{SU}(2)_R$ & Rest of $\mathrm{SU}(2)_L$, $\mathbf2_{\pm1}$\\
$\xi'$ & $\mathrm{U}(1)_{\xi'}\subset \mathrm{SU}(2)_R$ & $\mathrm{SU}(2)_L$ & Rest of $\mathrm{SU}(2)_R$, $\mathbf2_{\pm1}$\\
\bottomrule
\end{tabular}
\caption{Two Hopf-type IIA frames built from the same split $\mathbb{C}^2 \oplus \mathbb{R} \subset \mathbb{R}^5$.}
\label{tab:frames}
\end{table}

To obtain the rest of $\mathrm{SU}(2)_L$ generated by $\mathbf{1}_{\pm2}$, one can use a different IIA frame with the same rotation axis but with, say, $\mathrm{U}(1)_{\xi'} \subset \mathrm{SU}(2)_R$, generated by $\xi' = J_{12}-J_{34}$, so that the centralizer is $(\mathrm{SU}(2)_L \times \mathrm{U}(1)_{\xi'})/\mathbb{Z}_2$. Together the two distinct IIA frames sharing the \textit{same} axis generate all of $\mathrm{SO}(4)$ (see table~\ref{tab:frames}).

Surprisingly, one needs only two IIA frames with \textit{different} axes to generate the full $\mathrm{SO}(5)$. We outline the proof as follows, generalizing the argument in \cite{Bah:2025vfu}. Let $\xi$ and $\xi'$ be two arbitrary IIA frames. Take any $X \in \mathfrak{u}(2)_\xi$ and $Y \in \mathfrak{u}(2)_{\xi'}$, then one can construct by conjugation
\begin{equation}
    W = \mathrm{Ad}_{e^X}Y = Y + [X,Y] + \tfrac{1}{2}[X,[X,Y]] + \dots \in \mathfrak{u}(2)_{\xi''} \, .
\end{equation}
Here $W$ generates a one-parameter subgroup $\{e^{sW}\}_{s\in\mathbb{R}} \subset \mathrm{U}(2)_{\xi''}$, which is manifest in a third IIA frame with $\xi'' = e^X \xi' e^{-X}$. The set $\mathsf{W}$ of all such $W$, together with $\mathfrak{u}(2)_\xi$, satisfies\footnote{The second factor $\mathfrak{u}(2)_{\xi'}$ is generated with $X=0$.}
\begin{equation}
    \mathfrak{so}(5) \supseteq \mathrm{span}\{\mathfrak{u}(2)_\xi,\mathsf{W}\} = \mathfrak{u}(2)_\xi + \mathfrak{u}(2)_{\xi'} + [\mathfrak{u}(2)_\xi,\mathfrak{u}(2)_{\xi'}] + [\mathfrak{u}(2)_\xi,[\mathfrak{u}(2)_\xi,\mathfrak{u}(2)_{\xi'}]] + \dots \, .
\end{equation}
Since $\dim{\mathfrak{u}(2)_\xi}=\dim{\mathfrak{u}(2)_{\xi'}}=4$, we have $\dim(\mathfrak{u}(2)_\xi+\mathfrak{u}(2)_{\xi'})\leq8<10=\dim{\mathfrak{so}(5)}$. It turns out that adding in the next-order term $[\mathfrak{u}(2)_\xi,\mathfrak{u}(2)_{\xi'}]$ suffices to saturate the inclusion for a suitable choice of $\xi'$. For example, given $\xi=J_{12}+J_{34}$ (with axis $y^5$), we may take $\xi'=J_{12}+J_{35}$ (with axis $y^4$). In general, one can show that, for any $\xi'$ whose axis differs from that of $\xi$, the inclusion is always saturated once all higher-order terms are taken into account (see appendix~\ref{app:frames}).

In short, every element of $\mathfrak{so}(5)$ is a real linear combination of elements in $\mathfrak{u}(2)_\xi \cup \mathfrak{u}(2)_{\xi'}$ and their commutators. A different rotation axis for $\xi'$ is necessary and sufficient to generate the entire $\mathfrak{so}(5)$.

The symmetry operators we will construct are labeled by group elements $g \in \mathrm{SO}(5)$, so the Lie algebra statement above translates into a finite product of symmetry operators \cite{Yamabe1950OnAA}, schematically, $e^{sW}=e^Xe^{sY}e^{-X}$. Nevertheless, the fusion of operators in two distinct IIA frames generally cannot be described within a single IIA frame, so strictly speaking it makes sense to talk about the product only in M-theory, in which case the notion of ``frames'' merely serves a bookkeeping purpose.\footnote{In other words, the hanging D8s or KK8s in section~\ref{sec:IIAops} realize only $\mathrm{U}(2)_\xi$ in a given $\xi$-frame, and we really need the hanging M9 description to realize $\mathrm{SO}(5)$ in full.}

\paragraph{\boldmath No if we want to measure the $\mathrm{SO}(5)$ irrep of any charged operator.}

As far as measuring the $\mathrm{SO}(5)$ irrep goes, one actually does not need all of the $\mathrm{SO}(5)$ symmetry generators. Every (finite-dimensional) irrep is uniquely specified by its highest weight, with which the Wilson line is labeled \cite{Beasley:2009mb,Bah:2026gcf}. The charge measurement of a Wilson line using the symmetry operators $U_g(M^5)$, with $g \in \mathrm{U}(2)_\xi$, in a given IIA frame returns the (normalized) characters $\chi(g)/\chi(1)$ of the $\mathrm{SO}(5)$ irrep.\footnote{More precisely, an $\mathrm{SO}(5)$ Wilson line in M-theory decomposes into a superposition of $\mathrm{U}(2)_\xi$ Wilson lines in the IIA frame $\xi$, according to the branching rule for $\mathrm{SO}(5)\supset\mathrm{U}(2)_\xi$. Therefore, when saying we perform the charge measurement, we really mean summing up the $\mathrm{U}(2)_\xi$ characters for the components within the $\mathrm{SO}(5)$ irrep.}

Moreover, the character is only a function of the conjugacy class of $g \in \mathrm{U}(2)_\xi \subset \mathrm{SO}(5)$, so $\chi(g)=\chi(t)$ for any representative $t$ in the maximal torus $T \subset \mathrm{U}(2)_\xi$, such that $g=hth^{-1}$ for some $h \in \mathrm{U}(2)_\xi$. A maximal torus of $\mathrm{U}(2)_\xi$ is also a maximal torus of $\mathrm{SO}(5)$, since they both have rank two, so every element of $\mathrm{SO}(5)$ is conjugate into $T$ and $\chi|_T$ determines $\chi$ on all of $\mathrm{SO}(5)$. It follows that the highest weight, and hence the $\mathrm{SO}(5)$ irrep, can already be fully determined in a single IIA frame.

\subsection{Regimes of control}\label{sec:control}

As mentioned earlier, the charged operators and the symmetry operators are better controlled/described in M-theory and IIA respectively. We argue below why this is the case.

The dilaton in \eqref{eq:IIA} reaches $e^\Phi\sim\sqrt N$ at the equator, so the IIA frame is strongly coupled. Quotienting $S^4$ by a subgroup $\mathbb Z_k\subset\mathrm{U}(1)_\xi$ while keeping the flux as $N$, i.e.~$\int_{S^4/{\mathbb Z_k}} G_4=N$, lowers the dilaton by a factor of $k$ to give  $e^\Phi\propto\sqrt N/k$.

\paragraph{Charged operators are controlled in M-theory.}

The background $\mathrm{AdS}_7\times S^4$ has curvature radius $L\sim N^{1/3}\ell_P$,
so 11d supergravity is reliable at large $N$. As we will show, the charged objects correspond to 11d gravitons, M2 giant gravitons, and maximal M2s. These are BPS probes with known actions. Their backreaction on the background is negligible, so they are described by their worldvolume actions in the fixed background.

However, the IIA descendants (D0s, D2 bubbles and F1s) live in a strongly coupled frame with singular D6 cores, so we will primarily make use of the topological sector of their worldvolume couplings.

\paragraph{Symmetry operators are defined in IIA.}

The symmetry operators in IIA are the hanging D8s and KK8s, which admit known worldvolume actions. Inside the region enclosed by the hanging D8, there is a Romans mass $G_0 \neq 0$, with $G_0=1$ for a single D8. As we will discuss in detail in section~\ref{sec:D8}, the Bianchi identity $dG_2 = -H_3G_0 + j_{\rm D6}$ induces the presence of $G_0N$ copies of Freed-Witten D6s in the interior, in addition to the pair of background D6-$\Dbar6$ at the poles. The massive region enclosed by the hanging D8 (and similarly the KK8) therefore backreacts at $\mathcal{O}(N^2)$, and so it cannot be treated reliably as a probe in the background.

The situation is arguably worse in M-theory. There the common 11d origin of the D8 and KK8 is the M9, which exists only within non-covariant massive 11d supergravity \cite{Bergshoeff:1998bs,Sato:2000mw}. Nonetheless, the M9 will prove useful as an organizational device to relate the D8 and KK8 in IIA.

In both cases, we will again mostly rely on the topological couplings of these branes, as far as charge measurement is concerned.

\paragraph{The orbifold window.}

As anticipated in section~\ref{sec:IIA}, consider $\mathrm{AdS}_7\times S^4/\mathbb Z_k$ with $1\ll N\ll k$. The M-theory circle has radius scaling as $N^{1/3} k^{-2/3} \ll 1$, i.e.~much smaller than the 11d Planck length, so M-theory is no longer a natural description.

On the contrary, the corresponding IIA background is weakly coupled ($e^\Phi\propto\sqrt N/k$), and has small curvature. Now the hanging D8 and KK8 backreact at $\mathcal{O}(N^2/k^2)$ and are thus probes. In this regime, both the charged operators and the symmetry operators are well-controlled in IIA. Importantly, the dynamics of the operators can be more credibly determined, which we will use to infer some qualitative behavior of the massive region at $k=1$.

\paragraph{Dual approaches.} In the following sections, we first construct the charged operators in M-theory and then study their descendants in IIA. For the symmetry operators we proceed in the opposite direction, by constructing the hanging D8 and KK8 in IIA before lifting them to the M9 in M-theory. We then show that the charge measurement is compatible across the M-theory/IIA duality.

%=====================================================================

\section{M2 Wilson line and its IIA descendants}\label{sec:M2}

We start off by applying the prescription in \cite{Bah:2026gcf} for Wilson lines as certain M2-brane configurations in M-theory, then we will study their descendants in IIA, namely, F1-strings and D2-branes, upon reduction along the Killing direction $\xi$. As already noted in \cite{Bah:2026gcf}, the Wilson lines obtained as such are labeled by $\mathrm{SO}(5)$ irreps whose highest weights $q$ are proportional to the integer flux $N$. We will complete this picture in section~\ref{sec:D0} by elucidating the realization of Wilson lines with $q<N$.

\subsection{M2 Wilson line}\label{sec:M2WL}

Charged operators of an $\mathrm{SO}(n+1)$ isometry group can be realized by branes wrapping a codimension-2 sphere of a sphere factor $S^n$ in the internal space, extending radially in AdS and ending on the conformal boundary \cite{Bah:2026gcf}. On $\mathrm{AdS}_7 \times S^4$, such Wilson lines correspond to M2-branes wrapping $M^1 \times S^2_P$, with $M^1$ a radial line in $\mathrm{AdS}_7$ ending at a boundary point, and $S^2_P \subset S^4$ a maximal codimension-2 sphere.

For the purposes of this work, it will be useful to characterize such a 2-sphere as follows. Take an oriented 2-plane $P \subset \mathbb{R}^5$, with orthogonal complement a 3-plane $P^\perp$. The 2-sphere $S^2_P$ is then defined as the unit 2-sphere in $P^\perp$. Picking a codimension-2 sphere $S^2_P$ therefore amounts to picking a 2-plane $P$. This choice manifests in the $\mathrm{SO}(5)$ irrep of the Wilson line through the unit 2-form $J_P$ of $P$, with components $(J_P)_{ab}=u_av_b-u_bv_a$ for any pair of orthonormal vectors $(u,v)$ in $P$, such that $\tfrac{1}{2}(J_P)_{ab}(J_P)^{ab}=1$. For example, if $P=(y^1,y^2)$, we have $(J_P)_{12}=-(J_P)_{21}=1$, then the M2 wraps the sphere $(y^3)^2+(y^4)^2+(y^5)^2=1$ at $y^1=y^2=0$.

Furthermore, we would like to take into account fluctuations of the internal support of the Wilson line within $S^4$. To do so, we encode the embedding $S^2_P \subset S^4$ by a set of real scalar fields $Y^a$, $a=1,\dots,5$, where $Y^aY_a=1$, and consider the profile as in \cite{Bah:2026gcf},
\begin{equation}
    Y^a(\tau,\sigma) = \chi^a_{\phantom{a}b}(\tau) \, Y^b_{(0)}(\sigma) \, ,
\end{equation}
where $\chi$ is a dynamical $\mathrm{SO}(5)$-valued scalar field depending on the worldline coordinate $\tau$ on $M^1$,\footnote{This scalar field $\chi(\tau)$ should be distinguished from the character $\chi(g)$ of the $\mathrm{SO}(5)$ irrep.} and $Y^b_{(0)}$ can be regarded as a reference embedding which depends only on the worldvolume coordinates $\sigma=(\sigma^1,\sigma^2)$ of $S^2_P$. On each point $\tau$ along $M^1$, $\chi(\tau)$ rotates $S^2_P$ to $\chi(\tau) \cdot S^2_P$ within $S^4$.

We then evaluate the Wess-Zumino action of the M2 on $M^1 \times S^2_P$, i.e.
\begin{equation}
    S_{\rm WZ} = 2\pi \int_{M^1 \times S^2_P} \mathcal{P}[C_3] = 2\pi N \int_{\Sigma^4} \mathcal{P}[(V_4)^g] \, ,
\end{equation}
where $\mathcal{P}$ denotes the pullback from the bulk to the M2 worldvolume, with $\mathcal{P}[y^a]=\chi^a_{\phantom{a}b} \, Y^b_{(0)}$. Together with \eqref{eq:G4gauged}, we also used Stokes' theorem with $\partial \Sigma^4 = M^1 \times S^2_P$ in the above.\footnote{More precisely, we can take $\Sigma^4 = B^3_P \times M^1$, where $\partial B^3_P = S^2_P$, then $\partial(B^3_P \times M^1) = M^1 \times \partial B^3_P - \partial M^1 \times B^3_P$. The latter gives an endpoint term on the boundary, which does not affect our conclusion here.} The result reads
\begin{equation}\label{eq:M2WL}
    S=\tfrac12\int_{M^1}q_{ab}\big(\chi^{-1}d_A\chi\big)^{ab}\,,\qquad q_{ab}=Nw(J_P)_{ab}\,,
\end{equation}
where $d_A\chi=d\chi+A\chi$. With $A$ transforming in the adjoint, the constant parameter $q$ lives in the dual Lie algebra $\mathfrak{so}(5)^\ast$. The integer $w$ denotes the wrapping number of the M2 on $S^2_P \subset S^4$. Its sign encodes the orientation of the M2, equivalently of $P$.

Let us comment on some crucial properties of this quantum mechanical model for the Wilson line, following \cite{Beasley:2009mb,Bah:2026gcf}. The Wilson line $W_q(M^1)=\int \mathcal{D}\chi \, e^{iS}$ depends on $q$ only via its coadjoint orbit, i.e.~$W_{\mathrm{Ad}_g^\ast q}(M^1)=W_q(M^1)$ for any $g \in \mathrm{SO}(5)$. We can therefore always conjugate $q$ by some $g$ to take the Cartan form,
\begin{equation}\label{eq:Cartan}
   q=q_1J_{12}+q_2J_{34} \, .
\end{equation}
Without loss of generality, we can take $q_1 \geq q_2 \geq 0$ such that $(q_1,q_2)$ sits in the fundamental Weyl chamber. Moreover, demanding worldline gauge invariance requires $q$ to be \emph{analytically integral}, specifically, $q_1,q_2 \in \mathbb{Z}$. The pair $(q_1,q_2)$ is then the highest weight of an $\mathrm{SO}(5)$ irrep, e.g.~$(1,0)=\mathbf{5}$ and $(1,1)=\mathbf{10}$. For $\mathrm{Spin}(5)$ irreps, $q_1,q_2$ can be both integers or both half-integers. The latter originates from fermionic objects, which we will not study in this work.

For a single M2 Wilson line labeled by a 2-plane $P \subset \mathbb{R}^5$, the $\mathrm{SO}(5)$ irrep is $(q_1,q_2)=(Nw,0)$. The case of $w=1$ corresponds to the maximal giant graviton \cite{McGreevy:2000cw}, which is dual to a half-BPS operator with $\Delta=2N$.

Given the Cartan form \eqref{eq:Cartan}, in order to activate a non-zero $q_2=Nw'$, we need to pair the original M2 with another M2 labeled by an orthogonal 2-plane $P' \perp P$. Importantly, this pair of M2s must be such that their worldvolume scalar fields $\chi(\tau)$ and $\chi'(\tau)$ are constrained to interlock with each other, ensuring that $P,P'$ are rotated together and remain orthogonal in $\mathbb{R}^5$. Two locked maximal giants (i.e.~$w=w'=1$) labeled by, say, $P=(y^1,y^2)$ and $P'=(y^3,y^4)$ intersect at the poles $y^5=\pm1$ of $S^4$, so they may recombine into a smooth M2 (similarly to the holomorphic giants of \cite{Mikhailov:2000ya} in $\mathrm{AdS}_5\times S^5$). Such an M2 bound state would be dual to a quarter-BPS operator with $\Delta=4N$.

In contrast, one can consider a pair of M2s labeled by planes $P,P'$, not necessarily coincident or orthogonal, with independent scalars $\chi(\tau),\chi'(\tau)$. They correspond individually to $\mathrm{SO}(5)$ irreps $(q,0)$ and $(q',0)$, then the pair yields the tensor product representation
\begin{equation}
    (q,0) \otimes (q',0) = \bigoplus_{i=0}^{q'} \bigoplus_{j=0}^{q'-i} (q+q'-2i-j,j) \, .
\end{equation}
Here $(q,q')$ appears exactly once in the decomposition, independently of $P$ and $P'$. For M2s, $q,q' \propto N$, but the formula above applies equally well to the 11d gravitons discussed later in section~\ref{sec:D0}.

\subsection{Reduction to IIA: the great divide}\label{sec:wrapornot}

Consider the reduction to IIA along $\xi$. As was shown in table~\ref{tab:dict}, the image of a given M2 in IIA is an F1 or a D2 depending on whether its internal support $S^2_P$ wraps the M-theory circle or not. This can be characterized in terms of the 2-plane $P$ as follows.

Any $\mathrm{SO}(5)$ rotation preserves the orthogonality $P \perp P^\perp$ in $\mathbb{R}^5$. In particular, $S^2_P \subset P^\perp$ is invariant under $\xi$ if and only if $P$ is, i.e.~$\xi P=P$. The condition therefore requires $P\subset\mathbb{C}^2$. Otherwise, $P\cap\mathbb{C}^2$ would be a real line in $\mathbb{C}^2$ which cannot be preserved by $\xi$.

Using $J_\xi^2=-1$ on $\mathbb{C}^2$, the $\xi$-invariant planes necessarily admit a unit 2-form $J_P = \pm v \wedge J_\xi v$ for any unit vector $v \in P$,
\begin{equation}
    \xi \cdot J_P = \pm (J_\xi v \wedge J_\xi v + v \wedge J_\xi^2 v) = 0 \quad \Leftrightarrow \quad [\xi,J_P]=0 \, .
\end{equation}
Each term above vanishes because it is a wedge product of a 1-form with itself. $\xi$-invariant planes $P=\mathrm{span}\{v,J_\xi v\}$ are thereby complex lines in $\mathbb{C}^2$, \emph{holomorphic} (resp.~\emph{anti-holomorphic}) if the sign of $J_P$ is positive (resp.~negative), since $J_\xi$ rotates $v$ into $J_\xi v$.\footnote{The orientation distinguishes between an M2 and an $\overline{\mathrm{M2}}$.} For example, $P=(y^1,y^2)$ and $(y^3,y^4)$ are holomorphic complex lines, as can be checked explicitly using \eqref{eq:xi}.

\paragraph{F1 for $P$ a complex line.}

When $P$ is $\xi$-invariant, i.e.~a complex line, then $S^2_P \subset P^\perp$ is rotated by $\xi$ about the $y^5$ axis, so the M2 wraps the M-theory circle and reduces to an F1 in IIA. Accordingly, the internal support of this F1 in $M^3 = S^4/S^1_\xi$ becomes $S^2_P/S^1_\xi \cong [-1,1]_\mu \times \{n_P\}$. The point $\{n_P\}$ results from the quotient by $S^1_\xi$, and can be understood in the following manner.

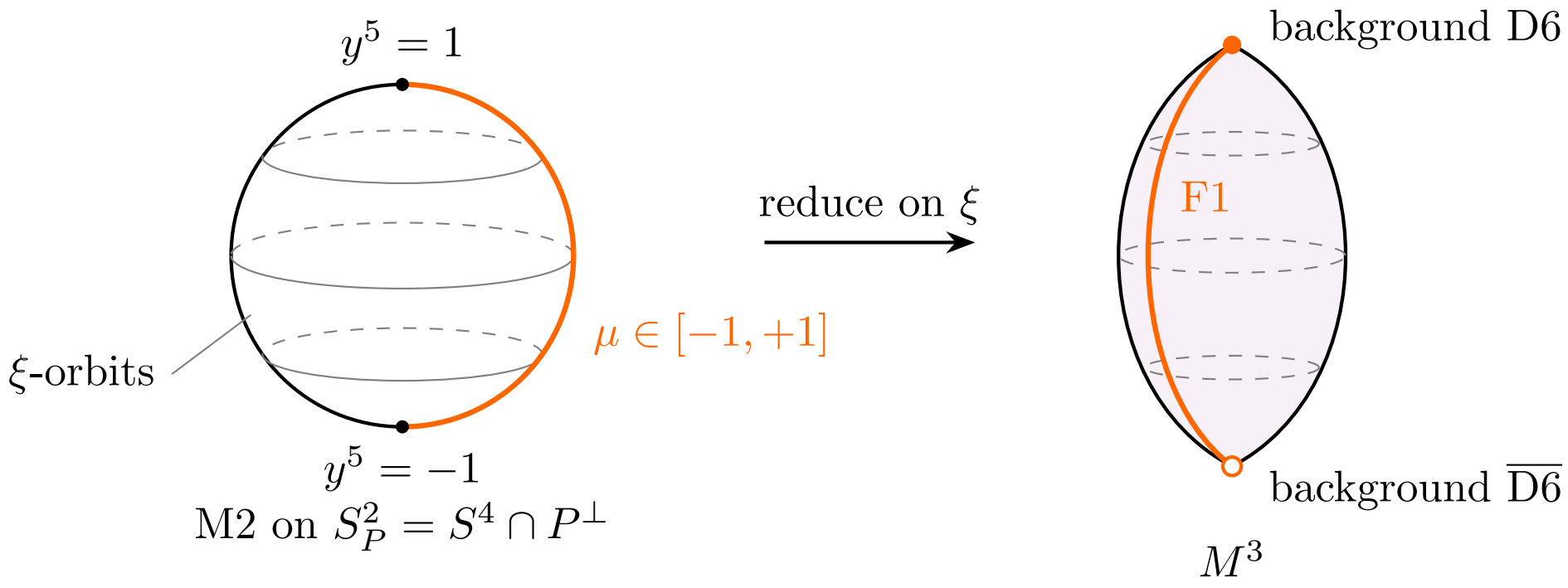
\begin{figure}[t!]
\centering
\begin{tikzpicture}[scale=1.05]
\draw[thick] (0,0) circle (1.3);
\draw[gray] (-1.062,0.75) arc (180:360:1.062 and 0.2);
\draw[gray,dashed] (1.062,0.75) arc (0:180:1.062 and 0.2);
\draw[gray] (-1.3,0) arc (180:360:1.3 and 0.25);
\draw[gray,dashed] (1.3,0) arc (0:180:1.3 and 0.25);
\draw[gray] (-1.062,-0.75) arc (180:360:1.062 and 0.2);
\draw[gray,dashed] (1.062,-0.75) arc (0:180:1.062 and 0.2);
\draw[very thick,orange!80!red] (0,1.3) arc (90:-90:1.3);
\fill (0,1.3) circle (0.05); \fill (0,-1.3) circle (0.05);
\node[above] at (0,1.32) {\small $y^5=1$};
\node[below] at (0,-1.32) {\small $y^5=-1$};
\draw[gray] (-1.15,-0.45) -- (-1.75,-0.9);
\node[left] at (-1.75,-0.9) {\small $\xi$-orbits};
\node[right,orange!80!red] at (1.32,-0.6) {\small $\mu\in[-1,+1]$};
\node at (0,-2.05) {\small M2 on $S^2_P=S^4\cap P^\perp$};
\draw[-{Stealth},thick] (2.75,0.1) -- (4.35,0.1) node[midway,above] {\small reduce on $\xi$};
\begin{scope}[xshift=6.3cm]
\fill[violet!6] (0,1.6) .. controls (1.15,1.0) and (1.15,-1.0) .. (0,-1.6) .. controls (-1.15,-1.0) and (-1.15,1.0) .. (0,1.6);
\draw[thick] (0,1.6) .. controls (1.15,1.0) and (1.15,-1.0) .. (0,-1.6) .. controls (-1.15,-1.0) and (-1.15,1.0) .. (0,1.6);
\draw[dashed,gray] (0,0.85) ellipse (0.66 and 0.09);
\draw[dashed,gray] (0,0) ellipse (0.86 and 0.13);
\draw[dashed,gray] (0,-0.85) ellipse (0.66 and 0.09);
\draw[very thick,orange!80!red] (0,1.6) .. controls (-0.85,0.95) and (-0.85,-0.95) .. (0,-1.6);
\fill[orange!80!red] (0,1.6) circle (0.07);
\draw[orange!80!red,thick,fill=white] (0,-1.6) circle (0.07);
\node[orange!80!red] at (-0.2,0.45) {\small F1};
\node[right] at (0.15,1.72) {\small background D6};
\node[right] at (0.15,-1.75) {\small background $\overline{\rm D6}$};
\node at (0,-2.3) {\small $M^3$};
\end{scope}
\end{tikzpicture}
\caption{Left: The $\xi$-invariant maximal $S^2_P$, whose $\xi$-orbits are its latitude circles. Their quotient is the polar arc. Right: The resulting F1 stretches between the background D6 and $\overline{\rm D6}$ at the poles of $M^3$. It runs along $[-1,+1]_\mu$ at the fiber point $n_P \in S^2_\mu$.}
\label{fig:F1geom}
\end{figure}

Recall from section~\ref{sec:IIA} that, away from the poles, $S^4$ is an $S^3$-fibration over $(-1,1)_\mu$, but each fiber $S^3_\mu$ is itself an $S^1_\xi$-fibration over $S^2_\mu$. Analogously, $S^2_P \subset S^4$ is an $S^1_\xi$-fibration over $(-1,1)_\mu \times \{n_P\}$, where $\{n_P\}$ is a point on the base $S^2_\mu$ of the Hopf fibration at every $\mu \in (-1,1)$ away from the poles. The nested fibration structure is reflected in the diagram below.
\begin{equation}\label{eq:fibrations}
\begin{array}{ccccccccc}
\big(S^1_\xi&\hookrightarrow&S^3_\mu&\to&S^2_\mu\big)&\hookrightarrow&S^4\setminus\{N,S\}&\to&(-1,1)_\mu\\[2pt]
\veq&&\vsub&&\vsub&&\vsub&&\veq\\[2pt]
\big(S^1_\xi&\hookrightarrow&S^2_P\cap S^3_\mu&\to&\{n_P\}\big)&\hookrightarrow&S^2_P\setminus\{N,S\}&\to&(-1,1)_\mu
\end{array}
\end{equation}
All the reduction does is to quotient out the common $S^1_\xi$ fibers in both rows above, so $\{n_P\}$ projects onto a point on the fiber $S^2_\mu$ of $M^3$. See figure~\ref{fig:F1geom} for a depiction of the F1 Wilson line.

\paragraph{D2 for $P$ not a complex line.}

When $P$ is not $\xi$-invariant, the M2 does not wrap the M-theory circle and reduces to a D2 in IIA, wrapping the image $\Sigma^2_P\subset M^3$ of $S^2_P$. Points of $S^2_P$ on a common $\xi$-orbit land on the same point of $\Sigma^2_P$, so the D2 may wrap $\Sigma^2_P$ more than once. This wrapping number is the degree of the map $S^2_P \to \Sigma^2_P$, i.e.~the number of points of $S^2_P$ over a generic point of $\Sigma^2_P$, counted with signs according to orientation.

\begin{figure}[t!]
\centering
\begin{tikzpicture}[scale=1.0]
\foreach \x in {0,4.6,9.2}{
\begin{scope}[xshift=\x cm]
\fill[violet!6] (0,1.6) .. controls (1.15,1.0) and (1.15,-1.0) .. (0,-1.6) .. controls (-1.15,-1.0) and (-1.15,1.0) .. (0,1.6);
\draw[thick] (0,1.6) .. controls (1.15,1.0) and (1.15,-1.0) .. (0,-1.6) .. controls (-1.15,-1.0) and (-1.15,1.0) .. (0,1.6);
\draw[dashed,gray] (0,0.85) ellipse (0.66 and 0.09);
\draw[dashed,gray] (0,-0.85) ellipse (0.66 and 0.09);
\fill[orange!80!red] (0,1.6) circle (0.07);
\draw[orange!80!red,thick,fill=white] (0,-1.6) circle (0.07);
\end{scope}}
\draw[dashed,gray] (0,0) ellipse (0.86 and 0.13);
\draw[dashed,gray] (9.2,0) ellipse (0.86 and 0.13);
\fill[blue!20] (0,1.6) .. controls (0.45,1.0) and (0.45,-1.0) .. (0,-1.6) .. controls (-0.45,-1.0) and (-0.45,1.0) .. (0,1.6);
\draw[blue!70!black,thick] (0,1.6) .. controls (0.45,1.0) and (0.45,-1.0) .. (0,-1.6) .. controls (-0.45,-1.0) and (-0.45,1.0) .. (0,1.6);
\begin{scope}
\clip (0,1.6) .. controls (0.45,1.0) and (0.45,-1.0) .. (0,-1.6) .. controls (-0.45,-1.0) and (-0.45,1.0) .. (0,1.6);
\draw[dashed,blue!45] (0.66,0.85) arc (0:180:0.66 and 0.09);
\draw[dashed,blue!45] (0.86,0) arc (0:180:0.86 and 0.13);
\draw[dashed,blue!45] (0.66,-0.85) arc (0:180:0.66 and 0.09);
\end{scope}
\draw[dashed,gray] (-0.66,0.85) arc (180:360:0.66 and 0.09);
\draw[dashed,gray] (-0.86,0) arc (180:360:0.86 and 0.13);
\draw[dashed,gray] (-0.66,-0.85) arc (180:360:0.66 and 0.09);
\draw[blue!70!black,thick,dashed] (-0.268,0.768) arc (246:294:0.66 and 0.09);
\draw[blue!70!black,thick,dashed] (-0.337,-0.120) arc (246.9:293.1:0.86 and 0.13);
\draw[blue!70!black,thick,dashed] (-0.268,-0.932) arc (246:294:0.66 and 0.09);
\node at (0,-2.1) {\small $P\subset\mathbb C^2$};
\node at (0,-2.55) {\small meridian D2, degree 2};
\fill[blue!25] (4.6,0) ellipse (0.86 and 0.13);
\draw[blue!70!black,thick] (4.6,0) ellipse (0.86 and 0.13);
\node at (4.6,-2.1) {\small $P\supset\mathbb R_{y^5}$};
\node at (4.6,-2.55) {\small folded D2 at $\mu=0$, degree 0};
\fill[blue!20,rotate around={25:(9.2,0)}] (9.2,0) ellipse (0.914 and 0.22);
\draw[blue!70!black,thick,rotate around={25:(9.2,0)}] (9.2,0) ellipse (0.914 and 0.22);
\begin{scope}
\clip[rotate around={25:(9.2,0)}] (9.2,0) ellipse (0.914 and 0.22);
\draw[dashed,blue!45] (10.06,0) arc (0:180:0.86 and 0.13);
\end{scope}
\draw[dashed,gray] (8.34,0) arc (180:360:0.86 and 0.13);
\node at (9.2,-2.1) {\small generic $P$};
\node at (9.2,-2.55) {\small D2, degree 1};
\end{tikzpicture}
\caption{IIA images of maximal M2s whose planes are not complex lines, with $M^3$ drawn as in figure~\ref{fig:F1geom} and the shaded regions the internal supports of the D2s. Left: For $P\subset\mathbb C^2$, the D2 wraps twice a sphere through the background D6 and $\overline{\rm D6}$, meeting each fiber in a circle, marked by dashed blue arcs on three fibers. For a Lagrangian $P$, with $\xi P\perp P$, each circle is a great circle of the fiber, and the arcs become the front half of each dashed ellipse. Middle: For $P$ containing the $y^5$ axis, it covers the equatorial fiber with two sheets of opposite orientations. Right: For generic $P$, it wraps once a sphere tilted between the other two cases, spanning only part of the range of $\mu$.}
\label{fig:D2s}
\end{figure}
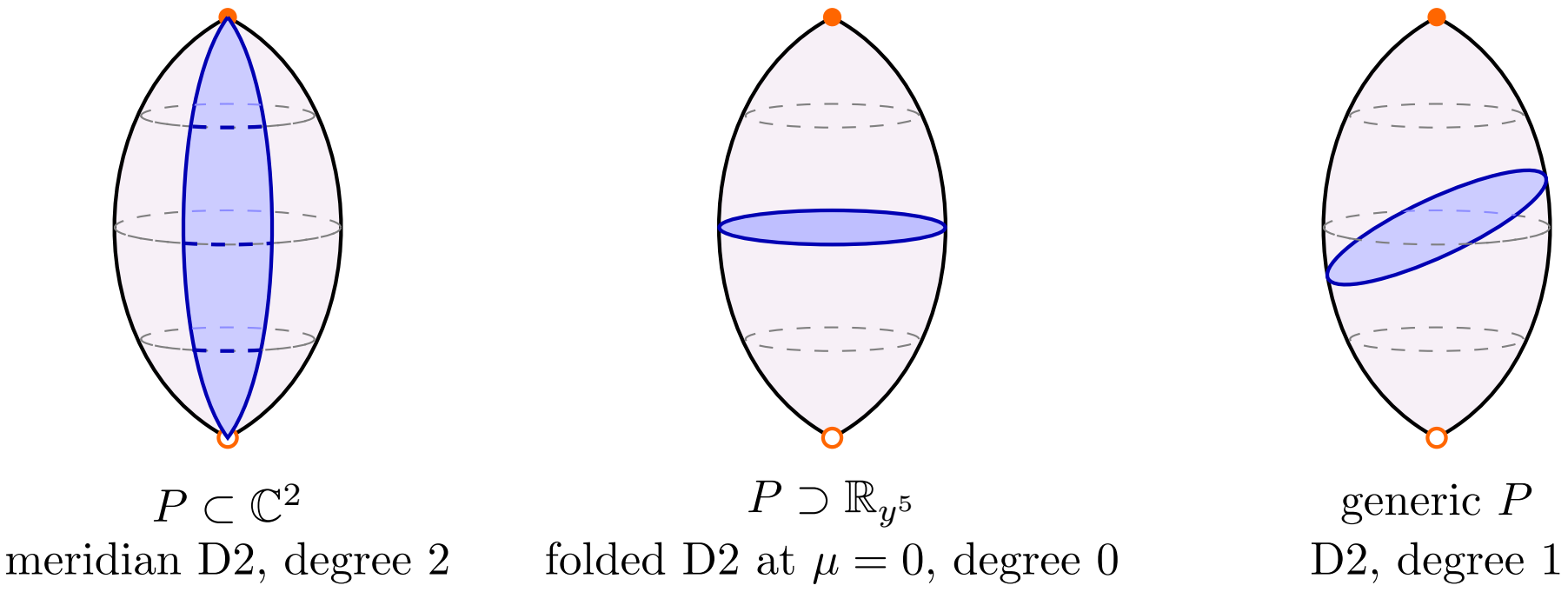

Degree $\neq 1$ cases arise if some $e^{t\xi}\neq1$ maps $S^2_P$ to itself, hence preserving $P^\perp$. Since $e^{t\xi}$ acts on $\mathbb{C}^2$ as $\cos(t) + \sin(t) J_\xi$, for $\sin(t) \neq 0$ it can preserve $P^\perp$ only if $P$ is a complex line. The only option is therefore $e^{\pi\xi}$. This results in the three cases below (see figure~\ref{fig:D2s} for an illustration).
\begin{itemize}
    \item \textbf{\boldmath Degree 2 for $P\subset\mathbb C^2$ not a complex line.} We have $P^\perp \supset \mathbb{R}_{y^5}$, then $e^{\pi\xi}$ acts on $S^2_P$ as a rotation by $\pi$ about the $y^5$ axis, with fixed points at the poles. Therefore, the quotient $S^2_P/\mathbb{Z}_2 \cong S^2$ identifies any point $x \in S^2_P$ away from the poles with $e^{\pi\xi}x$. Since the rotation map preserves orientation, the degree is 2. The D2 thus wraps a sphere through both poles twice. As $S^2_P$ is a meridian sphere of $S^4$, we call it the meridian D2. It meets each fiber in a circle, which is a great circle when $P$ is Lagrangian, i.e.~$\xi P\perp P$, as for $P=(y^1,y^3)$, and a smaller circle otherwise.
    \item \textbf{\boldmath Degree 0 for $P \supset \mathbb{R}_{y^5}$.} We have $P^\perp \subset \mathbb{C}^2$, then $e^{\pi\xi}$ acts on $S^2_P$, which lies at $y^5=0$, as the antipodal map, without any fixed point. Therefore, the quotient $S^2_P/\mathbb{Z}_2 \cong \mathbb{RP}^2$ identifies each point $x \in S^2_P$ with its antipodal partner. Since the antipodal map reverses orientation, the degree is 0. The D2 then folds onto the equatorial fiber $S^2_{\mu=0}$ of $M^3$ twice with opposite orientations. An example is $P=(y^1,y^5)$.
    \item \textbf{\boldmath Degree 1 for $P$ generic.} No rotation $e^{t\xi} \neq 1$ preserves $S^2_P$. Since a generic $\xi$-orbit meets $S^2_P$ only once, the degree is 1.
\end{itemize}
We remark that every closed surface in $M^3\cong S^3$ is null-homologous, as $H_2(M^3)=0$, so the degree describes the wrapping configuration but not a conserved D2 charge. The same holds for any closed D2 in $M^3$, including the D2 bubbles to be discussed in section~\ref{sec:myers}, whose only conserved charge is the dissolved D0 charge. Table \ref{tab:M2class} summarizes the configurations of these various IIA images depending on the choice of $P$.

\begin{table}[t!]
\centering\small
\begin{tabular}{@{}>{\raggedright\arraybackslash}p{3.6cm}>{\raggedright\arraybackslash}p{3.8cm}>{\centering\arraybackslash}p{1.9cm}>{\raggedright\arraybackslash}p{4.3cm}@{}}
\toprule
Plane $P$ & M2 wraps the unit sphere in & Wraps the M-theory circle & IIA image\\
\midrule
Holomorphic line\newline e.g.~$(y^1,y^2)$ & $P^\perp\supset\mathbb R_{y^5}$\newline e.g.~$(y^3,y^4,y^5)$ & \ding{51} & F1 along $[-1,+1]_\mu$ at $n_P$\\\addlinespace
Anti-holomorphic line & $P^\perp\supset\mathbb R_{y^5}$ & \ding{51} & $\overline{\mathrm{F1}}$\\\addlinespace
Other $P\subset\mathbb C^2$\newline e.g.~$(y^1,y^3)$ & $P^\perp\supset\mathbb R_{y^5}$\newline e.g.~$(y^2,y^4,y^5)$ & \ding{55} & D2 on a sphere through both poles\\\addlinespace
$P\supset\mathbb R_{y^5}$\newline e.g.~$(y^1,y^5)$ & $P^\perp\subset\mathbb C^2$, at $\mu=0$\newline e.g.~$(y^2,y^3,y^4)$ & \ding{55} & Folded D2 on the equatorial fiber\\\addlinespace
Generic & $P^\perp$ & \ding{55} & Tilted D2\\
\bottomrule
\end{tabular}
\caption{IIA descendants of maximal M2s.}
\label{tab:M2class}
\end{table}

\subsection{A Landau problem}\label{sec:F1}

The fact that the F1 Wilson line sits at a point $n_P$ on each fiber $S^2_\mu$ matches the prescription of \cite{Bah:2026gcf} for operators charged under the $\mathrm{SU}(2)$ isometry of $\mathbb{CP}^1 \cong S^2$.\footnote{In general, the branes underlying charged operators for $\mathrm{SU}(n+1)$ wrap a complex codimension-1 $\mathbb{CP}^{n-1} \subset \mathbb{CP}^n$.} This is no coincidence. The $\mathrm{SU}(2)_R$ charges of the Wilson line arise precisely from a (modified) Landau problem on the sphere \cite{Wu:1976ge,Haldane:1983xm}, namely, a charged particle of mass $M$ moving around a monopole with $q$ flux quanta, coupled to a background $\mathrm{SU}(2)$ gauge field $A^i$ that rotates the sphere. Its action is
\begin{equation}\label{eq:Landau}
    S=\int\frac{M}{2}\,|Dn|^2-iS_\mathrm{Berry} \, , \qquad Dn=dn-A\times n \, ,
\end{equation}
and the Berry term \cite{Berry:1984jv} is given by
\begin{equation}\label{eq:Berryterm}
    S_\mathrm{Berry}=q\int\Big[\cA(n)+\tfrac12n_iA^i\Big]\,,\qquad \cA=\tfrac12(1-\cos\alpha)\,d\beta\,,
\end{equation}
where $n = (\sin\alpha\cos\beta,\sin\alpha\sin\beta,\cos\alpha) \in S^2$.

The states of \eqref{eq:Landau} form Landau levels, labeled by $\ell=0,1,2,\dots$, of spin $\tfrac q2+\ell$ and energy \cite{Haldane:1983xm}
\begin{equation}\label{eq:LLenergy}
    E_\ell=\frac1{2M}\bigg[q\bigg(\ell+\frac{1}{2}\bigg)+\ell(\ell+1)\bigg]\,,
\end{equation}
so the lowest Landau level, of spin $q/2$, is separated from the next by a gap $(q+2)/2M$. As far as measuring the irrep of Wilson lines is concerned, we are interested only in these lowest-energy states. Projecting onto them removes the kinetic term and leaves only the Berry term. One can check that the remaining action \eqref{eq:Berryterm} is the coadjoint orbit action of $\mathrm{SU}(2)$ of the form \eqref{eq:M2WL}, up to a total derivative,
\begin{equation}\label{eq:BerryCO}
    S_\mathrm{Berry} = -\frac{iq}2\int{\rm tr}\big[(n_0\cdot\sigma)\,\chi^{-1}d_A\chi\big]\,,\quad n\cdot\sigma=\chi\,(n_0\cdot\sigma)\,\chi^{-1}\,,\quad d_A\chi=d\chi+iA^iT_i\chi\,,
\end{equation}
for any basepoint $n_0 \in S^2$, with $T_i=\tfrac{1}{2}\sigma_i$. Its path integral thus gives an $\mathrm{SU}(2)_R$ Wilson line with spin $j=q/2$.

The F1 obtained in section~\ref{sec:wrapornot} reproduces such a Wilson line for $q=N$. To see this, we study the topological coupling $2\pi \int B_2$ for the F1. A local expression for $B_2$ can be obtained using the equivariant completion of $H_3=dB_2$ in \eqref{eq:IIA}. Let us work in a gauge where $B_2$ vanishes at the poles (where the background D6s are located and IIA is unreliable), such that the coupling receives no contribution from the F1 endpoints, then
\begin{equation}\label{eq:Bform}
    B_2=\frac{3N}{8\pi}\,(1-\mu^2)\,d\mu\wedge\Big[\cA(n)+\tfrac{1}{2}n_iA^i\Big]+\frac{N}{4\pi}\,A^\xi\wedge d\mu+\frac{N}{16\pi}\,\mu(1-\mu^2)\,n_iF^i\,.
\end{equation}
Integrating the coupling along the internal support $[-1,1]_\mu$, the F1 action becomes
\begin{equation}\label{eq:F1action}
    S_{\rm WZ}=N\int_{M^1}A^\xi+N\int_{M^1}\Big[\cA(m)+\tfrac{1}{2}m_iA^i\Big]\,, \qquad m=-n_P \, ,
\end{equation}
which is the coadjoint orbit action for a $\mathrm{U}(2)_\xi \cong (\mathrm{U}(1)_\xi \times \mathrm{SU}(2)_R)/\mathbb{Z}_2$ Wilson line in the irrep $(j)_c = \big(\tfrac{N}{2}\big)_N$, as anticipated from the reduction of a maximal M2 with wrapping number $w=1$.\footnote{The \emph{Berry point} $m$, the point at which the moment map is evaluated, is the antipode of the position $n_P$ of the F1 on $S^2_\mu$, whereas for the charged particle of the Landau problem, $m$ is simply its position.} Table~\ref{tab:F1irreps} lists the representations that can be constructed using only F1s.

\begin{table}[t!]
\centering\small
\begin{tabular}{@{}m{0.30\textwidth}m{0.29\textwidth}m{0.33\textwidth}@{}}
\toprule
Configuration & $\mathrm{U}(2)$ representation $(j)_c$ & Spins $j$ included\\
\midrule
Single F1 & $\big(\tfrac N2\big)_N$ & $N/2$ only\\
\addlinespace[2ex]
$w$ coincident F1s\newline moving together & $\big(\tfrac{Nw}2\big)_{Nw}$ & $Nw/2$ only\\
\addlinespace[2ex]
$w\ge2$ F1s\newline at independent points & $\big(\tfrac N2\big)_N^{\otimes w}$ &
All $j\le\tfrac{Nw}2$\newline with $2j\equiv Nw$ mod 2\\
\bottomrule
\end{tabular}
\caption{$\mathrm{U}(2)$ representations reached by F1s alone. Coincident F1s give the component $\big(\tfrac{Nw}2\big)_{Nw}$ of $(Nw,0)$, and independent F1s the tensor products of $\big(\tfrac N2\big)_N$. Under fusion, all $\mathrm{SU}(2)_R$ spins appear for $N$ odd, but only integer spins for $N$ even. Other components of $(Nw,0)$ are reached by configurations discussed in sections~\ref{sec:D0}--\ref{sec:myers}.}
\label{tab:F1irreps}
\end{table}

\subsection{Brane realization of the branching rule}\label{sec:noncircle}

A classical M2 configuration that wraps a fixed $S^2_P \subset S^4$ is an $\mathrm{SO}(5)$ coherent state, but not a Wilson line. To construct the latter, as we did in section~\ref{sec:M2WL}, one needs to integrate over the dynamical worldvolume scalar $\chi$ on the M2, which rotates $S^2_P$ to $\chi \cdot S^2_P$ over all of $S^4$. The path integral then gives the trace in the $\mathrm{SO}(5)$ irrep $(Nw,0)$. We emphasize that the plane $P$ in \eqref{eq:M2WL} only determines a choice of the representative $q_{ab}=Nw(J_P)_{ab}$ on its coadjoint orbit, and the irrep $(Nw,0)$ does not depend on such a choice. For ease of exposition, let us set $w=1$ in this subsection.

Upon reduction along $\xi$, the M2 Wilson line descends to a sum of F1s and D2s. More precisely, when $\chi\cdot P$ is a complex line, the M2 reduces to an F1/$\overline{\mathrm{F1}}$ with a definite $\mathrm{U}(1)_\xi$ charge $c=\pm N$ as we saw in section~\ref{sec:F1}. Otherwise the M2 does not wrap the M-theory circle, so its momentum along the circle is not fixed. In terms of the resulting D2, this momentum is D0 charge dissolved in it as a quantized (but not fixed) worldvolume flux, i.e.~the Page charge
\begin{equation}\label{eq:pagecharge}
    c = \int_{\Sigma^2} f \in \mathbb{Z} \, .
\end{equation}
We will discuss the D2 in more detail in section~\ref{sec:myers}.

What we have observed is thus a brane realization of the branching rule. Specifically, since the $\mathrm{SO}(5)$ Wilson line is a trace over $(N,0)$, it splits into a sum of traces over its components under $\mathrm{U}(2)_\xi$, the subgroup manifest in IIA,
\begin{equation}\label{eq:sectors}
    (N,0)\cong\bigoplus_{2j=0}^{N}\ \bigoplus_{c=-2j,\,-2j+2,\,\dots,\,2j}(j)_c \, .
\end{equation}
Each sector has a fixed $\mathrm{U}(1)_\xi$ charge $c$ and is realized by IIA branes of a definite type.
\begin{itemize}
    \item \textbf{\boldmath $c=\pm N$.} The sector is realized by an F1/$\overline{\mathrm{F1}}$ carrying a fixed spin $j=\tfrac{N}{2}$.
    \item \textbf{\boldmath $|c|<N$.} Each of these sectors consists of D2s carrying a fixed D0 Page charge but with spins $\tfrac{|c|}{2} \le j \le \tfrac{N}{2}$ with $2j \equiv c$ mod 2.
\end{itemize}
Therefore, the $\mathrm{SO}(5)$ Wilson line is a single 11d object, but in IIA it is a sum over brane types.\footnote{By the same token, the F1 studied in section~\ref{sec:F1} is a genuine $\mathrm{SU}(2)_R$ Wilson line, but a classical F1 at a fixed Berry point $m \in S^2$ is just an $\mathrm{SU}(2)$ coherent state.}

%=====================================================================

\section{11d graviton and the D0}\label{sec:D0}

The configurations constructed in the previous section all lead to $\mathrm{SO}(5)$ Wilson lines in the irrep $(q,q')$ for some $q,q' \propto N$. We shall look for alternative objects that will give us $q,q'<N$. In fact, doing so turns out to be the key to help us identify the correct branes that measure the $\mathrm{U}(2)_\xi$ charges of the Wilson lines, which we will address in section~\ref{sec:IIAops}.

As alluded to in section~\ref{sec:noncircle}, the $\mathrm{U}(1)_\xi$ charge carried by the D2 is encoded by the D0 Page charge dissolved in it, so the natural guess is to simply take a bare D0 with momentum along the M-theory circle \cite{Banks:1996vh}, whose uplift is the 11d graviton.\footnote{We refer to the probe particle as the ``graviton,'' as in the giant graviton literature \cite{McGreevy:2000cw}. The backreacted 11d supergravity solution sourced by such a particle is a \emph{pp-wave} \cite{Hull:1984vh}, often called the \emph{M-wave} in brane scans \cite{Townsend:1997wg}. Our use of the graviton is also motivated by a similar study on $\mathrm{AdS}_5 \times S^5$ by \cite{Mignosa:2026mgf}.} Let us start with the latter.

\subsection{11d graviton}\label{sec:graviton}

The M2s considered earlier wrap some 2-sphere $S^2_P \subset P^\perp \subset \mathbb{R}^5$ (albeit being rotated by $\chi$), characterized via a choice of the orthogonal 2-plane $P \perp P^\perp$. On the other hand, the graviton orbits along a great circle in $S^4 \cap P$, so it is labeled by $P$ directly. For a fixed $P$, the graviton is an $\mathrm{SO}(5)$ coherent state. The Wilson line is obtained by integrating over rotated planes $\chi \cdot P$.

Suppose the graviton carries $q$ units of angular momentum along the great circle. Its energy is $E=q/L_{S^4}$, so it is dual to a half-BPS operator with $\Delta=EL_{\mathrm{AdS}_7}=2q$ where $L_{\mathrm{AdS}_7}=2L_{S^4}$, similarly to the M2.\footnote{As before, a pair of gravitons orbiting locked orthogonal planes give $(q,q')$, dual to a quarter-BPS operator with $\Delta=2(q+q')$, while independent gravitons give tensor products $(q,0)\otimes(q',0)$.} Importantly, $q$ is an integer that is not necessarily equal to $N$.

Although the planes $P$ are summed over in the path integral, thus giving the trace over $(q,0)$, it is again instructive for us to study the fate of different classical graviton configurations under reduction along $\xi$. Similarly to the M2, there are four qualitatively distinct scenarios.
\begin{itemize}
    \item \textbf{\boldmath $P$ a complex line.} The circle is a $\xi$-orbit. Since $\xi$-orbits are great circles only where $|\xi|$ is maximal, it lies in the equatorial $S^3=\{y^5=0\}$. All of the momentum is along the M-theory circle, so under the quotient the graviton becomes $q$ D0s (resp.~$\overline{\mathrm{D0}}$s) at rest at $\mu=0$ for $P$ holomorphic (resp.~anti-holomorphic). They sit at the Hopf image of $P$ on $S^2_{\mu=0}$, which is the Berry point $m=-n_P$ of the F1 with the same $P$. Collectively, the D0s/$\overline{\mathrm{D0}}$s carry a definite $\mathrm{U}(1)_\xi$ charge $c=\pm q$ and lie in the single $\big(\tfrac q2\big)_{\pm q}$ component of $(q,0)$.
    \item \textbf{\boldmath $P\subset\mathbb{C}^2$ not a complex line.} The graviton stays at $\mu=0$, but its circle is not a $\xi$-orbit. Only part of the momentum is along the M-theory circle, so in IIA it carries less than $q$ units of D0 charge, with the rest being motion on the $S^2_{\mu=0}$ fiber. This is analogous to a charged particle in a cyclotron motion around the monopole in the Landau problem.
    \item \textbf{\boldmath $P\supset\mathbb{R}_{y^5}$.} The circle passes through both poles. There is no momentum along the M-theory circle, so the graviton is $\mathrm{U}(1)_\xi$-neutral and runs between the poles along $\mu$, at a fixed point on the $S^2_\mu$ fiber. Note that in 11d the orbit is a smooth great circle.
    \item \textbf{\boldmath $P$ generic.} The graviton oscillates along $\mu$ without reaching the poles, with an amplitude that grows with the tilt of $P$ out of $\mathbb C^2$. There is also residual motion on the fibers.
\end{itemize}
The roles of $P\subset\mathbb C^2$ and $P\supset\mathbb R_{y^5}$ are exchanged relative to the D2s in table~\ref{tab:M2class}, since the graviton moves in $P$ while the M2 wraps $S^2_P=S^4\cap P^\perp$.

Except for complex lines, the classical D0 charge is generally not an integer (see appendix~\ref{app:1d}). The graviton is then a coherent state superposing several sectors $(j)_c$ of \eqref{eq:sectors}, with $N$ replaced by $q$. In each sector $(j)_c$, $|c|$ D0s/$\overline{\mathrm{D0}}$s sit in the Landau level $\ell=j-\tfrac{|c|}2$, and the remaining $q-2j$ units of angular momentum are motion along $\mu$.

\begin{figure}[t!]
\centering
\begin{tikzpicture}[scale=0.95]
\foreach \x in {0,3.6,7.2,10.8}{
\begin{scope}[xshift=\x cm]
\fill[violet!6] (0,1.6) .. controls (1.15,1.0) and (1.15,-1.0) .. (0,-1.6) .. controls (-1.15,-1.0) and (-1.15,1.0) .. (0,1.6);
\draw[thick] (0,1.6) .. controls (1.15,1.0) and (1.15,-1.0) .. (0,-1.6) .. controls (-1.15,-1.0) and (-1.15,1.0) .. (0,1.6);
\draw[dashed,gray] (0,0.85) ellipse (0.66 and 0.09);
\draw[dashed,gray] (0,0) ellipse (0.86 and 0.13);
\draw[dashed,gray] (0,-0.85) ellipse (0.66 and 0.09);
\fill[orange!80!red] (0,1.6) circle (0.07);
\draw[orange!80!red,thick,fill=white] (0,-1.6) circle (0.07);
\end{scope}}
% (a) complex line: D0s at rest
\fill[gray!70!black] (0.45,-0.11) circle (0.07);
\node at (0,-2.1) {\small (a) complex line $P$};
\node at (0,-2.55) {\small D0s at rest};
% (b) Lagrangian: circling the equatorial fiber
\draw[very thick,gray!70!black] (3.6,0) ellipse (0.86 and 0.13);
\draw[very thick,gray!70!black,-{Stealth}] (3.55,-0.13) -- (3.75,-0.128);
\node at (3.6,-2.1) {\small (b) $P=(y^1,y^3)$};
\node at (3.6,-2.55) {\small circling the fiber at $\mu=0$};
% (c) P containing y^5: pole to pole at a fixed fiber point
\draw[very thick,gray!70!black] (7.2,1.6) .. controls (7.7,0.9) and (7.7,-0.9) .. (7.2,-1.6);
\draw[very thick,gray!70!black,{Stealth}-{Stealth}] (7.542,0.55) .. controls (7.586,0.193) and (7.586,-0.193) .. (7.542,-0.55);
\node at (7.2,-2.1) {\small (c) $P\supset\mathbb R_{y^5}$};
\node at (7.2,-2.55) {\small pole to pole};
% (d) generic: oscillating along mu while moving on the fiber
\draw[very thick,gray!70!black,rotate around={35:(10.8,0)}] (10.8,0) ellipse (0.8 and 0.2);
\draw[very thick,gray!70!black,-{Stealth},rotate around={35:(10.8,0)}] (10.75,-0.2) -- (10.9,-0.199);
\node at (10.8,-2.1) {\small (d) generic $P$};
\node at (10.8,-2.55) {\small oscillating along $\mu$};
\end{tikzpicture}
\caption{IIA images of half-BPS gravitons, with $M^3$ drawn as in figure~\ref{fig:F1geom} and the thick gray curves their orbits. (a) For $P$ a complex line, the graviton is $q$ D0s at rest at a point on the equatorial fiber. (b) For other $P\subset\mathbb C^2$, here a Lagrangian plane, it circles the equatorial fiber, while for non-Lagrangian $P$ the circle is smaller. (c) For $P$ containing the $y^5$ axis, it runs back and forth between the poles at a fixed point on the fiber. (d) For $P$ generic, it runs around a tilted loop within $M^3$.}
\label{fig:gravitons}
\end{figure}
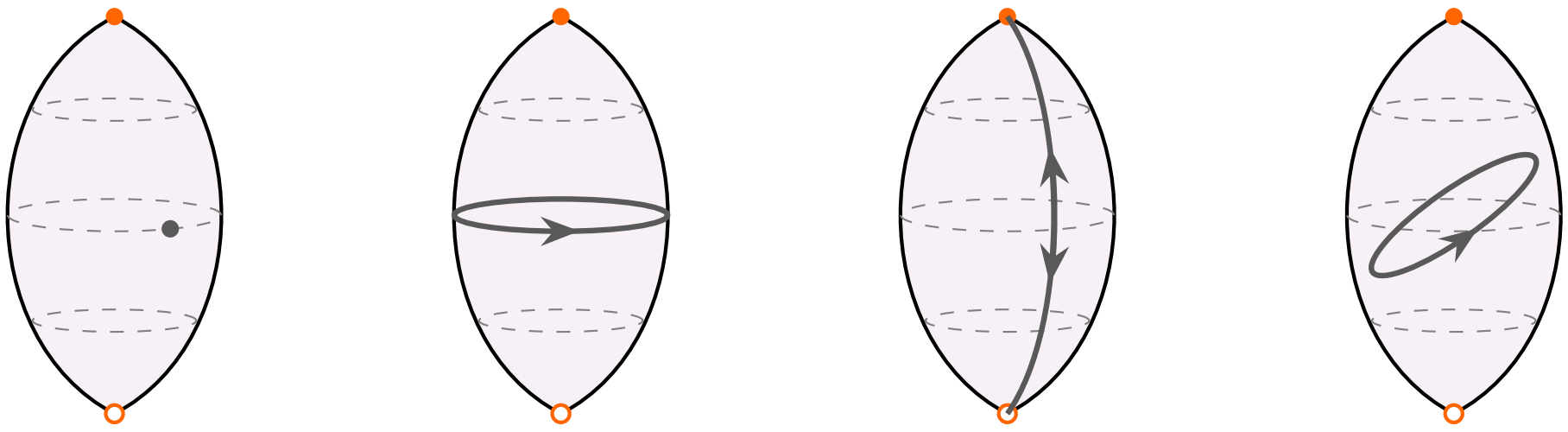

\subsection{D0 Wilson line}\label{sec:1d}

Let us check explicitly that the worldline theory of the D0 gives rise to a $\mathrm{U}(2)_\xi$ Wilson line. For simplicity, we focus on the case where $P$ is a (holomorphic) complex line, such that the 11d graviton reduces to $q$ D0s in IIA. As explained above, the other cases do not produce IIA configurations with definite D0 charges.

The full action of a single (Euclidean) D0 is
\begin{equation}\label{eq:D0Dp}
    S = S_{\rm DBI} - iS_{\rm WZ} = \int e^{-\Phi}\sqrt{g} - 2\pi i\int C_1 \, .
\end{equation}
We will study them separately below. The former provides intuition for the kinematics of the D0, although for $k=1$ only the latter is under control, as argued in section~\ref{sec:control}.

Consider $M^1$ as a radial line in $\mathrm{AdS}_7$ that ends on the conformal boundary at $z=0$, and parametrize the worldline coordinate as $\tau=\log z$.\footnote{In Poincar\'e coordinates, $ds^2(\mathrm{AdS}_7)=(dz^2+d\vec x^{\,2})/z^2$, so $\tau$ is the proper length along $M^1$ in unit-radius $\mathrm{AdS}_7$, and $4\,ds^2(\mathrm{AdS}_7)$ in \eqref{eq:IIA} contributes $4\,d\tau^2$.} As a function of $\mu \in [-1,1]$ and $n \in S^2_\mu$, we use the induced metric in \eqref{eq:IIA} to obtain
\begin{equation}\label{eq:D0DBIexp}
    \begin{aligned}
        S_\mathrm{DBI} = \int_{M^1} e^{-\Phi}\sqrt{g_{\tau\tau}} & = \int_{M^1} \frac{d\tau}{\sqrt{1-\mu^2}}\Big[4+\frac{(\mu')^2}{1-\mu^2}+\frac{1}{4}\,(1-\mu^2)|D_\tau n|^2\Big]^{1/2}\\
        & = \int_{M^1} d\tau\Big[2+(\mu^2+\tfrac14(\mu')^2)+\tfrac1{16}|D_\tau n|^2+\dots\Big]\,,
    \end{aligned}
\end{equation}
where $\mu'=\tfrac{d\mu}{d\tau}$ and $D_\tau n$ is the $\mathrm{SU}(2)_R$-covariant derivative inherited from $|Dn|^2$. In the second line, we performed an expansion around the equator $\mu=0$. Let us unpack the meaning of each term.
\begin{itemize}
    \item \textbf{Rest mass.} For a D0 at rest, $\mu'=0$ and $D_\tau n=0$, then the first line of \eqref{eq:D0DBIexp} gives
    \begin{equation}\label{eq:D0}
        S_{\rm DBI}=2\int_{M^1}\frac{d\tau}{\sqrt{1-\mu^2}}\,,
    \end{equation}
    which depends on $\mu$ through the size of the M-theory circle and is minimized at $\mu=0$. The prefactor $2$ then gives the dimension $\Delta=2q$ of the dual operator with $q=1$.
    \item \textbf{Harmonic oscillator.} The terms $\mu^2+\tfrac{1}{4}(\mu')^2$ describe a simple harmonic motion along $\mu$ of angular frequency $2$, centered at the equator $\mu=0$.\footnote{Near $\mu=0$ and up to the warp factor, the induced line element in units of $L_{\mathrm{AdS}_7}$ is
    \[ds^2\propto d\tau^2+\tfrac14\,d\mu^2+\tfrac1{16}|Dn|^2\,,\qquad \tfrac14=\big(L_{S^4}/L_{\mathrm{AdS}_7}\big)^2\,,
    \]
    so a displacement $d\mu$ on $S^4$ corresponds to a proper distance $\tfrac12d\mu$ in AdS units. In the standard form $\tfrac12m(\mu')^2+\tfrac12m\omega^2\mu^2$, the oscillator mass $m=2\cdot\tfrac14=\tfrac12$ is then the rest mass scaled by $\big(L_{S^4}/L_{\mathrm{AdS}_7}\big)^2$, which gives $\omega=2$.} Classically, a D0 oscillates about $\mu=0$, which corresponds to the graviton on a plane tilted out of $\mathbb{C}^2$ as depicted in figure~\ref{fig:gravitons}(d). Quantum mechanically, the ground state is localized near $\mu=0$.
    \item \textbf{Kinetic term on the fiber.} The term $\tfrac1{16}|D_\tau n|^2$ is the kinetic term for a particle of mass $2$ on an $S^2$ of radius $\tfrac{1}{4}$ in AdS units. Notably, the absence of a potential for $n$, as enforced by the $\mathrm{SU}(2)_R$ symmetry, means that there is no preferred position for the D0 on the $S^2_\mu$ fiber. As an $\mathrm{SU}(2)_R$ coherent state, the D0 sits on a fixed point on the fiber, but as an $\mathrm{SU}(2)_R$ Wilson line, $n$ is integrated over the whole fiber. By comparing to \eqref{eq:Landau}, one can confirm that this kinetic term, together with the Wess-Zumino coupling, defines a Landau problem.
\end{itemize}

Meanwhile, the Wess-Zumino action simply gives
\begin{equation}\label{eq:D0action}
    S_{\rm WZ}=\int_{M^1}\Big[A^\xi+\cA(n)+\tfrac12n_iA^i\Big]\,,
\end{equation}
using $C_1$ from \eqref{eq:IIA}. For $q$ D0s at the lowest Landau level this corresponds precisely to the coadjoint orbit action for a $\mathrm{U}(2)_\xi$ Wilson line in the irrep $\big(\tfrac{q}{2}\big)_q$, i.e.~the top component of the $\mathrm{SO}(5)$ irrep $(q,0)$. An excited state of $|c|$ D0s in Landau level $\ell$, with $q-2j$ quanta of motion along $\mu$, corresponds instead to the component $(j)_c$, $j=\tfrac{|c|}2+\ell$, of the irrep $(q,0)$.

%=====================================================================

\section{Interpolative family of charged operators}\label{sec:myers}

We showed in sections~\ref{sec:F1} and~\ref{sec:1d} that $\mathrm{U}(2)_\xi$ Wilson lines with irrep $\big(\tfrac{q}{2}\big)_q$ in IIA can be modeled by F1s, for $q$ a multiple of $N$, or by $q$ D0s. As an operator in the low-energy effective theory, the Wilson line of $N$ D0s is, at least naïvely, the same as that of a single F1, but it is not immediately obvious whether or how the two brane types are related.

To address the question, we uplift the operators back to M-theory, where the background geometry is smooth. There the gravitons and the M2s are related by the Myers effect \cite{Myers:1999ps} (also known as the dielectric effect), namely, $q$ gravitons moving on $S^4$ puff up into the M2 giant graviton \cite{McGreevy:2000cw,Janssen:2002cf}. The same connection was made recently between gravitons and D3 giant gravitons on $\mathrm{AdS}_5\times S^5$ in IIB \cite{Mignosa:2026mgf}. In the following, we will review the Myers effect in our setup, and then use it as a guide to study its image in IIA.

% Gravitons and M2-branes are related by the dielectric effect \cite{Myers:1999ps}, through which $q$ gravitons moving on $S^4$ puff up
% into an M2 giant graviton \cite{McGreevy:2000cw}. In $\mathrm{AdS}_5\times S^5$, \cite{Mignosa:2026mgf} used this to organize the $\mathrm{SO}(6)_R$-charged operators of IIB, which are gravitational waves at small charge and D3 giant gravitons at charge of order $N$, bridged by the dielectric effect. We show below that the same happens here, and that in IIA it relates the D0-branes of section~\ref{sec:D0} to the F1-strings of section~\ref{sec:F1}. The new feature is that a D2-brane interpolates between them, carrying the charge partly as dissolved D0 charge and partly through the $H_3$ flux it encloses.

\subsection{Myers effect: graviton $\to$ M2}\label{sec:11dfamily}

Following section~3.1 of \cite{McGreevy:2000cw}, we would like to construct a family of M2 giant gravitons, such that it interpolates between a graviton orbiting a great circle $S^4 \cap P$ and a static maximal M2 wrapping a 2-sphere $S^2_P = S^4 \cap P^\perp$, for any given choice of the 2-plane $P\subset\mathbb{R}^5$. These two limits were respectively constructed in sections~\ref{sec:graviton} and \ref{sec:M2WL}. We parametrize a generic member of the family as follows.

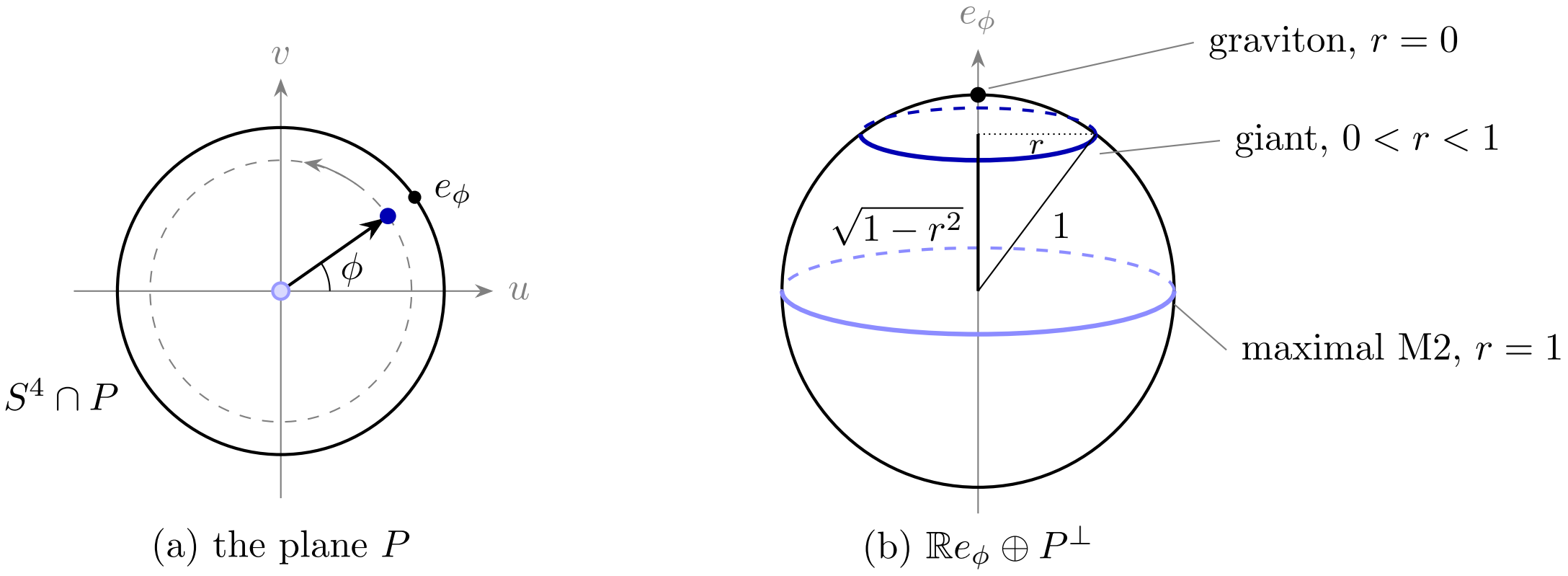
\begin{figure}[t!]
\centering
\begin{tikzpicture}[scale=1]
% (a) the plane P
\begin{scope}
\draw[gray,-{Stealth}] (-1.9,0) -- (1.95,0) node[right] {\small $u$};
\draw[gray,-{Stealth}] (0,-1.9) -- (0,1.95) node[above] {\small $v$};
\draw[thick] (0,0) circle (1.5);
\draw[dashed,gray] (0,0) circle (1.2);
\draw[gray,-{Stealth}] (55:1.2) arc[start angle=55,end angle=80,radius=1.2];
\draw[-{Stealth},thick] (0,0) -- (35:1.17);
\draw (0.45,0) arc[start angle=0,end angle=35,radius=0.45];
\node at (17:0.68) {\small $\phi$};
\fill[blue!70!black] (35:1.2) circle (0.075);
\fill (35:1.5) circle (0.06);
\draw[blue!40,thick,fill=blue!15] (0,0) circle (0.075);
\node[left] at (215:1.65) {\small $S^4\cap P$};
\node[right] at (35:1.55) {\small $e_\phi$};
\node at (0,-2.35) {\small (a) the plane $P$};
\end{scope}
% (b) R e_phi + P^perp
\begin{scope}[xshift=6.4cm,scale=1.2]
\draw[gray,-{Stealth}] (0,-1.7) -- (0,1.85) node[above] {\small $e_\phi$};
\draw[thick] (0,0) circle (1.5);
% maximal M2: equator
\draw[blue!45,thick,dashed] (1.5,0) arc[start angle=0,end angle=180,x radius=1.5,y radius=0.33];
\draw[blue!45,very thick] (-1.5,0) arc[start angle=180,end angle=360,x radius=1.5,y radius=0.33];
% giant: latitude at height sqrt(1-r^2)=0.8 (x1.5)
\draw[blue!70!black,thick,dashed] (0.9,1.2) arc[start angle=0,end angle=180,x radius=0.9,y radius=0.2];
\draw[blue!70!black,very thick] (-0.9,1.2) arc[start angle=180,end angle=360,x radius=0.9,y radius=0.2];
% graviton: pole
\fill (0,1.5) circle (0.06);
% right triangle
\draw (0,0) -- (0.9,1.2);
\draw[densely dotted] (0,1.2) -- (0.9,1.2);
\draw[thick] (0,0) -- (0,1.2);
\node[left] at (0,0.5) {\small $\sqrt{1-r^2}$};
\node[below,inner sep=1.5pt] at (0.45,1.2) {\scriptsize $r$};
\node[right] at (0.45,0.5) {\small $1$};
% labels
\draw[gray] (0.08,1.55) -- (1.65,1.9) node[right,black] {\small graviton, $r=0$};
\draw[gray] (0.93,1.05) -- (1.85,1.15) node[right,black] {\small giant, $0<r<1$};
\draw[gray] (1.5,-0.1) -- (1.9,-0.45) node[right,black] {\small maximal M2, $r=1$};
\node at (0,-1.96) {\small (b) $\mathbb R e_\phi\oplus P^\perp$};
\end{scope}
\end{tikzpicture}
\caption{The giant graviton family. (a) Projected to $P$, a generic M2 giant is a point displaced by $\sqrt{1-r^2}$ away from the origin along $e_\phi$, orbiting around the dashed circle. The graviton on the great circle $S^4 \cap P$ corresponds to $r=0$, while the maximal M2 at the origin corresponds to $r=1$. (b) The 4-space $\mathbb R e_\phi\oplus P^\perp$ at fixed $\phi$, with one direction of $P^\perp$ suppressed. A generic M2 giant wraps the 2-sphere (depicted as a circle) at height $\sqrt{1-r^2}$.}
\label{fig:giantgeom}
\end{figure}

Without loss of generality, let us pick an oriented orthonormal basis $(u,v)$ of $P$, such that $J_P u=v$, and denote by $e_\phi=\cos{\phi}\,u+\sin{\phi}\,v$ the unit vector at an angle $\phi$ in $P$. Take the 3-plane $P^\perp$ and displace it by $\sqrt{1-r^2}$ along $e_\phi$ from the origin of $\mathbb{R}^5$. Their intersection is a 2-sphere of radius $r$ (in units of $L_{S^4}$). The M2 then wraps such a 2-sphere and rotates rigidly in $\phi$ (see figure~\ref{fig:giantgeom}).\footnote{Externally, we place it at the center of global $\mathrm{AdS}_7$, such that the operator is dual to a conformal primary, with $\Delta=EL_{\mathrm{AdS}_7}$.} Since the Lagrangian is invariant under $\phi\mapsto\phi+c$ for any $c$, and $\phi\sim\phi+2\pi$, its conjugate momentum $q$ is conserved and quantized, i.e.~$q\in\mathbb Z$.

In fact, the orbital angular momentum receives two contributions from the M2 Lagrangian, one from the DBI term $\mathcal{L}_{\rm DBI}$ and the other from the Wess-Zumino coupling $\mathcal{L}_{\rm WZ}$ (see appendix~\ref{app:giantM2}),
\begin{equation}\label{eq:11dsplit}
    \begin{gathered}
        q=i\,\frac{\partial\mathcal L}{\partial\dot\phi}=q_{\rm DBI}+q_{\rm WZ}\,,\\
        q_{\rm DBI}=i\,\frac{\partial\mathcal L_{\rm DBI}}{\partial\dot\phi}=Nr^2\sqrt{1-r^2}\;\gamma\beta\,,\qquad q_{\rm WZ}=\frac{\partial\mathcal L_{\rm WZ}}{\partial\dot\phi}=Nr^3\,.
    \end{gathered}
\end{equation}
Here $\beta=L_{S^4}\sqrt{1-r^2}\,\dot\phi$ is the speed of every point on the 2-sphere and $\gamma=(1-\beta^2)^{-1/2}$. We therefore interpret $q_{\rm DBI}$ as the angular momentum of a relativistic particle moving on the circle of radius $\sqrt{1-r^2}\,L_{S^4}$. Its rest mass is given by $Nr^2/L_{S^4}=T_\mathrm{M2}\cdot4\pi r^2L_{S^4}^2$, i.e.~the M2 tension multiplied by the area of the 2-sphere. Meanwhile, $q_{\rm WZ}$ does not depend on the speed of the M2. There are two extreme cases.
\begin{itemize}
    \item At $r=0$, we get $q_{\rm DBI}=q$ and $q_{\rm WZ}=0$. The 2-sphere becomes a massless point particle orbiting around the great circle $S^4 \cap P$, i.e.~the graviton.
    \item At $r=1$, we get $q_{\rm DBI}=0$ and $q_{\rm WZ}=q=N$. The 2-sphere becomes static and centers at the origin of $\mathbb{R}^5$, i.e.~the maximal 2-sphere $S^2_P$. This maximal M2 gives the Wilson line \eqref{eq:M2WL} with wrapping number $w=1$.
\end{itemize}
We have thus built a family of M2 giant gravitons which interpolates between the two limits as desired. At a semi-classical level, one finds that the sphere radius $r$ is also quantized, so the family becomes discrete, which we will turn to next.

\paragraph{David vs.~Goliath.} At fixed $q$, the energy of the M2 giant graviton, as a function of the radius $r$ of the 2-sphere, is given by \cite[eq.~(3.25)]{McGreevy:2000cw}
\begin{equation}\label{eq:giantE}
    E(r)=\frac1{L_{S^4}}\sqrt{N^2r^4+\frac{(q-Nr^3)^2}{1-r^2}}\,.
\end{equation}
For $q\le N$, it has two degenerate stable minima at
\begin{itemize}
    \item $r=0$, i.e.~a point-like graviton, with $q_{\rm DBI}=q$ and $q_{\rm WZ}=0$;
    \item $r=q/N$, i.e.~a giant graviton, with
    \begin{equation}\label{eq:giantsplit}
        q_{\rm DBI}=q\bigg(1-\frac{q^2}{N^2}\bigg)\,,\qquad q_{\rm WZ}=\frac{q^3}{N^2}\,.
    \end{equation}
\end{itemize}
Together with the quantization $q \in \mathbb{Z}$, we obtain a discrete family of M2 giant gravitons with sphere radius $r=q/N$, bounded above by the maximal M2 at $q=N$.\footnote{The upper bound manifests dually as the fact that single-particle half-BPS operators of the $A_{N-1}$ theory terminate at charge $N$ \cite{McGreevy:2000cw}. Half-BPS operators with $q>N$ exist as multi-particle operators, realized in the bulk by several gravitons or giants as in sections~\ref{sec:M2WL} and \ref{sec:graviton}, or by a dual M5 giant expanding in $\mathrm{AdS}_7$ \cite{Grisaru:2000zn,Hashimoto:2000zp}.} For a full quantum treatment in terms of fuzzy spheres, we refer the reader to \cite{Janssen:2002cf}.

Since the graviton and the M2 giant are degenerate minima with $E=q/L_{S^4}$, they are both dual to the same half-BPS operator with scaling dimension $\Delta=EL_{\mathrm{AdS}_7}=2q$. These candidates are valid as effective descriptions in two different regimes. We compare the two by determining the physical sizes of the graviton and the M2 giant respectively.

The graviton is a plane wave orbiting around the great circle $S^4 \cap P$, but with fluctuations along directions of $P^\perp$. Consider the graviton displaced by a small distance $x \in P^\perp$ transverse from the great circle, such that the orbital radius is $(L_{S^4}^2-x^2)^{1/2}$. For a massless particle, its energy is given by the angular momentum divided by the orbital radius,
\begin{equation}
     E=\frac{q}{\sqrt{L_{S^4}^2-x^2}}\simeq\frac{q}{L_{S^4}}+\frac{q}{2L_{S^4}^3}\,x^2\,,
\end{equation}
which takes the form of the energy of a harmonic oscillator of mass $m=q/L_{S^4}$ and angular frequency $\omega=L_{S^4}^{-1}$. The ground state wavefunction is then a Gaussian of width
\begin{equation}\label{eq:gravwidth}
     \sigma\sim\frac{1}{\sqrt{m\omega}}=\frac{L_{S^4}}{\sqrt q}\sim q^{-1/2}N^{1/3}\,,
\end{equation}
where $L_{S^4} = (\pi N)^{1/3}$ \cite{Maldacena:1997re}. On the other hand, the M2 giant has a physical radius
\begin{equation}
    rL_{S^4} = \frac{q}{N} \, (\pi N)^{1/3} \sim qN^{-2/3} \, .
\end{equation}
This results in a dichotomy of effective descriptions.
\begin{itemize}
    \item \textbf{\boldmath Graviton for $q \ll N^{2/3}$.} We have $\sigma \gg 1 \gg rL_{S^4}$ (in Planck units), so the point-like graviton is a reliable supergravity mode.
    \item \textbf{\boldmath M2 giant for $q \gg N^{2/3}$.} We have $rL_{S^4} \gg 1 \gg \sigma$, so the M2 giant graviton is a reliable probe brane.
\end{itemize}
In this sense, the graviton puffs up into an M2 giant as we dial up the charge $q$.

\subsection{Brane transmutation: D0 $\to$ D2 $\to$ F1}\label{sec:transmutation}

\begin{figure}[t!]
\centering
\begin{tikzpicture}[scale=0.92]
\node[rotate=90] at (-2.1,2.2) {\small 11d: $S^4$};
\node[rotate=90] at (-2.1,-1.6) {\small IIA: $M^3$};
\foreach \x in {0,4.2,8.4}{\draw[thick] (\x,2.2) circle (1.1);}
\draw[gray] (0,2.2) ellipse (1.1 and 0.3);
\fill (0.8,2.0) circle (0.07);
\draw[gray,-{Stealth}] ([shift={(-145:1.1 and 0.3)}]0,2.2) arc[start angle=-145,end angle=-85,x radius=1.1,y radius=0.3];
% giant with r=0.32/1.1: center orbits at sqrt(1-r^2)=0.957 of the great circle
\draw[gray] (4.2,2.2) ellipse (1.053 and 0.287);
\fill[blue!20] (4.945,1.997) circle (0.32);
\draw[blue!70!black,thick] (4.945,1.997) circle (0.32);
\draw[gray,-{Stealth}] ([shift={(-145:1.053 and 0.287)}]4.2,2.2) arc[start angle=-145,end angle=-85,x radius=1.053,y radius=0.287];
\fill[blue!15] (8.4,2.2) ellipse (0.45 and 1.1);
\draw[blue!70!black,thick] (8.4,2.2) ellipse (0.45 and 1.1);
\foreach \yy/\rx in {2.8/0.36,2.2/0.45,1.6/0.36}{\draw[gray] (8.4,\yy) ellipse [x radius=\rx, y radius=0.08];}
\node at (0,0.82) {\small graviton};
\node at (4.2,0.82) {\small M2 giant};
\node at (8.4,0.82) {\small maximal M2};
\draw[-{Stealth},thick] (1.35,2.2) -- (2.85,2.2) node[midway,above] {\small $q$ grows};
\draw[-{Stealth},thick] (5.55,2.2) -- (7.05,2.2) node[midway,above] {\small $q\to N$};
\foreach \x in {0,4.2,8.4}{\draw[-{Stealth},thick] (\x,0.55) -- (\x,-0.15);}
\node[right] at (0.05,0.2) {\small reduce on $\xi$};
\foreach \x in {0,4.2,8.4}{
\begin{scope}[xshift=\x cm,yshift=-1.6cm,scale=0.8]
\fill[violet!6] (0,1.6) .. controls (1.15,1.0) and (1.15,-1.0) .. (0,-1.6) .. controls (-1.15,-1.0) and (-1.15,1.0) .. (0,1.6);
\draw[thick] (0,1.6) .. controls (1.15,1.0) and (1.15,-1.0) .. (0,-1.6) .. controls (-1.15,-1.0) and (-1.15,1.0) .. (0,1.6);
\draw[dashed,gray] (0,0) ellipse (0.86 and 0.13);
\fill[orange!80!red] (0,1.6) circle (0.08);
\draw[orange!80!red,thick,fill=white] (0,-1.6) circle (0.08);
\end{scope}}
\fill (0.36,-1.69) circle (0.055);
\fill[blue!20] (4.56,-1.66) circle (0.34);
\draw[blue!70!black,thick] (4.56,-1.66) circle (0.34);
\begin{scope}
\clip (4.56,-1.66) circle (0.34);
\draw[dashed,blue!45] (4.888,-1.6) arc (0:180:0.688 and 0.104);
\end{scope}
\draw[dashed,gray] (3.512,-1.6) arc (180:360:0.688 and 0.104);
\draw[very thick,orange!80!red] (8.4,-0.32) .. controls (7.72,-0.84) and (7.72,-2.36) .. (8.4,-2.88);
\draw[-{Stealth},thick] (1.2,-1.6) -- (2.95,-1.6);
\draw[-{Stealth},thick] (5.4,-1.6) -- (7.15,-1.6);
\node at (0,-3.3) {\small $q$ D0s at $m$};
\node at (4.2,-3.3) {\small D2 bubble};
\node at (8.4,-3.3) {\small F1 at $-m$};
\node at (0,-3.85) {\small $q\lesssim N^{2/3}$};
\node at (4.2,-3.85) {\small $N^{2/3}\ll q<N$};
\node at (8.4,-3.85) {\small $q=N$};
\end{tikzpicture}
\caption{IIA image of the M2 giant graviton family for $P$ a complex line. Top: In 11d a graviton in a $\xi$-orbit puffs up into an M2 giant, which at $q=N$ becomes the maximal M2. Bottom: The same objects in the IIA frame. All three are static as the orbit is along the M-theory circle. The angular momentum appears as $\mathrm{U}(1)_\xi$ charge, and is respectively carried by the D0s, dissolved in the D2 bubble, and induced on the F1.}
\label{fig:family}
\end{figure}
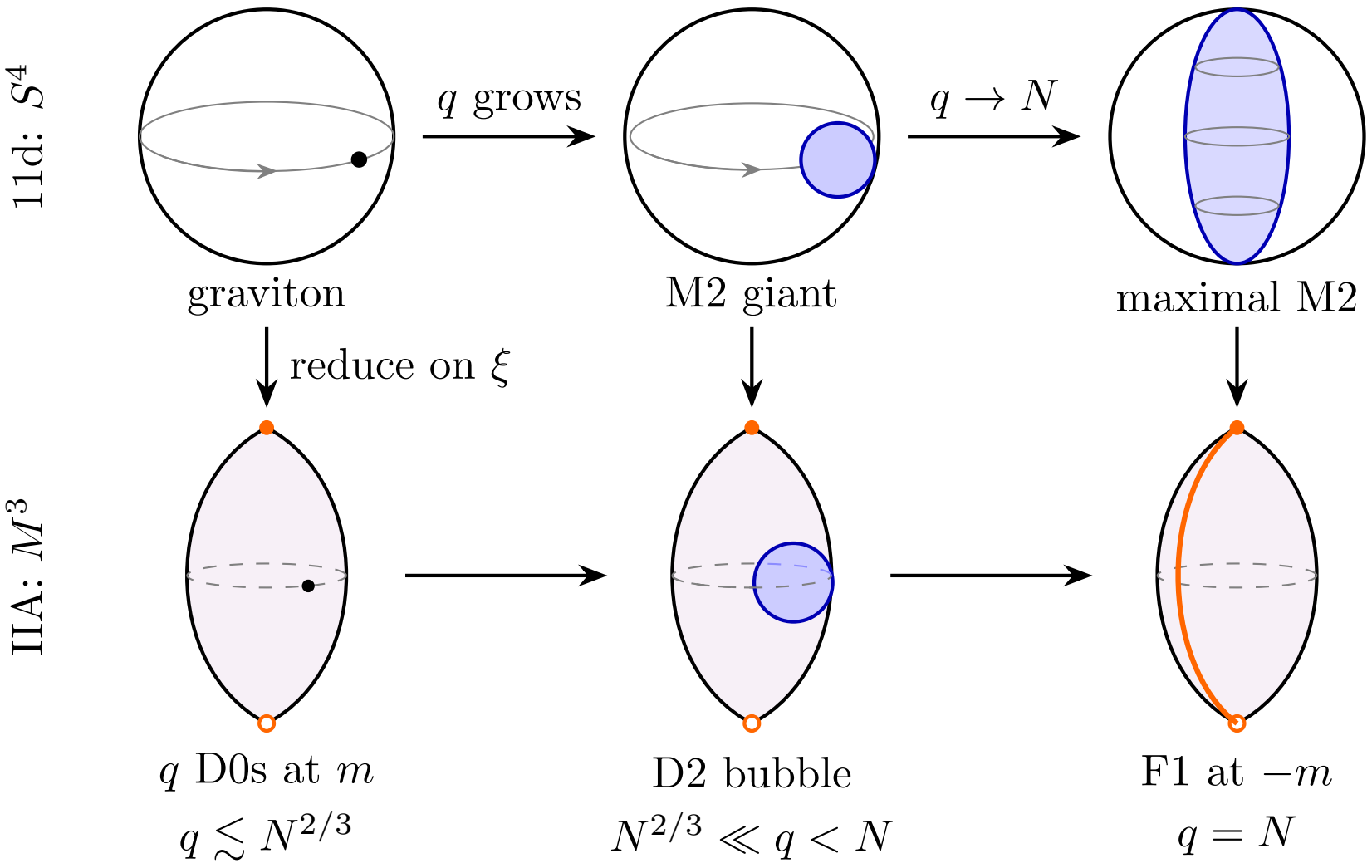

\begin{figure}[t!]
\centering
\begin{tikzpicture}[scale=0.78]
% lenses
\foreach \x in {0,3.6,7.2}{\foreach \y in {0,-4.3,-8.6}{
\begin{scope}[xshift=\x cm,yshift=\y cm]
\fill[violet!6] (0,1.6) .. controls (1.15,1.0) and (1.15,-1.0) .. (0,-1.6) .. controls (-1.15,-1.0) and (-1.15,1.0) .. (0,1.6);
\draw[thick] (0,1.6) .. controls (1.15,1.0) and (1.15,-1.0) .. (0,-1.6) .. controls (-1.15,-1.0) and (-1.15,1.0) .. (0,1.6);
\draw[dashed,gray] (0,0.85) ellipse (0.66 and 0.09);
\draw[dashed,gray] (0,0) ellipse (0.86 and 0.13);
\draw[dashed,gray] (0,-0.85) ellipse (0.66 and 0.09);
\fill[orange!80!red] (0,1.6) circle (0.07);
\draw[orange!80!red,thick,fill=white] (0,-1.6) circle (0.07);
\end{scope}}}
% column headers and arrows
\node at (0,2.35) {\small graviton};
\node at (3.6,2.35) {\small D2 bubble};
\node at (7.2,2.35) {\small maximal D2};
\foreach \y in {0,-4.3,-8.6}{
\draw[-{Stealth},thick] (1.2,\y) -- (2.4,\y);
\draw[-{Stealth},thick] (4.8,\y) -- (6.0,\y);}
% row labels
\node[rotate=90] at (-1.9,0) {\small other $P\subset\mathbb C^2$};
\node[rotate=90] at (-1.9,-4.3) {\small $P\supset\mathbb R_{y^5}$};
\node[rotate=90] at (-1.9,-8.6) {\small generic $P$};
% ---- row 1: other P in C^2 (non-Lagrangian example)
\draw[very thick,gray!70!black] (0,0) ellipse (0.55 and 0.085);
\draw[very thick,gray!70!black,-{Stealth}] (-0.05,-0.085) -- (0.15,-0.084);
\draw[thick,gray!70!black] (3.6,0) ellipse (0.55 and 0.085);
\draw[thick,gray!70!black,-{Stealth}] (3.3,-0.071) -- (3.42,-0.080);
\fill[blue!20] (4.076,0.758) .. controls (4.306,0.458) and (4.306,-0.542) .. (4.076,-0.843) .. controls (3.846,-0.542) and (3.846,0.458) .. (4.076,0.758);
\draw[blue!70!black,thick] (4.076,0.758) .. controls (4.306,0.458) and (4.306,-0.542) .. (4.076,-0.843) .. controls (3.846,-0.542) and (3.846,0.458) .. (4.076,0.758);
\draw[dashed,gray] (2.74,0) arc (180:360:0.86 and 0.13);
\draw[thick,gray!70!black] ([shift={(-75:0.55 and 0.085)}]3.6,0) arc[start angle=-75,end angle=-5,x radius=0.55,y radius=0.085];
\fill[blue!20] (7.2,1.6) .. controls (7.65,1.0) and (7.65,-1.0) .. (7.2,-1.6) .. controls (6.75,-1.0) and (6.75,1.0) .. (7.2,1.6);
\draw[blue!70!black,thick] (7.2,1.6) .. controls (7.65,1.0) and (7.65,-1.0) .. (7.2,-1.6) .. controls (6.75,-1.0) and (6.75,1.0) .. (7.2,1.6);
\begin{scope}
\clip (7.2,1.6) .. controls (7.65,1.0) and (7.65,-1.0) .. (7.2,-1.6) .. controls (6.75,-1.0) and (6.75,1.0) .. (7.2,1.6);
\draw[dashed,blue!45] (7.86,0.85) arc (0:180:0.66 and 0.09);
\draw[dashed,blue!45] (8.06,0) arc (0:180:0.86 and 0.13);
\draw[dashed,blue!45] (7.86,-0.85) arc (0:180:0.66 and 0.09);
\end{scope}
\draw[dashed,gray] (6.54,0.85) arc (180:360:0.66 and 0.09);
\draw[dashed,gray] (6.34,0) arc (180:360:0.86 and 0.13);
\draw[dashed,gray] (6.54,-0.85) arc (180:360:0.66 and 0.09);
\draw[blue!70!black,thick,dashed] (6.932,0.768) arc (246:294:0.66 and 0.09);
\draw[blue!70!black,thick,dashed] (6.863,-0.120) arc (246.9:293.1:0.86 and 0.13);
\draw[blue!70!black,thick,dashed] (6.932,-0.932) arc (246:294:0.66 and 0.09);
% ---- row 2: P containing y^5
\draw[very thick,gray!70!black] (0,-2.7) .. controls (0.5,-3.4) and (0.5,-5.2) .. (0,-5.9);
\draw[very thick,gray!70!black,{Stealth}-{Stealth}] (0.342,-3.75) .. controls (0.386,-4.107) and (0.386,-4.493) .. (0.342,-4.85);
% r=0.5 as in the top row: mu oscillates over |mu|<=sqrt(1-r^2)=0.866, i.e. -4.3 +- 1.386
\draw[thick,gray!70!black,{Stealth}-{Stealth}] (3.6,-2.914) -- (3.6,-5.686);
\fill[blue!20] (3.6,-3.75) ellipse (0.5 and 0.08);
\draw[blue!70!black,thick] (3.6,-3.75) ellipse (0.5 and 0.08);
\draw[thick,gray!70!black] (3.6,-3.75) -- (3.6,-3.6);
\fill[blue!25] (7.2,-4.3) ellipse (0.86 and 0.13);
\draw[blue!70!black,thick] (7.2,-4.3) ellipse (0.86 and 0.13);
% ---- row 3: generic P
\draw[very thick,gray!70!black,rotate around={35:(0,-8.6)}] (0,-8.6) ellipse (0.8 and 0.2);
\draw[very thick,gray!70!black,-{Stealth},rotate around={35:(0,-8.6)}] (-0.05,-8.8) -- (0.1,-8.799);
\draw[thick,gray!70!black,rotate around={35:(3.6,-8.6)}] (3.6,-8.6) ellipse (0.6 and 0.16);
\draw[thick,gray!70!black,-{Stealth},rotate around={35:(3.6,-8.6)}] (3.5,-8.76) -- (3.7,-8.759);
\fill[blue!20,rotate around={35:(4.091,-8.256)}] (4.091,-8.256) ellipse (0.32 and 0.11);
\draw[blue!70!black,thick,rotate around={35:(4.091,-8.256)}] (4.091,-8.256) ellipse (0.32 and 0.11);
\draw[thick,gray!70!black,rotate around={35:(3.6,-8.6)}] ([shift={(-60:0.6 and 0.16)}]3.6,-8.6) arc[start angle=-60,end angle=0,x radius=0.6,y radius=0.16];
\fill[blue!20,rotate around={25:(7.2,-8.6)}] (7.2,-8.6) ellipse (0.914 and 0.22);
\draw[blue!70!black,thick,rotate around={25:(7.2,-8.6)}] (7.2,-8.6) ellipse (0.914 and 0.22);
\begin{scope}
\clip[rotate around={25:(7.2,-8.6)}] (7.2,-8.6) ellipse (0.914 and 0.22);
\draw[dashed,blue!45] (8.06,-8.6) arc (0:180:0.86 and 0.13);
\end{scope}
\draw[dashed,gray] (6.34,-8.6) arc (180:360:0.86 and 0.13);
\end{tikzpicture}
\caption{IIA images of the M2 giant graviton family for planes that are not complex lines. Gray curves show the motion, shaded regions the D2s, and horizontal position stands for position on the fiber. Each row runs from the graviton of figure~\ref{fig:gravitons}, through a D2 bubble, to the maximal D2 of figure~\ref{fig:D2s}. Top: other $P\subset\mathbb C^2$. Middle: $P\supset\mathbb R_{y^5}$. Bottom: generic $P$. None of these members has a definite D0 charge.}
\label{fig:familyother}
\end{figure}
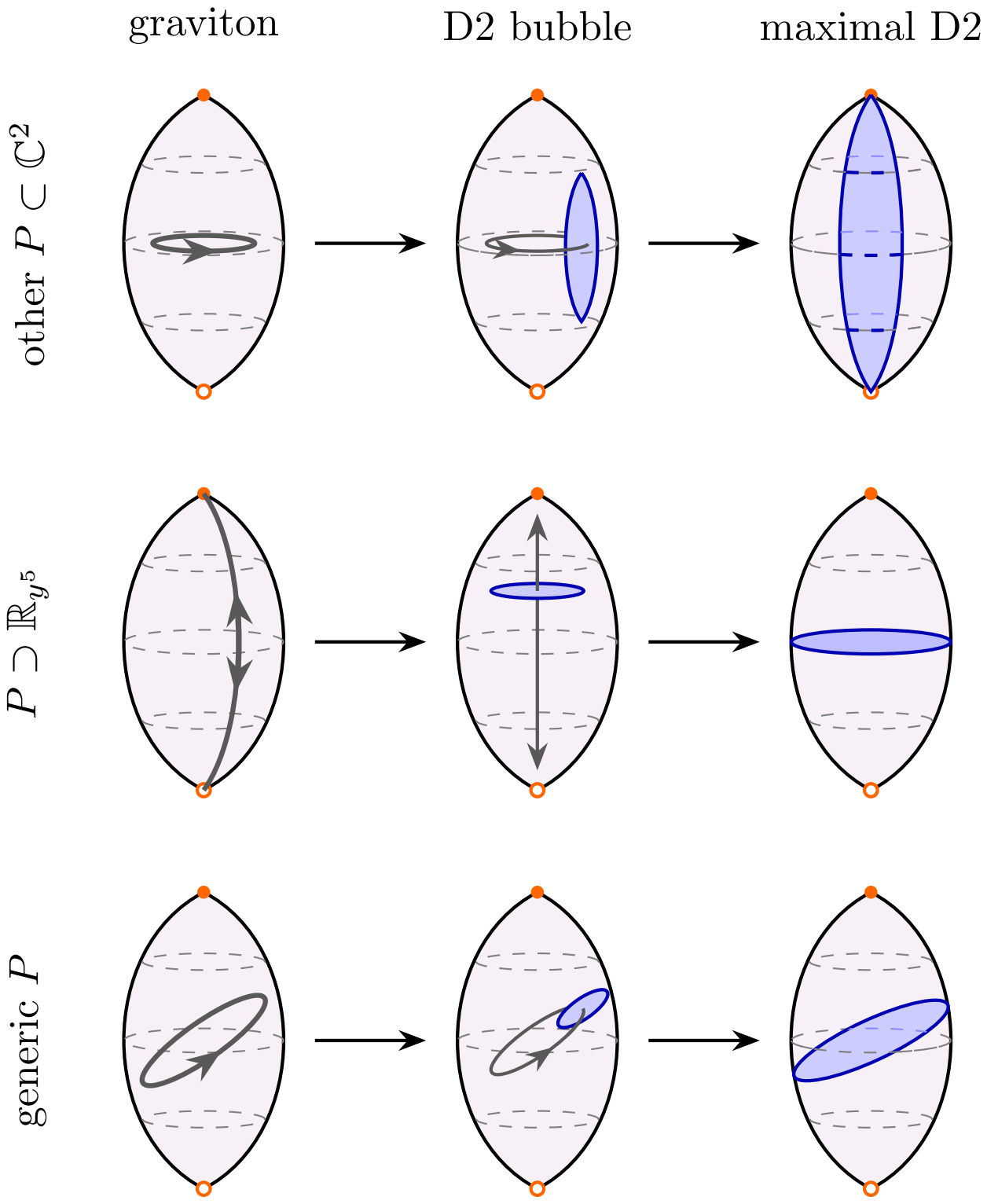

Upon reduction along $\xi$, the IIA image of the M2 giant graviton family depends on the choice of $P$, as we expected already from the analyses in sections~\ref{sec:wrapornot} and \ref{sec:graviton} for the two ends of the family. Let us briefly describe the IIA images of the generic M2 giants, following the same classification of $P$ as before.
\begin{itemize}
    \item \textbf{\boldmath $P$ a complex line.} For $P$ holomorphic, $\xi$ acts on $P$ as $J_P$, which rotates the unit vector $e_\phi$ along $P$. As a result, the M2 giant goes around a $\xi$-orbit and does not wrap the M-theory circle for $0 \leq r < 1$, thus descending to a D2 bubble in IIA. We call it a \emph{D2 bubble} since it is a closed spherical D2, with no net D2 charge. Note that the orbital motion of the M2s is quotiented out under the reduction, so they become static IIA configurations. For $r=1$, the M2 is static and wraps the maximal $S^2_P = S^4 \cap P^\perp$, which is $\xi$-invariant and wraps the M-theory circle, thus descending to an F1 in IIA. The family runs from $q$ D0s, through a D2 bubble, to an F1 (see figure~\ref{fig:family}). All the orientations flip if $P$ is anti-holomorphic.
    \item \textbf{\boldmath $P \subset \mathbb{C}^2$ not a complex line.} Since $\xi$ does not preserve $P$, none of the members wraps the M-theory circle, so their IIA images are generally not static. The family runs from a graviton orbiting around the equatorial fiber, through a D2 bubble spanning $|\mu| \leq r$ and orbiting around the fibers, to the meridian D2 through both poles (see top row of figure~\ref{fig:familyother}).
    \item \textbf{\boldmath $P \supset \mathbb{R}_{y^5}$.} The family runs from a neutral graviton moving between the poles, through a D2 bubble folded over a single fiber and oscillating along $|\mu| \leq \sqrt{1-r^2}$, to the D2 folded over the equatorial fiber (see middle row of figure~\ref{fig:familyother}).
    \item \textbf{\boldmath $P$ generic.} The family runs from a graviton orbiting around a tilted loop, through an orbiting tilted D2 bubble, to the tilted D2 (see bottom row of figure~\ref{fig:familyother}).
\end{itemize}
We emphasize again that except when $P$ is a complex line, the classical configurations described above correspond to $\mathrm{SO}(5)$ coherent states superposing multiple $(j)_c$ components of $(q,0)$, hence no definite D0 charge.\footnote{IIA images of giants that do not move along the M-theory circle also appear for $\mathrm{AdS}_4\times S^7/\mathbb Z_k$ \cite{Giovannoni:2011pn,Lozano:2013ehu,Nishioka:2008ib}. There the circle acts freely, so there is no analog of $P\supset\mathbb R_{y^5}$, which reaches the fixed points of $\xi$.} From here on we focus on the case where $P$ is a (holomorphic) complex line.

We refer to the chain of brane type changes along the complex-line family as a \emph{brane transmutation}, borrowing the term from \cite{Gomberoff:1999zy}, where a D6 catalyzes the transmutation of an NS5 into a D4, and \cite{Angelantonj:2000hi}, where flux on a D9 carries D5 charge. The first step, D0 $\to$ D2, is the magnetic version of the Myers effect found in \cite{Das:2000ab}.\footnote{A similar pattern appears in the $\mathrm{SU}(2)$ WZW model, i.e.~on $S^3$ with $H_3$ flux \cite{Bachas:2000ik,Alekseev:2000fd}, where the branes wrap conjugacy classes. Going between the central elements $1$ and $-1$ runs from a D0, through spherical D2s, to a D0 at the antipode, much as our family runs from D0s at $m$, through a D2 bubble, to the F1 at $-m$.} Along the family the effective operator always corresponds to the same component $\big(\tfrac q2\big)_q$, and only the brane carrying the $\mathrm{U}(1)_\xi$ charge changes, with the D2 bubble interpolating between the point-like D0s and the F1.

\subsection{The $\mathrm{U}(1)_\xi$ charge in IIA terms}\label{sec:IIAcharge}

As we will see in section~\ref{sec:IIAops}, the symmetry operators, realized as hanging branes, are easier to construct and better defined in IIA than in M-theory, and so is the measurement of charges. Rather than reading off the $\mathrm{U}(1)_\xi$ charge $c=q$ in one go, a hanging brane measures its two shares $q_{\rm DBI}$ and $q_{\rm WZ}$ through separate mechanisms. It is therefore important for us to understand concretely what these two shares are in IIA terms.

When $P$ is a complex line, an M2 giant reduces to a D2 bubble supported on $M^1 \times \Sigma^2$, where $\Sigma^2$ is the image of the 2-sphere wrapped by the M2 giant. The relevant Wess-Zumino coupling of the D2 is $2\pi\int \mathcal{F} \wedge C_1$, with which there are two distinct notions of dissolved D0 charge, namely,
\begin{itemize}
    \item the \emph{Page charge} $Q_P = \int_{\Sigma^2} f \in \mathbb{Z}$, which is conserved and quantized, but is not invariant under large gauge transformations $a \to a - \Lambda$;
    \item the \emph{Maxwell charge} $Q_M = \int_{\Sigma^2} \mathcal{F}$, where $\mathcal{F} = f + B_2$, which is gauge-invariant (under $B_2 \to B_2 + d\Lambda$ and $a \to a - \Lambda$) but not quantized in general.
\end{itemize}
Moreover, only the gauge-invariant combination $\mathcal{F}$ enters the DBI action of the D2. Our goal is to make an identification between these IIA charges and the 11d charges as
\begin{equation}\label{eq:IIAchargesidentify}
    q = Q_P \, , \qquad q_{\rm DBI} = Q_M \, , \qquad q_{\rm WZ} = Q_P - Q_M \, .
\end{equation}

\paragraph{The induced share $\boldsymbol{q_{\rm WZ}}$.}

Recall that $\xi$ acts on $P$ as $J_P$ and shifts the angular position $\phi$ of the M2 giant along the M-theory circle. In the notation of section \ref{sec:M2WL}, the embedding $Y:M^1\times S^2\to S^4$ of the M2 can therefore be written as the flow of $\xi$, i.e.~$Y^a(\tau,\sigma)=\chi^a_{\phantom{a}b}(\tau)\,Y_{(0)}^b(\sigma)$ with $\chi(\tau)=e^{\phi(\tau)\xi}$, and $Y_{(0)}$ is the M2 position at $\phi=0$. Accordingly, the Wess-Zumino action of the M2 is given by the pullback of $C_3$,
\begin{equation}
    S_{\rm WZ} = 2\pi \int_{M^1 \times S^2} \mathcal{P}[C_3] \, , \qquad \mathcal{L}_{\rm WZ} = \int_{S^2} \iota_{\partial_\tau} \mathcal{P}[C_3] \, ,
\end{equation}
such that $S_{\rm WZ} = \int d\tau\,\mathcal{L}_{\rm WZ}$. Note also that $\iota_{\partial_\tau}\mathcal{P}[C_3]=\mathcal{P}[\iota_{\dot{Y}}C_3]$, where $\dot{Y}=\tfrac{\partial Y}{\partial\tau}=Y_\ast\partial_\tau$.

Since $\dot{Y}=\dot{\phi}\,\xi$, only the components of $C_3$ with a leg along the M-theory circle contribute. With $C_3\supset -B_2\wedge d\phi/2\pi$, we find
\begin{equation}
    \mathcal L_{\rm WZ}=\int_{S^2}\mathcal{P}[\iota_{\dot{Y}}C_3]=\dot\phi\int_{S^2}\mathcal{P}[\iota_\xi C_3]=-\dot\phi\int_{\Sigma^2}\mathcal{P}[B_2]\,.
\end{equation}
The last term should be understood as the pullback of $B_2$ after the projection $S^2 \to \Sigma^2$ in IIA. We can then express the induced share using Stokes' theorem,
\begin{equation}\label{eq:qWZIIA}
    q_{\rm WZ}=\frac{\partial\mathcal{L}_{\rm WZ}}{\partial\dot{\phi}}=-\int_{\Sigma^2} B_2=-\int_{V^3} H_3
\end{equation}
as the $H_3$ flux enclosed by the D2 bubble in IIA. Here we omitted the pullback notation for simplicity, and $V^3$ is the region bounded by $\Sigma^2$.

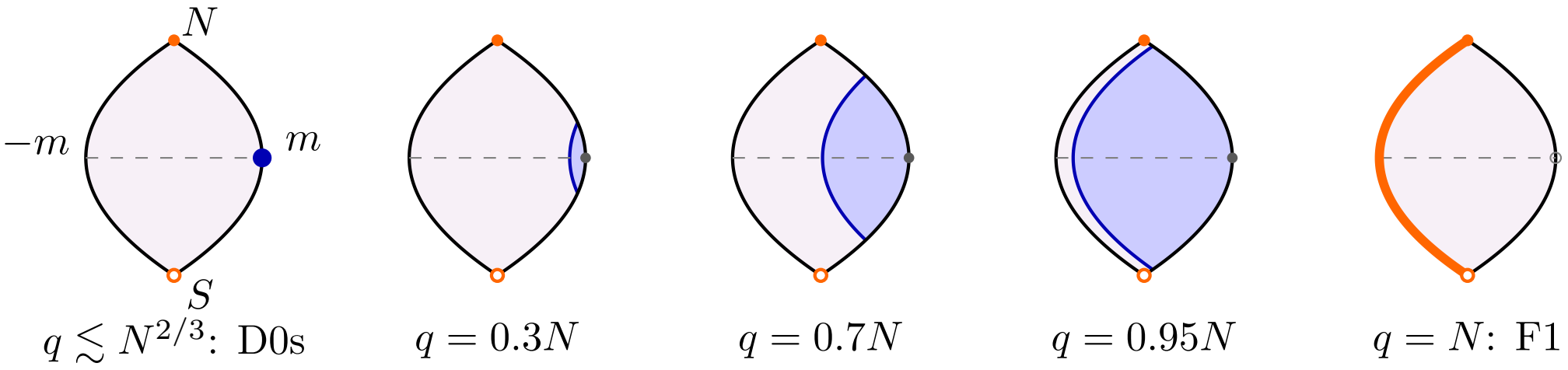
\begin{figure}[t!]
\centering
\begin{tikzpicture}[scale=1.0]
% M^3 drawn as the lens of figure 1: half-width w(mu)=0.75(1-mu^2)
\def\lens{plot[domain=-1:1,samples=80] ({0.75*(1-\x*\x)},{\x}) -- plot[domain=1:-1,samples=80] ({-0.75*(1-\x*\x)},{\x}) -- cycle}
\def\poles{\fill[orange!80!red] (0,1) circle (0.05); \draw[orange!80!red,thick,fill=white] (0,-1) circle (0.05);}
% point-like limit: D0s at m
\begin{scope}[xshift=0cm]
\fill[violet!6] \lens; \draw[thick] \lens;
\draw[gray,dashed] (-0.75,0) -- (0.75,0);
\poles
\fill[blue!70!black] (0.75,0) circle (0.08);
\node at (0,-1.55) {\small $q\lesssim N^{2/3}$: D0s};
\end{scope}
\foreach \xx/\rr/\laba in {2.75/0.3/{$q=0.3N$},5.5/0.7/{$q=0.7N$},8.25/0.95/{$q=0.95N$}}{
\begin{scope}[xshift=\xx cm]
\fill[violet!6] \lens;
\fill[blue!20] plot[domain=\rr:-\rr,samples=80] ({0.75*(1-2*\rr*\rr+\x*\x)},{\x}) -- plot[domain=-\rr:\rr,samples=60] ({0.75*(1-\x*\x)},{\x}) -- cycle;
\draw[blue!70!black,thick] plot[domain=\rr:-\rr,samples=80] ({0.75*(1-2*\rr*\rr+\x*\x)},{\x});
\draw[thick] \lens;
\draw[gray,dashed] (-0.75,0) -- (0.75,0);
\poles
\fill[gray!70!black] (0.75,0) circle (0.045);
\node at (0,-1.55) {\small \laba};
\end{scope}}
\begin{scope}[xshift=11.0cm]
\fill[violet!6] \lens; \draw[thick] \lens;
\draw[gray,dashed] (-0.75,0) -- (0.75,0);
\draw[orange!80!red,line width=2.2pt] plot[domain=1:-1,samples=80] ({-0.75*(1-\x*\x)},{\x});
\poles
\draw[gray] (0.75,0) circle (0.045);
\node at (0,-1.55) {\small $q=N$: F1};
\end{scope}
\node at (0.22,1.16) {\small $N$};
\node at (0.22,-1.16) {\small $S$};
\node[right] at (0.81,0.14) {\small $m$};
\node[left] at (-0.75,0.12) {\small $-m$};
\end{tikzpicture}
\caption{Meridian slice of $M^3$, with $\mu$ vertical and the position on the fiber $S^2$ horizontal. Each interior point is a circle. In the point-like limit, $q\lesssim N^{2/3}$, the object is $q$ D0s at $m$. For larger $q$, the D0s puff up into a D2 bubble enclosing the shaded region. As $q$ grows it stretches toward both poles and around the fibers, until at $q=N$ only the arc passing through $-m$ remains, i.e.~the F1.}
\label{fig:slice}
\end{figure}

The derivation above gives the identification $q_{\rm WZ} = Q_P-Q_M$. To compute it, note that $V^3$ is a 3-ball around the Berry point $m$ (where the point-like graviton would be located), extending over $|\mu| \leq r$ (see figure~\ref{fig:slice}). In appendix~\ref{app:bubble}, we use \eqref{eq:IIA} to directly integrate $H_3$ over this region, yielding
\begin{equation}\label{eq:enclosedflux}
    \int_{V^3}H_3=-Nr^3\,.
\end{equation}
Hence, $q_{\rm WZ} = Nr^3$, which agrees with the 11d computation \eqref{eq:11dsplit}.

\paragraph{The dissolved share $\boldsymbol{q_{\rm DBI}}$.}

We solve for $q_{\rm DBI}=q-q_{\rm WZ}$ by determining $q$ first, where the latter arises by dualizing the angular position $\phi$ of the M2 giant into the worldvolume gauge field $a$ of the D2 bubble \cite{Townsend:1995af,Schmidhuber:1996fy}. The M2 action $S_{\rm M2} = S_{\rm DBI} + S_{\rm WZ}$ comprises two parts, with $S_{\rm WZ} = 2\pi\int C_3^{11} = 2\pi\int C_3 -\int B_2 \wedge d\phi$.\footnote{For clarity, here $C_3^{11}$ denotes the M-theory 3-form while $C_3$ denotes the IIA RR 3-form.} Both terms depend on $\phi$ only through $d\phi$. To dualize, we promote $d\phi$ to a (not necessarily closed) 1-form $\Theta$ and add a Lagrange multiplier term for a $\mathrm{U}(1)$ gauge field $a$, with $f=da$ normalized with integral periods,
\begin{equation}\label{eq:parent}
    S=S_{\rm DBI}[\Theta]-iS_{\rm WZ}[\Theta]+i\int_{M^1 \times S^2}f\wedge\Theta=S_{\rm DBI}[\Theta]-2\pi i\int C_3 + i \int \mathcal{F} \wedge \Theta \,,
\end{equation}
where $\mathcal{F}=f+B_2$. The M2 action can be recovered by integrating out $a$, which imposes $d\Theta=0$ with periods in $2\pi\mathbb{Z}$, such that $\Theta=d\phi$ for a circle-valued $\phi \sim \phi + 2\pi$. Alternatively, integrating out $\Theta$ turns $S_{\rm DBI}[\Theta]+i\int\mathcal F\wedge\Theta$ into the DBI action of the D2, as a functional of $\mathcal{F}$, while $2\pi\int C_3$ becomes its Wess–Zumino coupling to $C_3$.

More explicitly, we vary \eqref{eq:parent} with respect to $\Theta$. Let us define the momentum density
\begin{equation}\label{eq:momentumdensity}
    \begin{gathered}
        \Pi=\Pi_{\rm DBI}+\Pi_{\rm WZ}\,,\\
        \delta S_{\rm DBI} = -i \int \Pi_{\rm DBI} \wedge \delta\Theta \, , \qquad \delta S_{\rm WZ} = \int \Pi_{\rm WZ} \wedge \delta\Theta \, ,
    \end{gathered}
\end{equation}
then $\delta S = -i \int (\Pi-f) \wedge \delta\Theta$. The equation of motion for $\Theta$, i.e.~$\Pi=f$, thus identifies the M2 momentum density along the M-theory circle with the D2 worldvolume field strength. Noting that $\Pi_{\rm WZ}=-B_2$, we obtain $\Pi_{\rm DBI}=\Pi-\Pi_{\rm WZ}=\mathcal{F}$.

Furthermore, we make use of the on-shell relation $\Theta=d\phi$, and for the M2 giant in orbit, $\delta\Theta=\delta\dot{\phi}\,d\tau$. This gives $\delta S_{\rm M2}=\int_{M^1}d\tau\,\delta\dot{\phi}\int_{S^2}\Pi$, and so
\begin{equation}\label{eq:Pagesplit}
    \begin{gathered}
        q=i\,\frac{\partial\mathcal{L}}{\partial\dot{\phi}}=\int_{S^2}\Pi=\int_{\Sigma^2}f\,,\\
        q_{\rm DBI}=i\,\frac{\partial\mathcal{L}_{\rm DBI}}{\partial\dot{\phi}}=\int_{S^2}\Pi_{\rm DBI}=\int_{\Sigma^2}\mathcal F\,,\qquad q_{\rm WZ}=\frac{\partial\mathcal{L}_{\rm WZ}}{\partial\dot{\phi}}=\int_{S^2}\Pi_{\rm WZ}=-\int_{\Sigma^2}B_2 \,,
    \end{gathered}
\end{equation}
where the momentum densities are evaluated on $S^2$, and the IIA fields are evaluated on the image $\Sigma^2$ under the projection. The identifications in \eqref{eq:IIAchargesidentify} are thus complete. In addition,
\begin{equation}
    q_{\rm DBI} = q - q_{\rm WZ} = q - Nr^3 \, ,
\end{equation}
which is consistent with the 11d computation \eqref{eq:11dsplit} for any $r$.

\paragraph{Runs in the family.}

Combining with the discrete values $r=q/N$, \eqref{eq:Pagesplit} becomes
\begin{equation}\label{eq:IIAshares}
    \int_{\Sigma^2}f=q\,,\qquad \int_{\Sigma^2}\mathcal F=q_{\rm DBI}=q\Big(1-\frac{q^2}{N^2}\Big)\,,\qquad -\int_{V^3}H_3=q_{\rm WZ}=\frac{q^3}{N^2}\,.
\end{equation}
As we increase $q$, the D2 bubble grows in size. The fraction $q_{\rm WZ}/q=r^2$ grows from $0$ to $1$ and $q_{\rm DBI}/q=1-r^2$ falls from $1$ to $0$, while keeping their sum equal to the Page charge $q$ along the family. We are going to demonstrate in section~\ref{sec:D8} that the hanging brane will have the correct worldvolume couplings to measure exactly this sum $q=q_{\rm DBI}+q_{\rm WZ}$. Although the individual shares depend on the dynamics that fixes $r$, their sum, and hence the measurement, is topological.

We have phrased the discussion in this section for $\mathrm{U}(1)_\xi$, but the split \eqref{eq:11dsplit} is a property of the M2 alone, so the same conclusion holds as well for a maximal torus of $\mathrm{SU}(2)_R$. A suitable hanging brane again measures $q_{\rm DBI}$ and $q_{\rm WZ}$ through separate couplings and with equal weights, so that the measured character determines the $\mathrm{SU}(2)_R$ spins $j$ of the components (see section~\ref{sec:KK8}).

\begin{table}[t!]
\centering\small
\begin{tabular}{@{}>{\raggedright\arraybackslash}m{2.3cm}>{\raggedright\arraybackslash}m{3.0cm}>{\raggedright\arraybackslash}m{6.5cm}>{\raggedright\arraybackslash}m{2.0cm}@{}}
\toprule
$\mathrm{SO}(5)$ irrep & Component $(j)_c$ & IIA realization & Section\\
\midrule
$(q,0)$, $q<N$ & $\big(\tfrac q2\big)_{\pm q}$ & $q$ D0s/$\overline{\rm D0}$s at rest at $m$, in the lowest Landau level; a D2 bubble for $q\gg N^{2/3}$ & \ref{sec:1d}, \ref{sec:transmutation}\\
\addlinespace
$(q,0)$, $q<N$ & $(j)_c$, $|c|<q$ & $|c|$ D0s in Landau level $j-\tfrac{|c|}2$, with $q-2j$ quanta of motion along $\mu$; D2 bubbles expected for $q\gg N^{2/3}$ & \ref{sec:graviton}\\
\addlinespace
$(N,0)$ & $\big(\tfrac N2\big)_{\pm N}$ & F1/$\overline{\rm F1}$ at $-m$ & \ref{sec:F1}\\
\addlinespace
$(N,0)$ & $(j)_c$, $|c|<N$ & D2 with Page charge $c$ & \ref{sec:noncircle}\\
\addlinespace
$(wN,0)$ & $\big(\tfrac{wN}2\big)_{\pm wN}$ & $w$ coincident F1s & \ref{sec:F1}\\
\addlinespace
$(q_1,q_2)$, $q_2\neq0$ & E.g.~$(0)_{2N}$ in $(N,N)$ & Two locked branes on orthogonal planes, e.g.~two antipodal F1s for $(N,N)$ & \ref{sec:M2WL}\\
\addlinespace
Spinor weights & E.g.~$(0)_{\pm1}$, $\big(\tfrac12\big)_0$ in $\mathbf 4$ & Not realized by M2s or gravitons & \ref{sec:M2WL}\\
\bottomrule
\end{tabular}
\caption{IIA realizations of the components $(j)_c$ of $\mathrm{SO}(5)$ Wilson lines, with $j$ the $\mathrm{SU}(2)_R$ spin and $c$ the $\mathrm{U}(1)_\xi$ charge. A Wilson line is the trace over its whole $\mathrm{SO}(5)$ irrep, so in IIA it is the sum over the realizations of its components, not any single one. The components have $c\in\mathbb Z$ and $j\in\tfrac{|c|}2+\mathbb Z_{\ge0}$ with $2j\le q$; the spinor weights violate this, as $\mathbf 4$ is an irrep of $\mathrm{Spin}(5)$ only.}
\label{tab:WLcomponents}
\end{table}

Before moving to the construction of the symmetry operators, we collect in table~\ref{tab:WLcomponents} the IIA realizations of the components of the Wilson lines in various irreps of $\mathrm{SO}(5)$.

%=====================================================================

\section{Measuring $\boldsymbol{\mathrm{U}(1)_\xi}$ with the hanging D8}\label{sec:IIAops}

With the Dirichlet boundary condition $A|_{\partial\mathrm{AdS}_7}=0$, which realizes $\mathrm{SO}(5)$ as a global symmetry, the kinetic term in \eqref{eq:S7} gives rise to the Gauss's law $\tau\,d\star_7F^{ab}=0$ for each $\mathrm{SO}(5)$ generator $J_{ab}$, away from charged operator insertions. For any $\zeta \in \mathfrak{so}(5)$, then, the associated coupling is $\tau^\zeta=\tau\|\zeta\|^2$ with $\|\zeta\|^2=-\tfrac12\mathrm{tr}_{\mathbf5}\,\zeta^2$. Exponentiating the enclosed charge gives the symmetry operator on a closed 5-manifold $M^5$,
\begin{equation}\label{eq:Uop}
    U_\zeta(\alpha;M^5)=\exp\Big(i\alpha\,\tau^\zeta\!\int_{M^5}\star_7F^\zeta\Big)\,.
\end{equation}
Since the Killing vector $\zeta$ generates a one-parameter subgroup $\{\exp(\alpha\zeta)\}_{\alpha\in\mathbb{R}} \subset \mathrm{SO}(5)$, we interpret $\alpha$ as the magnitude of the rotation along the direction $\zeta$.

In the IIA $\xi$-frame of section~\ref{sec:IIA}, obtained by reducing M-theory along $\xi$, the manifest symmetry is $\mathrm{U}(2)_\xi \cong (\mathrm{U}(1)_\xi \times \mathrm{SU}(2)_R)/\mathbb{Z}_2$. By construction, $\mathrm{U}(1)_\xi$ is generated by $\xi=J_{12}+J_{34}$, whereas we pick $\xi'=J_{12}-J_{34}$ to generate a maximal torus of $\mathrm{SU}(2)_R$. Any $\theta \in \mathfrak{so}(5)$ is conjugate to a representative in the Cartan form $\theta_1J_{12}+\theta_2J_{34}$, and since $[\xi,\xi']=0$,
\begin{equation}\label{eq:Cartanfactor}
    \exp(\theta_1J_{12}+\theta_2J_{34}) = \exp(\alpha\xi)\,\exp(\alpha'\xi') \, , \qquad \alpha=\frac{\theta_1+\theta_2}{2} \, , \qquad \alpha'=\frac{\theta_1-\theta_2}{2} \, .
\end{equation}
Up to conjugation, a generic symmetry operator \eqref{eq:Uop} therefore factorizes into $U_\xi(\alpha)$ and $U_{\xi'}(\alpha')$.\footnote{Recall from section~\ref{sec:frames} that this is all we need to measure the characters of the $\mathrm{SO}(5)$ irrep, which depend only on the conjugacy class of $g=\exp\theta$.} Note that $\|\xi\|^2=\|\xi'\|^2=2$, so
\begin{equation}\label{eq:tauxi}
    \tau^\xi=\tau^{\xi'}=2\tau=\frac{N^2}{48\pi^4}\,.
\end{equation}
In this section, we will restrict our attention to the measurement of the $\mathrm{U}(1)_\xi$ charge, and defer the discussion of the $\mathrm{SU}(2)_R$ sector, as well as the M-theory origin of both, to section~\ref{sec:KK8M9}.

\subsection{Regularization by thickening}\label{sec:hanging}

\begin{figure}[t!]
\centering
\vspace*{3ex}
\begin{tikzpicture}[scale=1.25]
% brane surface: projection of the arc swept along M^{d-1}
\fill[violet!8] (2.247,-0.329) -- (2.226,-0.248) -- (2.212,-0.165) -- (2.203,-0.081) -- (2.200,0.000) -- (3.800,1.600) -- (3.803,1.515) -- (3.812,1.431) -- (3.826,1.352) -- (3.847,1.271) -- (3.872,1.196) -- (3.904,1.120) -- (3.939,1.051) -- (3.980,0.983) -- (4.025,0.923) -- (4.075,0.864) -- (4.130,0.811) -- (4.188,0.764) -- (4.246,0.726) -- (4.310,0.691) -- (4.376,0.664) -- (4.444,0.644) -- (5.400,1.600) -- (5.396,1.507) -- (5.385,1.410) -- (5.365,1.315) -- (5.339,1.227) -- (5.305,1.139) -- (5.263,1.055) -- (5.217,0.980) -- (5.163,0.908) -- (5.109,0.848) -- (3.503,-0.758) -- (3.433,-0.820) -- (3.360,-0.871) -- (3.280,-0.913) -- (3.200,-0.944) -- (3.118,-0.964) -- (3.035,-0.974) -- (2.951,-0.973) -- (2.868,-0.962) -- (2.783,-0.938) -- (2.704,-0.906) -- (2.628,-0.863) -- (2.556,-0.811) -- (2.488,-0.750) -- (2.425,-0.677) -- (2.370,-0.600) -- (2.322,-0.517) -- (2.279,-0.424) -- cycle;
\draw[thick] (0.3,0) -- (5.7,0) -- (7.3,1.6) -- (1.9,1.6) -- cycle;
\draw[very thick,violet] (2.2,0) arc[start angle=180,end angle=360,x radius=0.8,y radius=0.975];
\draw[thick,violet,dashed] (3.8,1.6) arc[start angle=180,end angle=360,x radius=0.8,y radius=0.975];
\draw[thick,violet] (3.507,-0.754) -- (4.261,0);
\draw[thick,violet,dashed] (4.261,0) -- (5.107,0.846);
\draw[very thick,violet] (2.2,0) -- (3.8,1.6);
\draw[very thick,violet] (3.8,0) -- (5.4,1.6);
\begin{scope}[overlay]
\draw[-{Stealth}] (-1.0,0.6) -- (-0.2,0.6) node[right] {\small $x^d$};
\draw[-{Stealth}] (-1.0,0.6) -- (-1.0,-0.2) node[below] {\small $z$};
\end{scope}
\draw[very thick,gray!70!black,dashed] (1.6,0.8) -- (1.6,0);
\draw[very thick,gray!70!black] (1.6,0) -- (1.6,-1.1);
\fill[gray!70!black] (1.6,0.8) circle (0.06);
\node at (1.88,0.98) {\small $\mathcal O$};
\node[left] at (1.6,-0.65) {\small $M^1$};
\draw[{Stealth}-{Stealth}] (2.65,0.45) -- (4.25,0.45) node[midway,above] {\scriptsize $2\epsilon$};
\node at (3.0,-0.45) {\small $D^2$};
\node[violet] at (2.1,-0.98) {\small $\gamma^1$};
\node[rotate=45] at (3.05,1.15) {\scriptsize $M^{d-1}$};
\node at (6.2,1.3) {\small $\partial\mathrm{AdS}_{d+1}$};
\node at (6.3,-0.45) {\small $\mathrm{AdS}_{d+1}$};
\end{tikzpicture}
\caption{A hanging brane. It extends along the arc $\gamma^1$, whose two ends lie on the conformal boundary, and along the directions of $M^{d-1}$; together with the boundary interval it bounds the half-disk $D^2$. A Wilson line ends on the local operator $\mathcal O$ and extends into the bulk along $M^1$.}
\label{fig:hanging}
\end{figure}
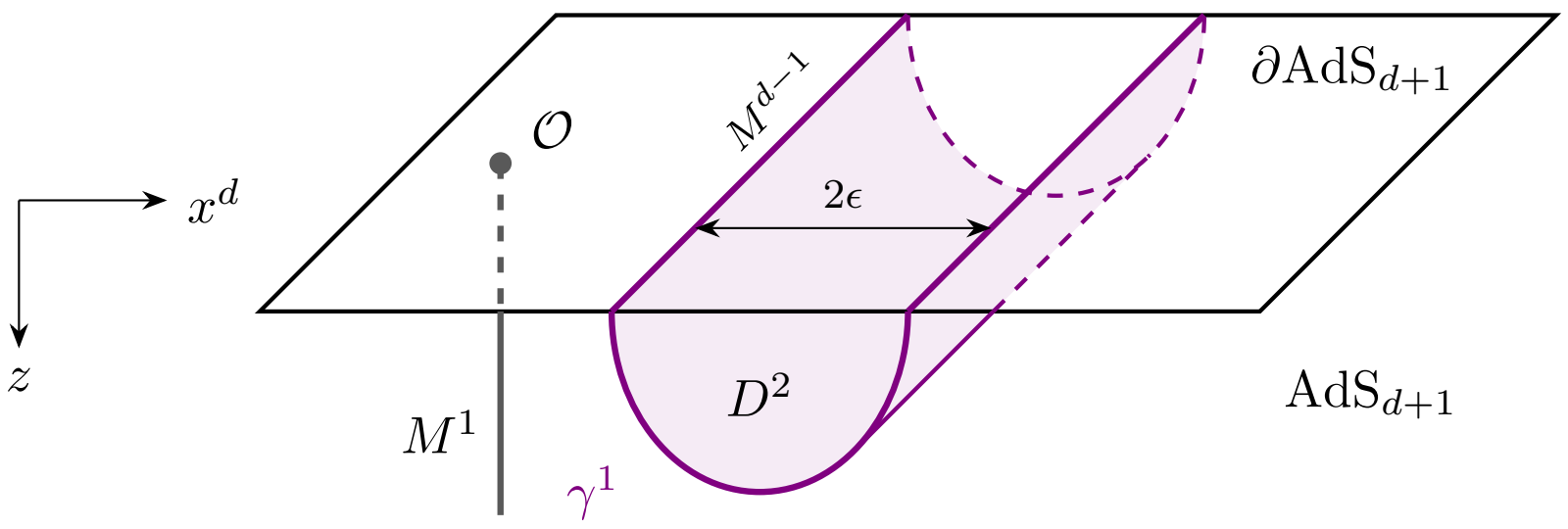

It is fairly well-established that symmetry operators of finite symmetries can be realized as branes at the conformal (or asymptotic) boundary in holography (or geometric engineering) \cite{Apruzzi:2022rei,GarciaEtxebarria:2022vzq,Heckman:2022muc,Heckman:2022xgu,Etheredge:2023ler,Dierigl:2023jdp,Bah:2023ymy,Apruzzi:2023uma,Cvetic:2023pgm,Baume:2023kkf,Yu:2023nyn,DelZotto:2024tae,Hu:2024zvz,Argurio:2024oym,Zhang:2024oas,Braeger:2024jcj,Franco:2024mxa,Gutperle:2024vyp,Knighton:2024noc,Bergman:2024its,Bonetti:2024etn,Christensen:2024fiq}. The picture for continuous symmetries, on the other hand, has complications and is less understood, even more so for non-Abelian ones \cite{Cvetic:2023plv,Bergman:2024aly,Waddleton:2024iiv,Cvetic:2025kdn,Calvo:2025usj,Najjar:2025htp,Calvo:2025kjh}. A necessary (but not sufficient) requirement for constructing such an operator is a stringy mechanism that realizes the continuous parameter $\alpha$, for which two main realizations have been proposed.
\begin{itemize}
    \item \textbf{Non-BPS branes \cite{Bergman:2024aly,Calvo:2025usj,Mignosa:2026mgf} (or fluxbranes \cite{Cvetic:2023plv,Najjar:2025htp}).} A non-BPS $(p-1)$-brane sitting at the boundary in its tachyon vacuum has the Wess-Zumino coupling $\int W(T)\,dT\wedge C_{p-1}$, which reduces to $\alpha\int dC_{p-1}$, with $\alpha$ set by the tachyon profile. The non-BPS brane has a counterpart realized as a brane/anti-brane pair extending into the bulk \cite{Calvo:2025kjh}, as described below.
    \item \textbf{Hanging branes \cite{Calvo:2025kjh,Bah:2025vfu,Bah:2026gcf}.} In Poincar\'e coordinates $(x^1,\dots,x^d,z)$ of $\mathrm{AdS}_{d+1}$, a hanging $p$-brane extends along an arc $\gamma^1$ in the $(x^d,z)$ plane, whose ends lie on the boundary at $x^d=\pm\epsilon$ (see figure~\ref{fig:hanging}). Its worldvolume gauge field $a$ has Dirichlet conditions at $\partial\gamma^1$, and appears linearly in the Wess-Zumino coupling $\alpha\int dC_{p-1}$,\footnote{We will soon see that this is not the only worldvolume coupling contributing to the measurement.} with $\alpha$ given by the holonomy $\alpha=2\pi\int_{\gamma^1}a$.
\end{itemize}
If we were to take the zero-width limit $\epsilon \to 0$, the hanging brane would approach a non-BPS brane at the boundary \cite{Bergman:2024aly, Calvo:2025kjh}, as in the hanging D5 studied in \cite{Bah:2026gcf}. In our current setup, the hanging D8 would become a non-BPS D7, while the hanging KK8 and M9 in section~\ref{sec:KK8M9} would respectively become some non-BPS KK monopole \cite{Calvo:2025usj,Mignosa:2026mgf} and a non-BPS M8 \cite{Houart:2000vm}. The existence of the latter two, however, remains conjectural.

Said differently, the hanging brane should be regarded as a regularization of \eqref{eq:Uop} by thickening \cite{Bah:2024ucp,Bah:2025vfu,Bah:2026gcf}. At finite width it is a physical object, which encloses a region of the bulk and need not be topological. The main observation of this section is that, at least in $\mathrm{AdS}_7 \times S^4$, the thickening regularization is not merely a mathematical trick. As we will show in section~\ref{sec:interior}, the interior enclosed by the hanging D8 hosts a massive IIA solution, so that at finite width the symmetry operator is dual to a slab of a physically distinct theory, bounded by two interfaces.

\subsection{Hanging D8}\label{sec:D8}

We note that in the limit $q \lesssim N^{2/3}$, the Wilson line corresponds simply to $q$ D0s, so following \cite{Bah:2026gcf,Bah:2025vfu}, a natural candidate for the symmetry operator is a brane that forms a Hanany-Witten pair with the $q$ D0s, such that exactly $q$ F1s are created as one moves the D0s across such a brane \cite{Hanany:1996ie,Danielsson:1997wq,Bachas:1997kn}. The hanging brane is then a D8 on $\gamma^1\times M^5\times M^3$, which shares eight ND, i.e.~mutually transverse, directions with the D0s (see table~\ref{tab:scanD8}). In the following, let us study some properties of the D8, and see how it systematically measures the $\mathrm{U}(1)_\xi$ charge across the whole family in section~\ref{sec:transmutation}, interpolated by the D2 bubbles.

\begin{table}[t!]
\centering\small
\begin{tabular}{@{}llcccccc@{}}
\toprule
 & & \multicolumn{3}{c}{$\mathrm{AdS}_7$} & & \multicolumn{2}{c}{$M^3$}\\
\cmidrule(lr){3-5}\cmidrule(lr){7-8}
 & & $z$ & $x^{1,\dots,5}$ & $x^6$ & & $\mu$ & $S^2$\\
\midrule
Wilson line & D0 & $\times$ & & & & & \\
Symm.\ op. & D8 & $\times$ & $\times$ & & & $\times$ & $\times$\\
 & F1 & $\times$ & & $\times$ & & & \\
\bottomrule
\end{tabular}
\caption{The D0-D8 Hanany-Witten transition, with the D8 straightened. The D0 sits at a point of $M^3$, while the D8 wraps all of $M^3$, then the created F1 stretches along $(z,x^6)$.}
\label{tab:scanD8}
\end{table}

\paragraph{Freed-Witten anomaly.} The D8 is a domain wall in 10d Type IIA string theory, across which the piecewise-constant Romans mass jumps, i.e.~$G_0=\pm1$ inside the region $D^2\times M^5\times M^3$ that it encloses, and $G_0=0$ outside, with the sign determined by the orientation of the D8. For a single D8, its Wess-Zumino action is given by
\begin{equation}\label{eq:D8action}
    S_{\rm WZ}=2\pi\!\int\Big(C_9+C_7\wedge\cF_{\rm D8}+\tfrac12\,C_5\wedge\cF_{\rm D8}\wedge\cF_{\rm D8}+\dots\Big)\,,
\end{equation}
where the gauge-invariant worldvolume flux is $\cF_{\rm D8}=f+B_2$ with $f=da$.\footnote{We use the subscript to distinguish between the independent worldvolume fluxes of various branes.} Since the worldvolume of the D8 includes $M^3$, on which $B_2$ is topologically non-trivial by \eqref{eq:IIA}, its partition function vanishes unless a suitable number of D6s end on the D8 \cite{Freed:1999vc,Hsieh:2020jpj,Christensen:2025ktc}.

The endpoints $p_i\in M^3$ of D6s are magnetic sources for the worldvolume gauge field $a$ of the D8, i.e.~$df=-j_{\rm D6}$, where $j_{\rm D6}=\sum_i\delta_3(p_i)$ is the D6 current restricted to the worldvolume. It follows that
\begin{equation}\label{eq:FWcondition}
    d\cF_{\rm D8}=H_3-j_{\rm D6}\,.
\end{equation}
Integrating the above, and using $\int_{M^3}H_3=N$, we find that $N$ D6s must end on the D8.\footnote{The Freed-Witten anomaly does not arise in the constructions of \cite{Bah:2025vfu,Bah:2026gcf}, with hanging D5s in $\mathrm{AdS}_5\times \mathrm{SE}_5$, and M5s in $\mathrm{AdS}_4\times \mathrm{SE}_7$. There the pullback of $H_3$, or $G_4$, to the worldvolume vanishes, so no branes need to end on the hanging brane.} More generally, suppose there are $n=G_0$ coincident D8s, then integrating the Bianchi identity $dG_2=-H_3G_0+j_{\rm D6}$ over $M^3$ gives $G_0N$ D6s ending on the D8s.

Each of the Freed-Witten D6s wraps $D^2\times M^5\times\{p_i\}$, so it fills $D^2$ and reaches the conformal boundary along $[-\epsilon,+\epsilon]\times M^5$. We shall also stress that they should be distinguished from the background D6s in section~\ref{sec:bgD6}.

\paragraph{Measuring the dissolved and induced shares.}

The part of the Wess-Zumino action linear in the worldvolume gauge field $a$ is
\begin{equation}\label{eq:D8WZ}
    S_{\rm WZ} \supset 2\pi\int_{\gamma^1\times M^5\times M^3}a\wedge\big(G_8+\cF_{\rm D8}\wedge G_6+\dots\big)=\alpha\int_{M^5\times M^3}\big(G_8+\cF_{\rm D8}\wedge G_6\big)\,,
\end{equation}
where the remaining terms do not survive the integration over the arc $\gamma^1$. By the Bianchi identities $dG_8=-H_3\wedge G_6+j_{\rm D0}$ and $dG_6=-H_3\wedge G_4+j_{\rm D2}$, the two couplings above are not individually closed, but together they are closed away from charged insertions, i.e.~topological.

To be explicit, using \eqref{eq:FWcondition}, we have
\begin{equation}\label{eq:D8sources}
    d\big(G_8+\cF_{\rm D8}\wedge G_6\big)=j_{\rm D0}+\cF_{\rm D8}\wedge j_{\rm D2}-j_{\rm D6}\wedge G_6-\cF_{\rm D8}\wedge H_3\wedge G_4\,,
\end{equation}
where $j_{\rm D0}$ and $j_{\rm D2}$ are the D0 and D2 currents restricted to the D8 worldvolume. If we expand the last term $\cF_{\rm D8}\wedge H_3\wedge G_4$ in the gauge field $A^\xi$, terms up to quadratic order vanish by degree reasons, while cubic-order terms are trivialized by the Dirichlet boundary condition $A^\xi|_{\partial\mathrm{AdS}_7}=0$. The term with $j_{\rm D6}$ is localized at the endpoints $\{p_i\}$ of the Freed-Witten D6s, which, as we will see in section~\ref{sec:FWD6}, sit at the poles of $M^3$ where $G_6$ vanishes, so it does not contribute as long as the charged insertions stay away from the poles. (We will comment later on the meridian D2, which passes through both poles.)

Now we sweep the D8 past charge insertions, moving from $M^5\times M^3$ to $(M')^5\times M^3$, then the symmetry operator picks up a phase,
\begin{equation}\label{eq:phasejump}
    U_\xi(\alpha;(M')^5)=U_\xi(\alpha;M^5)\,\exp\Big(i\alpha\!\int_{\mathcal W^9}\big(j_{\rm D0}+\cF_{\rm D8}\wedge j_{\rm D2}-j_{\rm D6}\wedge G_6\big)\Big)\,,
\end{equation}
where $\partial\mathcal W^9=(M')^5\times M^3-M^5\times M^3$. For the D2 bubble wrapping $\Sigma^2$ as in section~\ref{sec:IIAcharge}, $j_{\rm D0}=-\mathcal F_{\rm D2}\wedge j_{\rm D2}$ carries the dissolved D0 charge,\footnote{The sign is fixed by imposing $d(dG_8)=0$, together with $d\mathcal F_{\rm D2}=H_3$ on the D2 worldvolume $M^1 \times \Sigma^2$.} with $j_{\rm D2}=-\delta_7(\Sigma^2)$. The phase then localizes on the bubble, giving
\begin{equation}\label{eq:measurefamily}
    \begin{gathered}
        \exp\Big(i\alpha\!\int_{\Sigma^2}\!\big(\mathcal F_{\rm D2}-\cF_{\rm D8}\big)\Big)=e^{i\alpha(q_{\rm DBI}+q_{\rm WZ})}=e^{i\alpha q}\,,\\
        q_{\rm DBI}=\int_{\Sigma^2}\!\mathcal F_{\rm D2}\,,\qquad q_{\rm WZ}=-\int_{\Sigma^2}\!\cF_{\rm D8}=-\int_{V^3}H_3\,,
    \end{gathered}
\end{equation}
where the second line follows from \eqref{eq:Pagesplit}. Note that $\int_{\Sigma^2}f$ does not contribute to $q_{\rm WZ}$ away from the poles, since $\Sigma^2=\partial V^3$ is homologically trivial.

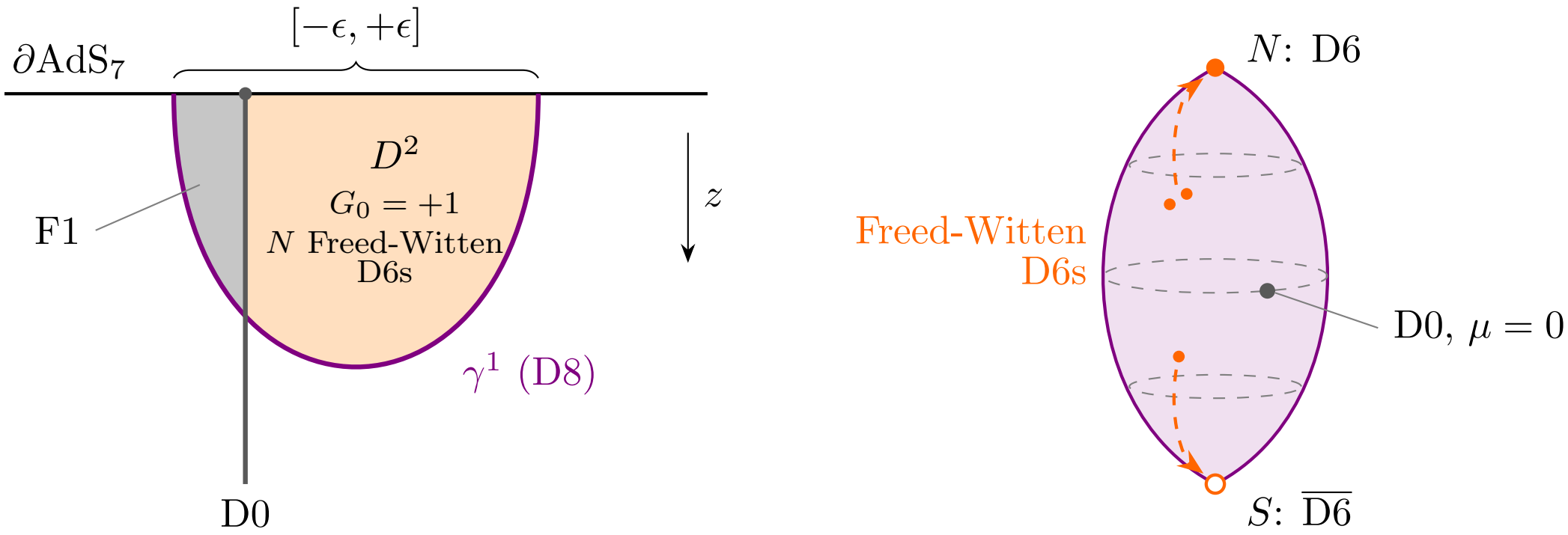
\begin{figure}[t!]
\centering
\begin{tikzpicture}[scale=1.15]
% left panel: AdS slice
\fill[orange!25] (-1.4,0) .. controls (-1.4,-2.8) and (1.4,-2.8) .. (1.4,0) -- cycle;
\fill[gray!45] (-1.4,0) -- (-0.85,0) -- (-0.85,-1.7085) .. controls (-1.174,-1.365) and (-1.4,-0.7955) .. (-1.4,0) -- cycle;
\draw[thick] (-2.7,0) -- (2.7,0);
\draw[very thick,violet] (-1.4,0) .. controls (-1.4,-2.8) and (1.4,-2.8) .. (1.4,0);
\draw[very thick,gray!70!black] (-0.85,0) -- (-0.85,-3.0);
\fill[gray!70!black] (-0.85,0) circle (0.05);
\node[above] at (-2.2,0) {\small $\partial \mathrm{AdS}_7$};
\draw[decorate,decoration={brace,amplitude=4pt}] (-1.4,0.12) -- (1.4,0.12) node[midway,above=4pt] {\small $[-\epsilon,+\epsilon]$};
\node at (0.3,-0.45) {\small $D^2$};
\node at (0.3,-0.85) {\scriptsize $G_0=+1$};
\node[align=center,font=\scriptsize,inner sep=1pt] at (0.22,-1.25) {$N$ Freed-Witten\\[-3pt] D6s};
\node[right,violet] at (0.7,-2.15) {\small $\gamma^1$ (D8)};
\draw[gray] (-2.0,-1.05) -- (-1.2,-0.7);
\node[left] at (-2.0,-1.05) {\small F1};
\node[below] at (-0.85,-3.0) {\small D0};
\draw[-{Stealth}] (2.55,-0.3) -- (2.55,-1.3) node[midway,right] {\small $z$};
\node at (0,-3.7) {\small (a) $(x^6,z)$ slice of $\mathrm{AdS}_7$, $M^5$ suppressed};
% right panel: M3
\begin{scope}[xshift=6.6cm,yshift=-1.4cm]
\fill[violet!12] (0,1.6) .. controls (1.15,1.0) and (1.15,-1.0) .. (0,-1.6) .. controls (-1.15,-1.0) and (-1.15,1.0) .. (0,1.6);
\draw[violet,thick] (0,1.6) .. controls (1.15,1.0) and (1.15,-1.0) .. (0,-1.6) .. controls (-1.15,-1.0) and (-1.15,1.0) .. (0,1.6);
\draw[dashed,gray] (0,0.85) ellipse (0.66 and 0.09);
\draw[dashed,gray] (0,0) ellipse (0.86 and 0.13);
\draw[dashed,gray] (0,-0.85) ellipse (0.66 and 0.09);
\fill[orange!80!red] (0,1.6) circle (0.07);
\draw[orange!80!red,thick,fill=white] (0,-1.6) circle (0.07);
\node[right] at (0.12,1.75) {\small $N$: D6};
\node[right] at (0.12,-1.78) {\small $S$: $\overline{\rm D6}$};
\fill[gray!70!black] (0.4,-0.115) circle (0.06);
\draw[gray] (0.46,-0.13) -- (1.25,-0.4);
\node[right] at (1.25,-0.4) {\small D0, $\mu=0$};
\fill[orange!80!red] (-0.35,0.55) circle (0.045);
\fill[orange!80!red] (-0.22,0.63) circle (0.045);
\draw[orange!80!red,dashed,thick,-{Stealth}] (-0.3,0.7) .. controls (-0.36,1.1) and (-0.25,1.4) .. (-0.09,1.52);
\fill[orange!80!red] (-0.28,-0.62) circle (0.045);
\draw[orange!80!red,dashed,thick,-{Stealth}] (-0.3,-0.72) .. controls (-0.36,-1.1) and (-0.25,-1.4) .. (-0.09,-1.52);
\node[left,align=right,font=\small,inner sep=1pt,text=orange!80!red] at (-0.95,0.2) {Freed-Witten\\[-3pt] D6s};
\node at (0,-2.3) {\small (b) $M^3$; shaded: D8 support};
\end{scope}
\end{tikzpicture}
\caption{External and internal supports during measurement. (a) The hanging D8 along $\gamma^1$ encloses $D^2$, where the $N$ Freed-Witten D6s live. The D0 has crossed part of $\gamma^1$, creating a Hanany-Witten F1 (gray) whose worldsheet fills the region between the D0 and the D8. There its Nambu-Goto term is non-trivial but its Wess-Zumino term is trivial, so only its endpoint on the D8 contributes to the phase. (b) The D8 wraps all of $M^3$, the D0 sits on the equatorial $S^2$, and the Freed-Witten D6s migrate to the poles. For $k=1$ two distinct interiors are allowed (see section~\ref{sec:FWD6}). We show the $\nu=1$ case, in which one Freed-Witten D6 annihilates the south-pole $\overline{\rm D6}$ and the other $N-1$ join the north-pole D6.}
\label{fig:supp}
\end{figure}

To summarize, the $G_8$ term measures the dissolved share $q_{\rm DBI}$, whereas the $\cF_{\rm D8}\wedge G_6$ term measures the induced share $q_{\rm WZ}$. Therefore, measuring the D0 (Maxwell) charge $q_{\rm DBI}$ alone, as one would expect from our earlier Hanany-Witten description, does not give the complete picture. The D8 carries a second coupling that guarantees it measures the quantized total charge $q=q_{\rm DBI}+q_{\rm WZ}$. It also allows us to see how the charge measurement with the D8 is performed democratically across the entire D2 bubble family, including its two ends where brane transmutation occurs.
\begin{itemize}
    \item \textbf{Brane-creation limit.} For $q\lesssim N^{2/3}$ the object is $q$ D0s and the phase arises purely from the $G_8$ term. A D0 crossing the D8 creates a Hanany-Witten F1 along $(z,x^6)$ (see table~\ref{tab:scanD8} and figure~\ref{fig:supp}(a)), which couples to $a$, and the phase reaches $e^{i\alpha}$ per D0 once the crossing is complete. This F1 is stretched between the D0 and the D8, not to be confused with the F1 Wilson line in section~\ref{sec:F1}.
    \item \textbf{Induced-charge limit.} At $q=N$ the object is the F1 Wilson line, whose charge $N$ is induced by the background $H_3$ flux in $M^3$, through the coupling $N\int A^\xi$. An F1 and a D8 do not form a Hanany-Witten pair, so nothing is created when one crosses the other. Moreover, since the F1 is electrically charged under $B_2$, it does not directly source \eqref{eq:D8sources}. Instead we regularize it as a big D2 bubble, whose $\Sigma^2$ becomes the surface of a thin tube enclosing the arc of the F1 from pole to pole (see figure~\ref{fig:slice}),\footnote{This is analogous to defining a 't Hooft line by excising a tube around it, with the Freed-Witten D6 endpoints playing the role of monopoles for $a$.} under which $q_{\rm DBI}\to0$ and the phase solely comes from the $\cF_{\rm D8}\wedge G_6$ term. If we integrate \eqref{eq:FWcondition} over the tube, then the volume term $\int_{\rm tube} H_3\to0$ as the tube shrinks, giving
    \begin{equation}
        q_{\rm WZ} = -\int_{\Sigma^2} \cF_{\rm D8} \to \int_{\rm tube} j_{\rm D6} = N \, ,
    \end{equation}
    where $N$ is the number of Freed-Witten D6s at the poles, all enclosed by the tube. The resultant phase is then $e^{iN\alpha}$, as anticipated.
    \item \textbf{Intermediate D2 bubble.} For $N^{2/3} \ll q < N$, both the $G_8$ and $\cF_{\rm D8}\wedge G_6$ terms contribute. The D2 and the D8 do not form a direct Hanany-Witten pair, since $\Sigma^2$ lies within the D8 worldvolume, leaving six ND directions. Rather, the D0s dissolved in the D2 form a Hanany-Witten pair with the D8. The number $q_{\rm DBI}$ of the dissolved D0s is not quantized, and neither is the number of created Hanany-Witten F1s. It is compensated by the induced charge $q_{\rm WZ}$ to give an integer $q$.
\end{itemize}

As a sanity check, we show in appendix~\ref{app:tau} that integrating the two terms of \eqref{eq:D8WZ} over $M^3$ gives\footnote{Only terms linear in $A^\xi$ contribute. Higher-order terms either vanish for degree reasons or are trivialized by the Dirichlet boundary condition.}
\begin{equation}\label{eq:match}
    \int_{M^3}G_8=\frac{N^2}{120\pi^4}\star_7F^\xi\,,\qquad \int_{M^3}\cF_{\rm D8}\wedge G_6=\frac{N^2}{80\pi^4}\star_7F^\xi\,,
\end{equation}
whose sum is $\tau^\xi\star_7F^\xi$, so the hanging D8 reproduces the Gauss's law operator \eqref{eq:Uop} exactly. The $G_8$ term gives $\tau^\xi_{\rm EH}=\tfrac25\tau^\xi$, because the 11d Kaluza-Klein vector lives entirely in $C_1$, with $G_8=(2\pi)^{-6}\star_{10}dC_1$, and the $\cF_{\rm D8}\wedge G_6$ term gives $\tau^\xi_{\rm flux}=\tfrac35\tau^\xi$. Neither the ratio nor the normalization requires any tuning. In particular, the relative coefficient of the two couplings is fixed by worldvolume gauge invariance. A single D8 couples to the sum with one holonomy, so it measures the charge $q=q_{\rm DBI}+q_{\rm WZ}$ topologically. Section~\ref{sec:M9} explains the 11d origin of the two terms.

\paragraph{Other sectors.}

The other components $(j)_c$ of the Wilson lines are measured in a similar fashion. Note that \eqref{eq:measurefamily} does not depend on where $\Sigma^2$ is embedded within $M^3$, as long as it is away from the poles, so the measurement always reads $e^{i\alpha c}$ with $c$ the D0 Page charge. This covers $|c|$ D0s in any Landau level, the D2 bubbles interpolating between them, and the maximal D2s of section~\ref{sec:noncircle} with $|c|<N$.

\begin{table}[t!]
\centering\small
\begin{tabular}{@{}llccccccc@{}}
\toprule
 & & \multicolumn{3}{c}{$\mathrm{AdS}_7$} & & \multicolumn{2}{c}{$M^3$}\\
\cmidrule(lr){3-5}\cmidrule(lr){7-8}
 & & $z$ & $x^{1,\dots,5}$ & $x^6$ & & $\Sigma^2$ & $\perp$\\
\midrule
Wilson line & D2 & $\times$ & & & & $\times$ & \\
Freed-Witten & D6 & $\times$ & $\times$ & $\times$ & & & \\
 & F1 & $\times$ & & & & & $\times$\\
\bottomrule
\end{tabular}
\caption{The D2-D6 Hanany-Witten transition near a pole of $M^3$. The meridian D2 wraps $\Sigma^2$ which passes through both poles, while the Freed-Witten D6 sits near a pole and fills the region of $\mathrm{AdS}_7$ enclosed by the D8, then the created F1 stretches along $z$ and the direction normal to $\Sigma^2$.}
\label{tab:scanD2D6}
\end{table}

The exception is the meridian D2, whose $\Sigma^2$ passes through the poles and hence through the endpoints of the Freed-Witten D6s. As a result, we see from \eqref{eq:measurefamily} that $q_{\rm WZ}$ receives a correction by $-\int_{\Sigma^2} f = \int_{V^3} j_{\rm D6}$, i.e.~the number of Freed-Witten D6 endpoints enclosed by $\Sigma^2$. This is ill-defined unless we displace the Freed-Witten D6s slightly off the poles to either side of $\Sigma^2$, in which case the term $-\int j_{\rm D6} \wedge G_6$ in \eqref{eq:phasejump} also contributes to the measured charge.

Let us characterize such a deformation via a one-parameter family $t \in [0,1]$, along which we denote by $\Delta\int_{V^3} j_{\rm D6}$ the number of Freed-Witten D6s moved to the interior $V^3$ of $\Sigma^2$, then $-\int j_{\rm D6} \wedge G_6$ shifts by
\begin{equation}
    \Delta\bigg(\!-\int_{\mathcal{W}^9} j_{\rm D6} \wedge G_6\bigg) = -\int_{\mathcal{W}^9 \times [0,1]} j_{\rm D6} \wedge dG_6 = -\int_{\mathcal{W}^9 \times [0,1]} j_{\rm D6} \wedge j_{\rm D2} = -\Delta\int_{V^3} j_{\rm D6} \, ,
\end{equation}
where we used the Bianchi identity $dG_6=-H_3G_4+j_{\rm D2}$, and that the former term has no delta-function support. In other words, the ambiguity in $q_{\rm WZ}$ is precisely absorbed by the same ambiguity in $-\int j_{\rm D6} \wedge G_6$, such that the measured phase $e^{i\alpha c}$ is the same as in the other cases. Geometrically, this transfer of charge is carried out by the F1 created in the Hanany-Witten transition between the meridian D2 and the Freed-Witten D6s, which share eight ND directions (see table~\ref{tab:scanD2D6}).

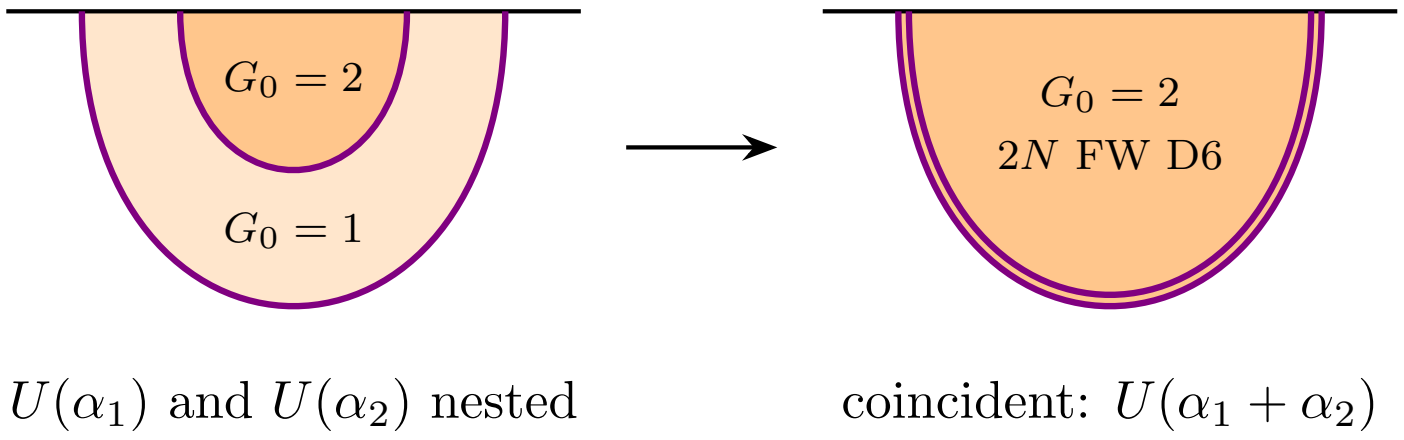
\begin{figure}[t!]
\centering
\begin{tikzpicture}[scale=1.0]
\fill[orange!20] (-1.4,0) .. controls (-1.4,-2.6) and (1.4,-2.6) .. (1.4,0) -- cycle;
\fill[orange!45] (-0.75,0) .. controls (-0.75,-1.4) and (0.75,-1.4) .. (0.75,0) -- cycle;
\draw[thick] (-1.9,0) -- (1.9,0);
\draw[very thick,violet] (-1.4,0) .. controls (-1.4,-2.6) and (1.4,-2.6) .. (1.4,0);
\draw[very thick,violet] (-0.75,0) .. controls (-0.75,-1.4) and (0.75,-1.4) .. (0.75,0);
\node at (0,-0.45) {\scriptsize $G_0=2$};
\node at (0,-1.45) {\scriptsize $G_0=1$};
\node at (0,-2.6) {\small $U(\alpha_1)$ and $U(\alpha_2)$ nested};
\draw[-{Stealth},thick] (2.2,-0.9) -- (3.2,-0.9);
\begin{scope}[xshift=5.4cm]
\fill[orange!45] (-1.4,0) .. controls (-1.4,-2.6) and (1.4,-2.6) .. (1.4,0) -- cycle;
\draw[thick] (-1.9,0) -- (1.9,0);
\draw[very thick,violet] (-1.4,0) .. controls (-1.4,-2.6) and (1.4,-2.6) .. (1.4,0);
\draw[very thick,violet] (-1.33,0) .. controls (-1.33,-2.5) and (1.33,-2.5) .. (1.33,0);
\node at (0,-0.55) {\scriptsize $G_0=2$};
\node at (0,-0.95) {\scriptsize $2N$ FW D6};
\node at (0,-2.6) {\small coincident: $U(\alpha_1+\alpha_2)$};
\end{scope}
\end{tikzpicture}
\caption{Fusion of two same-orientation hanging D8s ($G_0=1$ each) within a single $\mathrm{U}(1)_\xi$.}
\label{fig:fusion}
\end{figure}

\paragraph{Fusion.} As illustrated in figure~\ref{fig:fusion}, nesting two hanging D8s of the same orientation and letting them coincide gives a holonomy $\alpha_1+\alpha_2$, since the Wess-Zumino term couples only to the trace of the worldvolume gauge field \cite{Bah:2023ymy,Bah:2025vfu,Bah:2026gcf}. This thus realizes the group-like composition rule for $\mathrm{U}(1)_\xi$,
\begin{equation}\label{eq:D8fusion}
    U_\xi(\alpha_1)\,U_\xi(\alpha_2)=U_\xi(\alpha_1+\alpha_2)\,.
\end{equation}
The Romans mass in the interior adds to $G_0^{(1)}+G_0^{(2)}$, and so $(G_0^{(1)}+G_0^{(2)})N$ Freed-Witten D6s end on the resultant hanging D8. A D8 nested with a $\overline{\rm D8}$ realizes $U(\alpha_1-\alpha_2)$ and cancels $G_0$ in the overlap. As the two approach each other, the open string between them becomes tachyonic. We expect its condensation to leave a single hanging brane, or nothing for $\alpha_1=\alpha_2$, as in \cite{Bah:2023ymy}. Studying the dynamics of this configuration is beyond the scope of this work.

\subsection{Freed-Witten D6s and the massive interior}\label{sec:FWD6}

We saw earlier that the hanging D8 forces the presence of $G_0N$ Freed-Witten D6s. Each of these fills $D^2\times M^5$ in $\mathrm{AdS}_7$, while internally it sits at some point $p_i\in M^3$. As we are going to see, the interior region $D^2\times M^5\times M^3$ enclosed by the hanging D8 is determined by where the Freed-Witten D6s sit in $M^3$.

It will be instructive for us to consider the more general $\mathrm{AdS}_7\times S^4/\mathbb Z_k$ solutions in M-theory, all reduced to IIA along $\xi$. The exterior still has $G_0=0$, and there are $k$ background D6s (resp.~$\overline{\rm D6}$s) at the north (resp.~south) pole of $M^3$. We would like the interior vacuum to be stable, but the known non-supersymmetric $\mathrm{AdS}_7$ vacua of massive IIA are unstable \cite{Apruzzi:2019ecr}. At depths $z\ll\epsilon$, away from the legs of the hanging D8, we will thus take the interior to locally be a supersymmetric massive $\mathrm{AdS}_7$ vacuum with $G_0\neq0$ and $\int_{M^3}H_3=N$. Such vacua are dual to 6d $(1,0)$ linear quivers \cite{Gaiotto:2014lca}. In our normalization, the string-frame solution of \cite{Cremonesi:2015bld} is
\begin{equation}\label{eq:CTsol}
    \begin{gathered}
        \frac{ds^2}{\sqrt2\,\pi}=8\sqrt{-\frac{\alpha}{\ddot\alpha}}\,ds^2(\mathrm{AdS}_7)+\sqrt{-\frac{\ddot\alpha}{\alpha}}\Big(d\varsigma^2+\frac{\alpha^2}{\dot\alpha^2-2\alpha\ddot\alpha}\,ds^2(S^2)\Big)\,,\\
        e^{\Phi}=2^{5/4}\pi^{5/2}3^4\,\frac{(-\alpha/\ddot\alpha)^{3/4}}{\sqrt{\dot\alpha^2-2\alpha\ddot\alpha}}\,,\qquad B_2=\frac1{4\pi}\Big(-\varsigma+\frac{\alpha\dot\alpha}{\dot\alpha^2-2\alpha\ddot\alpha}\Big)\vol(S^2)\,,\\
        G_2=-\frac1{2\pi}\Big(\frac{\ddot\alpha}{162\pi^2}+\frac{G_0}2\,\frac{\alpha\dot\alpha}{\dot\alpha^2-2\alpha\ddot\alpha}\Big)\vol(S^2)\,,
    \end{gathered}
\end{equation}
where dots denote $d/d\varsigma$ on an interval $\varsigma\in[0,N]$, whose endpoints $\varsigma=0$ and $\varsigma=N$ correspond respectively to the south and north poles of $M^3$, and $\alpha$ vanishes at both ends.\footnote{The function $\alpha(\varsigma)$ of \cite{Cremonesi:2015bld} should not be confused with the holonomy $\alpha$ of our hanging D8.}

The solution is encoded in the rank function
\begin{equation}\label{eq:rho}
    \rho(\varsigma)=-\frac{\ddot\alpha}{81\pi^2}\,,
\end{equation}
which satisfies $\dot\rho=G_0$. Its values $\rho(j)$ for integers $j$ are the ranks of the gauge nodes. Note that the second terms of $B_2$ and $G_2$ in \eqref{eq:CTsol} vanish at the poles. Here $\int_{S^2}G_2=\rho$, so the boundary values $\rho(0)$ and $\rho(N)$ count the number of D6s stacked at the two poles. Similarly, it follows from $\int_{S^2}B_2=-\varsigma$ that $\int_{M^3}H_3=N$ for every solution, with $M^3$ oriented as in section~\ref{sec:IIA}. Moreover, $G_0$ being piecewise-constant means that $\rho$ is piecewise-linear, with slope given by the local Romans mass, and a kink in $\rho$ signals a D8 wrapping a fiber $S^2$. Supersymmetry requires $\rho$ to be non-negative and concave.\footnote{In the brane realization of \cite{Hanany:1997gh,Brunner:1997gf}, $N$ NS5s sit along a line with D6s stretched between them, and $\rho(j)$ counts the D6s between the $j$-th and $(j+1)$-th NS5s, with $\rho(0)$ and $\rho(N)$ the semi-infinite stacks on either end. In the near-horizon limit, the NS5s dissolve into the flux $\int_{M^3}H_3=N$ \cite{Gaiotto:2014lca}. The converse of the condition above also holds, i.e.~every non-negative, concave, piecewise-linear $\rho$ with integer slopes and boundary values gives a solution \cite{Gaiotto:2014lca,Cremonesi:2015bld}.}

These massive vacua realize the $\mathrm{SU}(2)_R$ R-symmetry of the dual $(1,0)$ SCFT as the isometry of the fiber $S^2$ \cite{Apruzzi:2013yva}. To preserve it, and hence supersymmetry, all the Freed-Witten D6s have to sit at the fixed points of $\mathrm{SU}(2)_R$, i.e.~the poles of $M^3$ where $S^2$ shrinks. Unlike the $(2,0)$ exterior, however, the interior has no $\mathrm{U}(1)_\xi$ symmetry, which can be seen as follows. In this massive region, $G_2=dC_1-G_0B_2$ realizes a Stückelberg mechanism, where $B_2$ eats $C_1$ and becomes massive, so no massless gauge field for $\mathrm{U}(1)_\xi$ remains in the interior. Equivalently, the Romans mass requires a D0 in the interior to have $G_0$ F1s attached \cite{Bachas:1997ui,Aharony:2010af}. We already saw an example of this from the Hanany-Witten F1s created when moving a D0 past the hanging D8 in section~\ref{sec:D8}.

\paragraph{Interior solutions.}

For our hanging D8 configuration, the Romans mass $G_0$ is constant in the interior, so $\rho$ has no kinks and is linear with slope $G_0$. Multiple solutions exist, characterized by how the $G_0N$ Freed-Witten D6s are distributed between the poles. Recall that there are $k$ background D6s/$\overline{\rm D6}$s at the poles. We define $\nu$ as the number of Freed-Witten D6s that annihilate against the stack of $\overline{\rm D6}$s at the south pole, and the rest joining the like-charged stack at the north pole. For $G_0>0$, then,
\begin{equation}\label{eq:mfamily}
    \rho(0)=k-\nu\,,\qquad \rho(N)=k+G_0N-\nu\,,\qquad 0\le \nu\le\min(G_0N,k)\,.
\end{equation}
Note that $\nu$ is compatible with the positivity of $\rho$. The dual quiver is
\begin{equation}\label{eq:generalquiver}
    [\mathrm{SU}(k-\nu)]-\mathrm{SU}(k-\nu+G_0)-\cdots-\mathrm{SU}(k-\nu+(N-1)G_0)-[\mathrm{SU}(k-\nu+G_0N)] \, ,
\end{equation}
where the flavor groups in brackets are those of the D6 stacks at the poles, of ranks $\rho(0)$ and $\rho(N)$. For $G_0<0$ the rank functions are the reflections $\varsigma\to N-\varsigma$ of these, with the roles of the two poles exchanged. We call the two extremes the \emph{aligned interior} ($\nu=0$), in which all Freed-Witten D6s join the like-charged stack, and the \emph{anti-aligned interior} ($\nu=G_0N$, available for $k\ge G_0N$), in which they all annihilate against the opposite stack.

In general, the total number of solutions is $\min(G_0N,k)+1$. For $k=1$ and a single D8 (i.e.~$G_0=1$), there are two of them, namely, $\nu=0$, in which all $N$ Freed-Witten D6s join the north stack and the $\overline{\rm D6}$ at the south pole remains, and $\nu=1$, in which one of them annihilates the $\overline{\rm D6}$ and leaves the south pole regular. The dual 6d $(1,0)$ quivers are
\begin{equation}\label{eq:quiverk1}
    \begin{aligned}
        \nu&=0: & &[\mathrm{SU}(1)]-\mathrm{SU}(2)-\cdots-\mathrm{SU}(N)-[\mathrm{SU}(N+1)]\,,\\
        \nu&=1: & &\mathrm{SU}(1)-\mathrm{SU}(2)-\cdots-\mathrm{SU}(N-1)-[\mathrm{SU}(N)]\,,
    \end{aligned}
\end{equation}
Given $k$, $N$, and the Romans mass $G_0$, the massive IIA solutions in the interior are classified by $\nu$, which fixes $\rho$ through \eqref{eq:mfamily}.

\begin{table}[t!]
\centering\small
\begin{tabular}{@{}lcccc@{}}
\toprule
 & $\rho$ & $e^\Phi$ & $L^2$ & Weakly coupled for\\
\midrule
Exterior & $k$ & $\sqrt N/k$ & $N$ & $k\gg\sqrt N$\\
Interior & $\gtrsim G_0N$ & $\lesssim G_0^{-1}N^{-1/2}$ & $N$ & All $k$\\
\bottomrule
\end{tabular}
\caption{Coupling and curvature away from the poles of $M^3$, with $L$ the curvature radius in string units and $N\gg1$. Both regions are weakly curved. Near a pole carrying a D6 stack the IIA description breaks down at the D6 cores, in either region.}
\label{tab:coupling}
\end{table}

\paragraph{Regimes of validity.}

Let us compare the interior with the exterior, separated by the hanging D8, in terms of the validity of their IIA descriptions. Integrating $\ddot\alpha=-81\pi^2\rho$ twice in $\varsigma$, with $\alpha$ vanishing at $\varsigma=0$ and $\varsigma=N$, gives $\alpha\sim\rho N^2$, so from \eqref{eq:CTsol} we find $e^\Phi\sim\sqrt N/\rho$ and $L^2\sim N$ away from the poles of $M^3$, with $L$ the curvature radius in string units (see table~\ref{tab:coupling}). As we already saw in section~\ref{sec:control}, the exterior, with $\rho=k$, is weakly coupled only for $k\gg\sqrt N$. Meanwhile, the interior, with $\rho\gtrsim G_0N$, is weakly coupled for any $k$, as massive IIA must be \cite{Aharony:2010af}. Both the exterior and the interior are weakly curved away from the poles.

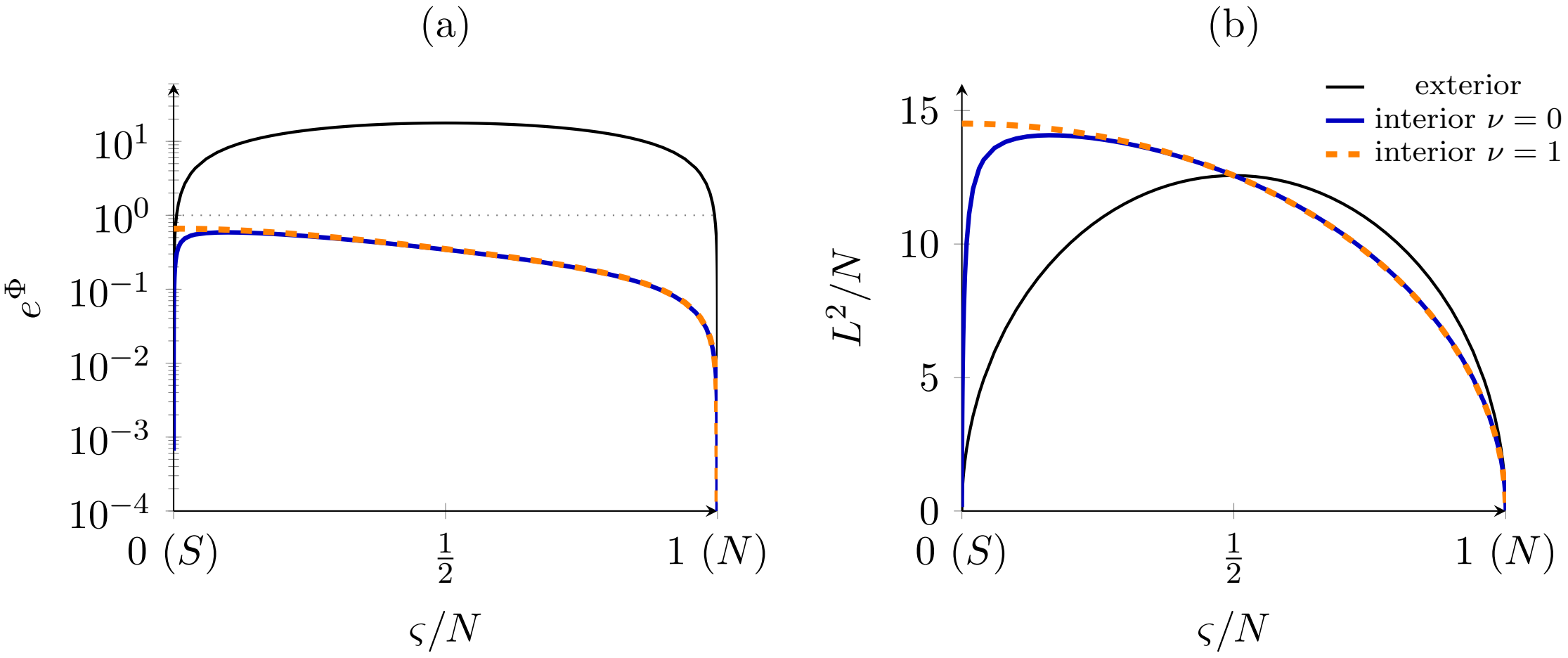
\begin{figure}[t!]
\centering
\begin{tikzpicture}
\begin{axis}[name=A,width=6.7cm,height=5.6cm,xmin=0,xmax=1,ymode=log,ymin=1e-4,ymax=60,
  xlabel={$\varsigma/N$},ylabel={$e^\Phi$},axis lines=left,
  xtick={0,0.5,1},xticklabels={$0$ ($S$),$\tfrac12$,$1$ ($N$)},title={(a)}]
\addplot[thick,black] coordinates {(0.000001,0.0015853) (0.000002,0.0021915) (0.000002,0.0030295) (0.000004,0.0041879) (0.000006,0.0057892) (0.000009,0.0080028) (0.000013,0.011063) (0.000021,0.015293) (0.000032,0.02114) (0.000049,0.029223) (0.000075,0.040397) (0.000115,0.055842) (0.000178,0.07719) (0.000274,0.1067) (0.000422,0.14748) (0.000649,0.20384) (0.001000,0.2817) (0.001540,0.38926) (0.002371,0.53777) (0.003652,0.74268) (0.005623,1.0251) (0.008660,1.4139) (0.013335,1.9476) (0.020535,2.6775) (0.031623,3.6699) (0.040000,4.3488) (0.060000,5.802) (0.080000,7.084) (0.100000,8.2376) (0.120000,9.2868) (0.140000,10.247) (0.160000,11.128) (0.180000,11.938) (0.200000,12.683) (0.220000,13.366) (0.240000,13.992) (0.260000,14.564) (0.280000,15.083) (0.300000,15.552) (0.320000,15.972) (0.340000,16.345) (0.360000,16.672) (0.380000,16.953) (0.400000,17.19) (0.420000,17.383) (0.440000,17.533) (0.460000,17.639) (0.480000,17.703) (0.500000,17.725) (0.520000,17.703) (0.540000,17.639) (0.560000,17.533) (0.580000,17.383) (0.600000,17.19) (0.620000,16.953) (0.640000,16.672) (0.660000,16.345) (0.680000,15.972) (0.700000,15.552) (0.720000,15.083) (0.740000,14.564) (0.760000,13.992) (0.780000,13.366) (0.800000,12.683) (0.820000,11.938) (0.840000,11.128) (0.860000,10.247) (0.880000,9.2868) (0.900000,8.2376) (0.920000,7.084) (0.940000,5.802) (0.960000,4.3488) (0.968377,3.6699) (0.979465,2.6775) (0.986665,1.9476) (0.991340,1.4139) (0.994377,1.0251) (0.996348,0.74268) (0.997629,0.53777) (0.998460,0.38926) (0.999000,0.2817) (0.999351,0.20384) (0.999578,0.14748) (0.999726,0.1067) (0.999822,0.07719) (0.999885,0.055842) (0.999925,0.040397) (0.999951,0.029223) (0.999968,0.02114) (0.999979,0.015293) (0.999987,0.011063) (0.999991,0.0080028) (0.999994,0.0057892) (0.999996,0.0041879) (0.999998,0.0030295) (0.999998,0.0021915) (0.999999,0.0015853)};
\addplot[very thick,blue!75!black] coordinates {(0.000001,0.00065487) (0.000002,0.00090524) (0.000002,0.0012513) (0.000004,0.0017296) (0.000006,0.0023906) (0.000009,0.003304) (0.000013,0.0045657) (0.000021,0.0063081) (0.000032,0.0087129) (0.000049,0.012029) (0.000075,0.016596) (0.000115,0.022873) (0.000178,0.031474) (0.000274,0.043203) (0.000422,0.059086) (0.000649,0.080365) (0.001000,0.10843) (0.001540,0.14459) (0.002371,0.18971) (0.003652,0.24357) (0.005623,0.30427) (0.008660,0.36808) (0.013335,0.43006) (0.020535,0.4854) (0.031623,0.53066) (0.040000,0.55031) (0.060000,0.57514) (0.080000,0.58495) (0.100000,0.58721) (0.120000,0.58485) (0.140000,0.57929) (0.160000,0.5714) (0.180000,0.56172) (0.200000,0.55067) (0.220000,0.53856) (0.240000,0.52564) (0.260000,0.51212) (0.280000,0.49818) (0.300000,0.48394) (0.320000,0.46954) (0.340000,0.45506) (0.360000,0.44059) (0.380000,0.42618) (0.400000,0.41188) (0.420000,0.39772) (0.440000,0.38374) (0.460000,0.36996) (0.480000,0.35637) (0.500000,0.34299) (0.520000,0.32982) (0.540000,0.31685) (0.560000,0.30407) (0.580000,0.29148) (0.600000,0.27905) (0.620000,0.26678) (0.640000,0.25464) (0.660000,0.24262) (0.680000,0.23069) (0.700000,0.21882) (0.720000,0.20699) (0.740000,0.19516) (0.760000,0.18331) (0.780000,0.17139) (0.800000,0.15935) (0.820000,0.14715) (0.840000,0.13471) (0.860000,0.12197) (0.880000,0.10882) (0.900000,0.095136) (0.920000,0.080732) (0.940000,0.065329) (0.960000,0.04844) (0.968377,0.040709) (0.979465,0.029549) (0.986665,0.021427) (0.991340,0.015525) (0.994377,0.011243) (0.996348,0.008139) (0.997629,0.0058905) (0.998460,0.0042625) (0.999000,0.0030841) (0.999351,0.0022313) (0.999578,0.0016142) (0.999726,0.0011678) (0.999822,0.0008448) (0.999885,0.00061114) (0.999925,0.0004421) (0.999951,0.00031982) (0.999968,0.00023136) (0.999979,0.00016736) (0.999987,0.00012107) (0.999991,8.7581e-05) (0.999994,6.3355e-05) (0.999996,4.5831e-05) (0.999998,3.3154e-05) (0.999998,2.3983e-05) (0.999999,1.7349e-05)};
\addplot[ultra thick,orange,dashed] coordinates {(0.000001,0.65978) (0.000002,0.65978) (0.000002,0.65978) (0.000004,0.65978) (0.000006,0.65978) (0.000009,0.65978) (0.000013,0.65978) (0.000021,0.65978) (0.000032,0.65978) (0.000049,0.65978) (0.000075,0.65978) (0.000115,0.65978) (0.000178,0.65978) (0.000274,0.65978) (0.000422,0.65978) (0.000649,0.65978) (0.001000,0.65978) (0.001540,0.65978) (0.002371,0.65977) (0.003652,0.65975) (0.005623,0.6597) (0.008660,0.6596) (0.013335,0.65934) (0.020535,0.65874) (0.031623,0.65732) (0.040000,0.65585) (0.060000,0.65102) (0.080000,0.6444) (0.100000,0.63611) (0.120000,0.62633) (0.140000,0.61522) (0.160000,0.60297) (0.180000,0.58975) (0.200000,0.57575) (0.220000,0.56113) (0.240000,0.54605) (0.260000,0.53064) (0.280000,0.51503) (0.300000,0.49932) (0.320000,0.48359) (0.340000,0.46793) (0.360000,0.45239) (0.380000,0.43702) (0.400000,0.42185) (0.420000,0.40691) (0.440000,0.39222) (0.460000,0.37777) (0.480000,0.36359) (0.500000,0.34967) (0.520000,0.33599) (0.540000,0.32256) (0.560000,0.30937) (0.580000,0.29638) (0.600000,0.2836) (0.620000,0.27099) (0.640000,0.25854) (0.660000,0.24623) (0.680000,0.23403) (0.700000,0.22191) (0.720000,0.20984) (0.740000,0.19779) (0.760000,0.18572) (0.780000,0.17359) (0.800000,0.16136) (0.820000,0.14897) (0.840000,0.13635) (0.860000,0.12343) (0.880000,0.11011) (0.900000,0.096249) (0.920000,0.081666) (0.940000,0.066077) (0.960000,0.04899) (0.968377,0.04117) (0.979465,0.029883) (0.986665,0.021668) (0.991340,0.0157) (0.994377,0.01137) (0.996348,0.0082306) (0.997629,0.0059568) (0.998460,0.0043104) (0.999000,0.0031187) (0.999351,0.0022564) (0.999578,0.0016324) (0.999726,0.0011809) (0.999822,0.00085431) (0.999885,0.00061801) (0.999925,0.00044708) (0.999951,0.00032341) (0.999968,0.00023396) (0.999979,0.00016924) (0.999987,0.00012243) (0.999991,8.8566e-05) (0.999994,6.4068e-05) (0.999996,4.6347e-05) (0.999998,3.3527e-05) (0.999998,2.4253e-05) (0.999999,1.7545e-05)};
\addplot[thin,black!50,dotted,domain=0:1] {1};
\end{axis}
\begin{axis}[at={(A.east)},anchor=west,xshift=2.3cm,width=6.7cm,height=5.6cm,xmin=0,xmax=1,ymin=0,ymax=16,
  xlabel={$\varsigma/N$},ylabel={$L^2/N$},axis lines=left,
  xtick={0,0.5,1},xticklabels={$0$ ($S$),$\tfrac12$,$1$ ($N$)},title={(b)},
  legend style={draw=none,fill=none,font=\scriptsize,at={(1.14,1.06)},anchor=north east,row sep=-2pt},legend image post style={xscale=0.6}]
\addplot[thick,black] coordinates {(0.000001,0.025133) (0.000002,0.031188) (0.000002,0.038703) (0.000004,0.048027) (0.000006,0.059599) (0.000009,0.073958) (0.000013,0.091778) (0.000021,0.11389) (0.000032,0.14133) (0.000049,0.17538) (0.000075,0.21763) (0.000115,0.27006) (0.000178,0.33512) (0.000274,0.41584) (0.000422,0.516) (0.000649,0.64025) (0.001000,0.79437) (0.001540,0.9855) (0.002371,1.2224) (0.003652,1.516) (0.005623,1.8794) (0.008660,2.3286) (0.013335,2.8829) (0.020535,3.5644) (0.031623,4.3981) (0.040000,4.925) (0.060000,5.9687) (0.080000,6.8183) (0.100000,7.5398) (0.120000,8.1672) (0.140000,8.7207) (0.160000,9.2138) (0.180000,9.6557) (0.200000,10.053) (0.220000,10.411) (0.240000,10.734) (0.260000,11.024) (0.280000,11.285) (0.300000,11.517) (0.320000,11.724) (0.340000,11.906) (0.360000,12.064) (0.380000,12.199) (0.400000,12.312) (0.420000,12.404) (0.440000,12.476) (0.460000,12.526) (0.480000,12.556) (0.500000,12.566) (0.520000,12.556) (0.540000,12.526) (0.560000,12.476) (0.580000,12.404) (0.600000,12.312) (0.620000,12.199) (0.640000,12.064) (0.660000,11.906) (0.680000,11.724) (0.700000,11.517) (0.720000,11.285) (0.740000,11.024) (0.760000,10.734) (0.780000,10.411) (0.800000,10.053) (0.820000,9.6557) (0.840000,9.2138) (0.860000,8.7207) (0.880000,8.1672) (0.900000,7.5398) (0.920000,6.8183) (0.940000,5.9687) (0.960000,4.925) (0.968377,4.3981) (0.979465,3.5644) (0.986665,2.8829) (0.991340,2.3286) (0.994377,1.8794) (0.996348,1.516) (0.997629,1.2224) (0.998460,0.9855) (0.999000,0.79437) (0.999351,0.64025) (0.999578,0.516) (0.999726,0.41584) (0.999822,0.33512) (0.999885,0.27006) (0.999925,0.21763) (0.999951,0.17538) (0.999968,0.14133) (0.999979,0.11389) (0.999987,0.091778) (0.999991,0.073958) (0.999994,0.059599) (0.999996,0.048027) (0.999998,0.038703) (0.999998,0.031188) (0.999999,0.025133)};
\addplot[very thick,blue!75!black] coordinates {(0.000001,0.14726) (0.000002,0.18273) (0.000002,0.22675) (0.000004,0.28136) (0.000006,0.34912) (0.000009,0.43317) (0.000013,0.53741) (0.000021,0.66666) (0.000032,0.82682) (0.000049,1.0252) (0.000075,1.2705) (0.000115,1.5735) (0.000178,1.9466) (0.000274,2.4043) (0.000422,2.9623) (0.000649,3.6365) (0.001000,4.4401) (0.001540,5.3794) (0.002371,6.4472) (0.003652,7.616) (0.005623,8.8342) (0.008660,10.031) (0.013335,11.129) (0.020535,12.071) (0.031623,12.824) (0.040000,13.154) (0.060000,13.598) (0.080000,13.825) (0.100000,13.952) (0.120000,14.025) (0.140000,14.062) (0.160000,14.074) (0.180000,14.068) (0.200000,14.047) (0.220000,14.013) (0.240000,13.968) (0.260000,13.912) (0.280000,13.847) (0.300000,13.773) (0.320000,13.69) (0.340000,13.599) (0.360000,13.5) (0.380000,13.392) (0.400000,13.276) (0.420000,13.151) (0.440000,13.018) (0.460000,12.877) (0.480000,12.726) (0.500000,12.566) (0.520000,12.397) (0.540000,12.219) (0.560000,12.03) (0.580000,11.831) (0.600000,11.62) (0.620000,11.398) (0.640000,11.164) (0.660000,10.917) (0.680000,10.656) (0.700000,10.38) (0.720000,10.087) (0.740000,9.7777) (0.760000,9.4487) (0.780000,9.0984) (0.800000,8.7241) (0.820000,8.3228) (0.840000,7.8902) (0.860000,7.421) (0.880000,6.9077) (0.900000,6.3396) (0.920000,5.7003) (0.940000,4.9624) (0.960000,4.0727) (0.968377,3.629) (0.979465,2.9327) (0.986665,2.3676) (0.991340,1.9102) (0.994377,1.5405) (0.996348,1.242) (0.997629,1.0012) (0.998460,0.80695) (0.999000,0.65037) (0.999351,0.52414) (0.999578,0.4224) (0.999726,0.3404) (0.999822,0.27431) (0.999885,0.22106) (0.999925,0.17814) (0.999951,0.14355) (0.999968,0.11568) (0.999979,0.093221) (0.999987,0.075122) (0.999991,0.060536) (0.999994,0.048783) (0.999996,0.039311) (0.999998,0.031679) (0.999998,0.025528) (0.999999,0.020572)};
\addplot[ultra thick,orange,dashed] coordinates {(0.000001,14.51) (0.000002,14.51) (0.000002,14.51) (0.000004,14.51) (0.000006,14.51) (0.000009,14.51) (0.000013,14.51) (0.000021,14.51) (0.000032,14.51) (0.000049,14.51) (0.000075,14.51) (0.000115,14.51) (0.000178,14.51) (0.000274,14.51) (0.000422,14.51) (0.000649,14.51) (0.001000,14.51) (0.001540,14.51) (0.002371,14.51) (0.003652,14.51) (0.005623,14.51) (0.008660,14.51) (0.013335,14.509) (0.020535,14.507) (0.031623,14.503) (0.040000,14.499) (0.060000,14.484) (0.080000,14.464) (0.100000,14.438) (0.120000,14.406) (0.140000,14.367) (0.160000,14.323) (0.180000,14.273) (0.200000,14.217) (0.220000,14.155) (0.240000,14.086) (0.260000,14.011) (0.280000,13.93) (0.300000,13.842) (0.320000,13.747) (0.340000,13.646) (0.360000,13.538) (0.380000,13.422) (0.400000,13.299) (0.420000,13.169) (0.440000,13.03) (0.460000,12.884) (0.480000,12.73) (0.500000,12.566) (0.520000,12.394) (0.540000,12.213) (0.560000,12.022) (0.580000,11.82) (0.600000,11.608) (0.620000,11.385) (0.640000,11.149) (0.660000,10.901) (0.680000,10.639) (0.700000,10.362) (0.720000,10.07) (0.740000,9.7598) (0.760000,9.4306) (0.780000,9.0803) (0.800000,8.7062) (0.820000,8.3052) (0.840000,7.8731) (0.860000,7.4046) (0.880000,6.8921) (0.900000,6.3249) (0.920000,5.6869) (0.940000,4.9506) (0.960000,4.0629) (0.968377,3.6202) (0.979465,2.9255) (0.986665,2.3618) (0.991340,1.9055) (0.994377,1.5367) (0.996348,1.2389) (0.997629,0.9987) (0.998460,0.80496) (0.999000,0.64876) (0.999351,0.52285) (0.999578,0.42136) (0.999726,0.33956) (0.999822,0.27364) (0.999885,0.22051) (0.999925,0.1777) (0.999951,0.1432) (0.999968,0.1154) (0.999979,0.092991) (0.999987,0.074936) (0.999991,0.060387) (0.999994,0.048662) (0.999996,0.039214) (0.999998,0.031601) (0.999998,0.025465) (0.999999,0.020521)};
\legend{exterior,interior $\nu=0$,interior $\nu=1$}
\end{axis}
\end{tikzpicture}
\caption{(a) The dilaton and (b) the squared $\mathrm{AdS}_7$ radius $L^2=8\sqrt2\pi\sqrt{-\alpha/\ddot\alpha}$ in string units, as functions of $\varsigma$, for $k=1$, $G_0=1$, and $N=100$. At a pole carrying a D6 stack $e^\Phi\to0$ and $L^2\to0$, i.e.~the coupling is weak, but the curvature diverges. For $\nu=1$ the south pole is regular, and both $e^\Phi$ and $L^2/N$ stay finite there.}
\label{fig:dilaton}
\end{figure}

Particularly, for $k=1$ and $G_0=1$, the two solutions have $\rho(0)=1-\nu$, and both have $e^\Phi\sim N^{-1/2}$ away from the poles, while the exterior has $e^\Phi\sim\sqrt N$ (see figure~\ref{fig:dilaton}). Their behavior differs at the poles. For $\nu=0$, both poles host a D6 stack, so the IIA description breaks down at the D6 cores, just like the exterior. For $\nu=1$, the south pole does not carry any $\overline{\rm D6}$ and is therefore regular, weakly coupled, and weakly curved.

\paragraph{Probe dynamics.}

One might wonder, right after we insert the hanging D8 into the otherwise-massless background, whether there is any mechanism that favors the Freed-Witten D6s at either of the poles, thus settling into some preferred massive interior solution. We can try to gain some insight by working in the probe regime $G_0N \ll k$, i.e.~the number of Freed-Witten D6s is much smaller than that of the background D6s.

As detailed in appendix~\ref{app:pot}, in the massless background the position $\mu$ of a probe Freed-Witten D6 has the effective action
\begin{equation}\label{eq:pot}
    \begin{gathered}
        S=\int_{D^2\times M^5}\vol(\mathrm{AdS}_7)\,\bigg[\frac{\cT}{8}(\partial\mu)^2+\mathcal U_\pm(\mu)\bigg]\,,\qquad \cT=\frac{2kN^3}{\pi^3}\,,\\[6pt]
        \mathcal U_\pm(\mu)=\underbrace{\cT(1-\mu^2)}_{\rm DBI}\;\underbrace{\pm\;2\cT\mu}_{\rm WZ}=\cT\big[2-(1\mp\mu)^2\big]\,,
    \end{gathered}
\end{equation}
with derivatives and volume taken in unit-radius $\mathrm{AdS}_7$, the upper (lower) sign for a probe of the same orientation as the D6 at the north ($\overline{\rm D6}$ at the south) pole, and $\cT$ the potential at $\mu=0$. By $\mathrm{SU}(2)_R$ invariance, $\mathcal U_\pm$ does not depend on the position $n\in S^2$ of the probe along the fiber, so we suppress $n$ here.

\begin{figure}[t!]
\centering
\begin{tikzpicture}
\begin{axis}[width=7.6cm,height=5cm,xmin=-1,xmax=1,ymin=-2.3,ymax=2.3,
  xtick={-1,0,1},xticklabels={$-1$ ($S$),$0$,$+1$ ($N$)},
  ytick={-2,0,2},xlabel={$\mu$},ylabel={$\mathcal U_\pm/\mathcal T$},
  legend style={draw=none,fill=none,font=\small,at={(1.04,0.5)},anchor=west},axis lines=left]
\addplot[domain=-1:1,samples=120,very thick,orange!80!red] {2-(1-x)^2};
\addplot[domain=-1:1,samples=120,very thick,dashed,blue!70!black] {2-(1+x)^2};
\legend{$\mathcal U_+$ (like $N$),$\mathcal U_-$ (like $S$)}
\end{axis}
\end{tikzpicture}
\caption{Potential $\mathcal U_\pm/\mathcal T=2-(1\mp\mu)^2$ of a Freed-Witten D6 in the massless background, reliable only for $G_0N\ll k$. The like-charged pole is a maximum, so a displaced probe tends to move toward the opposite pole.}
\label{fig:pot}
\end{figure}
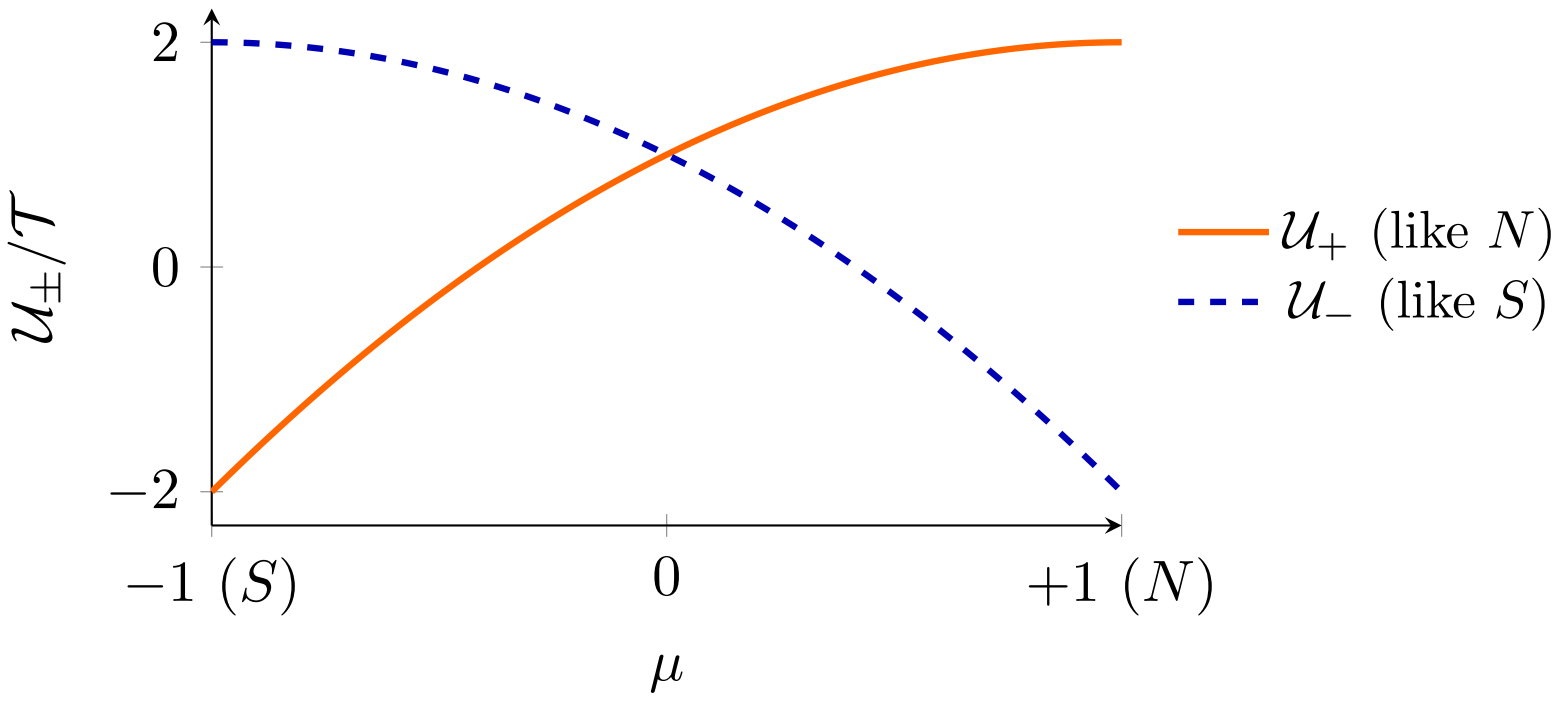

The force acting on the probe is
\begin{equation}\label{eq:force}
    -\frac{\partial\mathcal U_\pm}{\partial\mu}=\underbrace{2\cT\mu}_{\rm DBI}\;\underbrace{\mp\,2\cT}_{\rm WZ}=\mp2\cT(1\mp\mu)\,,
\end{equation}
so the DBI term pushes the probe toward the nearer pole, whereas the WZ term pushes it toward the opposite pole with constant strength. We therefore see that the probe is stationary at the like-charged pole, while the opposite pole has a lower potential, so a sufficiently large displacement takes the probe there (see figure~\ref{fig:pot}). The reliability of the naïve analysis above depends on the value of $k$.
\begin{itemize}
    \item \textbf{\boldmath Large $k$.} For $k \gg G_0N$, the Freed-Witten D6s are probes, so \eqref{eq:pot} is reliable. Suppose $G_0>0$, then all $G_0N$ Freed-Witten D6s roll to the south pole, where they annihilate $G_0N$ of the $k$ background $\overline{\rm D6}$s. This corresponds to the anti-aligned interior, $\nu=G_0N$.
    \item \textbf{\boldmath Small $k$.} For $k \lesssim G_0N$, the Freed-Witten D6s are no longer probes, making \eqref{eq:pot} not reliable. Extrapolating, the D6s annihilate as long as the opposite stack allows, and the rest stay at the like-charged pole, protected by supersymmetry against the potential, i.e.~$\nu=\min(G_0N,k)$.
    \item \textbf{$\boldsymbol{k=1}$.} The extrapolation suggests that $\nu=1$ rather than $\nu=0$ is energetically favorable, but for $k=1$ the probe potential is at best qualitative, so we treat both candidates on an equal footing.
\end{itemize}

\subsection{Dual slab CFTs}\label{sec:interior}

In flat space, the Romans mass sourced by a lone D8 drives the dilaton to strong coupling at finite distance, unless its charge is canceled by O8-planes \cite{Polchinski:1995df}. This is not an issue in our setup. In $\mathrm{AdS}_7$, the region with $G_0\neq0$ is instead, at depths $z\ll\epsilon$, the regular massive vacuum we have just constructed \cite{Apruzzi:2013yva,Gaiotto:2014lca}. Here inserting the D8 simply replaces the interior vacuum by another weakly coupled one, rather than driving the dilaton to strong coupling. At finite width the hanging D8 is therefore a slab of a 6d $(1,0)$ SCFT inside the $(2,0)$ theory, sandwiched between two interfaces along the legs of the arc $\gamma^1$. For $k=1$, the IIA dual of the slab theory is weakly coupled, in contrast with that of the $(2,0)$ theory outside, so the regularized symmetry operator is under better control than its surroundings.

\begin{figure}[t!]
\centering
\vspace*{2ex}
\begin{tikzpicture}[scale=1.25]
% hanging D8: swept surface
\fill[violet!8] (2.247,-0.329) -- (2.226,-0.248) -- (2.212,-0.165) -- (2.203,-0.081) -- (2.200,0.000) -- (3.800,1.600) -- (3.803,1.515) -- (3.812,1.431) -- (3.826,1.352) -- (3.847,1.271) -- (3.872,1.196) -- (3.904,1.120) -- (3.939,1.051) -- (3.980,0.983) -- (4.025,0.923) -- (4.075,0.864) -- (4.130,0.811) -- (4.188,0.764) -- (4.246,0.726) -- (4.310,0.691) -- (4.376,0.664) -- (4.444,0.644) -- (5.400,1.600) -- (5.396,1.507) -- (5.385,1.410) -- (5.365,1.315) -- (5.339,1.227) -- (5.305,1.139) -- (5.263,1.055) -- (5.217,0.980) -- (5.163,0.908) -- (5.109,0.848) -- (3.503,-0.758) -- (3.433,-0.820) -- (3.360,-0.871) -- (3.280,-0.913) -- (3.200,-0.944) -- (3.118,-0.964) -- (3.035,-0.974) -- (2.951,-0.973) -- (2.868,-0.962) -- (2.783,-0.938) -- (2.704,-0.906) -- (2.628,-0.863) -- (2.556,-0.811) -- (2.488,-0.750) -- (2.425,-0.677) -- (2.370,-0.600) -- (2.322,-0.517) -- (2.279,-0.424) -- cycle;
% interior: front face and boundary strip
\fill[orange!25] (2.2,0) arc[start angle=180,end angle=360,x radius=0.8,y radius=0.975] -- cycle;
\fill[orange!18] (2.2,0) -- (3.8,0) -- (5.4,1.6) -- (3.8,1.6) -- cycle;
\draw[thick] (0.3,0) -- (5.7,0) -- (7.3,1.6) -- (1.9,1.6) -- cycle;
\draw[very thick,violet] (2.2,0) arc[start angle=180,end angle=360,x radius=0.8,y radius=0.975];
\draw[thick,violet,dashed] (3.8,1.6) arc[start angle=180,end angle=360,x radius=0.8,y radius=0.975];
\draw[thick,violet] (3.507,-0.754) -- (4.261,0);
\draw[thick,violet,dashed] (4.261,0) -- (5.107,0.846);
\draw[very thick,violet] (2.2,0) -- (3.8,1.6);
\draw[very thick,violet] (3.8,0) -- (5.4,1.6);
\draw[-{Stealth}] (0.3,1.75) -- (0.95,1.75) node[right] {\small $x^6$};
\draw[-{Stealth}] (0.3,1.75) -- (0.3,1.1) node[below] {\small $z$};
% theories on the boundary
\node at (2.5,1.25) {\small $(2,0)$};
\node at (4.45,1.25) {\small $(1,0)_\nu$};
\node at (6.05,1.25) {\small $(2,0)$};
% dragging a charged operator into the slab
\draw[thick,-{Stealth},black!60,dashed] (2.1,0.6) -- (2.65,0.6);
\fill[black!35] (1.97,0.6) circle (0.055);
\fill[gray!55,fill opacity=0.5] (2.8,0.6) -- (3.3,0.6) -- (3.3,-0.304) arc[start angle=248.0,end angle=180,x radius=0.8,y radius=0.975] -- cycle;
\draw[very thick,gray!70!black] (2.8,0.6) -- (3.3,0.6);
\fill[gray!70!black] (3.3,0.6) circle (0.06);
\node[right] at (3.33,0.62) {\small $\mathcal O_q$};
\draw[gray!70!black,dashed] (3.3,0.6) -- (3.3,-0.304);
\node[violet] at (2.1,-0.98) {\small D8};
\node at (2.95,-0.62) {\scriptsize $G_0=1$};
\node at (5.0,-0.4) {\small $\mathrm{AdS}_7$};
% before regularization: a codimension-1 operator on the boundary
\begin{scope}[shift={(1.45,2.8)},scale=0.62]
\draw[thick] (0.3,0) -- (5.7,0) -- (7.3,1.6) -- (1.9,1.6) -- cycle;
\draw[very thick,violet] (3.0,0) -- (4.6,1.6);
\node[violet,above] at (4.6,1.6) {\small $U_\xi(\alpha)$};
\node at (2.3,0.75) {\small $(2,0)$};
\node at (5.2,0.75) {\small $(2,0)$};
\end{scope}
\draw[-{Stealth},thick] (3.9,2.52) -- (3.9,1.88) node[midway,right] {\scriptsize regularize};
% inset: the internal M^3 of the interior
\begin{scope}[xshift=8.75cm,yshift=0.45cm]
\draw[thick] (0,1.0) .. controls (0.72,0.62) and (0.72,-0.62) .. (0,-1.0) .. controls (-0.72,-0.62) and (-0.72,0.62) .. (0,1.0);
\draw[dashed,gray] (0,0) ellipse (0.54 and 0.08);
\fill[orange!80!red] (0,1.0) circle (0.065);
\draw[orange!80!red,thick,fill=white] (0,-1.0) circle (0.065);
\node[above] at (0,1.05) {\scriptsize $k+G_0N-\nu$ D6s};
\node[below] at (0,-1.05) {\scriptsize $k-\nu$ $\overline{\rm D6}$s};
\node[align=center,font=\scriptsize] at (0,-1.7) {$M^3$ inside, $\nu=0,\dots,\min(G_0N,k)$};
\end{scope}
\draw[gray,densely dotted] (4.9,1.1) -- (8.17,0.45);
\end{tikzpicture}
\caption{The slab and a charged operator. Top: before regularization, $U_\xi(\alpha)$ is a codimension-$1$ operator in the $(2,0)$ theory. Bottom: the hanging D8 (violet) encloses the interior (orange); the labels on the boundary indicate the dual CFT on each region. A $\mathrm{U}(1)_\xi$-charged operator $\mathcal O_q$ dragged into the slab leaves a line behind: the dual D0 (dashed) carries the Hanany-Witten F1 (gray), which reaches the boundary along that line. Inset: the internal space of the interior; the label $\nu$ determines the number of D6s at each pole, hence the resulting $(1,0)$ quiver theory.}
\label{fig:slabop}
\end{figure}
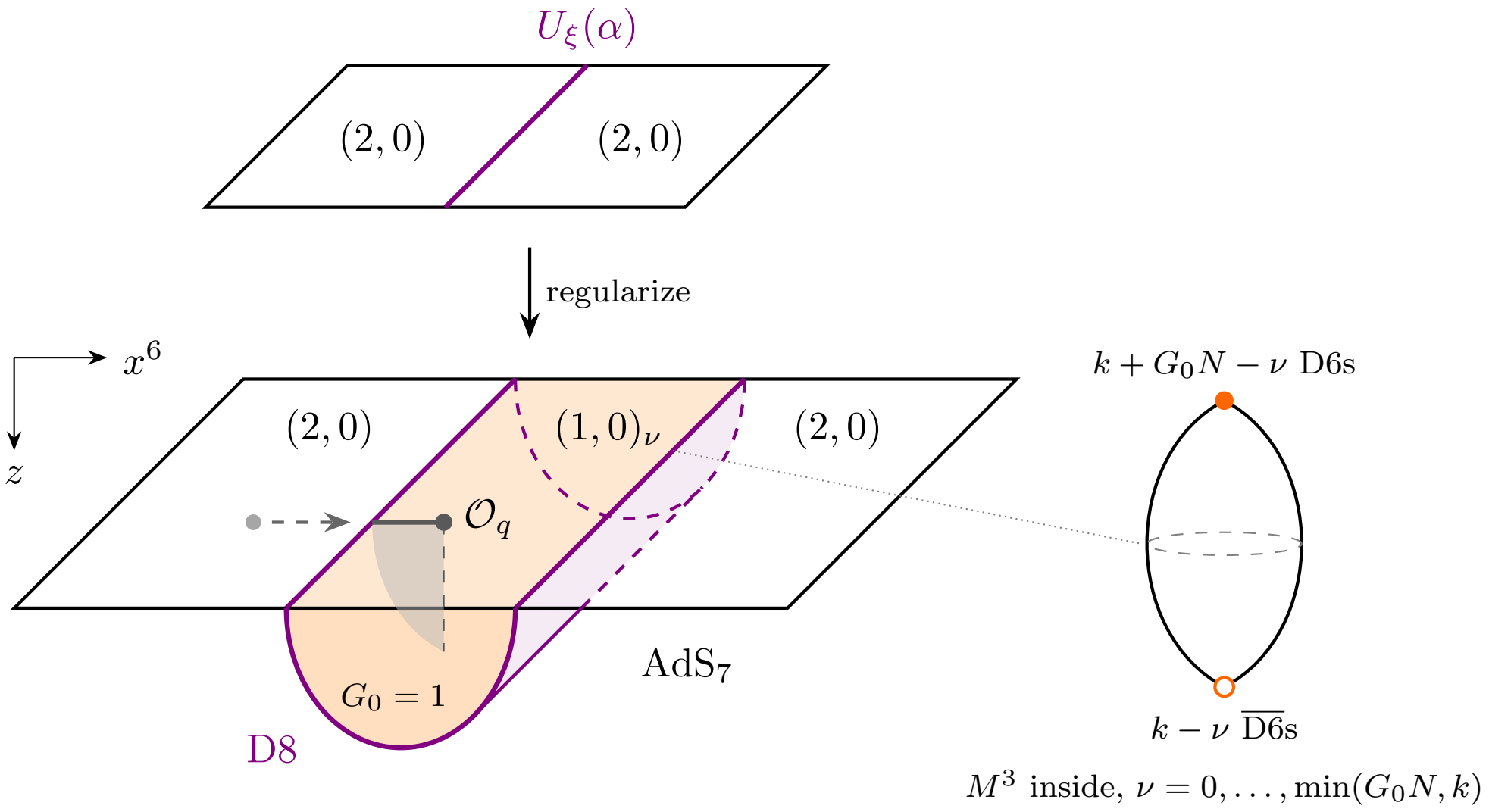

The $\mathrm{SO}(5)_R$ R-symmetry of the $(2,0)$ theory is broken to $\mathrm{SU}(2)_R$ within the slab, while $\mathrm{U}(1)_\xi$ is lost through the Stückelberg mechanism mentioned in section~\ref{sec:FWD6}. In this sense, the slab singles out $\mathrm{U}(1)_\xi\subset\mathrm{SU}(2)_L$, rather than $\mathrm{SU}(2)_R$, as the symmetry being measured. The fact that a D0 in the interior needs to be attached to $G_0$ F1s has the following dual description. As one moves a $\mathrm{U}(1)_\xi$-charged local operator into the slab, it drags (non-topological) line defects attached to the interface (see figure~\ref{fig:slabop}). Taking the zero-width limit $\epsilon\to0$ collapses the slab, and the symmetry operator $U_\xi(\alpha)$ should emerge from the pair of interfaces. Accordingly, the measurement results in a $\mathrm{U}(1)_\xi$ phase surviving as the remnant of these line defects \cite{Bah:2026gcf}.

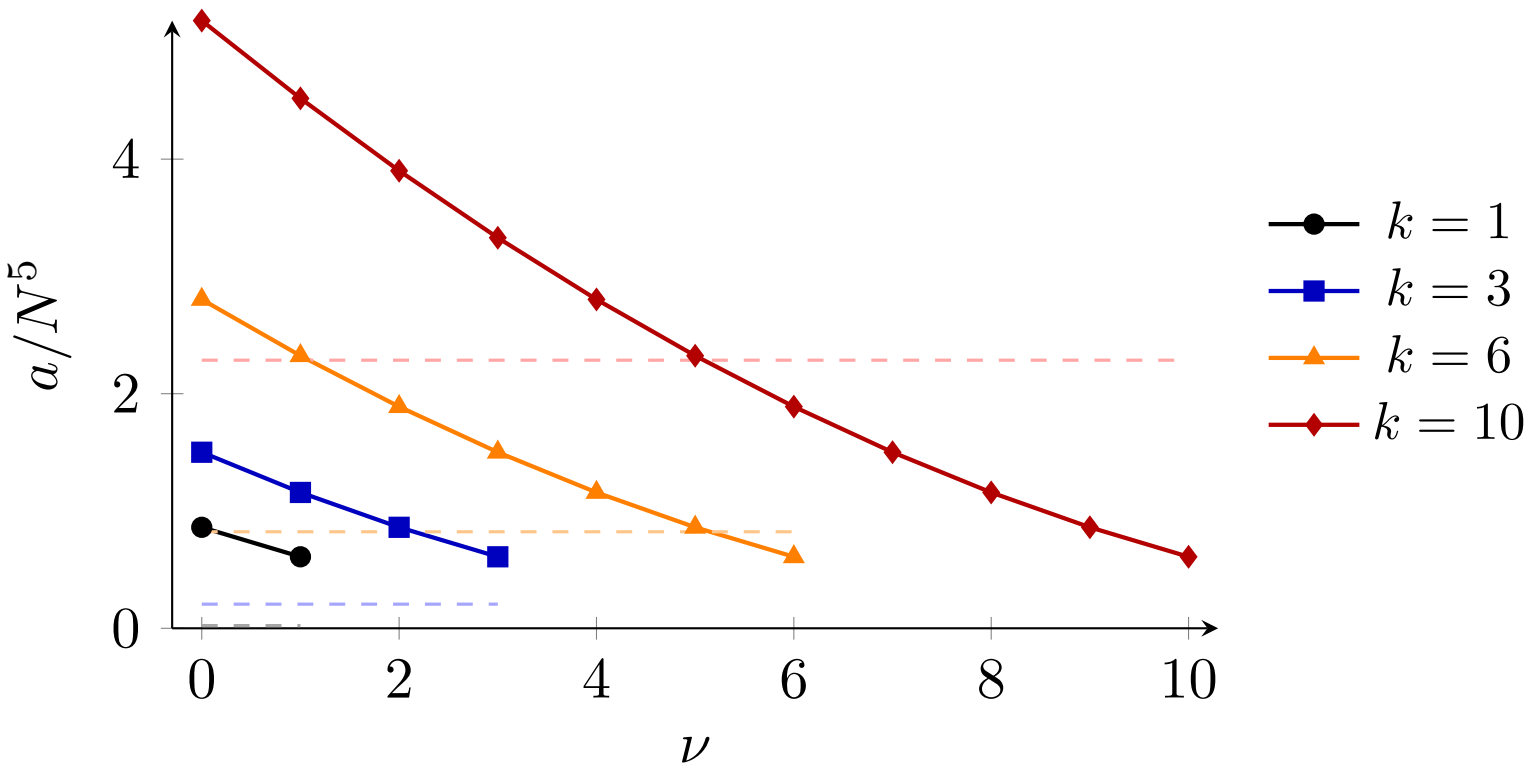
\begin{figure}[t!]
\centering
\begin{tikzpicture}
\begin{axis}[width=8.5cm,height=5.6cm,xmin=-0.3,xmax=10.3,ymin=0,
  xlabel={$\nu$},ylabel={$a/N^5$},axis lines=left,xtick={0,2,4,6,8,10},
  legend style={draw=none,fill=none,font=\small,at={(1.03,0.5)},anchor=west}]
\addplot[thick,black,mark=*,mark size=1.6pt] coordinates {(0,0.8610) (1,0.6095)};
\addplot[thick,blue!75!black,mark=square*,mark size=1.6pt] coordinates {(0,1.5010) (1,1.1581) (2,0.8610) (3,0.6095)};
\addplot[thick,orange,mark=triangle*,mark size=1.6pt] coordinates {(0,2.8038) (1,2.3238) (2,1.8895) (3,1.5010) (4,1.1581) (5,0.8610) (6,0.6095)};
\addplot[thick,red!70!black,mark=diamond*,mark size=1.6pt] coordinates {(0,5.1810) (1,4.5181) (2,3.9010) (3,3.3295) (4,2.8038) (5,2.3238) (6,1.8895) (7,1.5010) (8,1.1581) (9,0.8610) (10,0.6095)};
\addplot[semithick,black!35,dashed,forget plot] coordinates {(0,0.0229) (1,0.0229)};
\addplot[semithick,blue!35,dashed,forget plot] coordinates {(0,0.2057) (3,0.2057)};
\addplot[semithick,orange!45,dashed,forget plot] coordinates {(0,0.8229) (6,0.8229)};
\addplot[semithick,red!35,dashed,forget plot] coordinates {(0,2.2857) (10,2.2857)};
\legend{$k=1$,$k=3$,$k=6$,$k=10$}
\end{axis}
\end{tikzpicture}
\caption{The large-$N$ Weyl anomaly of the slab theory, for $G_0=1$, $N=10$, and several $k$. Each family runs over $0\le\nu\le\min(G_0N,k)$, and $a_{\rm slab}$ decreases at every step. Dashed: $a_{\rm ext}$ for the same $k$, spanning the range of its family.}
\label{fig:amono}
\end{figure}

\paragraph{Weyl anomaly.} Importantly, there are multiple 6d $(1,0)$ slab SCFTs, labeled by $\nu$, corresponding to different quivers \eqref{eq:generalquiver}. We interpret all such solutions as physically distinct regulators of the same symmetry operator, distinguished by their Weyl anomaly. At large $N$, $a\simeq\frac{192}7\,(81\pi^2)^{-2}\!\int_0^N(-\alpha\ddot\alpha)\,d\varsigma$ \cite{Cremonesi:2015bld}. Using the linear rank function $\rho(\varsigma)$ determined by \eqref{eq:mfamily}, we can infer $\alpha(\varsigma)$ and thereby
\begin{equation}\label{eq:aslab}
    a_{\rm ext}\simeq\tfrac{16}7k^2N^3\,,\qquad a_{\rm slab}(\nu)\simeq\tfrac{16}7\big[(k-\nu)^2N^3+G_0(k-\nu)N^4\big]+\tfrac{64}{105}\,G_0^2N^5\,,
\end{equation}
where $a_{\rm ext}$ follows from the same formula with $G_0=0$ and $\rho\equiv k$. Along the family \eqref{eq:mfamily},
\begin{equation}\label{eq:amono}
    a_{\rm slab}(\nu)-a_{\rm slab}(\nu+1)\simeq\tfrac{16}7\,N^3\big(G_0N+2(k-\nu)-1\big)>0\,,
\end{equation}
which is always positive. Therefore, $a_{\rm slab}$ strictly decreases at each step in $\nu$, and no two candidates share the same anomaly (see figure~\ref{fig:amono}).

In the case of $k=1$ and $G_0=1$, both candidates, $\nu=0,1$, have $a_{\rm slab}/a_{\rm ext}\simeq\tfrac4{15}N^2$ at leading order, so both slab theories have more degrees of freedom than the $(2,0)$ theory, by a factor of order $N^2$, and they differ only by a relative amount of $\tfrac{15}{4N}$. This is true only for small $k$. In general, \eqref{eq:aslab} gives $a_{\rm slab}(\nu)<a_{\rm ext}$ precisely for
\begin{equation}\label{eq:nustar}
    \nu>\nu_*\equiv k+\frac{G_0N}2-\sqrt{k^2-\frac{G_0^2N^2}{60}}\,,
\end{equation}
which lies within the family, i.e.~$\nu_*<\min(G_0N,k)$, once $k>\sqrt{4/15}\,G_0N\approx0.516\,G_0N$. For $k\gg G_0N$, $\nu_*\simeq G_0N/2$, so roughly the upper half of the family has $a_{\rm slab}<a_{\rm ext}$.

\paragraph{Interface properties.}

Let us turn to the interfaces which separate the $(2,0)$ theory and the $(1,0)$ slab theory. We would like to point out two key properties.
\begin{itemize}
    \item \textbf{Non-topological.} On a round $S^6$ of radius $R$, the Weyl anomaly $a$ of a CFT controls the dependence of its partition function on $R$,
    \begin{equation}\label{eq:aZ}
        \log Z[S^6_R]=\kappa\,a\log(R\Lambda)+\dots\,,
    \end{equation}
    where $\Lambda$ is a UV cutoff, the dots are power-law divergences and finite terms, and $\kappa\neq0$ is a constant fixed by the normalization of $a$. Let us insert a topological interface along some $S^5 \subset S^6$ between two CFTs $A$ and $B$. By definition, the topological interface can be freely deformed without affecting the partition function. Particularly, when shrunk to either of the poles of $S^6$, the sphere partition function becomes $Z_A[S^6_R]$ or $Z_B[S^6_R]$. They must be equal up to $R$-independent terms localized at the poles, thus $a_A=a_B$. It follows that an interface is topological only if the Weyl anomaly agrees on both sides (but the converse is not true).\footnote{In two dimensions this is the familiar statement that topological interfaces, across which the stress tensor is continuous, connect theories with equal central charges \cite{Bachas:2001vj,Quella:2006de,Fuchs:2007tx}, whereas in higher dimensions the corresponding condition is the vanishing of the displacement operator \cite{Niro:2022ctq}.}
    
    For example, the unregularized symmetry operator $U_\xi(\alpha)$ is a topological interface of the $(2,0)$ theory with itself. However, the interfaces sandwiching the slab instead separate theories with $a_{\rm slab}\neq a_{\rm ext}$, so they cannot be topological. The associated displacement operator is non-vanishing, and the momentum $P_\perp$ normal to them is not conserved. Nonetheless, we should stress that the charge measurement itself is topological, since the measured phase originates purely from the Wess-Zumino action of the hanging D8, and the non-topological features of the interfaces do not enter it.
    \item \textbf{Non-supersymmetric.} The $(2,0)$ theory and the slab $(1,0)$ theory are both supersymmetric, but the interfaces between them are not. To see this, note that an interface between the $(2,0)$ and $(1,0)$ theories can preserve at most the eight Poincar\'e supercharges $Q^A_\alpha$ of the $(1,0)$ theory, with $\alpha$ a chiral spinor index of $\mathrm{Spin}(5,1)$ and $A$ an $\mathrm{SU}(2)_R$ doublet index, subject to a reality condition. A (flat) interface breaks $\mathrm{Spin}(5,1)$ to $\mathrm{Spin}(4,1)$, so the preserved supercharges on it must span a $\mathrm{Spin}(4,1)$-invariant subspace. On the other hand, the eight supercharges form a single real irrep of $\mathrm{Spin}(4,1)$, so an interface preserves either all eight or none, whether or not it also breaks the $\mathrm{SU}(2)_R$ R-symmetry.
    
    If all eight supercharges were preserved, their anticommutator $\{Q^A_\alpha,Q^B_\beta\}\propto\epsilon^{AB}(\Gamma^M)_{\alpha\beta}P_M$ would contain $P_\perp$, but as we concluded earlier, it is not conserved by the interfaces. We have thus proved by contradiction that the interfaces do not preserve any of the supercharges, so they are non-supersymmetric.\footnote{The statement refers to Lorentzian signature. In Euclidean signature there is no reality condition on the supercharges, so an interface can formally preserve part of them and evade the arguments above.} The interfaces also cannot be superconformal, since 6d SCFTs admit no superconformal interfaces \cite{DHoker:2008wvd,Agmon:2020pde}.
\end{itemize}

The fact that the interfaces are non-supersymmetric is compatible with the non-BPS realization of the same symmetry operator. In our setup, we expect that the unregularized operator can be realized as a non-BPS D7 localized on the conformal boundary, in the spirit of \cite{Bergman:2024aly,Najjar:2025htp,Calvo:2025usj,Mignosa:2026mgf}. Regularizing it should yield a hanging D8, appearing as a D8-$\overline{\rm D8}$ pair near the boundary. The non-BPS D7 preserves no supersymmetry by construction, and neither does the D8-$\overline{\rm D8}$ pair, since no supercharge is preserved by both a D8 and a parallel $\overline{\rm D8}$ \cite{Sen:1999mg}. Our argument above refines this statement, i.e.~not only are the interfaces non-supersymmetric together, but also individually, as each of them breaks all supercharges.

\subsection{Existence, stability, and RG flows}\label{sec:existence}

The interior vacua found in section~\ref{sec:FWD6} are exact massive IIA solutions \eqref{eq:CTsol} of \cite{Cremonesi:2015bld} for any $k$ and $G_0$, but strictly speaking, they are applicable only locally at depths $z\ll\epsilon$, i.e.~away from the D8. A closer study of the backreacted geometry with the hanging D8 will be addressed elsewhere \cite{toappear}. Nevertheless, we can provide some qualitative criteria for the existence of such configurations, at least in the probe regime $k \gg G_0N$, and extrapolate our expectations to small $k$.

There are two scales in play, namely, the tension of the D8 and the pressure difference across the D8. The tension is given by $e^{-\Phi}$ times the string-frame volume of the D8. With $\gamma^1\times M^5$ contributing $L^6$, and $M^3$ contributing $\mathrm{vol}(M^3)$, we obtain, up to factors independent of $N$ and $k$,
\begin{equation}\label{eq:Tscale}
    T\sim e^{-\Phi}\,L^6\,\mathrm{vol}(M^3)\sim\frac{k}{\sqrt N}\cdot N^3\cdot N^{3/2}=kN^4\,,
\end{equation}
using $e^{-\Phi}\sim k/\sqrt{N}$ and $L^2\sim N$ from table~\ref{tab:coupling}, which hold on both sides of the interface for $k \gg G_0N$, and that $M^3$ has size of order $\sqrt N$, similarly to $\mathrm{AdS}_7$.

On the other hand, the pressure difference $\Delta E=E_{\rm int}-E_{\rm ext}$ arises from the $G_0N$ Freed-Witten D6s in the interior. By \eqref{eq:pot}, a probe Freed-Witten D6 contributes $+2\cT$ at the like-charged pole and $-2\cT$ at the opposite one, where it annihilates a background $\overline{\rm D6}$, so that
\begin{equation}\label{eq:dEscale}
    \Delta E\simeq2\cT\,(G_0N-2\nu)=\frac{4kN^3}{\pi^3}\,(G_0N-2\nu)\,.
\end{equation}
At leading order in $G_0N/k$, this is proportional to $a_{\rm slab}-a_{\rm ext}$ from \eqref{eq:aslab}, so the interior has higher energy exactly when $a_{\rm slab}>a_{\rm ext}$. Since $0\le\nu\le G_0N$, we have $|\Delta E|\lesssim G_0\,kN^4$. The ratio $\Delta E/T$ is then generically of order one and is independent of $N$ and $k$.

At the level of \eqref{eq:Tscale}, the tension is insensitive to $\nu$, so the outcome is set by $\Delta E$, whose sign is that of $a_{\rm slab}-a_{\rm ext}$. The question is whether the tension of the D8 can hold the wall against the collapse or the expansion of the interior region that $\Delta E$ drives.
\begin{itemize}
    \item \textbf{\boldmath $a_{\rm slab}>a_{\rm ext}$.} The interior has a higher energy and pulls the legs together, so the arc closes regardless of the tension. The tension only decides whether the wall stays static or the interior collapses toward the boundary, which happens once $\Delta E$ exceeds a critical value of order $T$. For $k \ll G_0N$, every $\nu$ falls in this case.
    \item \textbf{\boldmath $a_{\rm slab}=a_{\rm ext}$.} There is no pressure difference across the wall. The configuration is governed by its tension alone, so the legs leave the boundary at a right angle and close into an arc at a depth of order $\epsilon$, like a minimal surface anchored at $x^6=\pm\epsilon$.
    \item \textbf{\boldmath $a_{\rm slab}<a_{\rm ext}$.} The interior has a lower energy and tends to expand, pushing the legs apart. The tension resists by tilting the legs outward, and the arc closes as long as it can hold them at a large enough angle, i.e.~while $|\Delta E|/T$ stays below a critical value set by the geometry of $\mathrm{AdS}_7$. Beyond the critical value, the legs do not meet and the interior expands into the exterior. In other words, the D8 will no longer be a finite-width regulator. This is possible for sufficiently large values of $k$ and $\nu > \nu_\ast$ as given in \eqref{eq:nustar}. Whether or not the arc actually closes depends on order-one factors that the estimates above do not fix.
\end{itemize}

Since the interior vacua are supersymmetric, they are all stable, unlike the known non-supersymmetric ones \cite{Apruzzi:2019ecr}. However, the question of stability of the wall itself, i.e.~fluctuations of its shape, will be left to \cite{toappear}.

\paragraph{RG flows.}

Switching to a different interior solution, i.e.~changing $\nu$, means displacing some of the Freed-Witten D6s from one pole toward the other. Suppose we displace a Freed-Witten D6 from the like-charged pole of $M^3$ (i.e.~north pole if $G_0>0$). The displacement is parametrized by the radial distance $1\mp\mu$ away from the pole, together with a direction $n$ in the $S^2$ fiber. Since $\mathrm{SU}(2)_R$ rotates $n$, the displacement transforms as a triplet of scalars, and any non-zero displacement breaks $\mathrm{SU}(2)_R$ to $\mathrm{U}(1)$.

As shown in appendix~\ref{app:pot}, each component of this $\mathrm{SU}(2)_R$ triplet has $m^2L^2=-8$, i.e.~the displacement is tachyonic, but is above the Breitenlohner-Freedman bound $-d^2/4=-9$ \cite{Breitenlohner:1982jf}. The triplet is dual to an operator of scaling dimension $\Delta=4<6$ in the slab CFT. Turning it on is therefore a relevant deformation, which breaks $\mathrm{SU}(2)_R$ explicitly and drives an RG flow as the D6 slides to the opposite pole. At the end of the flow, $\nu$ has increased by $1$ and $\mathrm{SU}(2)_R$ is restored in the new interior solution. The RG flow itself being non-supersymmetric is consistent with the fact that 6d SCFTs admit no supersymmetric relevant deformations \cite{Cordova:2016xhm}.

It is unclear, though, whether the reverse process of moving a Freed-Witten D6 from the opposite pole to the like-charged pole, thus decreasing $\nu$, is allowed. Note that it is not just a small displacement like before, but also requires pair-creating first a D6-$\overline{\rm D6}$ at the opposite pole. Given the monotonically decreasing Weyl anomaly $a_{\rm slab}(\nu)$ as seen in \eqref{eq:amono}, it is tempting to conjecture that only the former kind of displacements gives rise to RG flows between slab theories.

This is moreover favored by the probe dynamics discussed in section~\ref{sec:FWD6}, which suggests that, in the probe regime $k \gg G_0N$, the Freed-Witten D6s tend to migrate toward the opposite pole. That being said, we also saw above that when $a_{\rm slab}(\nu) < a_{\rm ext}$ for some $\nu > \nu_\ast$, complications arise and a proper treatment using the backreacted geometry is needed. In this sense, perhaps the issue in question is not RG flows between slab theories, but between composite exterior-interface-slab systems.

To the best of our knowledge, no 6d $a$-theorem covers our situation. The established ones rely on supersymmetry \cite{Cordova:2015fha,Mekareeya:2016yal,DeLuca:2018zbi}, and the dilaton effective action that proves the 4d $a$-theorem \cite{Komargodski:2011vj} does not fix the sign of $\Delta a$ for non-supersymmetric 6d flows such as ours \cite{Elvang:2012st}. Seen from far away, the slab together with the interfaces enclosing it is a 5d defect of the $(2,0)$ theory, but the irreversibility of defect RG flows is proven only up to dimension four \cite{Wang:2021mdq,Casini:2023kyj}.

Without further evidence, we do not claim that any particular interior is selected. The choice of $\nu$ remains part of the data of the regulator.

%=====================================================================

\section{Measuring $\boldsymbol{\mathrm{SU}(2)_R}$ with the hanging KK8}\label{sec:KK8M9}

The hanging D8 constructed in section~\ref{sec:D8} does not measure the $\mathrm{SU}(2)_R$ spin $j$ of the Wilson lines. This follows from the fact that the $\mathrm{SU}(2)_R$ part of its coupling $G_8 + \cF_{\rm D8} \wedge G_6 \sim \big(\star_7F^\xi+n_i\star_7F^i\big) \wedge \vol(M^3)$ integrates to zero over $M^3$, since $\int_{S^2}n_i\vol(S^2)=0$. We must therefore find some other object that is sensitive to the $\mathrm{SU}(2)_R$ sector. 

As alluded to in the beginning of section~\ref{sec:IIAops}, we take $\xi'=J_{12}-J_{34}$ which commutes with $\xi=J_{12}+J_{34}$. It lies in $\mathfrak{su}(2)_R\cong\mathbb R^3$ along a unit vector $e$, and generates the maximal torus $\mathrm{U}(1)_{\xi'}\subset\mathrm{SU}(2)_R$, with $T_{e}=\tfrac12\xi'$ normalized so that the Hermitian charge $Q_{e}=-iT_{e}$ has spin eigenvalues. Since every element of $\mathrm{SU}(2)_R$ is conjugate into $\mathrm{U}(1)_{\xi'}$, a representation is fixed, up to isomorphism, by the restriction of its character to $\mathrm{U}(1)_{\xi'}$. Given spin $j$, this restriction yields $\chi_j(\theta)=\sum_{s=-j}^{j}e^{is\theta}$.

The easy way out is to pass to the IIA $\xi'$-frame, by first uplifting to M-theory and then reducing along $\xi'$, in which case the operator that measures $\mathrm{U}(1)_{\xi'}$ is simply the hanging D8 in this frame, and the discussion of section~\ref{sec:IIAops} applies verbatim. However, we are going to show that the measurement can be done purely in the original $\xi$-frame, using a suitable hanging brane.

\subsection{Hanging KK8}\label{sec:KK8}

We saw in section~\ref{sec:F1} that, in the $\xi$-frame, the $\mathrm{SU}(2)_R$ charge of a Wilson line is a Berry charge in the Landau problem. For the D0 Wilson line, the charge is the canonical momentum along the Killing vector $k\equiv k_{e}$ of $M^3$, of period $2\pi$, that rotates the $S^2$ fiber about $e$ and to which $T_{e}=\tfrac12\xi'$ projects. If the D0s are at rest in $M^3$, e.g.~those belonging to the complex-line family in section~\ref{sec:transmutation}, then the canonical momentum comes entirely from the Wess-Zumino coupling $2\pi C_1\supset\tfrac12n_iA^i$ in \eqref{eq:D0action}, with weight $\tfrac12n\cdot e$. For the F1 Wilson line, the $\mathrm{SU}(2)_R$ charge can be similarly read off from the action \eqref{eq:F1action}, with Berry point $m=-n_P$.

No D-brane is an obvious candidate to measure the Berry charge. As we saw above, even the most promising one, the D8, has a vanishing $\mathrm{SU}(2)_R$ coupling when integrated over $M^3$. Nevertheless, we can take inspiration from our previous construction for the $\mathrm{U}(1)_\xi$ measurement. There, we chose the D8 because it forms a Hanany-Witten pair with the D0, which creates an F1 manifesting as the $\mathrm{U}(1)_\xi$ phase upon crossing.

Here, the $\mathrm{SU}(2)_R$ charge carrier is not quite the D0 itself, but its momentum along $k$. T-duality of this momentum along the $k$-orbit turns it into an F1 winding the dual circle. This suggests us to look for a brane, possibly exotic, that forms a Hanany-Witten pair with this F1, and then T-dualize it back. Note that this F1 is the T-dual image of the momentum, not the F1 Wilson line.

In Type IIB, a D1 crossing a D7 creates an F1 \cite{Hanany:1996ie,Danielsson:1997wq}. S-duality, followed by T-duality along a circle wrapped by the resulting F1, gives the chain \cite{Eyras:1999at}
\begin{equation}\label{eq:HWchain}
    \begin{array}{r@{\quad}c@{\quad}c@{\quad}c}
        \text{IIB:} & \mathrm{D1}\ \text{across}\ \mathrm{D7} & \xrightarrow{\ \rm HW\ } & \mathrm{F1}\\[2pt]
        & \big\downarrow{\scriptstyle S} & & \big\downarrow{\scriptstyle S}\\[2pt]
        \text{IIB:} & \mathrm{F1}\ \text{across}\ \mathrm{NS7} & \xrightarrow{\ \rm HW\ } & \mathrm{D1}\\[2pt]
        & \big\downarrow{\scriptstyle T_k} & & \big\downarrow{\scriptstyle T_k}\\[2pt]
        \text{IIA:} & \mathrm P_k\ \text{across}\ \mathrm{KK8}_k & \xrightarrow{\ \rm HW\ } & \mathrm{D2}_k
    \end{array}
\end{equation}
where $\mathrm P_k$ is momentum along $k$, $\mathrm{KK8}_k$ is a KK8 with $k$ as its gauged isometry, and $\mathrm{D2}_k$ is a D2 wrapping the $k$-orbit. A D0 with momentum along $k$ crossing a KK8 with Killing vector $k$ should then create a D2 wrapping the $k$-orbit, which we expect to encode the $\mathrm{SU}(2)_R$, or rather, $\mathrm{U}(1)_{\xi'}$ phase. The KK8 was originally constructed in the literature as one of the domain walls of massive 9d Type II supergravities \cite{Meessen:1998qm}, and its action was obtained by T-duality from the NS7 \cite{Eyras:1999at}.

Let us wrap the KK8 on $\gamma^1\times M^5\times M^3$ with $k$ gauged, so its effective worldvolume is $\gamma^1\times M^5\times D_{e}$, with $\gamma^1$ the hanging arc, and $D_{e}=M^3/S^1_{e}$ the meridian disk, drawn as in figure~\ref{fig:slice} with $m$ replaced by $e$.\footnote{$D_{e}$ is the unit disk with coordinates $(\sqrt{1-\mu^2}\,n\cdot e,\mu)$, whose boundary consists of the two fixed arcs $n=\pm e$, where $k$ vanishes.} Its worldvolume fields are a scalar $\omega_0$, and a vector $w_1$ with Dirichlet conditions at $\partial\gamma^1$ and holonomy $\alpha'=2\pi\int_{\gamma^1}w_1$. We choose the Killing vector of this KK8 to be $2k$, the projection of $\xi'$. The factor of 2 reflects the $\mathbb Z_2$ quotient in $\mathrm{U}(2)=(\mathrm{U}(1)_\xi\times\mathrm{SU}(2)_R)/\mathbb Z_2$, in which the center $e^{\pi\xi'}=-1\in\mathrm{SU}(2)_R$ equals $e^{\pi\xi}\in\mathrm{U}(1)_\xi$, so it acts trivially on $M^3$, where $\xi$ is quotiented. In particular, the Hanany-Witten D2 that ends on our KK8 winds the $k$-orbit twice (see table~\ref{tab:scanKK8}).

\begin{table}[t!]
\centering\small
\begin{tabular}{@{}llccccccc@{}}
\toprule
 & & \multicolumn{3}{c}{$\mathrm{AdS}_7$} & & \multicolumn{3}{c}{$M^3$}\\
\cmidrule(lr){3-5}\cmidrule(lr){7-9}
 & & $z$ & $x^{1,\dots,5}$ & $x^6$ & & $\mu$ & $\theta_{e}$ & $\varphi_{e}$\\
\midrule
Wilson line & D0 & $\times$ & & & & & & \\
Symm.\ op. & KK8 & $\times$ & $\times$ & & & $\times$ & $\times$ & iso\\
 & D2 & $\times$ & & $\times$ & & & & $\times$\\
\bottomrule
\end{tabular}
\caption{The D0-KK8 Hanany-Witten transition, with the KK8 straightened. Here $(\theta_{e},\varphi_{e})$ are the polar and azimuthal angles on the fiber about $e$, and iso marks the gauged direction $k=\partial_{\varphi_{e}}$. The D0 sits at a point of $M^3$, while the KK8 wraps $M^3$, then the created D2 winds the $k$-orbit through the D0 twice and stretches along $(z,x^6)$.}
\label{tab:scanKK8}
\end{table}

In the $\xi'$-frame, this KK8 is nothing but a D8, so the KK8 action can be fully determined by the D8 action through a change of variables to the fields of the $\xi$-frame (see appendix~\ref{app:KK8}). For example, the worldvolume gauge field of such a D8 in the $\xi'$-frame is $a'=w_1+\omega_0\,d\phi/\pi$ with $\xi=\partial_\phi$. Our result is consistent with that independently derived by \cite{Eyras:1999at}, up to the rescaling of $k$.

The DBI action of the KK8 is
\begin{equation}\label{eq:KK8DBI}
    \begin{gathered}
        S_{\rm DBI}=4(2\pi)^{-7}\!\int d^8\sigma\;e^{-3\Phi}|k|^3\,h\,\sqrt{\det\!\Big(\tilde g+\frac{(2\pi)^2}{|k|^2}\,\mathcal K_1\mathcal K_1+\frac{(2\pi)^2e^{\Phi}}{|k|\,h^{1/2}}\,\mathcal K_2\Big)}\,,\\[4pt]
        \mathcal K_1=d\omega_0+\iota_kB_2\,,\qquad \mathcal K_2=\tfrac12dw_1-\iota_kC_3-\mathcal K_1\wedge C^h_1\,,
    \end{gathered}    
\end{equation}
where $h=1+e^{2\Phi}(\iota_kC_1)^2/|k|^2$, $\tilde g$ is the pullback of $g-k\otimes k/|k|^2$, $\iota_k$ is $2\pi$ times the interior product with respect to $k$, and $C^h_1$ is the part of $C_1$ without a leg along $k$. In addition, its Wess-Zumino action is given by
\begin{equation}\label{eq:KK8WZ}
    \begin{aligned}
        S_{\rm WZ}&=8\pi\!\int\Big[\iota_kN_9+\iota_kN_8\wedge d\omega_0+\iota_kN_7\wedge\big(\tfrac12dw_1-\iota_kC_3-\iota_kB_2\wedge C^h_1\big)\\
        & \phantom{=\ } +\iota_kB_6\wedge\mathcal K_1\wedge\mathcal K_2-\tfrac12\,\iota_kC_5\wedge\big(\tfrac12dw_1-\iota_kC_3\big)^2+\dots\Big]\,.
    \end{aligned}
\end{equation}
The potentials $\iota_kN_9$, $\iota_kN_8$, and $\iota_kN_7$, to which the KK8, the KK6 and the IIA KK monopole (i.e.~the KK5 in table~\ref{tab:dict}) with isometry $k$ respectively couple \cite{Eyras:1999at,Eyras:1998hn}, descend from the $C_9$ and $C_7$ of the $\xi'$-frame.\footnote{In the $\xi'$-frame, the KK8 is the D8, while the KK6 and the KK5 are D6s that respectively do not and do wrap the M-theory circle.}

\paragraph{Freed-Witten anomaly.}

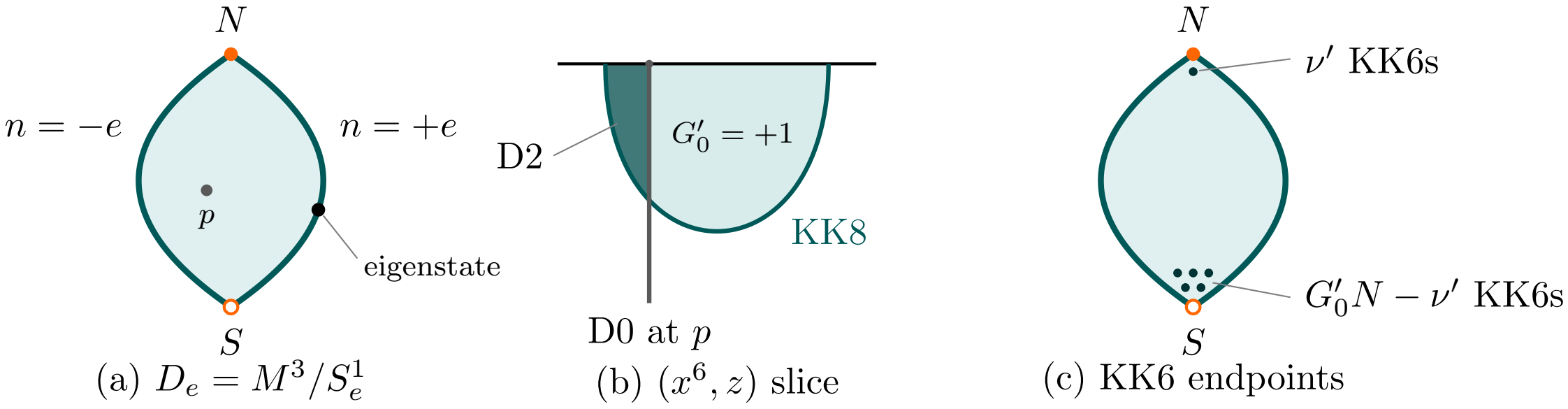
\begin{figure}[t!]
\centering
\begin{tikzpicture}[scale=0.92]
% (a) meridian disk with fixed arcs, drawn as the lens of figure 8
\def\lensK{plot[domain=-1:1,samples=80] ({0.95*(1-\x*\x)},{1.3*\x}) -- plot[domain=1:-1,samples=80] ({-0.95*(1-\x*\x)},{1.3*\x}) -- cycle}
\def\arcsK{\draw[teal!70!black,line width=1.6pt] plot[domain=-1:1,samples=80] ({0.95*(1-\x*\x)},{1.3*\x}); \draw[teal!70!black,line width=1.6pt] plot[domain=-1:1,samples=80] ({-0.95*(1-\x*\x)},{1.3*\x});}
\begin{scope}
\fill[teal!12] \lensK;
\arcsK
\fill[orange!80!red] (0,1.3) circle (0.07);
\draw[orange!80!red,thick,fill=white] (0,-1.3) circle (0.07);
\node[above] at (0,1.38) {\small $N$};
\node[below] at (0,-1.38) {\small $S$};
\node[right] at (0.97,0.55) {\small $n=+e$};
\node[left] at (-0.97,0.55) {\small $n=-e$};
\fill[gray!70!black] (-0.25,-0.1) circle (0.06);
\node[below] at (-0.25,-0.16) {\scriptsize $p$};
\fill[black] (0.899,-0.3) circle (0.07);
\draw[gray] (0.95,-0.36) -- (1.3,-0.8);
\node[right] at (1.22,-0.9) {\scriptsize eigenstate};
\node at (0,-2.05) {\small (a) $D_{e}=M^3/S^1_{e}$};
\end{scope}
% (b) AdS slice with KK8 and created D2
\begin{scope}[xshift=5.0cm,yshift=1.2cm,scale=0.82]
\fill[teal!15] (-1.4,0) .. controls (-1.4,-2.8) and (1.4,-2.8) .. (1.4,0) -- cycle;
\fill[teal!55!black,opacity=0.7] (-1.4,0) -- (-0.85,0) -- (-0.85,-1.7085) .. controls (-1.174,-1.365) and (-1.4,-0.7955) .. (-1.4,0) -- cycle;
\draw[thick] (-2.0,0) -- (2.0,0);
\draw[very thick,teal!70!black] (-1.4,0) .. controls (-1.4,-2.8) and (1.4,-2.8) .. (1.4,0);
\draw[very thick,gray!70!black] (-0.85,0) -- (-0.85,-3.0);
\fill[gray!70!black] (-0.85,0) circle (0.05);
\node[right,teal!70!black] at (0.75,-2.1) {\small KK8};
\node at (0.2,-0.9) {\scriptsize $G_0'=+1$};
\draw[gray] (-2.05,-1.15) -- (-1.25,-0.75);
\node[left] at (-2.0,-1.15) {\small D2};
\node[below] at (-0.85,-3.0) {\small D0 at $p$};
\node at (0,-4.0) {\small (b) $(x^6,z)$ slice};
\end{scope}

% (c) KK6 branes ending at the poles
\begin{scope}[xshift=9.9cm]
\fill[teal!12] \lensK;
\arcsK
\fill[orange!80!red] (0,1.3) circle (0.07);
\draw[orange!80!red,thick,fill=white] (0,-1.3) circle (0.07);
\node[above] at (0,1.38) {\small $N$};
\node[below] at (0,-1.38) {\small $S$};
\fill[teal!40!black] (0,1.12) circle (0.045);
\foreach \dx/\dy in {-0.08/-1.1,0.08/-1.1,-0.16/-0.95,0/-0.95,0.16/-0.95}{\fill[teal!40!black] (\dx,\dy) circle (0.045);}
\draw[gray] (0.06,1.13) -- (1.0,1.25);
\node[right] at (1.0,1.25) {\small $\nu'$ KK6s};
\draw[gray] (0.2,-1.05) -- (1.0,-1.2);
\node[right] at (1.0,-1.2) {\small $G_0'N-\nu'$ KK6s};
\node at (0,-2.05) {\small (c) KK6 endpoints};
\end{scope}
\end{tikzpicture}
\caption{The hanging KK8. (a) The meridian disk $D_{e}=M^3/S^1_{e}$. Its points are $k$-orbits, which shrink on the fixed arcs $n=\pm e$ (thick). A probe at $p$ has a definite $\mathrm{U}(1)_{\xi'}$ charge only on the fixed arcs. (b) A D0 at $p$ crossing the KK8 creates a D2 (dark) winding the $k$-orbit through $p$ twice. (c) The $G_0'N$ Freed-Witten KK6s end on the KK8 at the poles.}
\label{fig:KK8}
\end{figure}

As for the D8, the worldvolume flux $\mathcal K_1=d\omega_0+\iota_kB_2$ of the KK8 is not closed. By \eqref{eq:KK8DBI},
\begin{equation}\label{eq:KK6condition}
    d\mathcal K_1=-\iota_kH_3-j_{\rm KK6}\,,\qquad j_{\rm KK6}=\sum_i\delta_2(p_i)\,,
\end{equation}
where $j_{\rm KK6}$ denotes the KK6 current restricted to the KK8 worldvolume. These KK6s are the analog of the Freed-Witten D6s in section~\ref{sec:D8}. Their endpoints $p_i\in D_{e}$ act as magnetic sources for $\omega_0$. Integrating over $D_{e}$, and using $\int_{D_{e}}\iota_kH_3=-N$, we find
\begin{equation}\label{eq:KK6count}
    \int_{D_{e}}j_{\rm KK6}+\oint_{\partial D_{e}}d\omega_0=N\,.
\end{equation}
We used the fact that $\iota_kB_2=0$ on the fixed arcs, $\partial D_{e}$, where the Killing vector $k$ vanishes (see figure~\ref{fig:KK8}(a)). Since $\omega_0\sim\omega_0+1$ is circle-valued, the second term gives the winding of $\omega_0$ along $\partial D_{e}$. A priori, it can either be spread along the fixed arcs, or localized at the poles as jumps of $\omega_0$. Together the bulk and boundary contributions give a total of $N$ KK6 charge.

Similarly to the Freed-Witten D6s, each of these KK6s fills $D^2\times M^5$ in $\mathrm{AdS}_7$, reaching the conformal boundary along $[-\epsilon,+\epsilon]\times M^5$. Moreover, they are also placed at the poles of $M^3$ by supersymmetry. To see this, note that the rotation $(y^4,y^5)\to(-y^4,-y^5)$ is an orientation-preserving isometry of $S^4$, which preserves the background flux, maps $\xi$ to $\xi'$, and exchanges the two poles. As a result, the interior enclosed by the hanging KK8, with Romans mass $G_0'=1$ in the $\xi'$-frame, hosts one of the two massive IIA vacua studied in section~\ref{sec:FWD6}, except that its R-symmetry is replaced with $\mathrm{SU}(2)_L$. To preserve supersymmetry, then, the KK6s have to sit at the $\mathrm{SU}(2)_L$ fixed points, i.e.~the poles.

Since the aforementioned rotation exchanges the poles, the background D6s at the poles have opposite charges in the two IIA frames. In the $\xi$-frame, the D6 and $\overline{\rm D6}$ respectively sit at the north and south poles, whereas their positions get swapped in the $\xi'$-frame. Given that the KK6s are Freed-Witten D6s in the $\xi'$-frame, we follow our previous convention to define $\nu'\in\{0,1\}$ as the number of KK6s ending at the north pole, where they would annihilate against the $\overline{\rm D6}$ in the $\xi'$-frame. There are then $G_0'N-\nu'$ KK6s at the south pole (see figure~\ref{fig:KK8}(c)).

\paragraph{Measuring the dissolved and induced shares.}

We extract the part of the Wess-Zumino action linear in $w_1$, up to linear order in the fluctuations about the background,\footnote{The dropped terms are at least quadratic in $C_3$ and $C_5$, which are pure gauge on the background, so they contribute only at quadratic order in the probe charges, signifying interaction or backreaction effects.}
\begin{equation}\label{eq:KK8coupling}
    \begin{aligned}
        S_{\rm WZ}&\supset4\pi\!\int w_1\wedge\Big[\mathcal N_7-\iota_k\big(H_7-C_1\wedge G_6\big)\wedge\mathcal K_1\Big]\\
        &=2\alpha'\int_{M^5\times D_{e}}\Big[\mathcal N_7-\iota_k\big(H_7-C_1\wedge G_6\big)\wedge\mathcal K_1\Big]\,,
    \end{aligned}
\end{equation}
where $\mathcal N_7=d(\iota_kN_7)+\iota_kB_6\wedge\iota_kH_3+\dots$ is the gauge-invariant field strength of $\iota_kN_7$, the potential dual to the Kaluza-Klein vector of $k$, and $H_7=dB_6+C_1\wedge G_6-\tfrac12C_3\wedge dC_3$ is that of $B_6$, dual to $H_3$. This is the analog of \eqref{eq:D8WZ}, with the KK8 worldvolume flux $\mathcal K_1$ playing the role of $\cF_{\rm D8}$.

Using $d\iota_k=-\iota_kd$ on $k$-invariant forms, we derive the Bianchi identities,
\begin{equation}\label{eq:KK8Bianchi}
    d\big[\iota_k\big(H_7-C_1\wedge G_6\big)\big]=-\iota_kj_{\rm F1}\,,\qquad d\mathcal N_7=-\iota_k\big(H_7-C_1\wedge G_6\big)\wedge\iota_kH_3+\iota_kj_{P_k}\,,
\end{equation}
at linear order in the fluctuations. The first follows from $H_7-C_1\wedge G_6=dB_6$ with vanishing background $C_3$, and from $B_6$ being magnetically sourced by F1s. Meanwhile, the second follows from the term $\iota_kB_6\wedge\iota_kH_3 \subset \mathcal N_7$, with $d\iota_kB_6=-\iota_k(H_7-C_1\wedge G_6)$, and from $\iota_kN_7$ being magnetically sourced by momenta $P_k$ along $k$.

The two terms of \eqref{eq:KK8coupling} are therefore not individually closed, but together they are closed away from charged insertions. To be explicit, using \eqref{eq:KK6condition} and \eqref{eq:KK8Bianchi}, we have
\begin{equation}\label{eq:KK8sources}
    d\Big[\mathcal N_7-\iota_k\big(H_7-C_1\wedge G_6\big)\wedge\mathcal K_1\Big]=\iota_kj_{P_k}+\iota_kj_{\rm F1}\wedge\mathcal K_1+\iota_k\big(H_7-C_1\wedge G_6\big)\wedge j_{\rm KK6}\,.
\end{equation}
The last term with $j_{\rm KK6}$ is localized at the poles of $M^3$, where $k$ vanishes, so it does not contribute as long as the charged insertions stay away from the poles.\footnote{Insertions that pass through the poles are most easily treated in the $\xi'$-frame, where the KK8 is a D8 and the KK6s are its Freed-Witten D6s, so that the argument for the meridian D2 in section~\ref{sec:D8} applies (see appendix~\ref{kk:xiframe} for the F1 Wilson line).}

Now we sweep the KK8 past charged insertions, moving from $M^5\times D_{e}$ to $(M')^5\times D_{e}$, then the symmetry operator picks up a phase,
\begin{equation}\label{eq:KK8phasejump}
    U_{\xi'}(\alpha';(M')^5)=U_{\xi'}(\alpha';M^5)\,\exp\Big(2i\alpha'\!\int_{\mathcal W^8}\big(\iota_kj_{P_k}+\iota_kj_{\rm F1}\wedge\mathcal K_1\big)\Big)\,,
\end{equation}
where $\partial\mathcal W^8=(M')^5\times D_{e}-M^5\times D_{e}$. The first term measures the canonical momentum of the charged insertion along $k$. For a general D0 in motion, $\iota_kj_{P_k}$ receives two contributions, namely, a Berry term $(\iota_kC_1)j_{\rm D0}=\tfrac{1}{2}(m\cdot e)j_{\rm D0}$, and a kinetic term $P_k^{\rm kin}$. Note that only when $m=\pm e$, does the former give a definite $\mathrm{U}(1)_{\xi'}$ charge, i.e.~an eigenvalue of $Q_{e}$. In other words, the Berry point $m$ of the D0 lies on the fixed arcs. We therefore focus below on the D2 bubbles of the complex-line family in section~\ref{sec:transmutation}, which have a definite $\mathrm{U}(1)_{\xi'}$ charge when centered at $m=\pm e$.

The surface $\Sigma^2$ of such a D2 bubble is invariant under $k$, i.e.~a union of $k$-orbits over a curve $\Sigma^2/S^1_e$ in $D_{e}$. Recall that the D0 charge is dissolved in the D2 bubble via $j_{\rm D0}=-\cF_{\rm D2} \wedge j_{\rm D2}$ with $j_{\rm D2}=-\delta_7(\Sigma^2)$. On the other hand, the ``motion'' of these D0s is captured by the worldvolume fields, and we denote such momentum collectively as $P_k^{\rm wv}$. Altogether, as we show in appendix~\ref{app:KK8}, the measured charge can be expressed as
\begin{equation}\label{eq:KK8probe}
    \begin{gathered}
        q_{e}=q_{e,\rm DBI}+q_{e,\rm WZ}\,,\\
        q_{e,\rm DBI}=\int_{\Sigma^2}(\iota_kC_1)\,\mathcal F_{\rm D2}+P^{\rm wv}_k\,,\qquad q_{e,\rm WZ}=-\frac12\int_{\Sigma^2/S^1_e}\mathcal K_1\,.
    \end{gathered}
\end{equation}
For the subset of D2 bubbles centered at $m=\pm e$, whose size $r=q/N$ runs along the family, we find
\begin{equation}\label{eq:KK8bubblemain}
    \begin{gathered}
        q_{e,\rm DBI}=\tfrac q2(1-r^2)\langle n\cdot e\rangle+\tfrac q2(1-r^2)\big(m\cdot e-\langle n\cdot e\rangle\big)=\pm\tfrac12q_{\rm DBI}\,,\\
        q_{e,\rm WZ}=\pm\tfrac q2\,r^2=\pm\tfrac12q_{\rm WZ}\,,\qquad
        q_{e}=\pm\tfrac12\big(q_{\rm DBI}+q_{\rm WZ}\big)=\pm\tfrac12 q\,,
    \end{gathered}
\end{equation}
where $\langle n\cdot e\rangle$ is the average of $n\cdot e$ over the bubble,
\begin{equation}\label{eq:KK8bubbleavg}
    \langle n\cdot e\rangle=\pm \bigg(\!-1+\frac{2(1-r^2)}{r}\,\mathrm{artanh}\,r\bigg)\in[-1,1]\,.
\end{equation}
This $\tfrac q2$ corresponds precisely to the $\mathrm{SU}(2)_R$ spin $j$ of the component $\big(\tfrac q2\big)_q$ in table~\ref{tab:WLcomponents}.

To summarize, the $\mathcal N_7$ term measures the dissolved share $q_{e,\rm DBI}=\pm\tfrac12 q_{\rm DBI}$, whereas the $\iota_k\big(H_7-C_1\wedge G_6\big)\wedge\mathcal K_1$ term measures the induced share $q_{e,\rm WZ}=\pm\tfrac12 q_{\rm WZ}$, with equal weights, so that the KK8 measures $q_{e}=\pm\tfrac q2$ democratically across the family.
\begin{itemize}
    \item \textbf{Brane-creation limit.} For $q\lesssim N^{2/3}$ the object is $q$ D0s at $p=(\mu,m)$, and the phase is $e^{i\alpha' q\,m\cdot e}$. The brane created in the Hanany-Witten transition depends on whether $p$ lies on a fixed arc.
    \begin{itemize}
        \item[--] For generic $m$, the D0s crossing the KK8 create $q\,m\cdot e$ D2s, each winding the $k$-orbit through $p$ twice (see table~\ref{tab:scanKK8} and figure~\ref{fig:KK8}(b)). Their number is generally not an integer, indicating a superposition of $\mathrm{U}(1)_{\xi'}$ charges.
        \item[--] For $m=\pm e$, the $k$-orbit shrinks on the fixed arcs, and so does the tension of the KK8, which is proportional to $|k|^3$ by \eqref{eq:KK8DBI}.\footnote{Likewise, the D8 degenerates where the M-theory circle $S^1_\xi$ shrinks, i.e.~at the poles of $M^3$, where the background D6 cores sit and the IIA description breaks down. The fixed arcs of $k$ are instead regular away from the poles, so the KK8 degenerates where the background is under control.} The created D2s then transmute into $\pm q$ F1s along $(z,x^6)$, as in section~\ref{sec:transmutation}. In the $\xi'$-frame, these are the Hanany-Witten F1s created from $\pm q$ D0s crossing the D8, producing a definite phase $e^{\pm iq\alpha'}$.
    \end{itemize}
    \item \textbf{Induced-charge limit.} At $q=N$ the object is the F1 Wilson line, and no brane is created. The measured charge is solely contributed by $q_{e,\rm WZ}$ in \eqref{eq:KK8probe}, through the flux $\mathcal K_1$ sourced by the KK6 endpoints, and for an F1 at $-m\in S^2$,
    \begin{equation}\label{eq:KK8F1}
        q_{e}=\tfrac{\nu'}2\,m\cdot e+\tfrac{N-\nu'}2\,m\cdot e=\tfrac N2\,m\cdot e\,,
    \end{equation}
    i.e.~the Berry charge in \eqref{eq:F1action}, with $\nu'$ and $N-\nu'$ the number of Freed-Witten KK6s ending at the two poles.
    \item \textbf{Intermediate D2 bubble.} For $N^{2/3}\ll q<N$, all three terms in \eqref{eq:KK8probe} contribute. The D0s dissolved in the D2 form a Hanany-Witten pair with the KK8, but their number, weighted by $n\cdot e$, is not quantized, and neither is the number of created D2s. It is compensated by $P^{\rm wv}_k$ and by the induced share to give $q_{e}=\tfrac q2$.
\end{itemize}

Furthermore, one can check that integrating \eqref{eq:KK8coupling} over $D_e$ yields
\begin{equation}\label{eq:matchKK8}
    \int_{D_e}\mathcal N_7=\tfrac{1}{2}\,\tau^{\xi'}_{\rm EH}\star_7F^{\xi'}\,,\qquad \int_{D_e}\!\big[\!-\iota_k\big(H_7-C_1\wedge G_6\big)\wedge\mathcal K_1\big]=\tfrac{1}{2}\,\tau^{\xi'}_{\rm flux}\star_7F^{\xi'}\,,
\end{equation}
where $\tau^{\xi'}_{\rm EH}=\tfrac25\tau^{\xi'}$ and $\tau^{\xi'}_{\rm flux}=\tfrac35\tau^{\xi'}$, just as $G_8$ and $\cF_{\rm D8}\wedge G_6$ do for the D8, so that the hanging KK8 reproduces the Gauss's law operator \eqref{eq:Uop} for $\zeta=\xi'$.

\paragraph{Other sectors.}

Unless the D0s sit on the fixed arcs, $m=\pm e$, they are not $\mathrm{U}(1)_{\xi'}$ eigenstates but superpositions of them. Summing over its $2j+1$ states, each component $(j)_c$ of the $\mathrm{SO}(5)$ Wilson line contributes the character $\chi_j(2\alpha')=\sum_{c'}e^{ic'\alpha'}$, with $c'=-2j,-2j+2,\dots,2j$ the $\mathrm{U}(1)_{\xi'}$ charges, to the measurement with the KK8. Together with the D8, which measures the $\mathrm{U}(1)_\xi$ charge $c$, this determines the components $(j)_c$, as summarized in table~\ref{tab:measure}.

\begin{table}[t!]
\centering\small
\begin{tabular}{@{}>{\raggedright\arraybackslash}p{2.6cm}>{\raggedright\arraybackslash}p{6.0cm}>{\raggedright\arraybackslash}p{5.4cm}@{}}
\toprule
Wilson line & D8 ($\mathrm{U}(1)_\xi$ phase $e^{i\alpha Q_\xi}$) & KK8 ($\mathrm{U}(1)_{\xi'}$ phase $e^{2i\alpha' Q_{e}}$)\\
\midrule
$q$ D0s at $m$ & $e^{iq\alpha}$ at every $m\in S^2$;\newline $q$ Hanany-Witten F1s created & $e^{\pm iq\alpha'}$ at $m=\pm e$;\newline $\pm q$ Hanany-Witten F1s created\\
\addlinespace
D2 bubble at $m$ & $e^{iq\alpha}$; combined charge\newline $q=q_{\rm DBI}+q_{\rm WZ}$ from \eqref{eq:measurefamily} & $e^{\pm iq\alpha'}$; combined charge\newline $q_{e}=q_{e,\rm DBI}+q_{e,\rm WZ}$ from \eqref{eq:KK8probe}\\
\addlinespace
F1 at $-m$ & $e^{iN\alpha}$; induced charge via\newline $\cF_{\rm D8}\wedge G_6$ & $e^{\pm iN\alpha'}$; induced charge via\newline $\iota_k(H_7-C_1\wedge G_6)\wedge\mathcal K_1$\\
\addlinespace
Full $(q,0)$ line & $\mathrm{U}(1)_\xi$ character\newline $\chi_\xi(\alpha)=\sum_{2j=0}^{q}(2j+1)\sum_{m=-j}^{j}e^{2im\alpha}$ & $\mathrm{U}(1)_{\xi'}$ character\newline $\chi_{e}(\alpha')=\sum_{2j=0}^{q}(2j+1)\,\chi_j(2\alpha')$\\
\bottomrule
\end{tabular}
\caption{Measurements by the hanging D8 and KK8. The first three rows are $\mathrm{U}(2)_\xi$ Wilson lines, with the KK8 entries for $m=\pm e$, while the last is an $\mathrm{SO}(5)$ Wilson line, a sum over its components $(j)_c$ (see table~\ref{tab:WLcomponents}).}
\label{tab:measure}
\end{table}

\subsection{One object in two frames: the M9}\label{sec:M9}

We argued previously that the D8 and the KK8 are the same object in two different IIA frames. This suggests a common 11d parent object, the M9,\footnote{It is not the end-of-the-world M9 in Ho\v{r}ava-Witten theory \cite{Horava:1995qa}.} which reduces to the D8 or the KK8 depending on its Killing direction (see table~\ref{tab:dict}). Recall that massive IIA supergravity \cite{Romans:1985tz} does not have a covariant 11d uplift \cite{Bautier:1997yp}. The M9 that we work with should therefore be understood in the context of the non-covariant massive 11d supergravity by Bergshoeff, Lozano, and Ort\'in \cite{Bergshoeff:1997ak}, whose mass parameter $\hat{G}_0$ is associated with a Killing vector $\zeta$ that appears explicitly in the action. Consistency of the theory demands all fields to be independent of $\zeta$.

Reducing along $\xi$, we recover massive IIA supergravity with Romans mass $G_0$ when $\xi=\zeta$, otherwise we get a non-covariant massive IIA supergravity with some other mass parameter when $\xi\neq\zeta$ commutes with $\zeta$ \cite{Eyras:1999at}. For $\zeta=\xi'$, the latter gives rise to the massive interior enclosed by the hanging KK8 in section~\ref{sec:KK8}, with mass parameter $G_0'$. Only in this non-covariant 11d theory is the M9 defined, and it is the domain wall across which the 11d mass parameter $\hat{G}_0$ jumps \cite{Bergshoeff:1998bs,Hull:1997kt}.

The M9 has $\zeta$ as a gauged worldvolume direction, so its effective worldvolume is nine-dimensional, carrying a worldvolume 1-form $\hat b$. An M2, whose boundary couples electrically to $\hat{b}$, can end on the M9 only by wrapping a $\zeta$-orbit. Similarly, a KK monopole with Taub-NUT direction $\zeta$ can also end on it. The action of the M9 is given by \cite{Bergshoeff:1998bs,Eyras:1998rf,Sato:1999bu}
\begin{equation}\label{eq:M9kin}
    \begin{gathered}
        S_{\rm M9}=(2\pi)^{-8}\!\int d^9\sigma\,|\zeta|^3\sqrt{\det\Big(D_iX^\mu D_jX^\nu g_{\mu\nu}+\frac{(2\pi)^2}{|\zeta|}\,\hat{\mathcal K}_{ij}\Big)}\;-\;2\pi i\int C^\zeta\wedge e^{\hat{\mathcal K}}\,,\\[4pt]
        \hat{\mathcal K}=d\hat b-\iota_\zeta C_3\,,
    \end{gathered}
\end{equation}
where $D_iX^\mu=\partial_iX^\mu-\hat A_i\zeta^\mu$, with $\hat A_i=|\zeta|^{-2}\partial_iX^\nu\zeta_\nu$ the worldvolume gauge field of the gauged isometry $\zeta$, and $C^\zeta=C^\zeta_1+C^\zeta_3+\dots+C^\zeta_9$ is the formal sum of the Ramond-Ramond potentials in the IIA $\zeta$-frame, written in terms of 11d fields. The factor $|\zeta|^3$ makes the M9 tensionless where $\zeta$ vanishes. Two of its reductions to the IIA $\xi$-frame are of interest.
\begin{itemize}
    \item \textbf{D8 for $\boldsymbol{\zeta=\xi}$.} Here we are reducing along its own Killing direction $\zeta$. Upon the identifications $|\xi|=e^{2\Phi/3}$ and $\iota_\xi C_3=-B_2$, the worldvolume fields, $\hat b\to a$ and $\hat{\mathcal K}\to f+B_2=\cF_{\rm D8}$, become those of the D8. The DBI term reduces to $(2\pi)^{-8}\!\int e^{-\Phi}\sqrt{\det(g+4\pi^2\cF_{\rm D8})}$, while the Wess-Zumino term turns into \eqref{eq:D8action}. An M2 wrapping a $\xi$-orbit becomes an F1 ending on the D8, and a KK monopole with Taub-NUT direction $\xi$ becomes a Freed-Witten D6.
    \item \textbf{KK8 for $\boldsymbol{\zeta=\xi'}$.} Reducing along $\xi$, which is a worldvolume direction commuting with $\xi'$, the Killing vector $\zeta$ projects to $2k$. The components of $\hat b$ along and transverse to $d\phi$ become the two worldvolume fields of the KK8, i.e.
    \begin{equation}\label{eq:M9toKK8}
        \hat b=w_1+\omega_0\,\frac{d\phi}{\pi}\,,\qquad \hat{\mathcal K}=2\Big(\mathcal K_2+\mathcal K_1\wedge\frac{\theta}{2\pi}\Big)\,,
    \end{equation}
    where $\theta=d\phi+2\pi C^h_1$, and $\mathcal K_1$, $\mathcal K_2$ are defined as in \eqref{eq:KK8DBI}. The DBI term reduces to \eqref{eq:KK8DBI}, while the components of $C^{\xi'}_7$ and $C^{\xi'}_9$ give the potentials $\iota_kN_7$, $\iota_kN_8$ and $\iota_kN_9$ in \eqref{eq:KK8WZ}. An M2 wrapping a $\xi'$-orbit becomes a D2 winding the $k$-orbit twice, and a KK monopole with Taub-NUT direction $\xi'$ becomes a Freed-Witten KK6.
\end{itemize}

\paragraph{The 11d Page charge.}

We would like to show that, without resorting to the D8 or the KK8, the worldvolume couplings \eqref{eq:M9kin} of a hanging M9 directly reproduce that for an $\mathrm{SO}(5)$ symmetry operator. Said differently, the D8 couplings \eqref{eq:match} and the KK8 couplings \eqref{eq:matchKK8} admit a common M-theory origin in terms of a single 11d Page charge, which the M9 couples to.

To do so, consider (massless) 11d supergravity on $\mathrm{AdS}_7\times S^4$, whose reduction on $S^4$ gives \eqref{eq:S7}. For an isometry $\zeta$ of $S^4$, the gauge transformation $\delta A^\zeta=d\lambda$ acts in 11d as the diffeomorphism generated by $\lambda\zeta$. Using Cartan's formula, we get
\begin{equation}\label{eq:Liesplit}
    \mathcal L_{\lambda\zeta}g=\lambda\,\mathcal L_\zeta g+d\lambda\otimes\zeta^\flat+\zeta^\flat\otimes d\lambda\,,\qquad \mathcal L_{\lambda\zeta}C_3=\lambda\,\mathcal L_\zeta C_3+\frac1{2\pi}\,d\lambda\wedge\iota_\zeta C_3\,.
\end{equation}
With only $A^\zeta$ turned on, $g$ and $C_3$ are $\zeta$-invariant, so only the terms in $d\lambda$ survive, i.e.
\begin{equation}\label{eq:zetagauge}
    \delta g=d\lambda\otimes\zeta^\flat+\zeta^\flat\otimes d\lambda\,,\qquad \delta C_3=\frac1{2\pi}\,d\lambda\wedge\iota_\zeta C_3\,.
\end{equation}
The former reflects the shift $\delta A^\zeta=d\lambda$ in the metric, while the latter is not covariant, since it involves the bare potential $\iota_\zeta C_3$.

It follows that the Noether charge density associated with the transformation \eqref{eq:zetagauge} is given by \cite{Wald:1993nt,Iyer:1994ys}
\begin{equation}\label{eq:P11}
    \mathcal Q_\zeta=\mathcal K_\zeta+\iota_\zeta C_3\wedge G_7\,,
\end{equation}
where the purely geometric part $\mathcal K_\zeta=\star_{11}d\zeta^\flat/16\pi G^{(11)}_{\rm N}$ is the Komar density of $\zeta$ \cite{Komar:1958wp}, and the flux part originates from the non-covariant shift of $C_3$ in \eqref{eq:zetagauge}. Note that the Komar density $\mathcal{K}_\zeta$ is the gauge-invariant but not quantized Maxwell charge. Combining with the flux term $\iota_\zeta C_3 \wedge G_7$ leads to the Page charge $\mathcal{Q}_\zeta$, which is both conserved and quantized.

As verified in appendix~\ref{app:KK8}, integrating \eqref{eq:P11} over $S^4$ gives
\begin{equation}\label{eq:match11}
    \int_{S^4}\mathcal K_\zeta=\tau^\zeta_{\rm EH}\star_7F^\zeta\,,\qquad \int_{S^4}\iota_\zeta C_3\wedge G_7=\tau^\zeta_{\rm flux}\star_7F^\zeta\,,
\end{equation}
where $\tau^\zeta_{\rm EH}=\tfrac25\tau^\zeta$ and $\tau^\zeta_{\rm flux}=\tfrac35\tau^\zeta$. They give rise to the shares of the metric and of $G_4$ in the 7d kinetic term \eqref{eq:S7}, with $\int_{S^4}\mathcal Q_\zeta=\tau^\zeta\star_7F^\zeta$.

\paragraph{Charge measurement in M-theory.}

Let us wrap a hanging M9 on $\gamma^1\times M^5\times S^4$, with holonomy $\alpha=2\pi\int_{\gamma^1}\hat b$. The part of the Wess-Zumino term  linear in $\hat b$ is, up to linear order in the fluctuations,
\begin{equation}\label{eq:M9WZlin}
    S_{\rm M9}\supset-2\pi\!\int\hat b\wedge\Big[\hat{\mathcal N}_8+\iota_\zeta C_3\wedge\iota_\zeta G_7\Big]=-\alpha\int_{M^5\times S^4/S^1_\zeta}\Big[\hat{\mathcal N}_8+\iota_\zeta C_3\wedge\iota_\zeta G_7\Big]\,,
\end{equation}
where $\hat{\mathcal N}_8=d(\iota_\zeta N_8)+\iota_\zeta C_6\wedge\iota_\zeta G_4+\dots$ is the field strength of $\iota_\zeta N_8$. In fact, it is the contraction of the Komar density with respect to $\zeta$, i.e.~$\hat{\mathcal N}_8=\iota_\zeta\mathcal K_\zeta$, by the duality between $C_1^\zeta$ and $\iota_\zeta N_8$ (see appendix~\ref{app:KK8}). The bracket in \eqref{eq:M9WZlin} then corresponds to $\iota_\zeta\mathcal Q_\zeta$. With $\int_{S^4} \mathcal{Q}_\zeta=-\int_{S^4/S^1_\zeta} \iota_\zeta\mathcal{Q}_\zeta$, we can rewrite
\begin{equation}\label{eq:M9coupling}
    S_{\rm M9}\supset\alpha\int_{M^5\times S^4}\mathcal Q_\zeta=\alpha\,\tau^\zeta\!\int_{M^5}\star_7F^\zeta\,,
\end{equation}
giving the symmetry operator \eqref{eq:Uop} for any $\zeta\in\mathfrak{so}(5)$ with closed orbits. We therefore see that the hanging M9 is precisely the M-theory object that couples to the full 11d Page charge $\mathcal{Q}_\zeta$.

As a consistency check, for $\zeta=\xi$ and $\zeta=\xi'$, the reduction of \eqref{eq:M9WZlin} along $\xi$ reproduces the couplings of the D8 and the KK8.
\begin{itemize}
    \item \textbf{$\boldsymbol{\zeta=\xi}$.} Here $\mathcal K_\xi\to G_8$, and with $\iota_\xi C_3=-B_2$ the flux term becomes $B_2\wedge G_6$. Since $\int_{M^3}B_2\wedge G_6=\int_{M^3}\cF_{\rm D8}\wedge G_6$, we recover the D8 couplings \eqref{eq:D8WZ}.
    \item \textbf{$\boldsymbol{\zeta=\xi'}$.} Reducing along $\xi$ gives $\int_{S^4}\mathcal Q_{\xi'}=2\int_{M^3}\big(Y^{\rm EH}_8+Y^{\rm flux}_8\big)$ at linear order, where contractions of $Y^{\rm EH}_8$ and $Y^{\rm flux}_8$ with $k$ result in the KK8 couplings \eqref{eq:KK8coupling}, i.e.
    \begin{equation}\label{eq:KK8Y}
    \begin{gathered}
        \mathcal N_7=\iota_kY^{\rm EH}_8\,,\qquad -\iota_k\big(H_7-C_1\wedge G_6\big)\wedge\mathcal K_1=\iota_kY^{\rm flux}_8\,,\\
        Y^{\rm EH}_8=\mathcal K_8+(\iota_kC_1)\,G_8\,,\qquad Y^{\rm flux}_8=\iota_kB_2\wedge H_7+(\iota_kC_1)\,B_2\wedge G_6\,,
    \end{gathered}
    \end{equation}
    with $\mathcal K_8$ the Komar density of $k$ in IIA. The terms proportional to $\iota_kC_1$ are fixed by the reduction from 11d (see appendix~\ref{kk:xiframe}).
\end{itemize}
In both cases, we observe that \eqref{eq:match11} naturally descends to IIA, offering a common explanation for the split of $\tau^\xi$ into $\tau^\xi_{\rm EH}=\tfrac25\tau^\xi$ and $\tau^\xi_{\rm flux}=\tfrac35\tau^\xi$ in \eqref{eq:match}, and likewise that of $\tau^{\xi'}$ in \eqref{eq:matchKK8}, as expected from $\mathrm{SO}(5)$ covariance.

Following the analyses we did for the D8 and the KK8, the two components of $\mathcal Q_\zeta$ obey the Bianchi identities,
\begin{equation}\label{eq:M9Bianchi}
    d\big(\iota_\zeta C_3\wedge G_7\big)=-\iota_\zeta G_4\wedge G_7+\iota_\zeta C_3\wedge j_{\rm M2}\,,\qquad d\mathcal K_\zeta=\iota_\zeta G_4\wedge G_7+j^{\rm kin}_{P_\zeta}\,,
\end{equation}
at linear order in the fluctuations. The first follows from $d\iota_\zeta=-\iota_\zeta d$ on $\zeta$-invariant forms, and from $G_7$ being magnetically sourced by M2s, with $\iota_\zeta C_3\wedge G_4\wedge G_4$ vanishing at this order. Meanwhile, the second is inferred from
\begin{equation}
    d\mathcal Q_\zeta=j_{P_\zeta}=j^{\rm kin}_{P_\zeta}+\iota_\zeta C_3\wedge j_{\rm M2}\,,
\end{equation}
where the momentum current $j_{P_\zeta}$ receives a contribution from the kinetic momentum, $j^{\rm kin}_{P_\zeta}$, and one from the coupling of the M2 to $C_3$, i.e.~$\iota_\zeta C_3\wedge j_{\rm M2}$. The latter term arises from the non-covariant shift of $C_3$ in \eqref{eq:zetagauge}.

\begin{table}[t!]
\centering\small
\begin{tabular}{@{}llccccccc@{}}
\toprule
 & & \multicolumn{3}{c}{$\mathrm{AdS}_7$} & & \multicolumn{3}{c}{$S^4$}\\
\cmidrule(lr){3-5}\cmidrule(lr){7-9}
 & & $z$ & $x^{1,\dots,5}$ & $x^6$ & & $\mu$ & $S^2$ & $S^1_\zeta$\\
\midrule
Wilson line & Graviton & $\times$ & & & & & & p\\
Symm.\ op. & M9 & $\times$ & $\times$ & & & $\times$ & $\times$ & iso\\
 & M2 & $\times$ & & $\times$ & & & & $\times$\\
\bottomrule
\end{tabular}
\caption{The graviton-M9 Hanany-Witten transition, with the M9 straightened. Here p marks the momentum of the graviton, and iso marks the gauged direction $\zeta$.}
\label{tab:scanM9}
\end{table}

\begin{figure}[t!]
\centering
\begin{tikzpicture}[scale=0.92]
\def\lensM{(0,1.3) .. controls (0.93,0.8) and (0.93,-0.8) .. (0,-1.3) .. controls (-0.93,-0.8) and (-0.93,0.8) .. (0,1.3)}
% (a) S^4 with zeta-orbits
\begin{scope}
\fill[blue!10] (0,0) circle (1.3);
\draw[thick] (0,0) circle (1.3);
\draw[dashed,gray] (0,0.77) ellipse (1.05 and 0.14);
\draw[dashed,gray] (0,0) ellipse (1.3 and 0.2);
\draw[dashed,gray] (0,-0.77) ellipse (1.05 and 0.14);
\fill[orange!80!red] (0,1.3) circle (0.07);
\draw[orange!80!red,thick,fill=white] (0,-1.3) circle (0.07);
\draw[gray!70!black,very thick,-{Stealth}] (-0.49,-0.185) arc (247:292:1.3 and 0.2);
\node[below] at (0,-0.24) {\scriptsize graviton};
\draw[gray] (0.95,0.83) -- (1.25,1.25);
\node[right] at (1.2,1.3) {\small $\zeta$-orbits};
\node at (0,-2.05) {\small (a) $S^4$};
\end{scope}
% (b) AdS slice with M9 and created M2
\begin{scope}[xshift=5.0cm,yshift=1.2cm,scale=0.82]
\fill[blue!10] (-1.4,0) .. controls (-1.4,-2.8) and (1.4,-2.8) .. (1.4,0) -- cycle;
\fill[blue!45!black,opacity=0.55] (-1.4,0) -- (-0.85,0) -- (-0.85,-1.7085) .. controls (-1.174,-1.365) and (-1.4,-0.7955) .. (-1.4,0) -- cycle;
\draw[thick] (-2.0,0) -- (2.0,0);
\draw[very thick,blue!70!black] (-1.4,0) .. controls (-1.4,-2.8) and (1.4,-2.8) .. (1.4,0);
\draw[very thick,gray!70!black,decorate,decoration={snake,amplitude=0.6pt,segment length=5pt}] (-0.85,0) -- (-0.85,-3.0);
\fill[gray!70!black] (-0.85,0) circle (0.05);
\node[right,blue!70!black] at (0.75,-2.1) {\small M9};
\node at (0.2,-0.9) {\scriptsize $\hat G_0=+1$};
\draw[gray] (-2.05,-1.15) -- (-1.25,-0.75);
\node[left] at (-2.0,-1.15) {\small M2};
\node[below] at (-0.85,-3.0) {\small graviton};
\node at (0,-4.0) {\small (b) $(x^6,z)$ slice};
\end{scope}
% (c) KK monopoles ending at the fixed points
\begin{scope}[xshift=9.9cm]
\fill[blue!10] \lensM;
\draw[blue!70!black,thick] \lensM;
\draw[dashed,gray] (0,0.7) ellipse (0.53 and 0.07);
\draw[dashed,gray] (0,0) ellipse (0.7 and 0.1);
\draw[dashed,gray] (0,-0.7) ellipse (0.53 and 0.07);
\fill[orange!80!red] (0,1.3) circle (0.07);
\draw[orange!80!red,thick,fill=white] (0,-1.3) circle (0.07);
\fill[blue!40!black] (0,1.12) circle (0.045);
\draw[dashed,gray] (0,-0.98) ellipse (0.27 and 0.037);
\foreach \t in {30,90,150,240,300}{\fill[blue!40!black] ({0.27*cos(\t)},{-0.98+0.037*sin(\t)}) circle (0.045);}
\draw[gray] (0.06,1.13) -- (1.0,1.25);
\node[right] at (1.0,1.25) {\small $\hat\nu$};
\draw[gray] (0.2,-1.05) -- (1.0,-1.2);
\node[right] at (1.0,-1.2) {\small $\hat G_0N-\hat\nu$};
\node at (0,-2.05) {\small (c) $S^4/S^1_\zeta$};
\end{scope}
\end{tikzpicture}
\caption{Charge measurement in M-theory. (a) The orbits of $\zeta$ on $S^4$ shrink at its fixed points. (b) A graviton with momentum along $\zeta$ crossing the hanging M9 creates an M2 (dark) wrapping the $\zeta$-orbit. (c) The $\hat G_0N$ Freed-Witten KK monopoles end on the M9 at the fixed points.}
\label{fig:M9}
\end{figure}
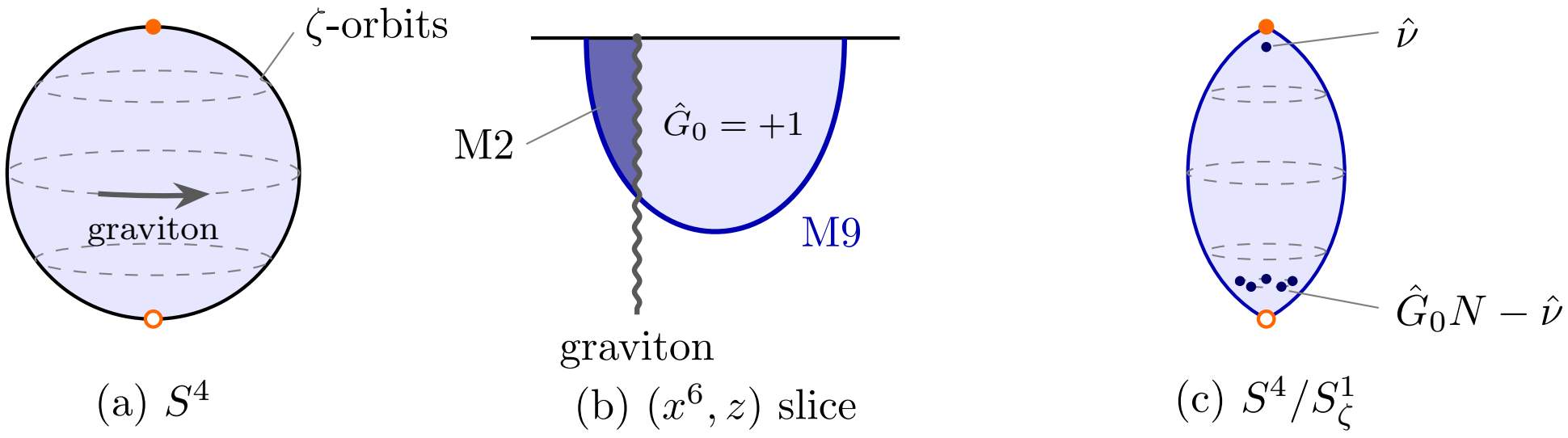

Sweeping the M9 past a charged insertion therefore multiplies it by $e^{i\alpha q}$, with $q$ its canonical momentum along $\zeta$. The Komar term measures the kinetic momentum $q_{\rm DBI}$ carried by the motion of an M2 giant, while the flux term measures the momentum $q_{\rm WZ}$ carried by its Wess-Zumino coupling.
\begin{itemize}
    \item \textbf{Brane-creation limit.} For $q \lesssim N^{2/3}$ the object is a graviton with $q$ units of momentum along $\zeta$, which creates $q$ M2s wrapping the $\zeta$-orbit when crossing the M9 (see table~\ref{tab:scanM9} and figure~\ref{fig:M9}(b)). This is the common 11d uplift of the D0-D8 Hanany-Witten transition which creates F1s when $\zeta=\xi$, and the D0-KK8 Hanany-Witten transition which creates D2s, or F1s on the fixed arcs, when $\zeta=\xi'$.
    \item \textbf{Induced-charge limit.} At $q=N$ the object is a maximal M2 giant. No brane is created upon crossing. All the measured charge comes from the induced share $q_{\rm WZ}$.
\end{itemize}
On an $\mathrm{SO}(5)$ Wilson line of weight $(q,0)$, the measurement with the hanging M9 produces the character of $\mathrm{U}(1)_\zeta$. Explicitly, let $\zeta$ be conjugate to $c_1J_{12}+c_2J_{34}$ for some $c_i\in\mathbb Z$, branching $(q,0)\to\bigoplus_{p=0}^q(\tfrac p2,\tfrac p2)$ under $\mathrm{SO}(4)\cong(\mathrm{SU}(2)_L\times\mathrm{SU}(2)_R)/\mathbb{Z}_2$ yields
\begin{equation}\label{eq:chizeta}
\chi_\zeta(\alpha)=\sum_{p=0}^{q}\chi_{p/2}\big((c_1+c_2)\alpha\big)\,\chi_{p/2}\big((c_1-c_2)\alpha\big)\,,
\end{equation}
where those on the right are spin-$j$ $\mathrm{SU}(2)$ characters $\chi_j(\theta)=\sum_{m=-j}^j e^{im\theta}$, as we saw in table~\ref{tab:measure}.

\paragraph{Freed-Witten KK monopoles.}

Since $\int_{S^4}G_4=N$, the worldvolume flux of the M9 satisfies
\begin{equation}\label{eq:M9tadpole}
    d\hat{\mathcal K}=\iota_\zeta G_4-j_{\rm KK6}\,,\qquad j_{\rm KK6}=\sum_i\delta_3(p_i)\,,
\end{equation}
so $\hat{G}_0N$ KK monopoles with Taub-NUT direction $\zeta$ end on the M9, within which $\hat{G}_0=1$. They sit at points $p_i \in S^4/S^1_\zeta$ while filling $D^2\times M^5$, and are the common 11d lift of the Freed-Witten D6s when $\zeta=\xi$, and the Freed-Witten KK6s when $\zeta=\xi'$.

For a supersymmetric interior, its $(1,0)$ R-symmetry, i.e.~the $\mathrm{SU}(2)$ commuting with $\mathrm{U}(1)_\zeta$, is preserved, so the KK monopoles end at the $\mathrm{SU}(2)$ fixed points. When $\zeta$ is conjugate to $\xi$, these correspond to the poles, which are also the two isolated nuts of $\zeta$, and $S^4/S^1_\zeta\cong M^3$. In this case, we denote by $\hat\nu\in\{0,1\}$ the number of KK monopoles ending at the pole where they cancel against the background nut of the $\zeta$-circle (see figure~\ref{fig:M9}(c)), so that $\hat\nu=\nu$ for $\zeta=\xi$ and $\hat\nu=\nu'$ for $\zeta=\xi'$. The interior enclosed by the hanging M9, labeled by $\hat\nu$, is then a vacuum of the non-covariant massive 11d supergravity with Killing vector $\zeta$, and, in the sense of \cite{Bergshoeff:1997ak}, is the 11d uplift of the massive IIA vacua studied in section~\ref{sec:FWD6}.

The couplings of the D8 and the KK8 are thus reductions of the single M9 coupling \eqref{eq:M9coupling}, for the Killing vectors $\xi$ and $\xi'$. This confirms our earlier claim that the D8 and the KK8 are the same object, the M9, manifesting in two IIA frames. In M-theory there is no preferred circle, so the M9 realizes the symmetry operator $U_\zeta(\alpha)$ for any Killing vector $\zeta$ with closed orbits, whereas a IIA frame only sees those commuting with its own M-theory circle.

\subsection{Fusing the D8 and the KK8}\label{sec:fusion}

By \eqref{eq:Cartanfactor}, every element of $\mathrm{SO}(5)$ can be expressed as $e^{\alpha\,g\xi g^{-1}}e^{\alpha'\,g\xi'g^{-1}}$ for some $g\in\mathrm{SO}(5)$. As anticipated in section~\ref{sec:frames}, it can be realized by two hanging M9s with commuting Killing vectors, which correspond to the D8 and the KK8 in the $\xi$-frame for $g=1$.

In contrast, two KK8s sharing a common axis $e$ are two D8s in the $\xi'$-frame, so they fuse as in \eqref{eq:D8fusion}, whereas for different axes the generators do not commute. At the level of topological operators, composing them together should result in a single KK8 with another axis. However, nesting the two would require overlapping massive regions with non-commuting isometries, for which no massive supergravity is known, and hence no interior vacuum.

On the other hand, the composition of a D8 and a KK8, with holonomies $\alpha$ and $\alpha'$ respectively, gives us the topological operator
\begin{equation}\label{eq:D8KK8fusion}
    U_\xi(\alpha)\,U_{\xi'}(\alpha')=\exp\Big(i\tau^\xi\int_{M^5}\star_7\big(\alpha F^\xi+\alpha' F^{\xi'}\big)\Big)\,,
\end{equation}
using $\tau^\xi=\tau^{\xi'}$, which is the Gauss's law operator for $\alpha\xi+\alpha'\xi'=\theta_1J_{12}+\theta_2J_{34}\in\mathfrak{so}(5)$ as in \eqref{eq:Cartanfactor}. A treatment of the overlapping massive regions requires a massive theory with two commuting Killing vectors, carrying both mass parameters $G_0$ and $G_0'$. Such a theory is the $\mathrm{SL}(2,\mathbb R)$-covariant massive 11d supergravity by Meessen and Ort\'in \cite{Meessen:1998qm}. As shown in appendix~\ref{app:fusion}, on the background its Bianchi identities do not add any new Freed-Witten-type objects beyond those of the D8 and the KK8 separately, so it is natural to expect that the overlapping massive interior should still be labeled by the pair $(\nu,\nu')$. The hanging brane bounding the region, though, is not known. It is likely a bound state of the two M9s, and while the action \eqref{eq:M9kin} of a single M9 is known, that of the bound state is not.

Let us comment more on the overlapping massive interior, where both $G_0,G_0'\neq0$. A continuous symmetry of the overlap must preserve both Killing vectors $\xi,\xi'$, so it lies in the centralizer of the torus $T=(\mathrm{U}(1)_\xi\times\mathrm{U}(1)_{\xi'})/\mathbb Z_2$ that they generate, which is $T$ itself. The mass $G_0$ breaks $\mathrm{U}(1)_\xi$, as in the $\mathrm{SU}(2)_R$-preserving interior of the D8, and likewise $G_0'$ breaks $\mathrm{U}(1)_{\xi'}$, as in the $\mathrm{SU}(2)_L$-preserving interior of the KK8. Consequently, no continuous symmetry remains, and the remnant can at most lie in $\mathrm{SU}(2)_R\cap\mathrm{SU}(2)_L\subset T$, i.e.~the $\mathbb Z_2$ generated by $e^{\pi\xi}=e^{\pi\xi'}$. The overlap, then, cannot be dual to a $(1,0)$ SCFT, whose R-symmetry $\mathrm{SU}(2)_R$ is continuous.

This leaves two possibilities. Away from the hanging arc, the massive interior may be a non-supersymmetric $\mathrm{AdS}_7$ vacuum, which, by analogy with massive IIA \cite{Apruzzi:2019ecr}, is likely unstable. It may also be that the interior is not asymptotically $\mathrm{AdS}_7$, then the slab $[-\epsilon,\epsilon] \times M^5$ on the boundary will not be described by a CFT. In any case, provided that the hanging brane configuration exists, the exterior is still asymptotically $\mathrm{AdS}_7$, and the low-energy effective symmetry operator is topological in the zero-width limit $\epsilon\to0$ \cite{Bah:2024ucp}. Only at finite width will we encounter a potentially non-supersymmetric and/or non-conformal slab theory.

%=====================================================================

\section{Orbifold generalization}\label{sec:orbifold}

Most of our results so far can be generalized mildly to when $N$ M5-branes probe a $\mathbb{C}^2/\mathbb{Z}_k$ singularity, i.e.~M-theory on $\mathrm{AdS}_7 \times S^4/\mathbb{Z}_k$. Several aspects of this general setup were already covered previously. For example, the background geometry and flux data were described in section~\ref{sec:IIA}, and we discussed its regime of control in section~\ref{sec:control}. We further explored the properties of the massive interior enclosed by the hanging D8 in sections~\ref{sec:FWD6} to \ref{sec:existence}. Here we will collect some qualitatively different features compared with the $k=1$ case.

For $k\ge2$, the orbifold preserves half of the supersymmetry, and the dual theory is a 6d $(1,0)$ SCFT. Among the generators \eqref{eq:branching} of $\mathrm{SO}(5)$, only those commuting with $\mathbb Z_k=\langle e^{2\pi\xi/k}\rangle$ survive, i.e.~those with $\mathrm{U}(1)_\xi$ charge $c \in k\mathbb Z$. Together with the background D6s at the poles, the global symmetries in the theory are
\begin{itemize}
    \item the R-symmetry $\mathrm{SU}(2)_R$ arising from the isometry of the $S^2$ fiber in $M^3$;
    \item a flavor $\mathrm{U}(1)_{\tilde\xi}$, generated by $\tilde\xi=\xi/k$, which couples to $A^{\tilde\xi}=kA^\xi$ with charge the D0 charge. It is the $\mathrm{U}(1)$ flavor symmetry of the dual quiver \cite{Lee:2018ihr,Apruzzi:2020eqi}. For $k=2$ the $\mathbf1_{\pm2}$ survive as well and enhance it to $\mathrm{SU}(2)_L$ \cite{Bah:2019vmq,Bah:2021brs}. In the IIA $\tilde{\xi}$-frame, though, they are D0-charged Kaluza-Klein modes, so only $\mathrm{U}(1)_{\tilde\xi}$ is manifest (see section~\ref{sec:frames});
    \item a flavor $\mathrm{SU}(k)_N\times\mathrm{SU}(k)_S$, the gauge symmetry of the 7d super Yang-Mills theory on the $k$ D6s and $k$ $\Dbar6$s at the orbifold singularities, which fill $\mathrm{AdS}_7$ and are physical branes, weakly coupled for $k\gg\sqrt N$ since $e^\Phi\sim\sqrt N/k$.
\end{itemize}
Similarly to before, we denote $\mathrm{U}(1)_{\tilde\xi}\times\mathrm{SU}(2)_R$ irreps as $(j)_{\tilde c}$, with $\tilde c=c/k$ the $\mathrm{U}(1)_{\tilde{\xi}}$ charge. As we will see, the global form of these symmetries is determined by how the hanging branes act on the Wilson lines in this theory, and specifically, what combinations of these symmetry operators act trivially.

\subsection{Wilson lines}\label{sec:orbcharged}

Previously, the Wilson lines were constructed from the charged operator families in section~\ref{sec:transmutation}. For $k\geq2$, only some of them survive the $\mathbb{Z}_k$ quotient. Moreover, when $k=1$, we were interested in Wilson lines labeled by $\mathrm{SO}(5)$ irreps rather than $\mathrm{U}(2)_\xi$ irreps, in which case we considered superpositions of multiple $(j)_c$ components of $(q,0)$ according to the branching rule as in, e.g.~section~\ref{sec:noncircle}. The surviving Wilson lines here, on the contrary, are genuinely labeled by a $\mathrm{U}(1)_{\tilde\xi}\times\mathrm{SU}(2)_R$ irrep $(j)_{\tilde c}$ (or an $\mathrm{SU}(2)_L\times\mathrm{SU}(2)_R$ irrep when $k=2$), since $\mathrm{SO}(5)$ is explicitly broken. Additionally, a new family of Wilson lines charged under the $\mathrm{SU}(k)_N\times\mathrm{SU}(k)_S$ flavor symmetry emerges.

\paragraph{Complex-line family.}

The complex-line family in section~\ref{sec:transmutation} survives the quotient, since $\mathbb Z_k\subset\mathrm{U}(1)_\xi$ rotates a complex line within itself. A D0 corresponds to one unit of momentum along $\phi'=k\phi$, i.e.~a $\mathrm{U}(1)_\xi$ charge $c=k$ in the $S^4$ cover. As seen in \eqref{eq:IIAk}, the string-frame metric is unchanged while $e^{-\Phi}\to k\,e^{-\Phi}$, so its DBI action is $k$ times \eqref{eq:D0}. Moreover, $\int_{S^2_\mu} G_2=k$, so $\tilde{q}$ D0s carry the irrep $\big(\tfrac{q}{2}\big)_{\tilde{q}}$ with $q=k\tilde{q}$ and $\Delta=2q$. In terms of the covering $\mathrm{SO}(5)$ irrep, this would be the top component of $(q,0)$ with $\mathrm{U}(1)_\xi$ charge $c=q$, whose spin and charge are related by $2j=c$.

Similarly, the rest of the family have covering momentum $q$ and flux $kN$, so the giant graviton radius $r=q/kN=\tilde{q}/N$ is unchanged, with $\tilde{q} \leq N$. For the D2 bubble with $N^{2/3}\ll\tilde{q}<N$, the dissolved and induced shares of its $\mathrm{U}(1)_{\tilde{\xi}}$ charge $\tilde{c}=\tilde{q}$ obey \eqref{eq:Pagesplit} with $q$ replaced by $\tilde{q}$, given that $B_2$ and $H_3$ do not depend on $k$. It is important to note that at $\tilde{q}=N$, the maximal M2 on $S^2_P$ covers the quotient $S^2_P/\mathbb Z_k$ $k$ times, so the D2 bubble transmutes into $k$ coincident F1s on a polar arc, rather than one, corresponding to the irrep $\big(\tfrac{kN}2\big)_N$.

\paragraph{F1s.}

One may nevertheless consider configurations of $m$ coincident F1s along the polar arc. A single F1 is an M2 wrapping $S^2_P/\mathbb Z_k$ once, which is not the image of a $\mathbb Z_k$-invariant brane on the cover. Its Berry level is still $\int H_3=N$, yet its coupling to $B_2\supset\frac{N}{4\pi k}A^{\tilde\xi}\wedge d\mu$ induces a $\mathrm{U}(1)_{\tilde{\xi}}$ charge $\tilde{c}=\tfrac{N}{k}$, which is fractional unless $k\,|\,N$. The irrep is then $\big(\tfrac{N}{2}\big)_{N/k}$, again with $2j=k\tilde c$. Crucially, the F1 endpoints on the stacks of background D6s/$\Dbar6$s at the poles carry Chan-Paton charges $(\mathbf k,\bar{\mathbf k})$ under $\mathrm{SU}(k)_N\times\mathrm{SU}(k)_S$.

In general, $m$ coincident F1s carry $\big(\tfrac{mN}2\big)_{mN/k}$ with $\Delta=2mN$, and their Chan-Paton factors lie in the product of $m$ copies of $(\mathbf k,\bar{\mathbf k})$. Note that the $\tilde{q}=N$ end of the complex-line family above also corresponds to $k$ coincident F1s, thus sharing the same irrep $\big(\tfrac{kN}2\big)_N$. However, since the D0s and D2 bubbles in that family do not end at the poles, they are not charged under $\mathrm{SU}(k)_N\times\mathrm{SU}(k)_S$. It suggests that those $k$ transmuted F1s, which are also the image of a single M2 on the cover like its fellow members, correspond to the unique flavor singlet in $(\mathbf k,\bar{\mathbf k})^{\otimes k}$. This flavor-neutral state is the only configuration of $k$ coincident F1s that can consistently detach from the pole stacks, and possibly shrink back to a D2 bubble away from the poles.

There is a dual quiver description. The D0 is a baryon of charge $1$, while the single F1 is the string-meson of charge $N/k$, the product of all bifundamentals. Accordingly, $N$ D0s and $k$ F1s are dual respectively to $N$ baryons and the determinant of the string-meson, which are identified via a chiral ring relation \cite{Bergman:2020bvi}.

\paragraph{Other planes.}

Members in the remaining families in section~\ref{sec:transmutation}, labeled by $P$ which is not a complex line, are not generally invariant under $\mathbb Z_k\subset\mathrm{U}(1)_\xi$ since it rotates $P$ into other planes. Those that survive the quotient must therefore be $\mathbb Z_k$-invariant superpositions of states in the cover. As with their counterparts in the complex-line family, they do not end on the pole stacks, and so are not charged under $\mathrm{SU}(k)_N\times\mathrm{SU}(k)_S$.\footnote{Note that the meridian D2 depicted in figure~\ref{fig:familyother} passes through, but does not end on, the poles, so it carries no Chan-Paton factors.}

Unlike in the $k=1$ case where components $(j)_c$ of $(q,0)$ are organized by the branching rule to form a single $\mathrm{SO}(5)$ Wilson line, for $k\geq2$ each surviving component $(j)_{\tilde{c}}$ is a Wilson line of $\mathrm{U}(1)_{\tilde\xi}\times\mathrm{SU}(2)_R$ on its own. The covering $(q,0)$ contains each $(j)_c$ once with $|c|\le2j\le q$ and $c\equiv2j$ mod $2$ (see appendix~\ref{app:1d}). A configuration with plane $P$ is a coherent state $|P\rangle$ in $(q,0)$, which generally has components in several $(j)_c$ (see section~\ref{sec:transmutation}). Its component in $(j)_c$ is obtained by superposing configurations over rotated planes, and projecting with the spin-$j$ $\mathrm{SU}(2)_R$ character $\chi_j(g)$ and the charge-$c$ $\mathrm{U}(1)_\xi$ character $e^{ic\theta}$,
\begin{equation}\label{eq:projcj}
    |P\rangle_{c,j}=\frac{2j+1}{2\pi}\int_0^{2\pi}d\theta\int_{\mathrm{SU}(2)_R}dg\;e^{-ic\theta}\,\overline{\chi_j(g)}\,\big|e^{\theta\xi}gP\big\rangle\,,
\end{equation}
where $dg$ is the normalized Haar measure. We see that $|P\rangle_{c,j}$ is invariant under $\mathbb{Z}_k$, which shifts $\theta$ by $2\pi/k$, if and only if $c\in k\mathbb Z$, i.e.~$\tilde{c}\in\mathbb{Z}$. The Wilson line with irrep $(j)_{\tilde{c}}$ is then the trace over such states.

All these Wilson lines have $\Delta=2q$, so they are half-BPS exactly when $j=\tfrac q2$, saturating the unitarity bound $\Delta\ge4j$ of the $(1,0)$ superconformal algebra \cite{Cordova:2016emh}.\footnote{In the dual quiver, they correspond to Higgs-branch chiral-ring operators, like the baryons and string-mesons \cite{Bergman:2020bvi}.} In fact, $j=\tfrac q2$ necessarily when $P \subset \mathbb{C}^2$, complex line or not, in which case the projection with $\overline{\chi_{q/2}(g)}$ in \eqref{eq:projcj} acts as the identity. Wilson lines with $j<\tfrac q2$, however, require $P\not\subset\mathbb C^2$ and are not BPS. Table~\ref{tab:familiesk} lists the surviving Wilson lines.

\begin{table}[t!]
\centering
\begin{tabular}{llll}
\toprule
Family & $\mathrm{U}(1)_{\tilde\xi}\times\mathrm{SU}(2)_R$ & $\mathrm{SU}(k)_N\times\mathrm{SU}(k)_S$ & Half-BPS\\
\midrule
Complex line & $\big(\tfrac q2\big)_{\pm\tilde q}$ & $(\mathbf 1,\mathbf 1)$ & \ding{51}\\
Other $P\subset\mathbb C^2$ & $\big(\tfrac q2\big)_{\tilde c}$; $k|\tilde c|\le q$, $k\tilde c\equiv q$ mod $2$ & $(\mathbf 1,\mathbf 1)$ & \ding{51}\\
$P\not\subset\mathbb C^2$ & $(j)_{\tilde c}$; $k|\tilde c|\le2j\le q$, $k\tilde c\equiv2j$ mod $2$ & $(\mathbf 1,\mathbf 1)$ & Only $j=\tfrac q2$\\
\midrule
$m$ F1s & $\big(\tfrac{mN}2\big)_{mN/k}$ & $(\mathbf k,\bar{\mathbf k})^{\otimes m}$ & \ding{51}\\
\bottomrule
\end{tabular}
\caption{Irreps of Wilson lines on $S^4/\mathbb Z_k$ under $\mathrm{U}(1)_{\tilde\xi}\times\mathrm{SU}(2)_R$ and $\mathrm{SU}(k)_N\times\mathrm{SU}(k)_S$. The first three rows come from the charged operator families in section~\ref{sec:transmutation}, with $q$ the covering momentum and $q=k\tilde q$ for $\tilde q$ D0s, and have $\Delta=2q$. The same irrep can arise from several of these families. The last row is the new family of coincident F1s, with $\Delta=2mN$.}
\label{tab:familiesk}
\end{table}

\subsection{Charge measurement}\label{sec:orbops}

The hanging D8 and KK8 constructed in earlier sections still measure the charges of the Wilson lines. They also probe the center of $\mathrm{SU}(k)_N\times\mathrm{SU}(k)_S$ through the F1 endpoints. Since the measurement is topological, it does not depend on whether the Wilson line is BPS or not.

\paragraph{The D8.}

Since $S^4/\mathbb Z_k$ has $1/k$ of the volume of its cover, whose flux is $Nk$, the coupling $\tau$ of \eqref{eq:S7} becomes $\tau_k=\frac1k\frac{(Nk)^2}{96\pi^4}$, so that of $A^\xi$ is $2\tau_k$, and since $A^{\tilde\xi}=kA^\xi$, that of $A^{\tilde\xi}$ is $2\tau_k/k^2$. The D8 coupling \eqref{eq:D8WZ} can then be evaluated in the background \eqref{eq:IIAk}, which gives (see appendix~\ref{app:tau})
\begin{equation}\label{eq:matchk}
    \int_{M^3}\big(G_8+\cF_{\rm D8}\wedge G_6\big)=\tau^{\tilde\xi}\star_7F^{\tilde\xi}\,,\qquad \tau^{\tilde\xi}=\frac{2\tau_k}{k^2}=\frac{N^2}{48\pi^4k}\,,
\end{equation}
with the same $\tfrac25:\tfrac35$ split between the Einstein-Hilbert and flux contributions, thus realizing the symmetry operator $U_{\tilde\xi}(\alpha)$.

For concreteness, let us consider sweeping the hanging D8 past insertions of Wilson lines from the complex-line family. For the D2 bubble wrapping $\Sigma^2$, with $\int_{\Sigma^2}f=\tilde q$ the $\mathrm{U}(1)_{\tilde\xi}$ charge, the phase \eqref{eq:phasejump} becomes
\begin{equation}\label{eq:measurefamilyk}
    \exp\Big(i\alpha\!\int_{\Sigma^2}\!\big(\mathcal F_{\rm D2}-\cF_{\rm D8}\big)\Big)=e^{i\alpha(q_{\rm DBI}+q_{\rm WZ})}=e^{i\alpha\tilde q}\,,\quad q_{\rm DBI}=\tilde q\Big(1-\frac{\tilde q^2}{N^2}\Big)\,,\quad q_{\rm WZ}=\frac{\tilde q^3}{N^2}\,,
\end{equation}
as in \eqref{eq:measurefamily} and \eqref{eq:IIAshares}. The D8 thus multiplies $\tilde q$ D0s, every D2 bubble of the family, and the $k$ coincident F1s at its end by $e^{i\alpha\tilde q}$, and likewise every Wilson line $(j)_{\tilde c}$ from the other planes by $e^{i\alpha\tilde c}$. Note that $U_{\tilde{\xi}}(2\pi)$ acts trivially on all of them since $\tilde{q},\tilde{c}\in\mathbb{Z}$.

Meanwhile, $m$ coincident F1s along the polar arc carry a generally fractional $\mathrm{U}(1)_{\tilde\xi}$ charge $\tilde{c}=mN/k$, so the D8 multiplies them by $e^{i\alpha mN/k}$. At $\alpha=2\pi$, this phase is $e^{2\pi iN/k}$ for a single F1, which is non-trivial unless $k\,|\,N$, so $U_{\tilde{\xi}}(2\pi)$ is actually not the identity operator. The reason is that the hanging D8 also acts on the endpoints of the F1, as required by gauge invariance.

To see this, note that an F1 with boundary couples to $B_2\supset\frac{N}{4\pi k}A^{\tilde\xi}\wedge d\mu$ on its worldsheet, and its endpoints couple to the stack gauge fields $a_N$, $a_S$, which enter through the gauge-invariant combination $\mathcal F=f+B_2$. Under a $\mathrm{U}(1)_{\tilde{\xi}}$ gauge transformation $A^{\tilde\xi}\to A^{\tilde\xi}+d\lambda$, $B_2$ shifts by $d\Lambda$, with
\begin{equation}\label{eq:LambdaF1}
    \Lambda=-\frac{N}{4\pi k}\,(\mu+1)\,d\lambda
\end{equation}
in a gauge where it vanishes at the south pole. Worldsheet gauge invariance then requires
\begin{equation}
    a_N\to a_N-\Lambda|_{\mu=1}\,I_k=a_N+\frac{N}{2\pi k}\,d\lambda\,I_k\,,    
\end{equation}
where $I_k$ denotes the $k\times k$ identity matrix acting on the $\mathbf{k}$ of $\mathrm{U}(k)_N$. The D8 implements a $\mathrm{U}(1)_{\tilde{\xi}}$ rotation by $\alpha$ through $d\lambda=\alpha\delta_{\rm D8}$, so it acts on the north endpoint in the $\mathbf k$ as $e^{i\alpha N/k}I_k$, which reproduces the earlier phase $e^{2\pi iN/k}$ at $\alpha=2\pi$. Analogously, in a gauge where $\Lambda$ vanishes at the north pole, the D8 acts on the south endpoint in the $\bar{\mathbf k}$ as $e^{i\alpha N/k}I_k$, i.e.~as the element $e^{-i\alpha N/k}I_k$ of $\mathrm U(k)_S$. Different choices of gauge redistribute the phase between the north and south poles.

\paragraph{The KK8.}

The orbifold action commutes with $\mathrm{U}(1)_{\xi'}$, so the hanging M9 with Killing vector $\xi'$ is $\mathbb Z_k$-invariant and reduces along $\tilde\xi$ to the KK8 in section~\ref{sec:KK8}, thus realizing the symmetry operator $U_{\xi'}(\alpha')$. It multiplies the component of any Wilson line $(j)_{\tilde c}$ in table~\ref{tab:familiesk} with spin component $m$ along the axis $e$ of the KK8 by $e^{2im\alpha'}$, as for $k=1$. Since all $\mathrm{U}(1)_{\xi'}$ charges $2m$ are integers, $U_{\xi'}(2\pi)$ acts trivially, while at $\alpha'=\pi$ it is the center $-1$ of $\mathrm{SU}(2)_R$, which multiplies every operator by $(-1)^{2j}$.

\paragraph{Interior vacua.}

The interior vacua studied in section~\ref{sec:FWD6} already allow for general $k\geq1$. By \eqref{eq:mfamily}, the hanging D8 is an interface between the flavor groups,
\begin{equation}\label{eq:flavorinterface}
    \mathrm{SU}(k)_N\times\mathrm{SU}(k)_S\,,\qquad\mathrm{SU}(k+G_0N-\nu)_N\times\mathrm{SU}(k-\nu)_S\,,
\end{equation}
of the exterior and the interior. For $k\gg G_0N$, where the Freed-Witten D6s are probes, the probe analysis in section~\ref{sec:FWD6} favors the anti-aligned interior $\nu=G_0N$. A caveat is that, since it has $a_{\rm slab}<a_{\rm ext}$, a D8 bounding this interior is not guaranteed to close into a hanging arc (see section~\ref{sec:existence}).

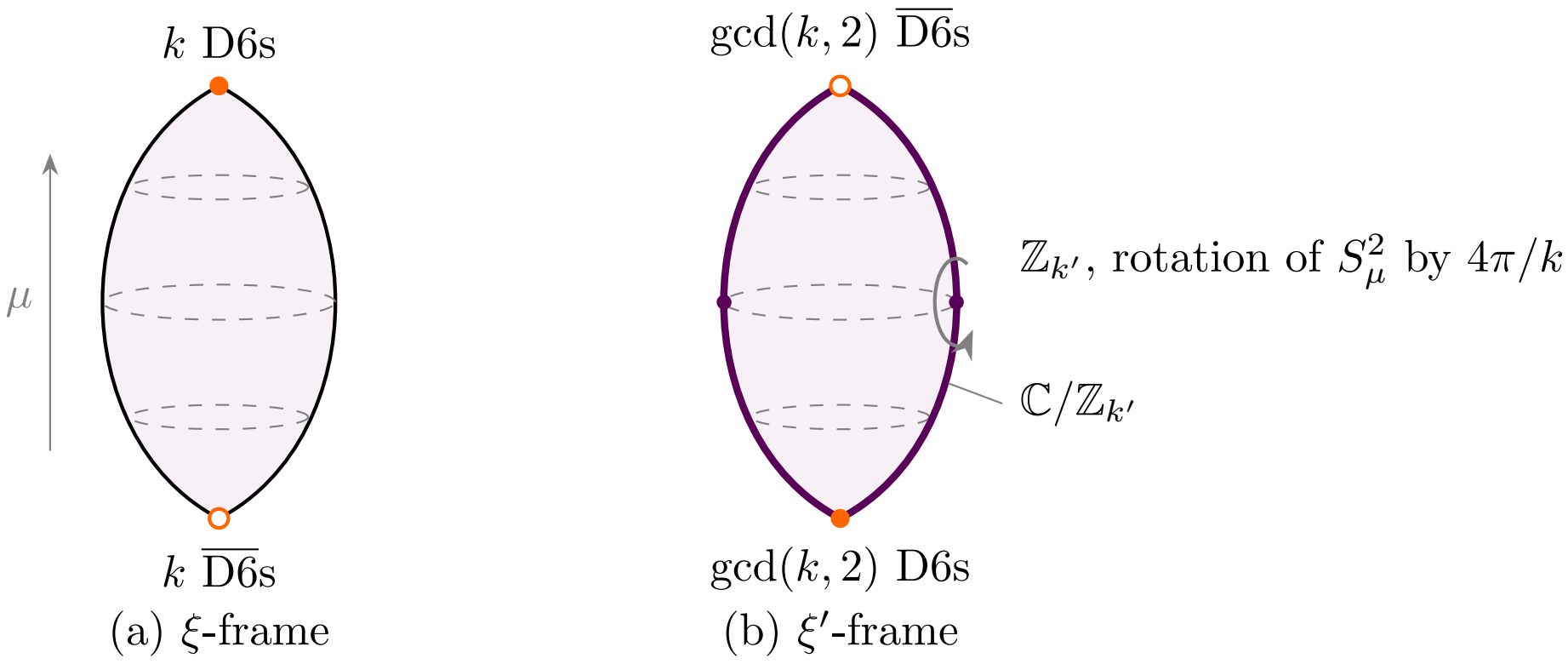
\begin{figure}[t!]
\centering
\begin{tikzpicture}[scale=1.05]
\def\lensM{(0,1.6) .. controls (1.15,1.0) and (1.15,-1.0) .. (0,-1.6) .. controls (-1.15,-1.0) and (-1.15,1.0) .. (0,1.6)}
% (a) xi-frame
\begin{scope}
\fill[violet!6] \lensM;
\draw[thick] \lensM;
\draw[dashed,gray] (0,0.85) ellipse (0.66 and 0.09);
\draw[dashed,gray] (0,0) ellipse (0.86 and 0.13);
\draw[dashed,gray] (0,-0.85) ellipse (0.66 and 0.09);
\fill[orange!80!red] (0,1.6) circle (0.07);
\draw[orange!80!red,thick,fill=white] (0,-1.6) circle (0.07);
\node[above] at (0,1.68) {\small $k$ D6s};
\node[below] at (0,-1.68) {\small $k$ $\overline{\rm D6}$s};
\draw[-{Stealth},gray] (-1.25,-1.1) -- (-1.25,1.1) node[midway,left] {\small $\mu$};
\node at (0,-2.45) {\small (a) $\xi$-frame};
\end{scope}
% (b) xi'-frame
\begin{scope}[xshift=4.6cm]
\fill[violet!6] \lensM;
\draw[thick] (0,1.6) .. controls (-1.15,1.0) and (-1.15,-1.0) .. (0,-1.6);
\draw[thick] (0,1.6) .. controls (1.15,1.0) and (1.15,-1.0) .. (0,-1.6);
\draw[dashed,gray] (0,0.85) ellipse (0.66 and 0.09);
\draw[dashed,gray] (0,0) ellipse (0.86 and 0.13);
\draw[dashed,gray] (0,-0.85) ellipse (0.66 and 0.09);
\draw[violet!70!black,line width=1.6pt] (0,1.6) .. controls (1.15,1.0) and (1.15,-1.0) .. (0,-1.6);
\draw[violet!70!black,line width=1.6pt] (0,1.6) .. controls (-1.15,1.0) and (-1.15,-1.0) .. (0,-1.6);
\draw[orange!80!red,thick,fill=white] (0,1.6) circle (0.07);
\fill[orange!80!red] (0,-1.6) circle (0.07);
\fill[violet!70!black] (0.86,0) circle (0.055);
\fill[violet!70!black] (-0.86,0) circle (0.055);
\draw[-{Stealth},gray,thick] (0.94,0.28) arc[start angle=60,end angle=320,x radius=0.16,y radius=0.32];
\node[right] at (1.2,0.3) {\small $\mathbb Z_{k'}$, rotation of $S^2_\mu$ by $4\pi/k$};
\node[right] at (1.2,-0.75) {\small $\mathbb C/\mathbb Z_{k'}$};
\draw[gray] (0.8,-0.6) -- (1.2,-0.75);
\node[above] at (0,1.68) {\small $\gcd(k,2)$ $\overline{\rm D6}$s};
\node[below] at (0,-1.68) {\small $\gcd(k,2)$ D6s};
\node at (0,-2.45) {\small (b) $\xi'$-frame};
\end{scope}
\end{tikzpicture}
\caption{The internal space near the KK8 for $k\ge3$. (a) In the $\xi$-frame, $M^3$ carries $k$ D6s and $k$ $\overline{\rm D6}$s at the poles. (b) In the $\xi'$-frame, $S^4/\mathrm{U}(1)_{\xi'}$ is further divided by $\mathbb Z_{k'}$, $k'=k/\gcd(k,2)$, which rotates each $S^2_\mu$ by $4\pi/k$ about two antipodal points. These trace two arcs joining the poles (thick), along which the space has the orbifold singularity $\mathbb C/\mathbb Z_{k'}$. The poles carry $\gcd(k,2)$ $\overline{\rm D6}$s and D6s, at fixed points of $\mathbb Z_{k'}$, so the flux of $G_2$ around each is $\pm\gcd(k,2)/k'$.}
\label{fig:orbKK8}
\end{figure}

For the hanging KK8 the situation differs. Only for $k=2$ is $\mathbb Z_k\subset\mathrm{U}(1)_{\xi'}$, in which case the $\xi'$-frame, like the $\xi$-frame, has two D6s and two $\Dbar6$s at the poles and no further singularity. The interior of the KK8 is then obtained from that of the D8 by a rotation (see section~\ref{sec:KK8}). For $k\ge3$, we expect the $\xi'$-frame to contain an orbifold singularity $\mathbb C/\mathbb Z_{k/\gcd(k,2)}$ along two arcs joining the poles (see figure~\ref{fig:orbKK8}). It would be interesting to understand the interior of the KK8 in this case.

\subsection{Global form}\label{sec:orbglobal}

We will first fix the global form of the flavor symmetry, and then include $\mathrm{SU}(2)_R$. Consider the most general element of $\mathrm{U}(1)_{\tilde\xi}\times\mathrm{SU}(k)_N\times\mathrm{SU}(k)_S$ that acts on D0s or F1s by a phase,
\begin{equation}\label{eq:centralelt}
    g=\big(U_{\tilde\xi}(\alpha),\,e^{2\pi ia/k}I_k,\,e^{2\pi ib/k}I_k\big)\,,
\end{equation}
with $\alpha\in[0,2\pi k)$ and $a,b\in\mathbb Z_k$. A single D0 has unit $\mathrm{U}(1)_{\tilde\xi}$ charge and is flavor-neutral, so $g$ multiplies it by $e^{i\alpha}$, which is trivial if and only if $\alpha=2\pi\ell$ with $\ell\in\mathbb Z_k$. A single F1 has $\mathrm{U}(1)_{\tilde\xi}$ charge $\tilde{c}=N/k$, and its endpoints lie in the $\mathbf k$ of $\mathrm{SU}(k)_N$ and the $\bar{\mathbf k}$ of $\mathrm{SU}(k)_S$, so
\begin{equation}\label{eq:gF1}
    g:\ \text{F1}\;\mapsto\;\exp\bigg[\frac{2\pi i}{k}\Big(\frac{N\alpha}{2\pi}+a-b\Big)\bigg]\,\text{F1}\,.
\end{equation}
For $\alpha=2\pi\ell$, $g$ acts trivially on the F1 if and only if $b\equiv a+\ell N$ mod $k$. These solutions form a $\mathbb Z_k\times\mathbb Z_k$, where the two factors are generated respectively by the diagonal central element $(1,e^{2\pi i/k}I_k,e^{2\pi i/k}I_k)$ with $\ell=0$ and $a=b=1$, and by
\begin{equation}\label{eq:trivialelt}
    \big(U_{\tilde\xi}(2\pi),\,e^{-2\pi iN/k}I_k,\,I_k\big)
\end{equation}
with $\ell=1$, $a=-N$ and $b=0$, i.e.~the element found earlier from the gauge invariance of the F1. Therefore, the flavor group acting faithfully on the D0s and F1s is
\begin{equation}\label{eq:globalformk}
    G_f=\frac{\mathrm{U}(1)_{\tilde\xi}\times\mathrm{SU}(k)_N\times\mathrm{SU}(k)_S}{\mathbb Z_k\times\mathbb Z_k}\,.
\end{equation}
The diagonal $\mathbb Z_k$ is the quotient of the flavor symmetry found in \cite{Bah:2017gph}, while the other $\mathbb Z_k$ mixes $\mathrm{U}(1)_{\tilde\xi}$ with the center of $\mathrm{SU}(k)_N$. It imposes that an operator in a representation of $N$-ality $n$ under $\mathrm{SU}(k)_N$ has $\tilde c\equiv nN/k$ mod $1$. For example, the $m$ F1s have $n=m$ and $\tilde c=mN/k$, while the D0s have $n=0$ and $\tilde c\in\mathbb Z$. Since the D0 and the F1 generate all charges of the chiral ring \cite{Bergman:2020bvi}, we expect no other operator to make the quotient smaller.

The $\mathrm{SU}(2)_R$ part of the global form follows from the KK8. Note that the central element $-1\in\mathrm{SU}(2)_R$ is realized by $U_{\xi'}(\pi)$, which acts on every Wilson line in the same way as the D8 operator $U_{\tilde\xi}(k\pi)$ does, since $k\tilde c\equiv2j$ mod $2$ for all the Wilson lines in table~\ref{tab:familiesk}. Hence $\big(U_{\tilde\xi}(k\pi),-1\big)\in\mathrm{U}(1)_{\tilde\xi}\times\mathrm{SU}(2)_R$ acts trivially, and the full symmetry is
\begin{equation}
    \frac{G_f\times\mathrm{SU}(2)_R}{\mathbb Z_2}\,.    
\end{equation}
This is the same $\mathbb Z_2$ as in $\mathrm{U}(2)\cong(\mathrm{U}(1)_\xi\times\mathrm{SU}(2)_R)/\mathbb Z_2$ for $k=1$ (see section~\ref{sec:frames}).

For $k=2$, $\mathrm{U}(1)_{\tilde\xi}$ enhances to $\mathrm{SU}(2)_L$. Since $\tilde\xi=\xi/2$ is its Cartan generator, $\tilde c$ is the $\mathrm{SU}(2)_L$ spin component, and $U_{\tilde\xi}(2\pi)$ realizes $-1\in\mathrm{SU}(2)_L$. The symmetry is the quotient of $\mathrm{SU}(2)_L\times\mathrm{SU}(2)_R\times\mathrm{SU}(2)_N\times\mathrm{SU}(2)_S$ by the subgroup acting trivially on all Wilson lines. This subgroup is normal and discrete, hence central in the connected group, so it consists of elements $(a,b,c,d)$ with $a,b,c,d=\pm1$, each of which multiplies spin $j$ by $(\pm1)^{2j}$.

The first three rows of table~\ref{tab:familiesk} have $\tilde c\in\mathbb{Z}$, i.e.~integer $\mathrm{SU}(2)_L$ spin, and also integer $\mathrm{SU}(2)_R$ spin since $2j\equiv2\tilde c$ mod $2$. They carry no flavor charge, so all $(a,b,c,d)$ act trivially on them. On the other hand, a single F1 corresponds to the irrep $\big(\tfrac N2\big)_{N/2}$, so $2j_R=N$ and $2j_L\equiv N$ mod $2$. Its endpoints are doublets of $\mathrm{SU}(2)_N$ and $\mathrm{SU}(2)_S$, so it is multiplied by $(ab)^Ncd$. The resultant symmetry is then
\begin{equation}\label{eq:k2quotient}
    \frac{\mathrm{SU}(2)_L\times\mathrm{SU}(2)_R\times\mathrm{SU}(2)_N\times\mathrm{SU}(2)_S}{\Gamma_N}\,,\qquad \Gamma_N=\big\{(a,b,c,d)\,\big|\,(ab)^N\,cd=1\big\}\cong\mathbb Z_2^3\,.
\end{equation}
For $N$ even, it is $\mathrm{SO}(4)/\mathbb Z_2\times\big(\mathrm{SU}(2)_N\times\mathrm{SU}(2)_S\big)/\mathbb Z_2$, where $\mathrm{SO}(4)/\mathbb Z_2\cong\mathrm{SO}(3)_L\times\mathrm{SO}(3)_R$, and the latter $\mathbb Z_2$ is the diagonal center. For $N$ odd, $\Gamma_N$ ties the centers of $\mathrm{SU}(2)_L$ and $\mathrm{SU}(2)_R$ to those of the flavor factors. In both cases, \eqref{eq:k2quotient} matches $(G_f\times\mathrm{SU}(2)_R)/\mathbb Z_2$ with $\mathrm{U}(1)_{\tilde\xi}$ enhanced to $\mathrm{SU}(2)_L$.

%=====================================================================

\section{Conclusion}\label{sec:outlook}

We conclude by summarizing the main findings of this work and discussing some of their implications. The charge of each operator in the family of giant gravitons is split between a dissolved share, carried as D0 charge, and an induced share, sourced by $H_3$. Tracking this split along the family of charged objects was crucial for identifying the mechanisms that measure the charge, namely brane creation for the dissolved share and a coupling to the worldvolume flux for the induced share. This then led us to the hanging D8 and KK8, which measure the $\mathrm{U}(1)_\xi$ and $\mathrm{U}(1)_{\xi'}\subset\mathrm{SU}(2)_R$ charges, respectively. Moreover, the same $H_3$ flux that sources the induced share also requires Freed-Witten D6s to end on the D8 and KK6s to end on the KK8.

The hanging D8 and KK8 are also domain walls for the mass parameters $G_0$ and $G_0'$, which are the Romans masses of the $\xi$-frame and the $\xi'$-frame. Each of them therefore encloses one of several massive vacua, which differ in how the Freed-Witten branes are distributed between the poles of $M^3$. These vacua are distinguished by their Weyl anomaly and serve as physically different regulators of the same symmetry operator. Determining which of them, if any, is preferred requires the full backreacted geometry, which we have not constructed here and leave to upcoming work \cite{toappear}.

In the region enclosed by the hanging D8, the theory on the slab is a 6d $(1,0)$ theory, distinct from the $(2,0)$ theory outside. A similar phenomenon occurs for the $(-1)^{F_L}$ R7-brane, which realizes charge conjugation \cite{Dierigl:2023jdp} and can be viewed as a collapsed IIA/IIB wall enclosing the other Type II theory \cite{Heckman:2025wqd}. We expect symmetry operators of finite width to enclose a different theory whenever the background flux pulls back non-trivially to the brane realizing them.

A further question concerns the limit of zero width, in which the hanging branes should approach non-BPS branes localized at the conformal boundary \cite{Bergman:2024aly,Calvo:2025kjh}. For the D8, the natural candidate is the non-BPS D7 of IIA. Its coupling to the gauge field is that of the D8 with the worldvolume field strength $da$ replaced by $W(T)\,dT$, where $W(T)$ is a function of the tachyon $T$ \cite{Billo:1999tv}. The continuous parameter $\alpha$ of the symmetry operator $U_\xi(\alpha)$ is then set by the tachyon profile, $\alpha=2\pi\int W(T)\,dT$, which plays the role of the holonomy $\alpha=2\pi\int_{\gamma^1}a$ of the hanging D8. Since the KK8 is a D8 in the $\xi'$-frame, it should likewise approach the non-BPS D7 of that frame.

Seen from the $\xi$-frame, the non-BPS D7 of the $\xi'$-frame is an exotic non-BPS 7-brane with special isometry $k$, i.e.~a non-BPS KK7, denoted $\widetilde{\rm KK7}$, similar to the non-BPS KK monopoles proposed for isometries in \cite{Calvo:2025usj,Mignosa:2026mgf}. We expect its coupling to the gauge field to take the schematic form
\begin{equation}\label{eq:KK7}
    S_{\widetilde{\rm KK7}}\supset\int W(T)\,dT\wedge\big(\iota_kN_7+\iota_kB_6\wedge\mathcal K_1+\dots\big)\,.
\end{equation}
Both the D7 and the KK7 would then descend from the non-BPS M8 of massive 11d supergravity \cite{Houart:2000vm}. The coupling \eqref{eq:KK7} still needs to be derived. It would also be interesting to understand how the massive interior and the attached Freed-Witten branes behave as the width shrinks to zero.

One can also follow the hanging branes under compactification to four dimensions. On a Riemann surface, the $(2,0)$ theory gives the 4d $\mathcal N=2$ theories of class $\mathcal S$ \cite{Gaiotto:2009we,Gaiotto:2009gz}, whose topological twist breaks $\mathrm{SO}(5)$ to $\mathrm{SO}(2)\times\mathrm{SO}(3)$. Since $\xi$ and $\xi'$ generate a maximal torus of this subgroup, the hanging D8 and KK8 still realize symmetry operators of the 4d theory, although neither generates a rotation within $\mathrm{SO}(2)$ or $\mathrm{SO}(3)$ alone. These require $J_{12}=\tfrac12(\xi+\xi')$ or $J_{34}=\tfrac12(\xi-\xi')$, which correspond to fused D8-KK8 operators, or to single M9s whose Killing vectors fix a 2-sphere of $S^4$.

At finite width, however, their fusion is not yet understood, since the massive regions of the D8 and the KK8 overlap (see section~\ref{sec:fusion}). This overlap is described by the massive 11d supergravity of \cite{Meessen:1998qm}, but its interior cannot be dual to a $(1,0)$ SCFT. Nor is the action of the bounding brane known. Moreover, the twist involves both $\mathrm{U}(1)_\xi$ and $\mathrm{U}(1)_{\xi'}$, which are lost in the massive interiors of the D8 and the KK8, respectively. The slabs may therefore not survive the twist.

A twist that does not involve $\mathrm{U}(1)_\xi$ would give the slab of the D8 a better chance of surviving. This is the case for the orbifold $\mathrm{AdS}_7\times S^4/\mathbb Z_k$ studied in section~\ref{sec:orbifold}, whose dual $(1,0)$ theory, compactified on a Riemann surface, gives the 4d $\mathcal N=1$ theories of class $\mathcal S_k$ \cite{Gaiotto:2015usa}. Besides $\mathrm{SU}(2)_R$, the orbifold has a flavor symmetry $\mathrm{U}(1)_{\tilde\xi}\times\mathrm{SU}(k)_N\times\mathrm{SU}(k)_S$. In the absence of flavor flux on the Riemann surface, the twist uses only the Cartan generator $\xi'$ of $\mathrm{SU}(2)_R$, which is preserved inside the slab of the D8. Of the flavor symmetry, the hanging D8 detects only the center of $\mathrm{SU}(k)_N\times\mathrm{SU}(k)_S$, through the endpoints of the F1s. It would be interesting to find the branes that realize the symmetry operators of the full flavor group.

%=====================================================================

\acknowledgments

We would like to thank Ibrahima Bah, Federico Bonetti, Stefano Cremonesi, Iñaki García Etxebarria, and Ruben Minasian for useful discussions. MC and EL are supported by the Simons Collaboration on Global Categorical Symmetries. MC is also supported by the NSF grant PHY-2412361. Part of this work was carried out while EL was at the Max Planck Institute for Mathematics in the Sciences.

%=====================================================================

\appendix
% Show only appendix titles, not their subsections, in the table of contents
\addtocontents{toc}{\protect\setcounter{tocdepth}{1}}

\section{Gauge couplings and the Freed-Witten D6 potential}\label{app:couplings}
We derive four results used in the main text.
The first is the $\mathrm{SO}(5)$ coupling $\tau$ and its split into $\tau_{\rm EH}+\tau_{\rm flux}$
\eqref{eq:tau}.
The second is the decomposition of the kinetic term along
$\mathrm{U}(1)_\xi$ and $\mathrm{SU}(2)_R$, which gives $\tau^\xi$ of
\eqref{eq:tauxi}, together with the IIA fields linear in $F^\xi$, which
sections~\ref{sec:F1} and~\ref{sec:D8} use.
The third is $\int_{M^3}\big(G_8+\cF_{\rm D8}\wedge G_6\big)=\tau^{\tilde\xi}\star_7F^{\tilde\xi}$ for the hanging D8, which for $k=1$ is $\tau^\xi\star_7F^\xi$.
The fourth is the action \eqref{eq:pot} of a probe Freed-Witten D6 and $m^2L^2=-8$ for its displacement from the like-charged pole, which sections~\ref{sec:FWD6} and~\ref{sec:existence} use.

\subsection{The couplings from the reduction}\label{app:gaugedred}
\paragraph{The $\mathrm{SO}(5)$ coupling.}
With $K_{ab}=2y_{[a}dy_{b]}$ and $\star_{S^4}\omega_{ab}=-\frac1{8\pi}dK_{ab}$, $G_7=(2\pi)^{-3}\star_{11}G_4$ contains
\begin{equation}
G_7\supset-\frac{N}{32\pi^2(2\pi)^3}\,\star_7F^{ab}\wedge dK_{ab}\,,
\end{equation}
so every term linear in $F$ has two legs on $S^4$.

\paragraph{The split for general Freund-Rubin backgrounds.}
The ratio $\tau_{\rm flux}/\tau_{\rm EH}=\tfrac32$ in \eqref{eq:tau} is a special case of a formula that holds for any $\mathrm{AdS}_{d+1}\times S^n$ supported by a flux through the sphere. We derive it in this generality, since the same computation then also gives the couplings of $\mathrm{AdS}_5\times S^5$ and $\mathrm{AdS}_4\times S^7$ found in \cite{Bah:2026gcf}.

The spacetime has $D=d+n+1$ dimensions and metric $L^2ds^2_{\mathrm{AdS}_{d+1}}+L_{S^n}^2ds^2_{S^n}$, similar to \eqref{eq:bg11}, and the flux through the sphere is an $n$-form of constant strength $f$,
\begin{equation}
G_n=f\,L_{S^n}^n\,\widehat{\vol}(S^n)\,,
\end{equation}
where $\widehat{\vol}(S^n)$ is the volume form of the unit sphere and the kinetic term is $-\tfrac12G_n\wedge\star G_n$. This flux is $(2\pi)^3G_4$ for $\mathrm{AdS}_7\times S^4$, with $G_4$ of \eqref{eq:bg11}, and the magnetic half of the self-dual $G_5$ for $\mathrm{AdS}_5\times S^5$. For $\mathrm{AdS}_4\times S^7$ the background $G_4$ fills $\mathrm{AdS}_4$, so the flux through $S^7$ is its dual $G_7$, and at quadratic order in the gauge fields this dualization does not change the kinetic term.

The strength $f$ is fixed by the radius. For the round sphere $R_{mn}=(n-1)L_{S^n}^{-2}g_{mn}$, and the Einstein equation along $S^n$ gives
\begin{equation}
f^2L_{S^n}^2=\frac{2(n-1)(D-2)}{d}\,,
\end{equation}
which for $\mathrm{AdS}_7\times S^4$ is $fL_{S^4}=3$.

We now gauge a Killing vector $\zeta$ of the unit $S^n$. The flux becomes
\begin{equation}\label{eq:Gngauged}
G_n=fL_{S^n}^n\big[\widehat{\vol}^{\,g}\pm F^\zeta\wedge\hat\omega_\zeta\big]\,,\qquad d\hat\omega_\zeta=i_\zeta\widehat{\vol}\,,
\end{equation}
where the condition on the $(n-2)$-form $\hat\omega_\zeta$ makes $G_n$ closed. It fixes $\hat\omega_\zeta$ only up to adding a closed form, and the equation of motion $d\star G_n=0$ removes this freedom. At first order in $F^\zeta$, the second term of \eqref{eq:Gngauged} contributes $\star_{d+1}F^\zeta\wedge\hat\star\,\hat\omega_\zeta$ to $\star G_n$, up to a constant, and $d\star_{d+1}F^\zeta=0$ at this order, so the equation of motion requires $d\hat\star\,\hat\omega_\zeta=0$. For a Killing vector of the unit sphere, whose Ricci tensor is $(n-1)\hat g$, the dual 1-form $\zeta^\flat$ satisfies $d\hat\star\,d\zeta^\flat=2(n-1)\,\hat\star\,\zeta^\flat=2(n-1)\,i_\zeta\widehat{\vol}$, so both conditions are solved by
\begin{equation}\label{eq:omegahat}
\hat\omega_\zeta=\frac{1}{2(n-1)}\,\hat\star\,d\zeta^\flat\,.
\end{equation}
The difference of two solutions would be closed and co-closed, and $S^n$ has no such $(n-2)$-forms, so this solution is unique.

To find the two contributions to $\tau$, we reduce the $D$-dimensional action
\begin{equation}
S_D=\frac1{16\pi G_{\rm N}^{(D)}}\int\Big(R\star1-\frac12G_n\wedge\star G_n\Big)
\end{equation}
on $S^n$, keeping the terms quadratic in $F^\zeta$. In the metric, the gauge field enters through the covariantization $dy^a\mapsto Dy^a$ of section~\ref{sec:setup}, and since $\zeta$ is a Killing vector the Einstein-Hilbert term gives the Kaluza-Klein term weighted by the squared norm $L_{S^n}^2|\zeta|^2$ of $\zeta$. In the flux, the gauge field enters through the second term of \eqref{eq:Gngauged}, and since $\star_{S^n}\hat\omega_\zeta=L_{S^n}^{4-n}\hat\star\,\hat\omega_\zeta$,
\begin{equation}
\begin{aligned}
R\star1&\supset-\frac12L_{S^n}^{n+2}|\zeta|^2\,F^\zeta\wedge\star_{d+1}F^\zeta\wedge\widehat{\vol}\,,\\
-\frac12G_n\wedge\star G_n&\supset-\frac12f^2L_{S^n}^{n+4}\,F^\zeta\wedge\star_{d+1}F^\zeta\wedge\hat\omega_\zeta\wedge\hat\star\,\hat\omega_\zeta\,.
\end{aligned}
\end{equation}
Integrating over $S^n$ gives $-\tfrac12(\tau_{\rm EH}+\tau_{\rm flux})\int F^\zeta\wedge\star_{d+1}F^\zeta$ with
\begin{equation}
\tau_{\rm EH}=\frac{L_{S^n}^{n+2}}{16\pi G_{\rm N}^{(D)}}\int_{S^n}|\zeta|^2\,\widehat{\vol}\,,\qquad \tau_{\rm flux}=\frac{L_{S^n}^{n+2}}{16\pi G_{\rm N}^{(D)}}\,f^2L_{S^n}^2\int_{S^n}\hat\omega_\zeta\wedge\hat\star\,\hat\omega_\zeta\,.
\end{equation}
Substituting \eqref{eq:omegahat},
\begin{equation}
\int_{S^n}\hat\omega_\zeta\wedge\hat\star\,\hat\omega_\zeta=\frac{1}{4(n-1)^2}\int_{S^n}d\zeta^\flat\wedge\hat\star\,d\zeta^\flat=\frac{1}{2(n-1)}\int_{S^n}|\zeta|^2\,\widehat{\vol}\,,
\end{equation}
where the last step integrates by parts and uses $d\hat\star\,d\zeta^\flat=2(n-1)\,\hat\star\,\zeta^\flat$.
Hence, for every Killing vector,
\begin{equation}\label{eq:taugeneral}
\frac{\tau_{\rm flux}}{\tau_{\rm EH}}=\frac{f^2L_{S^n}^2}{2(n-1)}=\frac{D-2}{d}\,.
\end{equation}

To normalize $\tau_{\rm EH}$, we take $\zeta=J_{12}$, for which $|\zeta|^2=y_1^2+y_2^2$ and $\int_{S^n}(y_1^2+y_2^2)\,\widehat{\vol}=2\mathcal V_n/(n+1)$, with $\mathcal V_n$ the volume of the unit $S^n$. In terms of the $(d+1)$-dimensional Newton constant, $1/G_{\rm N}=L_{S^n}^n\mathcal V_n/G_{\rm N}^{(D)}$, this gives
\begin{equation}\label{eq:tauEHn}
\tau_{\rm EH}=\frac{2}{n+1}\,\frac{L_{S^n}^2}{16\pi G_{\rm N}}\,.
\end{equation}
The three maximally supersymmetric backgrounds give
\begin{center}
\small
\begin{tabular}{@{}lccc@{}}
\toprule
Background & $(d,n)$ & $\tau_{\rm flux}/\tau_{\rm EH}$ & $\tau_{\rm EH}:\tau_{\rm flux}$\\
\midrule
$\mathrm{AdS}_7\times S^4$ & $(6,4)$ & $\tfrac32$ & $\tfrac25:\tfrac35$\\
$\mathrm{AdS}_5\times S^5$ & $(4,5)$ & $2$ & $\tfrac13:\tfrac23$\\
$\mathrm{AdS}_4\times S^7$ & $(3,7)$ & $3$ & $\tfrac14:\tfrac34$\\
\bottomrule
\end{tabular}
\end{center}
In all three the ratio \eqref{eq:taugeneral} equals $\frac{n-1}2$, so with \eqref{eq:tauEHn} the total is $\tau=\tau_{\rm EH}+\tau_{\rm flux}=L_{S^n}^2/16\pi G_{\rm N}$. For general $(d,n)$, $\frac{D-2}d=\frac{n-1}2$ only when $(d-2)(n-3)=4$, whose solutions are exactly these three. For $\mathrm{AdS}_7\times S^4$, with $1/16\pi G_{\rm N}^{(7)}=N^3/(3\pi^3L^5)$, this gives \eqref{eq:tau}, and the other two rows reproduce \cite{Bah:2026gcf}.

\paragraph{The kinetic term along $\mathrm{U}(1)_\xi$ and $\mathrm{SU}(2)_R$.}
We now restrict the kinetic term of \eqref{eq:S7} to the gauge fields of the $\xi$-frame. This gives the coupling $\tau^\xi=2\tau$ of \eqref{eq:tauxi} and the coupling of the $\mathrm{SU}(2)_R$ gauge fields. The gauge fields of the $\xi$-frame are $A^\xi$ and the $A^i$ of \eqref{eq:Hopfgauged}. Comparing $Dz=dz+i(A^\xi+\tfrac12A^i\sigma_i)z$ with $Dy^a=dy^a-A^{ab}y_b$, they are the components of $A^{ab}$ along $\xi=J_{12}+J_{34}$ and along the $\mathrm{SU}(2)_R$ generators $T_i$,
\begin{equation}\label{eq:Adecomp}
\begin{gathered}
\tfrac12A^{ab}J_{ab}=A^\xi\,\xi+A^iT_i\,,\\
T_1=\tfrac12(J_{14}-J_{23})\,,\qquad T_2=-\tfrac12(J_{13}+J_{24})\,,\qquad T_3=\tfrac12(J_{12}-J_{34})\,.
\end{gathered}
\end{equation}
Reading off the coefficient of each $J_{ab}$ gives $A^{ab}$ in terms of $A^\xi$ and $A^i$. Since $\xi$ and the $T_i$ span a subalgebra, the same relations hold for the field strengths,
\begin{equation}\label{eq:Fcomp}
\begin{gathered}
F^{12}=F^\xi+\tfrac12F^3\,,\qquad F^{34}=F^\xi-\tfrac12F^3\,,\\
F^{14}=-F^{23}=\tfrac12F^1\,,\qquad F^{13}=F^{24}=-\tfrac12F^2\,,
\end{gathered}
\end{equation}
and all other components vanish. The sum over $a,b$ in the kinetic term counts each pair twice, so, writing $(F)^2$ for $F\wedge\star_7F$,
\begin{equation}\label{eq:Fsplit}
\begin{aligned}
F_{ab}\wedge\star_7F^{ab}&=2\sum_{a<b}F^{ab}\wedge\star_7F^{ab}\\
&=2\Big[\big(F^\xi+\tfrac12F^3\big)^2+\big(F^\xi-\tfrac12F^3\big)^2
+2\cdot\tfrac14\big(F^1\big)^2+2\cdot\tfrac14\big(F^2\big)^2\Big]\\
&=4\,F^\xi\wedge\star_7F^\xi+F^i\wedge\star_7F^i\,,
\end{aligned}
\end{equation}
where the cross terms between $F^\xi$ and $F^3$ cancel. Multiplying by $-\tfrac14\tau$,
\begin{equation}\label{eq:kinsplit}
-\frac14\tau\,F_{ab}\wedge\star_7F^{ab}=-\frac12(2\tau)\,F^\xi\wedge\star_7F^\xi-\frac12\Big(\frac\tau2\Big)F^i\wedge\star_7F^i\,,
\end{equation}
so the coupling of $A^\xi$ is $\tau^\xi=2\tau$ and that of each $A^i$ is $\tau/2$. With the norm $\|X\|^2=\tfrac12X_{ab}X^{ab}$, the generators have $\|\xi\|^2=2$ and $\|T_i\|^2=\tfrac12$, so each coupling is $\tau$ times the squared norm of its generator.

\paragraph{The IIA fields linear in $F^\xi$.}
Sections~\ref{sec:F1} and~\ref{sec:D8} use the IIA fields linear in $F^\xi$, which we derive here. Setting $A^i=0$ in \eqref{eq:Fcomp}, the $F$-linear part of \eqref{eq:G4gauged} is $\frac N{2\pi}F^\xi\wedge(\omega_{12}+\omega_{34})$. Its sign relative to $N(V_4)^g$ fixes the signs of the IIA fields, so we first check that \eqref{eq:G4gauged} is closed in the orientation of section~\ref{sec:IIA}. To do so, we write $V_4$ and $\omega_{12}+\omega_{34}$ in the coordinates \eqref{eq:adapted}, with $D\phi=d\phi+\cA+A^\xi$,
\begin{equation}\label{eq:G4signfix}
\begin{gathered}
V_4=-\frac3{32\pi^2}(1-\mu^2)\,D\phi\wedge d\mu\wedge\vol(S^2)\,,\\
\omega_{12}+\omega_{34}=\frac1{4\pi}\Big[-d\mu\wedge D\phi+\tfrac14\mu(1-\mu^2)\,\vol(S^2)\Big]\,.
\end{gathered}
\end{equation}
Since $dD\phi=\tfrac12\vol(S^2)+F^\xi$, the parts of $dG_4$ linear in $F^\xi$ are
\begin{equation}\label{eq:dV4lin}
\begin{aligned}
N\,d(V_4)^g&\supset-\frac{3N}{32\pi^2}(1-\mu^2)\,F^\xi\wedge d\mu\wedge\vol(S^2)\,,\\
\frac N{2\pi}F^\xi\wedge d(\omega_{12}+\omega_{34})&\supset\frac{3N}{32\pi^2}(1-\mu^2)\,F^\xi\wedge d\mu\wedge\vol(S^2)\,,
\end{aligned}
\end{equation}
which cancel. We now reduce along $\xi$ with $2\pi C_1=\cA+A^\xi$ of \eqref{eq:IIA} and $G^{11}_4=G_4+D\phi\wedge H_3/2\pi$ of section~\ref{sec:IIA}. The gauge field in $C_1$ gives $G_2$, the term of $\omega_{12}+\omega_{34}$ with a leg along $D\phi$ gives $H_3$, and the other term gives $G_4$,
\begin{equation}\label{eq:xipieces}
G_2\supset\frac{F^\xi}{2\pi}\,,\qquad H_3\supset\frac{N}{4\pi}F^\xi\wedge d\mu\,,\qquad G_4\supset\frac{N}{32\pi^2}\mu(1-\mu^2)\,F^\xi\wedge\vol(S^2)\,.
\end{equation}

\subsection{The coupling measured by the D8}\label{app:tau}
The hanging D8 measures the $\mathrm{U}(1)_\xi$ charge through the term $\alpha\int_{M^5\times M^3}\big(G_8+\cF_{\rm D8}\wedge G_6\big)$ of its Wess-Zumino action \eqref{eq:D8WZ}. We compute both terms at linear order in $F^\xi$ and show that they sum to $\tau^\xi\star_7F^\xi$. We first write the Hodge stars that give $G_8$ and $G_6$, then compute the two terms and compare their split with that of the kinetic term, and finally repeat the computation for the orbifold.

\paragraph{The Hodge stars.}
The field strengths $G_8$ and $G_6$ are dual to $G_2$ and $G_4$. With integrally normalized fluxes and $\ell_s=1$,
\begin{equation}\label{eq:G8G6dual}
G_8=(2\pi)^{-6}\star G_2\,,\qquad G_6=-(2\pi)^{-2}\star G_4\,.
\end{equation}
The relative sign and factor are fixed by requiring that the Bianchi identity $dG_8=-H_3\wedge G_6$ of section~\ref{sec:D8} be the equation of motion of $C_1$, with $G_4=dC_3+H_3\wedge C_1$. To evaluate the Hodge star, we write the string-frame metric \eqref{eq:IIA} as a conformal factor times a simpler metric,
\begin{equation}\label{eq:gconf}
g_{10}=\Omega\,\hat g\,,\qquad \Omega=\pi N\sqrt{1-\mu^2}\,,\qquad \hat g=4\,ds^2(\mathrm{AdS}_7)+\frac{d\mu^2}{1-\mu^2}+\frac14(1-\mu^2)\,ds^2(S^2)\,.
\end{equation}
In 10d the Hodge star of a $p$-form scales as $\star_g=\Omega^{5-p}\star_{\hat g}$, so $\star_g=\Omega^3\star_{\hat g}$ on 2-forms and $\star_g=\Omega\star_{\hat g}$ on 4-forms. We write $\hstar$ for the Hodge star of $4\,ds^2(\mathrm{AdS}_7)$, which is the $\mathrm{AdS}_7$ part of $\hat g$. Since $\star_7$ is the Hodge star of $L^2ds^2(\mathrm{AdS}_7)$ with $L=2L_{S^4}$, on 2-forms $\star_7=L_{S^4}^3\hstar=\pi N\hstar$. On $M^3$, oriented by $-d\mu\wedge\vol(S^2)$ as in section~\ref{sec:IIA},
\begin{equation}\label{eq:M3stars}
\vol_{\hat g}(M^3)=-\tfrac14\sqrt{1-\mu^2}\,d\mu\wedge\vol(S^2)\,,\qquad \star_{\hat g}\vol(S^2)=-\frac4{(1-\mu^2)^{3/2}}\,d\mu\,.
\end{equation}
Reversing the orientation of $M^3$ flips the sign of both terms below, so their relative sign does not depend on it.

\paragraph{The two terms.}
For the $G_8$ term, $G_2\supset F^\xi/2\pi$ of \eqref{eq:xipieces} gives $G_8\supset(2\pi)^{-7}\star_gF^\xi$. With $\star_g=\Omega^3\star_{\hat g}$ and $\vol_{\hat g}(M^3)$ of \eqref{eq:M3stars},
\begin{equation}
\star_gF^\xi=-\Omega^3\,\hstar F^\xi\wedge\tfrac14\sqrt{1-\mu^2}\,d\mu\wedge\vol(S^2)=-\frac{(\pi N)^3}4(1-\mu^2)^2\,\hstar F^\xi\wedge d\mu\wedge\vol(S^2)\,.
\end{equation}
Integrating over $M^3$, whose orientation absorbs the minus sign, with $\int_{-1}^1(1-\mu^2)^2d\mu=\tfrac{16}{15}$ and $\int\vol(S^2)=4\pi$,
\begin{equation}\label{eq:tauG8}
\int_{M^3}G_8=(2\pi)^{-7}(\pi N)^3\cdot\frac14\cdot\frac{16}{15}\cdot4\pi\;\hstar F^\xi=\frac{N^3}{120\pi^3}\,\hstar F^\xi\,.
\end{equation}

For the $\cF_{\rm D8}\wedge G_6$ term, we apply $\star_g=\Omega\star_{\hat g}$ and $\star_{\hat g}\vol(S^2)$ of \eqref{eq:M3stars} to $G_4$ of \eqref{eq:xipieces},
\begin{equation}\label{eq:G6B2}
\begin{aligned}
G_6&\supset-(2\pi)^{-2}\cdot\pi N\sqrt{1-\mu^2}\cdot\frac{N}{32\pi^2}\mu(1-\mu^2)\cdot\frac{-4}{(1-\mu^2)^{3/2}}\;\hstar F^\xi\wedge d\mu\\
&=\frac{N^2}{32\pi^3}\,\mu\;\hstar F^\xi\wedge d\mu\,.
\end{aligned}
\end{equation}
This has one leg on $M^3$, so $\cF_{\rm D8}$ enters only through its background part on $M^3$. By \eqref{eq:FWcondition}, $d\cF_{\rm D8}=H_3-j_{\rm D6}$. The Freed-Witten D6s end at the poles (section~\ref{sec:FWD6}), so $d\cF_{\rm D8}=H_3$ away from them. Since $H_3$ and the poles are $\mathrm{SU}(2)_R$-invariant, $\cF_{\rm D8}$ is a function of $\mu$ times $\vol(S^2)$, and integrating $H_3$ of \eqref{eq:IIA} gives
\begin{equation}
\cF_{\rm D8}=-\frac{3N}{16\pi}\Big(c+\mu-\frac13\mu^3\Big)\vol(S^2)\,,
\end{equation}
with $c$ a constant fixed by the number of Freed-Witten D6s ending at each pole. The constant drops out, since $\int_{-1}^1\big(c+\mu-\tfrac13\mu^3\big)\mu\,d\mu=\tfrac8{15}$ for every $c$, and the minus sign of $\cF_{\rm D8}$ is again absorbed by the orientation of $M^3$,
\begin{equation}\label{eq:tauB2G6}
\int_{M^3}\cF_{\rm D8}\wedge G_6=\frac{3N}{16\pi}\cdot\frac{N^2}{32\pi^3}\cdot\frac8{15}\cdot4\pi\;\hstar F^\xi=\frac{N^3}{80\pi^3}\,\hstar F^\xi\,.
\end{equation}

\paragraph{The total.}
Adding the two terms and using $\hstar=\star_7/\pi N$,
\begin{equation}\label{eq:tausum}
\int_{M^3}\big(G_8+\cF_{\rm D8}\wedge G_6\big)=\frac{N^3}{48\pi^3}\,\hstar F^\xi=\frac{N^2}{48\pi^4}\star_7F^\xi=\tau^\xi\star_7F^\xi\,,
\end{equation}
with $\tau^\xi=N^2/48\pi^4$ of \eqref{eq:tauxi}. In the 7d kinetic term, $\tau^\xi$ splits in the ratio \eqref{eq:taugeneral} into $\tau^\xi_{\rm EH}=\tfrac25\tau^\xi$ and $\tau^\xi_{\rm flux}=\tfrac35\tau^\xi$. The Einstein-Hilbert part comes from $G_2$, since $A^\xi$ enters the 11d metric only through $D\phi=d\phi+2\pi C_1$. The flux part comes from the term $-\tfrac12G^{11}_4\wedge\star_{11}G^{11}_4$ of the 11d action. Substituting $G^{11}_4=G_4+D\phi\wedge H_3/2\pi$,
\begin{equation}\label{eq:G11split}
G^{11}_4\wedge\star_{11}G^{11}_4=G_4\wedge\star_{11}G_4+\frac1{(2\pi)^2}\,(D\phi\wedge H_3)\wedge\star_{11}(D\phi\wedge H_3)\,,
\end{equation}
where the cross terms vanish because $D\phi$ is orthogonal to the IIA directions. The two terms reduce to the $G_4$ and $H_3$ kinetic terms in 10d. The $G_8$ term carries $\tfrac25$ of the total, which is $\tau^\xi_{\rm EH}$, since $G_8$ is dual to $G_2$. The $\cF_{\rm D8}\wedge G_6$ term carries $\tfrac35$, which is $\tau^\xi_{\rm flux}$.

\paragraph{The orbifold.}
For $\mathrm{AdS}_7\times S^4/\mathbb Z_k$ the same computation gives \eqref{eq:matchk}. The M-theory background has covering flux $Nk$. Its reduction \eqref{eq:IIAk} differs from \eqref{eq:IIA} by $e^{-\Phi}\to k\,e^{-\Phi}$ and $k$ units of $G_2$ flux, while the string-frame metric and $H_3$ are unchanged. The dilaton does not enter, since $G_8$ and $G_6$ are Hodge duals in the string-frame metric. With $\phi'=k\phi$ and $A^{\tilde\xi}=kA^\xi$, the 11d fields linear in the gauge field are
\begin{equation}
2\pi C_1=k\cA+A^{\tilde\xi}\,,\qquad G^{11}_4\supset Nk\,\frac{F^\xi}{2\pi}\wedge(\omega_{12}+\omega_{34})=N\,\frac{F^{\tilde\xi}}{2\pi}\wedge(\omega_{12}+\omega_{34})\,.
\end{equation}
The IIA fields that enter $G_8$ and $G_6$ are therefore $G_2\supset F^{\tilde\xi}/2\pi$ and $G_4\supset\frac N{32\pi^2}\mu(1-\mu^2)\,F^{\tilde\xi}\wedge\vol(S^2)$, which are those of $k=1$ with $F^\xi\to F^{\tilde\xi}$. Both terms are those of \eqref{eq:tausum} with $F^\xi\to F^{\tilde\xi}$, with the same split, and their sum is $\frac{N^3}{48\pi^3}\hstar F^{\tilde\xi}$. The only change is in converting $\hstar$ to $\star_7$. With covering flux $Nk$, $L_{S^4}^3=\pi Nk$, so $\star_7=\pi Nk\,\hstar$ and
\begin{equation}\label{eq:tausumk}
\int_{M^3}\big(G_8+\cF_{\rm D8}\wedge G_6\big)=\frac{N^2}{48\pi^4k}\star_7F^{\tilde\xi}\,.
\end{equation}
On $S^4/\mathbb Z_k$ the coupling $\tau$ of \eqref{eq:S7} becomes $\tau_k=\frac1k\frac{(Nk)^2}{96\pi^4}$, so that of $A^\xi$ is $2\tau_k$. Since $A^{\tilde\xi}=kA^\xi$, the coupling of $A^{\tilde\xi}$ is $\tau^{\tilde\xi}=2\tau_k/k^2=N^2/48\pi^4k$, so \eqref{eq:tausumk} is $\tau^{\tilde\xi}\star_7F^{\tilde\xi}$.

\subsection{The Freed-Witten D6 potential}\label{app:pot}
The background \eqref{eq:IIAk} has $k$ D6s at the north pole $\mu=1$ and $k$ $\overline{\rm D6}$s at the south pole $\mu=-1$, which source its $G_2$. Its string-frame metric, dilaton and $G_2$ are
\begin{equation}
\begin{gathered}
ds^2_{10}=\pi N\sqrt{1-\mu^2}\Big[4\,ds^2(\mathrm{AdS}_7)+\frac{d\mu^2}{1-\mu^2}+\frac14(1-\mu^2)\,ds^2(S^2)\Big]\,,\\
e^\Phi=\frac{\sqrt{\pi N}}k(1-\mu^2)^{3/4}\,,\qquad G_2=\frac k{4\pi}\vol(S^2)\,.
\end{gathered}
\end{equation}
A probe Freed-Witten D6 or $\overline{\rm D6}$ moves in this background. It fills $D^2\times M^5\subset\mathrm{AdS}_7$ and sits at a point $(\mu,n)$ of $M^3$, with $n\in S^2$ the position on the fiber. We derive its effective action, which reduces to \eqref{eq:pot} at fixed $n$. This action is a kinetic term plus a potential $\mathcal U_\pm(\mu)$, whose two signs correspond to a D6 and a $\overline{\rm D6}$. We compute the DBI and Wess-Zumino terms in turn, and then expand the action around the like-charged pole, whose stack has the same orientation as the probe, to show that the displacement from that pole has $m^2L^2=-8$.

\paragraph{The DBI term.}
When $(\mu,n)$ is constant along the worldvolume, the induced metric is
\begin{equation}
g_7=4\pi N\sqrt{1-\mu^2}\,ds^2(\mathrm{AdS}_7)\,.
\end{equation}
With the D6 tension $(2\pi)^{-6}$,
\begin{equation}\label{eq:DBIpot}
\begin{aligned}
(2\pi)^{-6}e^{-\Phi}\sqrt{g_7}&=(2\pi)^{-6}\,\frac{k}{\sqrt{\pi N}}(1-\mu^2)^{-3/4}\cdot(4\pi N)^{7/2}(1-\mu^2)^{7/4}\sqrt{g_{\mathrm{AdS}_7}}\\
&=\cT(1-\mu^2)\sqrt{g_{\mathrm{AdS}_7}}\,,\qquad \cT=\frac{2kN^3}{\pi^3}\,,
\end{aligned}
\end{equation}
so the DBI term contributes $\cT(1-\mu^2)$ to $\mathcal U_\pm$.

We now let $(\mu,n)$ vary along the worldvolume. The induced metric becomes
\begin{equation}
g_{ab}=\pi N\sqrt{1-\mu^2}\,\Big[4\,g^{\mathrm{AdS}_7}_{ab}+\frac{\partial_a\mu\,\partial_b\mu}{1-\mu^2}+\frac14(1-\mu^2)\,\partial_an\cdot\partial_bn\Big]\,,
\end{equation}
with $g^{\mathrm{AdS}_7}_{ab}$ the unit-radius $\mathrm{AdS}_7$ metric. The first term is $g_7$, and we write $\delta g_{ab}$ for the other two, which contain the derivatives of $\mu$ and $n$. To quadratic order in derivatives,
\begin{equation}
\sqrt{\det g}=\sqrt{g_7}\,\Big(1+\tfrac12g_7^{ab}\,\delta g_{ab}\Big)\,,\qquad g_7^{ab}=\frac{g_{\mathrm{AdS}_7}^{ab}}{4\pi N\sqrt{1-\mu^2}}\,.
\end{equation}
Multiplying by $(2\pi)^{-6}e^{-\Phi}$ and using \eqref{eq:DBIpot}, the DBI term becomes
\begin{equation}\label{eq:DBIfull}
\begin{aligned}
&\cT(1-\mu^2)\Big[1+\frac18\Big(\frac{(\partial\mu)^2}{1-\mu^2}+\frac14(1-\mu^2)\,|\partial n|^2\Big)\Big]\\
&\qquad=\cT(1-\mu^2)+\frac{\cT}{8}\Big[(\partial\mu)^2+\frac14(1-\mu^2)^2\,|\partial n|^2\Big]\,,
\end{aligned}
\end{equation}
with contractions taken with $g_{\mathrm{AdS}_7}^{ab}$. The first term is the DBI term at constant $(\mu,n)$ found above, and the second is the kinetic term.

\paragraph{The Wess-Zumino term.}
The Wess-Zumino term is $\pm2\pi\int_{D^2\times M^5}C_7$, with the sign set by the orientation of the probe. To find $C_7$, we compute $G_8=dC_7=(2\pi)^{-6}\star G_2$ of \eqref{eq:G8G6dual}, using $\star=\Omega^3\star_{\hat g}$ on 2-forms from \eqref{eq:gconf}. In $\hat g$ the volume form of $4\,ds^2(\mathrm{AdS}_7)$ is $2^7\vol(\mathrm{AdS}_7)$, and $\vol(S^2)$ is $\frac4{1-\mu^2}$ times the unit-norm 2-form of the fiber, so, up to orientation,
\begin{equation}
\star\vol(S^2)=\Omega^3\cdot\frac{4}{1-\mu^2}\cdot2^7\vol(\mathrm{AdS}_7)\wedge\frac{d\mu}{\sqrt{1-\mu^2}}=512\,(\pi N)^3\,d\mu\wedge\vol(\mathrm{AdS}_7)\,.
\end{equation}
With $G_2=\frac k{4\pi}\vol(S^2)$, $G_8=(2\pi)^{-6}\cdot\frac k{4\pi}\cdot512(\pi N)^3\,d\mu\wedge\vol(\mathrm{AdS}_7)$, so
\begin{equation}
G_8=\frac{\cT}{\pi}\,d\mu\wedge\vol(\mathrm{AdS}_7)\,,\qquad C_7=\frac{\cT}{\pi}\,\mu\,\vol(\mathrm{AdS}_7)+{\rm const}\,.
\end{equation}
The Wess-Zumino term per unit volume of $\mathrm{AdS}_7$ is therefore $\pm2\cT\mu$, up to a constant. It contains no derivatives of $\mu$ or $n$, so it contributes only to $\mathcal U_\pm$. This contribution is real in Euclidean signature, since $C_7$ has a leg along Euclidean time and is imaginary there, which cancels the factor of $i$ in the Euclidean Wess-Zumino term.

\paragraph{The action.}
Adding the DBI and Wess-Zumino terms, the action is
\begin{equation}\label{eq:potfull}
\begin{aligned}
S&=\int_{D^2\times M^5}\vol(\mathrm{AdS}_7)\,\Big[\frac{\cT}{8}\Big((\partial\mu)^2+\frac14(1-\mu^2)^2\,|\partial n|^2\Big)+\cT(1-\mu^2)\pm2\cT\mu\Big]\\
&=\int_{D^2\times M^5}\vol(\mathrm{AdS}_7)\,\Big[\frac{\cT}{8}\Big((\partial\mu)^2+\frac14(1-\mu^2)^2\,|\partial n|^2\Big)+\mathcal U_\pm(\mu)\Big]\,,
\end{aligned}
\end{equation}
where $\mathcal U_\pm(\mu)=\cT\big[(1-\mu^2)\pm2\mu\big]$ collects the terms without derivatives. At fixed $n$ this is \eqref{eq:pot}. The upper sign is for a D6 and the lower sign for a $\overline{\rm D6}$, since the Wess-Zumino term changes sign with the orientation of the probe. With this assignment, the force $-\partial_\mu\mathcal U_\pm=2\cT(\mu\mp1)$ vanishes at $\mu=1$ for a D6 and at $\mu=-1$ for a $\overline{\rm D6}$, where the probe is mutually BPS with the pole stack.

\paragraph{The displacement from the like-charged pole.}
To find $m^2L^2$, we expand \eqref{eq:potfull} in $x=1\mp\mu$ around the like-charged pole $\mu=\pm1$. In terms of $x$, $\mathcal U_\pm=\cT\big[2-(1\mp\mu)^2\big]=\cT(2-x^2)$. Since $\frac14(1-\mu^2)^2=x^2\big(1+\mathcal O(x)\big)$, the kinetic term becomes $\frac{\cT}8\big[(\partial x)^2+x^2|\partial n|^2\big]$, which is the flat metric of $\mathbb R^3$ in polar coordinates with radius $x$ and direction $n$. In the Cartesian coordinates $y_i=x\,n_i$, the action is
\begin{equation}
S=\int_{D^2\times M^5}\vol(\mathrm{AdS}_7)\,\Big[\frac{\cT}{8}(\partial y)^2+\cT\big(2-|y|^2\big)+\mathcal O(|y|^3)\Big]\,.
\end{equation}
With the canonically normalized $\chi_i=\frac12\sqrt{\cT}\,y_i$, the kinetic term is $\frac12(\partial\chi)^2$ and the potential is $-\cT|y|^2=-4|\chi|^2=\frac12m^2|\chi|^2$ up to a constant. Each component of the $\mathrm{SU}(2)_R$ triplet $\chi_i$ therefore has $m^2L^2=-8$.

This computation neglects the backreaction of $G_0$ in the interior, including the shift of $G_2$ by a term of order $G_0B_2$, which changes the $C_7$ coupling at relative order $G_0N/k$. Similar probe computations, for space-filling D6s in massive $\mathrm{AdS}_7$ backgrounds, appear in \cite{Danielsson:2017max,Apruzzi:2019ecr}.

%=====================================================================
\section{$\mathrm{SO}(5)$ irreps and IIA frames}\label{app:so5}
\subsection{Coadjoint orbit model of Wilson lines}\label{app:1d}
Section~\ref{sec:noncircle} splits $(N,0)$ into the components $(j)_c$ of \eqref{eq:sectors}, with several $\mathrm{SU}(2)_R$ spins $j$ at each $\mathrm{U}(1)_\xi$ charge $c$. Here we find which components occur in $(q,0)$ for any $q$. We first compute $j$ and $c$ classically, for a graviton moving in a plane $P$, and then find the exact spectrum. We then check the energies of the components against the D0 action of section~\ref{sec:1d}. Finally we show that the Berry term \eqref{eq:Berryterm} is the coadjoint orbit action \eqref{eq:BerryCO}, and relate it to the $\mathrm{SO}(5)$ action \eqref{eq:M2WL}.

\paragraph{Classical charges.}
In section~\ref{sec:M2WL}, an M2 with wrapping number $w$ on $S^2_P$ gives the action \eqref{eq:M2WL} with $q_{ab}=Nw\,(J_P)_{ab}$, where $J_P$ is the unit 2-form of the oriented plane $P$. The graviton of section~\ref{sec:graviton}, which carries $q$ units of angular momentum in $P$, has the same action with $Nw$ replaced by $q$, so $q_{ab}=q\,(J_P)_{ab}$ and the weight is $(q,0)$. The coadjoint orbit of $q\,J_P$ is the space of oriented planes $P\subset\mathbb R^5=\mathbb C^2\oplus\mathbb R_{y^5}$. Since $P\cap\mathbb C^2$ contains at least a line, $P$ has an oriented orthonormal basis $(v_1,v_2)$ with $v_1\in\mathbb C^2$ and $v_2=\cos\psi\,v_0+\sin\psi\,\hat y_5$. Here $v_0\in\mathbb C^2$ is a unit vector orthogonal to $v_1$, $\hat y_5$ is the unit vector along $y^5$, and $\psi$ is the tilt of $P$ out of $\mathbb C^2$. Then
\begin{equation}\label{eq:JPsplit}
J_P=v_1\wedge v_2=\omega+\sin\psi\,v_1\wedge\hat y_5\,,\qquad \omega=\cos\psi\,v_1\wedge v_0\in\Lambda^2\mathbb C^2\,.
\end{equation}
The charge $c$ depends only on the self-dual part of $\omega$ and the spin $j$ only on its anti-self-dual part, so we split $\omega$ into the two. With $\mathbb C^2$ oriented by $dy^1\wedge dy^2\wedge dy^3\wedge dy^4$, we write $\omega=\omega^++\omega^-$, where the self-dual part $\omega^+$ lies in $\mathfrak{su}(2)_L$ and the anti-self-dual part $\omega^-$ lies in $\mathfrak{su}(2)_R$. The generator $\xi=J_{12}+J_{34}$ is self-dual, so it lies in $\mathfrak{su}(2)_L$. The generator $\xi'=J_{12}-J_{34}$ of section~\ref{sec:frames} is anti-self-dual, so it lies in $\mathfrak{su}(2)_R$. We take it as the Cartan generator of $\mathrm{SU}(2)_R$, with charges $\pm1$ on the doublet.

To compute $c$ and $j$ we need the norms of these elements in the pairing $\langle X,Y\rangle=\tfrac12X_{ab}Y^{ab}$. The generators have $\|\xi\|=\|\xi'\|=\sqrt2$, and $\omega=\cos\psi\,v_1\wedge v_0$ has $\|\omega\|=\cos\psi$. The two parts of $\omega$ are orthogonal, so $\|\omega^+\|^2+\|\omega^-\|^2=\|\omega\|^2=\cos^2\psi$. Their norms are equal, since $\omega\wedge\omega=0$ for $\omega=\cos\psi\,v_1\wedge v_0$ and
\begin{equation}
\omega\wedge\omega=\omega^+\wedge\omega^++\omega^-\wedge\omega^-=\big(\|\omega^+\|^2-\|\omega^-\|^2\big)\vol(\mathbb R^4)\,.
\end{equation}
Hence $\|\omega^+\|=\|\omega^-\|=\cos\psi/\sqrt2$.
The charge $c$ also depends on the angle between $\omega^+$ and $\xi$, which is the Kähler angle $\theta_K$ of $P$.

The $\mathrm{U}(1)_\xi$ charge $c$ is the pairing of $q\,J_P$ with $\xi$. Similarly, $2j$ is the pairing of $q\,J_P$ with $\xi'$, after an $\mathrm{SU}(2)_R$ rotation of $P$ that aligns $\omega^-$ with $\xi'$. Without this rotation, the pairing with $\xi'$ gives only one component of the $\mathrm{SU}(2)_R$ spin. The term $v_1\wedge\hat y_5$ of \eqref{eq:JPsplit} pairs to zero with both generators. Of the remaining two terms, only $\omega^+$ pairs with $\xi$ and only $\omega^-$ with $\xi'$, so
\begin{equation}\label{eq:cjangles}
\begin{aligned}
c&=q\,\langle J_P,\xi\rangle=q\,\|\omega^+\|\,\|\xi\|\cos\theta_K=q\cos\psi\cos\theta_K\,,\\
2j&=q\,\langle J_P,\xi'\rangle\big|_{\omega^-\parallel\,\xi'}=q\,\|\omega^-\|\,\|\xi'\|=q\cos\psi\,.
\end{aligned}
\end{equation}
The spin is thus fixed by the tilt $\psi$ alone. It is largest, $j=\tfrac q2$, for $P\subset\mathbb C^2$, where $c=q\cos\theta_K$. The same holds for the M2 of section~\ref{sec:M2WL} with $w=1$, for which $q=N$. This M2 wraps $S^2_P=S^4\cap P^\perp$, on which $y^5$ ranges over $[-\cos\psi,\cos\psi]$. Since $\mu=y^5$, the D2 obtained by reducing the M2 along $\xi$ extends between $\mu=\pm\cos\psi=\pm2j/N$.

\paragraph{Exact spectrum.}
The classical $c$ in \eqref{eq:cjangles} is generally not an integer, since a configuration with fixed $P$ is a coherent state that superposes several components $(j)_c$. To find which components occur, we decompose $(q,0)$ under $\mathrm{SO}(4)\cong(\mathrm{SU}(2)_L\times\mathrm{SU}(2)_R)/\mathbb Z_2$ and then under $\mathrm{U}(2)_\xi$. The states of $(q,0)$ are the harmonic polynomials of degree $q$ on $\mathbb R^5$. Under $\mathrm{SO}(4)$ they split into the harmonic polynomials of degree $p$ on $\mathbb R^4$, with each $p=0,1,\dots,q$ occurring once. These form the irrep $\big(\tfrac p2,\tfrac p2\big)$, so the $\mathrm{SU}(2)_R$ spin is $j=\tfrac p2$. The generator $\xi$ has charges $\pm1$ on the doublet of $\mathrm{SU}(2)_L$, so on the spin-$\tfrac p2$ irrep it takes the values $c=-p,-p+2,\dots,p$. Hence
\begin{equation}\label{eq:qbranching}
(q,0)\cong\bigoplus_{2j=0}^{q}\ \bigoplus_{c=-2j,\,-2j+2,\,\dots,\,2j}(j)_c\,,
\end{equation}
which is \eqref{eq:sectors} with $N$ replaced by $q$. The classical values \eqref{eq:cjangles} obey the same bounds, $|c|\le2j\le q$.

\paragraph{Energies.}
We now check that each component has the energy $\Delta=2q$ of the graviton when it is described by D0s. In IIA, $(j)_c$ consists of $|c|$ D0s, or $\overline{\rm D0}$s for $c<0$, in the Landau level $\ell=j-\tfrac{|c|}2$ \cite{Wu:1976ge}. The remaining $q-2j$ units of momentum are motion along $\mu$ (section~\ref{sec:graviton}). For $c\neq0$ the D0 action \eqref{eq:D0DBIexp} gives three contributions. Each D0 has rest energy $2$. The kinetic term on the fiber gives a spacing between Landau levels that approaches $4$ at large $|c|$. The oscillation along $\mu$ has frequency $2$. The sum is
\begin{equation}\label{eq:Ejc}
E=2|c|+4\ell+2(q-2j)=2q\,,
\end{equation}
at leading order in $(q-|c|)/|c|$ and up to a zero-point energy common to every component.

\paragraph{The Berry term as a coadjoint orbit action.}
It remains to show that the Berry term \eqref{eq:Berryterm}, which is part of the D0 action \eqref{eq:D0action}, is the coadjoint orbit action \eqref{eq:BerryCO}. We first recall how it arises from the Hopf fibration. We write $u=e^{i\phi}s(n)\in S^3$, where $s(n)=\big(\cos\tfrac\alpha2,\sin\tfrac\alpha2\,e^{i\beta}\big)$ is the section of \eqref{eq:adapted}, and gauge $\mathrm{U}(2)_\xi$ with $Du=du+i(A^\xi+A^iT_i)u$. Then
\begin{equation}\label{eq:gaugedHopf}
|Du|^2=(D\phi)^2+\tfrac14|Dn|^2\,,\qquad D\phi=-i\bar u\,Du=d\phi+\cA(n)+A^\xi+\tfrac12n_iA^i\,,
\end{equation}
since $\bar uT_iu=\tfrac12n_i$. The terms of $D\phi$ other than $d\phi$ are $2\pi C_1$ of \eqref{eq:IIA}, and their integral over $M^1$ is the D0 action \eqref{eq:D0action}.

Of these terms, $A^\xi$ is the $\mathrm{U}(1)_\xi$ part, which for $q$ D0s gives the $\mathrm{U}(1)_\xi$ Wilson line of charge $q$. The remaining terms, $\cA(n)+\tfrac12n_iA^i$, are the $\mathrm{SU}(2)_R$ part, which is the integrand of the Berry term. We take $n_0=(0,0,1)$ in \eqref{eq:BerryCO}, so that $\chi\in\mathrm{SU}(2)$ and $n$ are related by $n\cdot\sigma=\chi\sigma_3\chi^{-1}$. With $d_A\chi=d\chi+iA^iT_i\chi$ and $\langle\sigma_3,X\rangle=-i\,{\rm tr}(\sigma_3X)$, the claim \eqref{eq:BerryCO} becomes
\begin{equation}\label{eq:KK}
\cA(n)+\tfrac12n_iA^i=\tfrac12\big\langle\sigma_3,\chi^{-1}d_A\chi\big\rangle
\end{equation}
up to a total derivative. To evaluate the right-hand side we expand the Maurer-Cartan form as $\chi^{-1}d\chi=-i\omega^aT_a$, with $T_a=\tfrac12\sigma_a$. The Maurer-Cartan equation, and $\omega^3$ in Euler angles, are
\begin{equation}\label{eq:MCeuler}
d\omega^a=-\frac12\epsilon^a{}_{bc}\,\omega^b\wedge\omega^c\,,\qquad \chi=e^{-i\beta\sigma_3/2}e^{-i\alpha\sigma_2/2}e^{-i\gamma\sigma_3/2}\,,\qquad \omega^3=d\gamma+\cos\alpha\,d\beta\,.
\end{equation}
We first match the two terms of \eqref{eq:KK} in turn, and then use the curvature of $\cA$ to quantize $q$.
\begin{itemize}
\item \textbf{Berry connection.} At $A^i=0$ the right-hand side of \eqref{eq:KK} is $\tfrac12\langle\sigma_3,\chi^{-1}d\chi\rangle=-\tfrac12\omega^3$. The angles $\alpha,\beta$ are those of $n=(\sin\alpha\cos\beta,\sin\alpha\sin\beta,\cos\alpha)$, while $\gamma$ drops out of $n$ and has to be chosen. For $\gamma=-\beta$ we get $\tfrac12(1-\cos\alpha)\,d\beta=\cA(n)$, which is regular at the north pole. For $\gamma=\beta$ we get $-\tfrac12(1+\cos\alpha)\,d\beta$, which is regular at the south pole and differs from $\cA$ by $d\beta$. In general, $\chi\to\chi e^{i\theta\sigma_3}$ leaves $n$ fixed and shifts $-\tfrac12\omega^3$ by $d\theta$, so $-\tfrac12\omega^3$ is a connection on the Hopf bundle $\mathrm{SU}(2)\to S^2$.
\item \textbf{Zeeman term.} The part of the right-hand side linear in $A^i$ follows from the cyclicity of the trace and $\chi\sigma_3\chi^{-1}=n_j\sigma_j$,
\begin{equation}
\frac12\big\langle\sigma_3,i\chi^{-1}A^iT_i\chi\big\rangle=\frac12{\rm tr}\big(\chi\sigma_3\chi^{-1}A^iT_i\big)=\frac12n_iA^i\,.
\end{equation}
\item \textbf{Curvature.} The Maurer-Cartan equation gives $d\omega^3=-\omega^1\wedge\omega^2$, so $d\cA=\tfrac12\,\omega^1\wedge\omega^2=\tfrac12\vol(S^2)$, with flux $2\pi$. The Berry term is $q$ times \eqref{eq:KK}, and single-valuedness of $e^{iq\int\cA}$ requires $q\in\mathbb Z$, which gives spin $\tfrac q2$.
\end{itemize}
The left action $\chi\to g\chi$ is the $\mathrm{SU}(2)_R$ symmetry, gauged by $d_A$. The right action of the stabilizer of $\sigma_3$ changes the action only by a total derivative, so it is a redundancy.

Quantizing the Berry term \eqref{eq:Berryterm} gives a Hilbert space of dimension $q+1$, which is the spin-$\tfrac q2$ irrep of $\mathrm{SU}(2)_R$. It is spanned by the monopole harmonics of lowest angular momentum \cite{Wu:1976ge}. These are the monomials $z_1^az_2^{q-a}$ with $a=0,\dots,q$, where $(z_1,z_2)$ are the coordinates \eqref{eq:adapted} of $\mathbb C^2$. Each monomial is an eigenstate of $T_3$ with eigenvalue $a-\tfrac q2$. The path integral over $\chi$ is the trace over this Hilbert space, ${\rm Tr}_{q/2}P\exp(i\int A^iT_i)$.

We now relate this $\mathrm{SU}(2)_R$ action to the $\mathrm{SO}(5)$ action \eqref{eq:M2WL} with $q_{ab}=q\,(J_P)_{ab}$, in which $\chi$ rotates $P$ over all planes in $\mathbb R^5$. We first take $P$ to be a holomorphic line, for which $c=q$, and restrict $\chi$ to the $\mathrm{U}(2)_\xi$ that maps holomorphic lines to holomorphic lines. The $\mathrm{U}(1)_\xi$ factor of $\chi$ contributes $q\int A^\xi$ up to a total derivative, and the $\mathrm{SU}(2)_R$ factor contributes $q$ times the integral of \eqref{eq:KK}. Their sum is $q$ times the D0 action \eqref{eq:D0action}.

For a general $\chi\in\mathrm{SO}(5)$, the charge $c$ and the spin $j$ of \eqref{eq:cjangles} also vary. A generic plane is specified by the values of $c$ and $j$, together with an element $e^{\phi\xi}g$ of $\mathrm{U}(2)_\xi$ that rotates a reference plane with these values into it, where $g\in\mathrm{SU}(2)_R$. These are the six coordinates of the coadjoint orbit. We choose each reference plane with $\omega^-$ aligned with $\xi'$. As $c$ and $j$ vary, the reference plane also rotates, by an element $h$ of $\mathrm{SO}(5)$, which adds the pairing of $dh\,h^{-1}$ with $q\,J_P$ of the reference plane to the action. This pairing vanishes for the reference planes that $h=e^{\frac12\theta_K(J_{13}-J_{24})}e^{\psi J_{25}}$ gives from the $(y^1,y^2)$ plane, which we use. For $\chi=e^{\phi\,\xi}g$, since $\xi$ commutes with $g$,
\begin{equation}\label{eq:MCfactor}
\chi^{-1}d_A\chi=(d\phi+A^\xi)\,\xi+g^{-1}d_Ag\,.
\end{equation}
We pair this with $q\,J_P$ of the reference plane. The pairing with $\xi$ is $c$, and the pairing with $g^{-1}d_Ag$ involves only $\omega^-=\tfrac jq\,\xi'$. Up to total derivatives, this gives
\begin{equation}\label{eq:orbitcoords}
S=\int c\,\big(d\phi+A^\xi\big)+\int j\,\big\langle\sigma_3,g^{-1}d_Ag\big\rangle\,.
\end{equation}
The angle $\phi$ appears only through $d\phi$, so its conjugate momentum $c$ is conserved. At fixed $c$ the term $c\int d\phi$ is a total derivative, and what remains is
\begin{equation}\label{eq:reduced1d}
S_c=c\int A^\xi+\int j\,\big\langle\sigma_3,g^{-1}d_Ag\big\rangle\,.
\end{equation}
The second term is the $\mathrm{SU}(2)_R$ orbit action with $\tfrac q2$ replaced by the variable $j$, which ranges over $[\tfrac{|c|}2,\tfrac q2]$ by \eqref{eq:cjangles}.

The allowed values of $j$ follow from $e^{\pi\xi}=e^{\pi\xi'}$, since both act as $-1$ on $\mathbb C^2$. On a state with charge $c$ and spin $j$ the first acts as $(-1)^c$ and the second as $(-1)^{2j}$, so $j-\tfrac{|c|}2\in\mathbb Z$, in agreement with \eqref{eq:qbranching}. For $c=q$ the only value is $j=\tfrac q2$, and $S_c$ is $q$ times \eqref{eq:D0action}, as found above.

\subsection{Two IIA frames generate $\mathfrak{so}(5)$}\label{app:frames}
Section~\ref{sec:frames} states that the symmetries manifest in two IIA frames generate all of $\mathfrak{so}(5)$ if and only if the two frames have different axes. We prove this here. Let $\xi$ be the Killing vector of the first frame and $\eta$ that of the second, which is $\xi'$ in section~\ref{sec:frames}. We write $\eta$ here since $\xi'$ denotes $J_{12}-J_{34}$ elsewhere in the paper. Their axes are the unit vectors $a$ and $b$ in $\mathbb{R}^5$, defined up to sign, which $\xi$ and $\eta$ leave fixed.

\paragraph{Same axis.}
If $b=\pm a$, every element of $\mathfrak{u}(2)_\xi$ and $\mathfrak{u}(2)_\eta$ leaves $a$ fixed, since an element commuting with $\xi$ or $\eta$ preserves its kernel, which is the axis. Both therefore lie in the $\mathfrak{so}(4)$ that fixes $a$, and so do all their commutators. The two frames then do not generate $\mathfrak{so}(5)$.

\paragraph{Different axes.}
Let $b\neq\pm a$, and let $S$ be the span of $\mathfrak{u}(2)_\xi$, $\mathfrak{u}(2)_\eta$ and all repeated commutators of $\mathfrak{u}(2)_\eta$ with $\mathfrak{u}(2)_\xi$. By construction, $S$ is invariant under commutators with $\mathfrak{u}(2)_\xi$. By \eqref{eq:branching}, $\mathfrak{so}(5)$ splits under $\mathfrak{u}(2)_\xi$ into
\begin{equation}\label{eq:framesplit}
\mathfrak{so}(5)=\mathfrak{u}(2)_\xi\oplus\mathfrak{m}_1\oplus\mathfrak{m}_2\,,\qquad \mathfrak{m}_1=\mathbf{1}_{\pm2}\,,\qquad \mathfrak{m}_2=\mathbf{2}_{\pm1}\,.
\end{equation}
The real spaces $\mathfrak{m}_1$ and $\mathfrak{m}_2$ are irreducible and inequivalent, so $S$ contains each of them either entirely or not at all. It contains $\mathfrak{m}_i$ if some element of $\mathfrak{u}(2)_\eta$ has a component along $\mathfrak{m}_i$. We check this for each.
\begin{itemize}
\item \textbf{$\boldsymbol{\mathfrak{m}_2}$.} The elements of $\mathfrak{so}(5)$ with no component along $\mathfrak{m}_2$ are those that leave $a$ fixed. Since $\eta$ leaves only its own axis fixed, it moves $a$, so it has a component along $\mathfrak{m}_2$.
\item \textbf{$\boldsymbol{\mathfrak{m}_1}$.} We write $b=\cos\vartheta\,a+\sin\vartheta\,u_1$, where $u_1$ is a unit vector orthogonal to $a$ and $\cos\vartheta\neq\pm1$. Up to normalization, any element of $\mathfrak{m}_1$ can be written as
\begin{equation}\label{eq:framesJ}
J=u_1\wedge u_2+u_3\wedge u_4\,,
\end{equation}
with $(u_1,u_2,u_3,u_4)$ an orthonormal basis of the 4-space orthogonal to $a$. The 4-space orthogonal to $b$ has the orthonormal basis $(v_1,u_2,u_3,u_4)$ with $v_1=\cos\vartheta\,u_1-\sin\vartheta\,a$, and on it $J$ restricts to
\begin{equation}\label{eq:framesJm}
J\big|_{b^\perp}=\cos\vartheta\,v_1\wedge u_2+u_3\wedge u_4=\frac{1+\cos\vartheta}2\,\big(v_1\wedge u_2+u_3\wedge u_4\big)-\frac{1-\cos\vartheta}2\,\big(v_1\wedge u_2-u_3\wedge u_4\big)\,.
\end{equation}
The two terms are the self-dual and anti-self-dual parts of $J|_{b^\perp}$, and both are nonzero. One of these two parts lies in the $\mathfrak{su}(2)\subset\mathfrak{u}(2)_\eta$ that commutes with $\eta$, so $J$ is not orthogonal to $\mathfrak{u}(2)_\eta$. Since the split \eqref{eq:framesplit} is orthogonal, $\mathfrak{u}(2)_\eta$ therefore has a component along $\mathfrak{m}_1$.
\end{itemize}
Therefore $S=\mathfrak{so}(5)$, so the two frames generate all of $\mathfrak{so}(5)$.

%=====================================================================

\section{M-theory giant graviton and the D2 bubble}\label{app:giant}

We derive the energy \eqref{eq:giantE} of the M2 giant and the split \eqref{eq:11dsplit} of its momentum, following section~3.1 of \cite{McGreevy:2000cw} in our conventions. We then locate the giant on the fibers $S^2_\mu$ and compute the $H_3$ flux \eqref{eq:enclosedflux} enclosed by the D2 bubble.

\subsection{The M2 probe}\label{app:giantM2}
The M2 giant sits at the center of global $\mathrm{AdS}_7$ and wraps a 2-sphere of radius $rL_{S^4}$ in $S^4$, whose center moves on a circle in the plane $P$ (section~\ref{sec:myers}). From its Lagrangian we compute the angular momentum $q$ of this motion and the energy $E$. Minimizing $E$ at fixed $q$ then determines $r$.

\paragraph{Conventions.}
We work in Lorentzian signature, in which the giant rotates with real angular velocity $\dot\phi$. The momentum in the Euclidean conventions of the main text is $q=i\,\partial\mathcal L_E/\partial\dot\phi$ with $\mathcal L_E=-\mathcal L|_{\dot\phi\to i\dot\phi}$. Energies are conjugate to proper time $T$ at the center of $\mathrm{AdS}_7$, so $\Delta=EL_{\mathrm{AdS}_7}$ with $L_{\mathrm{AdS}_7}=2L_{S^4}$. The M2 has tension $T_{\rm M2}=(2\pi)^{-2}$ and couples through $2\pi\int C_3$, with $G_4=dC_3=NV_4$ and $\int_{S^4}V_4=1$. With $L_{S^4}^3=\pi N$ of \eqref{eq:bg11},
\begin{equation}\label{eq:TM2N}
T_{\rm M2}\cdot4\pi L_{S^4}^3=N\,.
\end{equation}
To compare with \cite{McGreevy:2000cw}, their sphere radius $R$ is our $L_{S^4}$, their brane radius $r$ is our $rL_{S^4}$ and their angular momentum $L$ is our $q$. Their flux density $B$, with $\Omega_4BR^4=2\pi N$, is $2\pi G_4$, so their coupling $\int C$ is our $2\pi\int C_3$.

\paragraph{The embedding.}
We take $P=(y^1,y^2)$ and parametrize the unit $S^4\subset\mathbb C\oplus\mathbb R^3$ by $z_1=\sqrt{1-\rho^2}\,e^{i\phi}$ and $(z_2,y^5)\in\mathbb R^3$ with $|z_2|^2+(y^5)^2=\rho^2$. The M2 wraps the 2-sphere $\rho=r$ and rotates with $\phi(T)$. The volume element is $\rho^2\,d\rho\wedge d\Omega_2\wedge d\phi$, with total volume $8\pi^2/3$, so
\begin{equation}
V_4=\frac{3}{8\pi^2}\,\rho^2\,d\rho\wedge d\Omega_2\wedge d\phi\,.
\end{equation}

\paragraph{The DBI term.}
Since $z_1$ moves on a circle of radius $\sqrt{1-r^2}$, the induced metric is $g_{TT}=-1+L_{S^4}^2(1-r^2)\dot\phi^2$ along $T$ and $L_{S^4}^2r^2\,d\Omega_2^2$ on the 2-sphere. With \eqref{eq:TM2N},
\begin{equation}
\mathcal L_{\rm DBI}=-T_{\rm M2}\,4\pi L_{S^4}^2r^2\sqrt{1-L_{S^4}^2(1-r^2)\dot\phi^2}=-\frac{Nr^2}{L_{S^4}}\sqrt{1-L_{S^4}^2(1-r^2)\dot\phi^2}\,.
\end{equation}

\paragraph{The Wess-Zumino term.}
The potential
\begin{equation}
C_3=\frac{N}{8\pi^2}\,\rho^3\,d\Omega_2\wedge d\phi
\end{equation}
satisfies $dC_3=NV_4$. It is regular at $\rho=0$, where the 2-sphere shrinks, which fixes the constant that could be added to $\rho^3$. Its pullback to the M2 gives $2\pi\int C_3=Nr^3\int d\phi$, so $\mathcal L_{\rm WZ}=Nr^3\dot\phi$.

\paragraph{The momentum and the energy.}
Every point of the 2-sphere moves with speed $L_{S^4}\sqrt{1-r^2}\,\dot\phi$, so the Lorentz factor is
\begin{equation}\label{eq:giantgamma}
\gamma=\frac1{\sqrt{1-L_{S^4}^2(1-r^2)\,\dot\phi^2}}\,,\qquad \mathcal L_{\rm DBI}=-\frac{Nr^2}{L_{S^4}\,\gamma}\,.
\end{equation}
The momentum conjugate to $\phi$ splits as
\begin{equation}
q=\frac{\partial\mathcal L}{\partial\dot\phi}=q_{\rm DBI}+q_{\rm WZ}\,,\qquad q_{\rm DBI}=Nr^2(1-r^2)\,\gamma\,L_{S^4}\dot\phi\,,\qquad q_{\rm WZ}=Nr^3\,,
\end{equation}
which is \eqref{eq:11dsplit}. The energy is $E=q\dot\phi-\mathcal L$, which splits into a DBI and a Wess-Zumino part,
\begin{equation}
E=\big(q_{\rm DBI}\dot\phi-\mathcal L_{\rm DBI}\big)+\big(q_{\rm WZ}\dot\phi-\mathcal L_{\rm WZ}\big)\,.
\end{equation}
The second part vanishes, since $\mathcal L_{\rm WZ}=q_{\rm WZ}\dot\phi$. In the first part we use $L_{S^4}^2(1-r^2)\,\dot\phi^2=1-\gamma^{-2}$, which gives
\begin{equation}
E=\frac{Nr^2}{L_{S^4}}\Big[\gamma\big(1-\gamma^{-2}\big)+\gamma^{-1}\Big]=\frac{Nr^2}{L_{S^4}}\,\gamma\,.
\end{equation}
To write $E$ in terms of the momentum, we use $q_{\rm DBI}^2=N^2r^4(1-r^2)(\gamma^2-1)$, which gives
\begin{equation}
E=\frac1{L_{S^4}}\sqrt{N^2r^4+\frac{q_{\rm DBI}^2}{1-r^2}}\,.
\end{equation}
With $q_{\rm DBI}=q-Nr^3$ this is \eqref{eq:giantE}, which is eq.~(3.25) of \cite{McGreevy:2000cw}.

\paragraph{The radius.}
The energy depends on $r$, and the giant sits at a minimum of $E$ at fixed $q$. To find the minima, we differentiate the square of \eqref{eq:giantE} with respect to $r$, which gives \cite[eq.~(3.26)]{McGreevy:2000cw}
\begin{equation}
\frac{d(E^2)}{dr}=\frac{2r\,(q-Nr)(q-2Nr+Nr^3)}{L_{S^4}^2(1-r^2)^2}\,.
\end{equation}
For $q<N$ this vanishes at three radii, which are $r=0$, $r=q/N$ and the radius $r_*$ at which $q-2Nr+Nr^3=0$. The last lies between the other two, since $q-2Nr+Nr^3$ is positive at $r=0$ and negative at $r=q/N$. The energy increases from $r=0$ to $r_*$, decreases from $r_*$ to $q/N$, and increases again beyond $q/N$. It therefore has minima at $r=0$ and $r=q/N$, separated by a maximum at $r_*$. The minimum at $r=q/N$ is the giant. There $E=q/L_{S^4}$, so $\Delta=2q$. Moreover $L_{S^4}\dot\phi=1$, so the giant moves around the origin of $P$ with speed $\sqrt{1-r^2}$. At $q=N$ the radius is $r=1$, and the circle $|z_1|=\sqrt{1-r^2}$ shrinks to a point. The M2 is then at rest, so $q_{\rm DBI}=0$ and all of the momentum is $q_{\rm WZ}=N$. This maximal giant is also stable \cite{McGreevy:2000cw}. For $q=N$ the energy decreases from $r_*=\tfrac12(\sqrt5-1)$ to $r=1$, which is the largest possible radius, so $r=1$ is a minimum of $E$.

\subsection{The D2 bubble}\label{app:bubble}
Reducing the giant along $\xi$ gives the D2 bubble of section~\ref{sec:myers}, which encloses a region $V^3$ of $M^3$. We now find $V^3$ and integrate $H_3$ over it, which gives the Wess-Zumino share $q_{\rm WZ}=-\int_{V^3}H_3$ of the charge.

\paragraph{The region $V^3$.}
At each $\mu\in[-1,1]$, $M^3$ contains the 2-sphere $S^2_\mu$, whose points are labeled by the unit vector $n$ with polar angles $(\alpha,\beta)$ of \eqref{eq:adapted}. In terms of $z_1$ and $z_2$,
\begin{equation}\label{eq:cosalpha}
\cos\alpha=\frac{|z_1|^2-|z_2|^2}{1-\mu^2}\,.
\end{equation}
We keep $P=(y^1,y^2)$, for which the Berry point $m$ of \eqref{eq:F1action} is $n=(0,0,1)$, at $\alpha=0$. Every other complex line is related to this one by the $\mathrm{U}(2)_\xi$ symmetry.

The giant of radius $r$ consists of points with $|z_1|^2=1-r^2$ and $|z_2|^2=r^2-\mu^2$, where $\mu=y^5$ ranges over $[-r,r]$. By \eqref{eq:cosalpha}, all its points at a given $\mu$ have the same $\alpha$, which we call $\alpha_b(\mu)$. The D2 bubble therefore meets $S^2_\mu$ in a circle around $m$, with
\begin{equation}\label{eq:capedge}
1-\cos\alpha_b(\mu)=\frac{2(r^2-\mu^2)}{1-\mu^2}\,,\qquad |\mu|\le r\,.
\end{equation}
The region $V^3$ consists of the insides of these circles, which are the caps $\alpha\le\alpha_b(\mu)$. As $r\to1$, $\cos\alpha_b\to-1$ for every $|\mu|<1$, so the caps grow to cover each $S^2_\mu$ except the point $n=-m$.

\paragraph{The reduction along $S^1_m$.}
The region $V^3$ is invariant under the circle $S^1_m$ that rotates each $S^2_\mu$ about $m$, so it is determined by its image in the two-dimensional quotient $M^3/S^1_m$, which is shown in figure~\ref{fig:slice}. We use the coordinates $\mu$ and $x=(1-\mu^2)\cos\alpha$ on this quotient, with $|x|\le1-\mu^2$. The right edge $x=1-\mu^2$ is the arc $n=m$, and the left edge $x=-(1-\mu^2)$ is the arc $n=-m$. By \eqref{eq:capedge}, the D2 bubble reduces to the curve
\begin{equation}\label{eq:bubble}
x_b(\mu)=1-2r^2+\mu^2\,,\qquad |\mu|\le r\,,
\end{equation}
and $V^3$ reduces to the region between this curve and the right edge.

\paragraph{The enclosed flux.}
The orientation of $V^3$ is fixed by $\partial V^3=\Sigma^2$, where $\Sigma^2$ has the orientation $d\Omega_2$ of the 2-sphere wrapped by the M2. This gives $V^3$ the orientation of $d\rho\wedge d\Omega_2$. Since $d\rho\wedge d\Omega_2\wedge d\phi$ and $d\mu\wedge\vol(S^2)\wedge d\phi$ both have the orientation of $S^4$, $V^3$ is oriented by $+d\mu\wedge\vol(S^2)$.\footnote{This is opposite to the orientation $-d\mu\wedge\vol(S^2)$ of $M^3$ in section~\ref{sec:IIA}, which is defined by writing the orientation of $S^4$ with $d\phi$ first, as $-d\phi\wedge d\mu\wedge\vol(S^2)$. Hence $\int_{M^3}H_3=N$, while $\int_{V^3}H_3$ is negative.} We integrate $H_3=-\frac{3N}{16\pi}(1-\mu^2)\,d\mu\wedge\vol(S^2)$ of \eqref{eq:IIA}. The cap at height $\mu$ has solid angle $2\pi(1-\cos\alpha_b)$, so with \eqref{eq:capedge}
\begin{equation}
\int_{V^3}H_3=-\frac{3N}{16\pi}\int_{-r}^{r}(1-\mu^2)\,2\pi\big(1-\cos\alpha_b\big)\,d\mu=-\frac{3N}{4}\int_{-r}^{r}(r^2-\mu^2)\,d\mu=-N\,r^3\,.
\end{equation}
This is \eqref{eq:enclosedflux}, and it gives $q_{\rm WZ}=Nr^3$, in agreement with the 11d result of section~\ref{app:giantM2}.

%=====================================================================
\section{KK8 action from M9}
\label{app:KK8}
We derive the action and the operator of the hanging KK8 of sections~\ref{sec:KK8} and~\ref{sec:M9}. We first fix the conventions (section~\ref{kk:conv}). We then lift the D8 action to the M9 (section~\ref{kk:M9}) and show in 11d that the M9 couples to the Page charge \eqref{eq:P11} (section~\ref{kk:check11}). Reducing the M9 along $\xi$ gives the KK8 action (section~\ref{kk:kin}), which we compare with that of \cite{Eyras:1999at} (section~\ref{kk:EL}). Finally we find the operator that this action gives (section~\ref{kk:xiframe}), and check the field strengths that enter it against the gauge transformations of \cite{Eyras:1998hn} (section~\ref{kk:EJL}).

\subsection{Conventions}\label{kk:conv}
We keep the units and flux normalizations of section~\ref{sec:setup}, and we reduce to IIA with the background \eqref{eq:IIA} and the orientations of section~\ref{sec:IIA}. Following section~\ref{sec:KK8}, we write $\iota_v=2\pi\,i_v$ for a Killing vector $v$, where $i_v$ is the interior product. Throughout this appendix we work in Euclidean signature, and the IIA potentials obey $G_n=dC_{n-1}+H_3\wedge C_{n-3}$.

\paragraph{The coordinates.}
We use the adapted coordinates \eqref{eq:adapted}, in which $\alpha$ and $\beta$ are the polar and azimuthal angles of $n$. The Killing vector $\xi'=J_{12}-J_{34}$ of section~\ref{sec:KK8} rotates $n$ about a fixed axis, whose direction is the unit vector $e$. Since $\xi'$ shifts $\beta$ and leaves $\alpha$ fixed, this is the third axis, so $e=(0,0,1)$ and $n\cdot e=\cos\alpha$. Following section~\ref{sec:IIA}, $S^4$ is oriented by $-d\phi\wedge d\mu\wedge d\alpha\wedge d\beta$ and $M^3$ by $-d\mu\wedge d\alpha\wedge d\beta$.

In the coordinates $(\phi,\mu,\alpha,\beta)$ of \eqref{eq:adapted}, $\xi'=\partial_\phi-2\partial_\beta$ has a component along the M-theory circle, which is generated by $\xi=\partial_\phi$. When we reduce along $\xi$, we want $\xi'$ to act only on the coordinates of $M^3$. We therefore replace $\phi$ by $\tilde\phi=\phi+\tfrac12\beta=\tfrac12\arg(z_1z_2)$, which is invariant under $\xi'$ because $\xi'$ rotates $z_1$ and $z_2$ by opposite phases. In the coordinates $(\tilde\phi,\mu,\alpha,\beta)$ we have $\xi=\partial_{\tilde\phi}$ and $\xi'=-2\partial_\beta$.

This redefinition changes $C_1$. The 1-form $d\phi+\cA$ on $S^4$ does not depend on the choice of coordinates, and in terms of $\tilde\phi$ it is $d\tilde\phi+\cA-\tfrac12d\beta$. Hence $2\pi C_1=\cA$ is replaced by
\begin{equation}\label{eq:C1shift}
2\pi C_1=\cA-\tfrac12d\beta=-\tfrac12\cos\alpha\,d\beta\,.
\end{equation}
If the shift by $-\tfrac12d\beta$ were a gauge transformation, it would have no physical effect. It is not one, since its holonomy around the $\beta$-circle is $e^{-\frac i2\oint d\beta}=-1$. Correspondingly, on small circles around $\alpha=0$ and $\alpha=\pi$, \eqref{eq:C1shift} has $\oint2\pi C_1=\mp\pi$, which is a Dirac string of half strength that a D0 of odd charge would detect. The resolution is that $\tilde\phi$ is not single-valued on these circles either. At fixed $\phi$, it shifts by $\pi$ when $\beta$ goes around once, so the coordinates are identified as
\begin{equation}\label{eq:phitilde}
(\tilde\phi,\beta)\sim(\tilde\phi+\pi,\beta+2\pi)\,.
\end{equation}
Adding this shift to $\oint2\pi C_1$ gives $-\pi+\pi=0$ at $\alpha=0$ and $\pi+\pi=2\pi$ at $\alpha=\pi$. Both are trivial holonomies, so the half-strength strings are not physical. From here on we write $\phi$ for $\tilde\phi$.

\paragraph{The reduction along $\xi$.}
In sections~\ref{sec:IIA}, \ref{sec:D8} and~\ref{sec:KK8} the IIA fields were defined such that
\begin{equation}\label{eq:IIAsigns}
G^{11}_4=G_4+\frac{D\phi}{2\pi}\wedge H_3\,,\qquad dG_6=-H_3\wedge G_4\,,\qquad dH_7=G_2\wedge G_6-\frac12G_4\wedge G_4\,,
\end{equation}
with $D\phi=d\phi+2\pi C_1$. For the 11d fields to agree with these relations, and to obey $dC^{11}_3=G^{11}_4$ and the field equation $dG^{11}_7=\tfrac12G^{11}_4\wedge G^{11}_4$, we must write
\begin{equation}\label{eq:C3red}
\begin{gathered}
g_{11}=e^{-2\Phi/3}g_{10}+e^{4\Phi/3}(D\phi)^2\,,\\
C^{11}_3=C_3+\frac{s_1}{2\pi}B_2\wedge d\phi\,,\qquad G^{11}_7=s_2\,\frac{D\phi}{2\pi}\wedge G_6+s_3\,H_7\,,
\end{gathered}
\end{equation}
with $s_1=-1$, $s_2=1$ and $s_3=-1$.

\paragraph{The background.}
The KK8 of section~\ref{sec:KK8} is defined with the Killing vector $k$ of $M^3$, which rotates the $S^2$ with unit vector $n$ about $e$ and has orbits of period $2\pi$. It is related to $\xi'$ by the reduction along $\xi$, under which $\xi'$ projects to $2k$. Since $\xi'=-2\partial_\beta$ in our coordinates, $k=-\partial_\beta$.

We now evaluate the contractions of $C_1$ and $B_2$ with $k$ on the background \eqref{eq:IIA}. For $B_2$ we choose the gauge
\begin{equation}\label{eq:B2gauge}
B_2=-\frac{3N}{16\pi}\Big(c+\mu-\frac13\mu^3\Big)\vol(S^2)\,,
\end{equation}
which is invariant under $k$ and gives the $H_3$ of \eqref{eq:IIA} for any constant $c$. With $C_1$ of \eqref{eq:C1shift}, we then have
\begin{equation}\label{eq:kdata}
\iota_kC_1=\tfrac12\cos\alpha\,,\qquad \iota_kB_2=\tfrac{3N}8\big(c+\mu-\tfrac13\mu^3\big)\,d\cos\alpha\,.
\end{equation}

The KK8 wraps the disk $D_{e}=M^3/S^1_{e}$ of section~\ref{sec:KK8}, whose points are the orbits of $k$ and whose coordinates are $(\mu,\alpha)$. We therefore need to relate integrals over $D_{e}$ to integrals over $M^3$. Let $Y_8=\rho_5\wedge y_3$ be invariant under $k$, with $\rho_5$ on $\mathrm{AdS}_7$ and $y_3$ on $M^3$. The integral of $y_3$ over $\beta$ gives a factor $2\pi$, which is the factor contained in $\iota_k=2\pi\,i_k$. We orient $D_{e}$ by $d\alpha\wedge d\mu$, so that there is no relative sign in
\begin{equation}\label{eq:Deorient}
\int_{M^5\times D_{e}}\iota_kY_8=\int_{M^5\times M^3}Y_8\,.
\end{equation}
For a 3-form on $M^3$ alone, $\iota_k$ does not pass through the 5-form $\rho_5$, which changes the sign. With $\int_{M^3}H_3=N$, this gives
\begin{equation}\label{eq:DeH3}
\int_{D_{e}}\iota_kH_3=-N\,.
\end{equation}

\subsection{The lift of the D8 action}\label{kk:M9}
Following section~\ref{sec:M9}, the action of the M9 with Killing vector $\zeta$ is the D8 action of the $\zeta$-frame, written in 11d fields \cite{Sato:1999bu}. The $\zeta$-frame is the IIA reduction along $\zeta$, and its fields carry the label $\zeta$. The orbits of $\zeta$ have period $2\pi$, and all fields are invariant under $\zeta$. The M9 gauge field $\hat b$ is the lift of the worldvolume gauge field $a$ of the D8. We now substitute the 11d fields in the kinetic term and in the Wess-Zumino term in turn.

\paragraph{The kinetic term.}
In the $\zeta$-frame the metric \eqref{eq:C3red} is $g_{11}=e^{-2\Phi_\zeta/3}g_\zeta+e^{4\Phi_\zeta/3}D\phi_\zeta^2$, with $D\phi_\zeta=d\phi_\zeta+2\pi C^\zeta_1$ and $D\phi_\zeta(\zeta)=1$. With $\zeta^\flat=g_{11}(\zeta,\cdot)$,
\begin{equation}\label{eq:kk-Pi}
|\zeta|=e^{2\Phi_\zeta/3},\qquad \Pi\equiv g_{11}-\frac{\zeta^\flat\zeta^\flat}{|\zeta|^2}=e^{-2\Phi_\zeta/3}g_\zeta .
\end{equation}
The D8 kinetic term is $(2\pi)^{-8}\int e^{-\Phi_\zeta}\sqrt{\det(g_\zeta+4\pi^2\cF_{\rm D8})}$, with $\cF_{\rm D8}=d\hat b+B_\zeta$. Substituting $g_\zeta=|\zeta|\,\Pi$, $e^{-\Phi_\zeta}=|\zeta|^{-3/2}$ and $B_\zeta=-\iota_\zeta C^{11}_3$, which is \eqref{eq:C3red} in the $\zeta$-frame, it becomes
\begin{equation}\label{eq:kk-M9}
S_{\rm DBI}=(2\pi)^{-8}\!\int d^9\sigma\,|\zeta|^3\sqrt{\det\Big(\Pi+\frac{(2\pi)^2}{|\zeta|}\hat{\mathcal K}\Big)},\qquad \hat{\mathcal K}=d\hat b-\iota_\zeta C^{11}_3 .
\end{equation}
Since the pullback of $\Pi$ is $D_iX^\mu D_jX^\nu g^{11}_{\mu\nu}$, this is \eqref{eq:M9kin}. The hanging M9 lies on $\gamma^1\times M^5\times S^4$, with holonomy
\begin{equation}\label{eq:kk-hol}
2\pi\int_{\gamma^1}\hat b=\alpha ,
\end{equation}
which has period $2\pi$.

\paragraph{The Wess-Zumino term.}
In the $\zeta$-frame the D8 Wess-Zumino term is $2\pi\int C\wedge e^{\cF_{\rm D8}}$ with $\cF_{\rm D8}=\hat{\mathcal K}$, so the Euclidean action is $S_{\rm DBI}-iS_{\rm WZ}$ with
\begin{equation}\label{eq:kk-M9WZ}
S_{\rm WZ}=2\pi\!\int_{W_9}C^\zeta\wedge e^{\hat{\mathcal K}},\qquad W_9=\gamma^1\times M^5\times M^3_\zeta,\qquad M^3_\zeta=S^4/S^1_\zeta .
\end{equation}
In 11d variables this is the M9 term (3.22) of \cite{Sato:1999bu}. We orient $M^3_\zeta$ similarly to $M^3$ in section~\ref{sec:IIA}, with $\phi_\zeta$, where $d\phi_\zeta(\zeta)=1$, in place of $\phi$.

\subsection{The coupling in 11d}\label{kk:check11}
The operator is the part of the lifted action linear in $\hat b$. We evaluate it for the hanging M9, with $\zeta$ conjugate to $\xi$ under $\mathrm{SO}(5)$, in three steps. We write the coupling in the fields of the $\zeta$-frame, identify it with the Page charge \eqref{eq:P11}, and integrate the two terms of the Page charge over $S^4$.

\paragraph{The M9 coupling.}
In the $\zeta$-frame, the part of \eqref{eq:kk-M9WZ} linear in $d\hat b$ is
\begin{equation}\label{eq:X7hat}
S_{\rm WZ}\supset2\pi\!\int d\hat b\wedge\hat X_7\,,\qquad \hat X_7=C^\zeta_7+C^\zeta_5\wedge B_\zeta+\frac12C^\zeta_3\wedge B_\zeta\wedge B_\zeta+\frac16C^\zeta_1\wedge B_\zeta^3\,.
\end{equation}
We want to compare this coupling with $\tau^\zeta\star_7F^\zeta$, so we need $\hat X_7$ only to linear order in $A^\zeta$. The last two terms do not contribute at this order. To see this, we expand $C^\zeta_3$ and $B_\zeta$ in powers of $A^\zeta$. The part of $C^\zeta_3$ without $A^\zeta$ is zero. The part of $B_\zeta$ without $A^\zeta$ is a 2-form on the 3-dimensional space $M^3_\zeta$, so its wedge product with itself is zero. Both terms therefore start at order $(A^\zeta)^2$.

The potential $\hat X_7$ is not globally defined on $M^5\times M^3_\zeta$, since the integral of $d\hat X_7$ that we find below is nonzero. We therefore write the coupling in terms of $d\hat X_7$, as $S_{\rm WZ}\supset2\pi\int\hat b\wedge d\hat X_7$, which the holonomy \eqref{eq:kk-hol} turns into $\alpha\int_{M^5\times M^3_\zeta}d\hat X_7$. With $G_n=dC_{n-1}+H_3\wedge C_{n-3}$,
\begin{equation}\label{eq:N8hat}
d\hat X_7=dC^\zeta_7-C^\zeta_5\wedge H^\zeta_3+dC^\zeta_5\wedge B_\zeta=G^\zeta_8+B_\zeta\wedge G^\zeta_6-H^\zeta_3\wedge C^\zeta_3\wedge B_\zeta\,.
\end{equation}
The last term vanishes at linear order in $A^\zeta$, since the background $C^\zeta_3$ vanishes and the background $H^\zeta_3\wedge B_\zeta$ would need five legs on $M^3_\zeta$.

\paragraph{The Page charge.}
We have found that the M9 couples to $d\hat X_7$, which by \eqref{eq:N8hat} is $G^\zeta_8+B_\zeta\wedge G^\zeta_6$ at linear order in $A^\zeta$. We now show that this is the Page charge $\mathcal Q_\zeta$ of \eqref{eq:P11}, contracted with $\zeta$. The contraction has two terms,
\begin{equation}\label{eq:iotaQ}
\iota_\zeta\mathcal Q_\zeta=\iota_\zeta\mathcal K_\zeta+\iota_\zeta C_3\wedge\iota_\zeta G_7\,,\qquad \mathcal K_\zeta=\frac{\star_{11}d\zeta^\flat}{16\pi G^{(11)}_{\rm N}}\,,
\end{equation}
with $16\pi G^{(11)}_{\rm N}=(2\pi)^8$ in our units. We write each of them in the fields of the $\zeta$-frame and compare with $d\hat X_7$.

We start with the flux term. By \eqref{eq:C3red} in the $\zeta$-frame, $\iota_\zeta C_3=-B_\zeta$ and $\iota_\zeta G_7=G^\zeta_6$, so
\begin{equation}\label{eq:fluxdual}
\iota_\zeta C_3\wedge\iota_\zeta G_7=-B_\zeta\wedge G^\zeta_6\,,
\end{equation}
which is minus the second term of $d\hat X_7$.

For the Komar term we need $d\zeta^\flat$. With the metric of \eqref{eq:kk-Pi},
\begin{equation}\label{eq:dzetaflat}
\zeta^\flat=e^{4\Phi_\zeta/3}D\phi_\zeta\,,\qquad d\zeta^\flat=2\pi\,e^{4\Phi_\zeta/3}G^\zeta_2+d\big(e^{4\Phi_\zeta/3}\big)\wedge D\phi_\zeta\,.
\end{equation}
The second term has a leg along $D\phi_\zeta$, so its dual has none and drops out of $\iota_\zeta\star_{11}d\zeta^\flat$. To dualize the first term, we use the orientations of section~\ref{sec:IIA}, in which $S^4$ is oriented by $-\vol(M^3_\zeta)\wedge d\phi_\zeta$, and the 11d and 10d spaces by $\mathrm{AdS}_7$ first. For a 2-form $\omega$ on the 10d base, this gives $\star_{11}\omega=-e^{-4\Phi_\zeta/3}\star_\zeta\omega\wedge D\phi_\zeta$, with $\star_\zeta$ the Hodge star of $g_\zeta$. The dilaton factors cancel, and with $G_8=(2\pi)^{-6}\star G_2$ of \eqref{eq:G8G6dual},
\begin{equation}\label{eq:Komardual}
\iota_\zeta\mathcal K_\zeta=-\frac{(2\pi)^2}{(2\pi)^8}\star_\zeta G^\zeta_2=-G^\zeta_8\,,
\end{equation}
which is minus the first term of $d\hat X_7$.

Adding the two terms, we find $d\hat X_7=-\iota_\zeta\mathcal Q_\zeta$ at linear order in $A^\zeta$. The coupling of the M9 is therefore
\begin{equation}\label{eq:X7Q}
S_{\rm WZ}\supset-2\pi\!\int\hat b\wedge\iota_\zeta\mathcal Q_\zeta=-\alpha\int_{M^5\times M^3_\zeta}\iota_\zeta\mathcal Q_\zeta=\alpha\int_{M^5\times S^4}\mathcal Q_\zeta\,,
\end{equation}
where the last step uses the $\zeta$-invariance of $\mathcal Q_\zeta$ and the orientation of $S^4$ above. This is \eqref{eq:M9coupling}.

In section~\ref{sec:M9} the same coupling is written in \eqref{eq:M9WZlin} with the M9 potential $\iota_\zeta N_8$. Its field strength is $\hat{\mathcal N}_8=d(\iota_\zeta N_8)+\iota_\zeta C_6\wedge\iota_\zeta G_4+\dots$, which is the second term of \cite[(3.14)]{Sato:1999bu}. With $G_7=-dC_6+\tfrac12C_3\wedge G_4$ and $\iota_\zeta N_8=-C^\zeta_7$, we have $\hat{\mathcal N}_8=-G^\zeta_8$, and \eqref{eq:Komardual} becomes $\hat{\mathcal N}_8=\iota_\zeta\mathcal K_\zeta$. This is the duality between $C^\zeta_1$ and $\iota_\zeta N_8$ of \cite[(3.13), (3.15)]{Sato:1999bu}.

The first two terms of $\hat X_7$ come from the second and third terms of the M9 Wess-Zumino term \cite[(3.22)]{Sato:1999bu}, which are $\iota_\zeta N_8\wedge\hat{\mathcal K}$ and $\iota_\zeta C_6\wedge\hat{\mathcal K}\wedge\hat{\mathcal K}$. The other terms of \cite[(3.22)]{Sato:1999bu} either contain no worldvolume field or are linear in $d\hat b$ only through products such as $C_3\wedge(\iota_\zeta C_3)^2$, which start at order $(A^\zeta)^2$. Under the reduction rules of \cite{Eyras:1999at,Sato:2000mw}, in particular $-\iota_\zeta N_8\to\iota_kN_7$ for components with a leg along the M-theory circle \cite[(3.7)]{Sato:2000mw}, the terms $\iota_\zeta N_8\wedge\hat{\mathcal K}$ and $\iota_\zeta C_6\wedge\hat{\mathcal K}\wedge\hat{\mathcal K}$ give the terms of the KK8 action linear in its worldvolume field. We use these terms in section~\ref{kk:xiframe}.

\paragraph{The two terms of $\mathcal Q_\zeta$.}
It remains to integrate $\mathcal Q_\zeta$ over $S^4$ and to show that this gives $\tau^\zeta\star_7F^\zeta$. We integrate the two terms of \eqref{eq:P11} separately, at linear order in $A^\zeta$. The metric is $ds^2_{11}=ds^2_7+L_{S^4}^2\delta_{ab}Dy^aDy^b$ with $Dy^a=dy^a-A^{ab}y_b$. From here to the end of this paragraph, $|\zeta|^2$, $\zeta^\flat$ and $\vol(S^4)$ refer to the unit $S^4$. By \eqref{eq:Gngauged} with $n=4$, the 4-form is
\begin{equation}\label{eq:G4lin11}
G_4=\frac{3L_{S^4}^3}{(2\pi)^3}\Big[\vol(S^4)-F^\zeta\wedge\omega_\zeta\Big]\,,\qquad \omega_\zeta=\tfrac16\star d\zeta^\flat\,,
\end{equation}
and by \eqref{eq:taugeneral} the two parts of the 7d coupling are
\begin{equation}\label{eq:tausplit11}
\tau^\zeta_{\rm EH}=\frac{L_{S^4}^6}{(2\pi)^8}\int_{S^4}|\zeta|^2\vol(S^4)\,,\qquad \tau^\zeta_{\rm flux}=\tfrac32\,\tau^\zeta_{\rm EH}\,.
\end{equation}
We compare each term of $\mathcal Q_\zeta$ with the corresponding part.
\begin{itemize}
\item \textbf{Komar term.} Since $A^\zeta$ gauges the rotations generated by $\zeta$, $g_{11}(\zeta,\cdot)\supset L_{S^4}^2|\zeta|^2A^\zeta$, so
\begin{equation}\label{eq:Komarlin}
\star_{11}d\big(g_{11}(\zeta,\cdot)\big)\supset L_{S^4}^6|\zeta|^2\star_7F^\zeta\wedge\vol(S^4)\,.
\end{equation}
The other term, $d|\zeta|^2\wedge A^\zeta$, has no 4-form part on $S^4$ after dualizing. Hence $\int_{S^4}\mathcal K_\zeta=\tau^\zeta_{\rm EH}\star_7F^\zeta$.
\item \textbf{Flux term.} The background $b_\zeta=\iota_\zeta C_3$ satisfies
\begin{equation}\label{eq:dbzeta}
db_\zeta=-\iota_\zeta G_4=-\frac{3L_{S^4}^3}{(2\pi)^3}\,\iota_\zeta\vol(S^4)\,,
\end{equation}
and is not globally defined, since the integral of $\iota_\zeta G_4$ over $M^3_\zeta$ is $N$ up to orientation. We take a gauge in which $b_\zeta$ is singular only at the fixed points of $\zeta$, similar to \eqref{eq:B2gauge}. The background $G_7$ fills $\mathrm{AdS}_7$, so only the part of $G_7$ linear in $F^\zeta$ contributes, which by \eqref{eq:G4lin11} is
\begin{equation}\label{eq:G7lin}
G_7\supset-\frac{3L_{S^4}^3}{(2\pi)^6}\star_7F^\zeta\wedge\tfrac16d\zeta^\flat\,.
\end{equation}
We now integrate by parts. There is no boundary term at the fixed points of $\zeta$, since $\zeta^\flat$ vanishes there. Using $\zeta^\flat\wedge\iota_\zeta\vol(S^4)=2\pi|\zeta|^2\vol(S^4)$,
\begin{equation}\label{eq:fluxint}
\int_{S^4}b_\zeta\wedge G_7=-\frac{L_{S^4}^3}{2(2\pi)^6}\star_7F^\zeta\int_{S^4}b_\zeta\wedge d\zeta^\flat=\frac{3L_{S^4}^6}{2(2\pi)^8}\star_7F^\zeta\int_{S^4}|\zeta|^2\vol(S^4)=\tau^\zeta_{\rm flux}\star_7F^\zeta\,.
\end{equation}
Only $db_\zeta$ enters this result, so it is the same in every gauge in which $b_\zeta$ is singular only at the fixed points of $\zeta$.
\end{itemize}
This is \eqref{eq:match11}. Adding the two terms gives $\int_{S^4}\mathcal Q_\zeta=\tau^\zeta\star_7F^\zeta$, so the coupling \eqref{eq:X7Q} of the M9 becomes
\begin{equation}\label{eq:M9final}
S_{\rm WZ}\supset\alpha\,\tau^\zeta\int_{M^5}\star_7F^\zeta\,,
\end{equation}
and the phase $e^{iS_{\rm WZ}}$ that the M9 contributes to the path integral is the symmetry operator $U_\zeta(\alpha;M^5)$ of \eqref{eq:Uop}. This holds for every $\zeta$ with closed orbits of period $2\pi$.

\subsection{The reduction along $\xi$}\label{kk:kin}
So far we have used only the part of the M9 action linear in $\hat b$. We now reduce the full action, which consists of the kinetic term \eqref{eq:kk-M9} and the Wess-Zumino term \eqref{eq:kk-M9WZ}, along $\xi$. This gives the action of the KK8 in IIA. We first reduce the Killing vector and the worldvolume fields, then substitute them in the two terms of the action, and at the end specialize to the hanging KK8.

Let $\zeta$ be a Killing vector that commutes with $\xi$ and has orbits of period $2\pi$, whose projection to 10d is $\lambda\,k$, with $k$ of period $2\pi$ and $\lambda$ a positive integer. The hanging KK8 has $\zeta=\xi'$ and $\lambda=2$, and we keep $\lambda$ general in order to compare with the literature. We take a gauge of $C_1$ in which $\zeta$ has no component along $\partial_\phi$, which for $\zeta=\xi'$ is the gauge of section~\ref{kk:conv}.

\paragraph{The Killing vector.}
The kinetic term \eqref{eq:kk-M9} contains $|\zeta|$ and $\Pi$ of \eqref{eq:kk-Pi}, which we write in terms of the IIA fields. Since $D\phi(k)=\iota_k C_1$, \eqref{eq:C3red} gives, with $k^\flat=g_{10}(k,\cdot)$,
\begin{equation}\label{eq:kk-zetaflat}
\zeta^\flat=\lambda\big[e^{-2\Phi/3}k^\flat+e^{4\Phi/3}(\iota_k C_1)\,D\phi\big],
\end{equation}
\begin{equation}\label{eq:kk-normz}
|\zeta|^2=\lambda^2e^{-2\Phi/3}|k|^2h,\qquad h=1+\frac{e^{2\Phi}(\iota_k C_1)^2}{|k|^2} .
\end{equation}
To find $\Pi$, we split $g_{10}=\tilde g+|k|^2u^2$, with $u=k^\flat/|k|^2$ and $\tilde g(k,\cdot)=0$. Then
\begin{equation}\label{eq:kk-Pired}
\begin{gathered}
\Pi=e^{-2\Phi/3}\tilde g+\frac{e^{4\Phi/3}}{h}\,\theta^2,\\
\theta=D\phi-(\iota_k C_1)\,u=d\phi+2\pi C^h_1,\qquad C^h_1=C_1-\frac{\iota_k C_1}{2\pi}\,u ,
\end{gathered}
\end{equation}
where $C^h_1$ has no component along $k$ and vanishes on the background of section~\ref{kk:conv}. For a form $P$ we write similarly $P^h=P-u\wedge\iota_k P/2\pi$.

\paragraph{The worldvolume fields.}
The other ingredients are the worldvolume field $\hat b$ and its field strength $\hat{\mathcal K}$. To reduce them, we first need the range of $\phi$ on the worldvolume. The fields of \eqref{eq:kk-M9} live on $W_9=W_{10}/S^1_\zeta$ of \eqref{eq:kk-M9WZ}, where $W_{10}$ is the M9 worldvolume. The orbits of $\xi$ and $k$ through a point span a torus of area $4\pi^2$. In it the orbits of $\zeta$ are lines of constant $\phi$ of length $2\pi\lambda$, so on the quotient
\begin{equation}\label{eq:kk-phirange}
\phi\sim\phi+\frac{2\pi}\lambda\,.
\end{equation}
For the hanging KK8, $\lambda=2$ and $\phi\sim\phi+\pi$. Since no field on the KK8 depends on the orbits of $\zeta$ or of $\xi$, its worldvolume is effectively $W_8=W_{10}/(S^1_\zeta\times S^1_\xi)$, which for the hanging KK8 is $\gamma^1\times M^5\times D_e$. The closed 1-form $\lambda\,d\phi/2\pi$ has unit period on the quotient, so
\begin{equation}\label{eq:kk-bhat}
\hat b=w_1+\omega_0\,\frac{\lambda\,d\phi}{2\pi},\qquad 2\pi\int_{\gamma^1}w_1=\alpha',\qquad \omega_0\sim\omega_0+1,
\end{equation}
with $w_1$ a 1-form and $\omega_0$ a scalar on $W_8$. The shift of $\omega_0$ by $1$ is a large gauge transformation of $\hat b$, and $\alpha'$ is the holonomy \eqref{eq:kk-hol} of the KK8. For $\hat{\mathcal K}=d\hat b-\iota_\zeta C^{11}_3$ we also need $\iota_\zeta C^{11}_3$. Since $d\phi(k)=0$, \eqref{eq:C3red} gives
\begin{equation}\label{eq:kk-izC}
\iota_\zeta C^{11}_3=\lambda\,\iota_k C_3-\lambda\,\iota_k B_2\wedge\frac{d\phi}{2\pi} ,
\end{equation}
and with $d\phi=\theta-2\pi C^h_1$,
\begin{equation}\label{eq:kk-Khat}
\begin{aligned}
\hat{\mathcal K}&=dw_1-\lambda\,\iota_k C_3+\lambda\big(d\omega_0+\iota_k B_2\big)\wedge\frac{d\phi}{2\pi}\\
&=\lambda\Big(\mathcal K_2+\mathcal K_1\wedge\frac{\theta}{2\pi}\Big),
\end{aligned}
\end{equation}
where $\mathcal K_1$ and $\mathcal K_2$ are the forms on $W_8$
\begin{equation}\label{eq:kk-K1K2q}
\mathcal K_1=d\omega_0+\iota_k B_2,\qquad \mathcal K_2=\tfrac1\lambda\,dw_1-\iota_k C_3-\mathcal K_1\wedge C^h_1 .
\end{equation}
On the arcs $\alpha=0$ and $\alpha=\pi$ the orbits of $k$ shrink and $\theta$ is singular, so $\hat{\mathcal K}$ is smooth only if $\mathcal K_1$ vanishes there. The background \eqref{eq:kdata} with constant $\omega_0$ satisfies this for every $c$, since $d\cos\alpha$ vanishes at $\alpha=0,\pi$.

\paragraph{The kinetic term.}
We can now substitute \eqref{eq:kk-normz}, \eqref{eq:kk-Pired} and \eqref{eq:kk-Khat} in the kinetic term \eqref{eq:kk-M9}. The determinant factorizes, and the integral over $\phi$ gives
\begin{equation}\label{eq:KK8DBIq}
S_{\rm DBI}=\lambda^2(2\pi)^{-7}\!\int d^8\sigma\;e^{-3\Phi}|k|^3\,h\,\sqrt{\det\!\Big(\tilde g+\frac{(2\pi)^2}{|k|^2}\,\mathcal K_1\mathcal K_1+\frac{(2\pi)^2e^{\Phi}}{|k|\,h^{1/2}}\,\mathcal K_2\Big)}\,.
\end{equation}

\paragraph{The Wess-Zumino term.}
The Wess-Zumino term \eqref{eq:kk-M9WZ} contains, in addition to $\hat{\mathcal K}$, the potentials of the $\zeta$-frame. The potentials $C^\zeta_1$, $C^\zeta_3$ and $C^\zeta_5$ are functions of the fields of the $\xi$-frame. $C^\zeta_7$ and $C^\zeta_9$ are not, so we name their components and identify them below. Up to products of the other potentials, $\lambda^2\iota_kN_7$ is the part of $C^\zeta_7$ along the M-theory circle, $\lambda^2\iota_kN_8$ its part without a leg along that circle, and $\lambda^3\iota_kN_9$ the part of $C^\zeta_9$ along that circle. We fix the products by requiring that $\iota_kN_7$, $\iota_kN_8$ and $\iota_kN_9$ have the gauge transformations of \cite{Eyras:1998hn,Eyras:1999at}.

We write $w\equiv w_1/\lambda$, so that $\mathcal K_2=dw-\iota_kC_3-\mathcal K_1\wedge C^h_1$, and $\varrho=e^{2\Phi}|k|^{-2}(\iota_kC_1)/h$. We orient $W_8$ so that $d\phi\wedge{\rm vol}(W_8)$ has the orientation of $W_9$. The integral over $\phi$ then gives
\begin{equation}\label{eq:L8}
\begin{aligned}
S_{\rm WZ}&=2\pi \lambda^2\!\int L_8\,,\\
L_8&=\iota_kN_9+\iota_kN_8\wedge d\omega_0+\iota_kN_7\wedge\big(dw-\iota_kC_3-\iota_kB_2\wedge C^h_1\big)\\
&\quad+\iota_kB_6\wedge\mathcal K_1\wedge\mathcal K_2-\tfrac12\,\iota_kC_5\wedge\big(dw-\iota_kC_3\big)^2\\
&\quad-\tfrac13C^h_3\wedge\iota_kC_3\wedge\iota_kB_2\wedge\mathcal K_2+\tfrac12C^h_3\wedge\mathcal K_1\wedge dw\wedge\mathcal K_2+\tfrac16C^h_3\wedge(\iota_kC_3)^2\wedge d\omega_0\\
&\quad-\tfrac13\iota_k(C_3\wedge B_2)\wedge\iota_kC_3\wedge C^h_1\wedge d\omega_0+\tfrac13B^h\wedge(\iota_kC_3)^2\wedge\mathcal K_2-\tfrac16B^h\wedge(dw)^3\\
&\quad+\tfrac16\tfrac u{2\pi}\wedge d\omega_0\wedge(dw)^3+\tfrac1{24}\,\varrho\,(\mathcal K_2)^4\,.
\end{aligned}
\end{equation}
When written in terms of $w$, the integrands of \eqref{eq:KK8DBIq} and \eqref{eq:L8} do not contain $\lambda$, so $S=\lambda^2\,S_1[k,\tfrac1\lambda w_1,\omega_0]$, with $S_1$ the action at $\lambda=1$.

It remains to identify $\iota_kN_7$, $\iota_kN_8$ and $\iota_kN_9$, which we do through their field strengths. These follow from $G^\zeta_8=(2\pi)^{-6}\star_\zeta G^\zeta_2$ and $G^\zeta_{10}=0$ in the $\zeta$-frame, and contain the Komar density of $k$ in IIA,
\begin{equation}\label{eq:K8komar}
\mathcal K_8=(2\pi)^{-7}e^{-2\Phi}\star_{10}\big(dk^\flat-\tfrac23\,d\Phi\wedge k^\flat\big)\,,
\end{equation}
with $k^\flat=g_{10}(k,\cdot)$ in the string frame. They are
\begin{equation}\label{eq:FN7}
\begin{aligned}
\mathcal N_7&=d(\iota_kN_7)+\iota_kB_6\wedge\iota_kH_3+\dots=\iota_k\big(\mathcal K_8+(\iota_kC_1)\,G_8\big)\,,\\
\mathcal N_8&=(\iota_kC_1)\big(\mathcal K_8+(\iota_kC_1)\,G_8\big)-(2\pi)^{-8}\,\iota_k\Big[e^{-10\Phi/3}\star_{10}d\big(e^{4\Phi/3}\iota_kC_1\big)\Big]\,,\\
\mathcal N_9&=0\,.
\end{aligned}
\end{equation}
Therefore $N_7$ is the dual of $k$, and $N_8$ is the dual of $e^{4\Phi/3}\iota_kC_1=g_{11}(\xi,\hat k)$, with $\hat k$ the lift of $k$ without a component along $\partial_\phi$.

\paragraph{The hanging KK8.}\label{kk:hanging}
For $\zeta=\xi'$ and $\lambda=2$, \eqref{eq:KK8DBIq} and \eqref{eq:L8} are the action \eqref{eq:KK8DBI} and \eqref{eq:KK8WZ} of the hanging KK8. As a check of the kinetic term, we compare it with that of the D8 of the $\xi'$-frame, which is the same M9 reduced along $\xi'$. On the background \eqref{eq:IIA}, $|k|^2=\tfrac{\pi N}4(1-\mu^2)^{3/2}\sin^2\alpha$ and $h=1/\sin^2\alpha$. When the KK6s of section~\ref{sec:KK8} end at the poles, the background flux is
\begin{equation}\label{eq:K1sol}
\mathcal K_1=g(\mu)\,d(n\cdot e)\,,\qquad g(\mu)=-\frac{N-\nu'}2+\frac N8(1+\mu)^2(2-\mu)=\frac{\nu'}2-\frac N8(1-\mu)^2(2+\mu)\,,
\end{equation}
where $\nu'\in\{0,1\}$ is the number of KK6s that end at the north pole $\mu=1$, and the other $N-\nu'$ end at the south pole $\mu=-1$. These numbers fix the values of $g$ at the poles, which are $g(1)=\tfrac{\nu'}2$ and $g(-1)=-\tfrac{N-\nu'}2$. With $\omega_0$ constant, \eqref{eq:K1sol} is $\mathcal K_1=\iota_kB_2$ of \eqref{eq:kdata} at $c=\tfrac23-\tfrac{4(N-\nu')}{3N}$.

The other field strength, $\mathcal K_2=\tfrac12dw_1-\iota_kC_3-\mathcal K_1\wedge C^h_1$, vanishes on the background, since $w_1$ is flat, $C_3=0$ and $C^h_1=0$. With these values of $\mathcal K_1$ and $\mathcal K_2$, \eqref{eq:KK8DBI} equals the Dirac-Born-Infeld term of the D8 of the $\xi'$-frame, which wraps $S^4/S^1_{\xi'}$ with the worldvolume flux fixed by \eqref{eq:FWcondition}. The two agree only with the prefactor $\lambda^2T_{\rm KK8}=4T_{\rm KK8}$ of \eqref{eq:KK8DBIq}, where $T_{\rm KK8}=(2\pi)^{-7}$ is the tension of the KK8 of \cite{Eyras:1999at}.

\subsection{Comparison with Eyras and Lozano}\label{kk:EL}
The KK8 action was also derived in \cite{Eyras:1999at}, by T-duality along a transverse isometry of the NS7-brane of IIB and without using the M9. Comparing \eqref{eq:KK8DBIq} and \eqref{eq:L8} with their action (4.1)-(4.6) therefore tests the reduction of section~\ref{kk:kin}. To make the comparison, we first translate their notation to ours. Their action is written in components with mostly-minus signature and implicit antisymmetrization. For a $p$-form $A$ and a $q$-form $B$,
\begin{equation}\label{eq:ELwedge}
(A\wedge B)_{i_1\dots i_{p+q}}=\frac{(p+q)!}{p!\,q!}A_{[i_1\dots}B_{\dots i_{p+q}]}\,.
\end{equation}
The combinatorial prefactors in (4.6) of \cite{Eyras:1999at} are these binomials, for instance $8\cdot\frac72=\binom82$ for the product of a 6-form and a 2-form. Every term therefore becomes a plain wedge product, and $\frac1{8!}\int d^8\xi\,\epsilon^{i_1\dots i_8}\mathcal K^{(8)}_{i_1\dots i_8}=\int\mathcal K^{(8)}$. We set $\ell_s=1$ and denote the fields of \cite{Eyras:1999at} by a superscript EL. The rest of the translation is as follows.
\begin{itemize}
\item \textbf{Potentials.} $C_1^{\rm EL}=2\pi C_1$, $B^{\rm EL}=(2\pi)^2B_2$, $C_3^{\rm EL}=-(2\pi)^3C_3$, $C_5^{\rm EL}=(2\pi)^5C_5$, $B_6^{\rm EL}=(2\pi)^6B_6$, $N_7^{\rm EL}=(2\pi)^7N_7$, $N_8^{\rm EL}=(2\pi)^8N_8$ and $N_9^{\rm EL}=-(2\pi)^9N_9$. The relative sign between $B_2$ and $C_3$ follows from \eqref{eq:C3red}, and that of $N_9$ is a convention. With this translation the monopole of \cite{Eyras:1998hn} couples as $2\pi\int\iota_kN_7$.
\item \textbf{Killing vector.} $k$ generates a $2\pi$-periodic isometry, so $|k|$ is the radius of its orbits.
\item \textbf{Tension.} The tension $T_{\rm KK8}$ is $2\pi$ times that of the M9 and the D8, from the reduction on a worldvolume circle of period $2\pi$.
\item \textbf{Contraction.} We write every contraction as $\iota_k\equiv2\pi\,i_k$, with $i_k$ the standard interior product acting on the first slot, so that $d\iota_k+\iota_kd=2\pi\mathcal L_k$. The contraction of \cite{Eyras:1999at,Eyras:1998hn} acts on the last slot \cite[footnote~8]{Eyras:1998hn}, and on a $p$-form equals $(-1)^{p-1}i_k$. It therefore differs in sign for even $p$, so $\iota_kB_2$, $\iota_kB_6$ and $\iota_kN_8$ change sign relative to \cite{Eyras:1999at}, while the contractions of $C_1$, $C_3$, $C_5$, $N_7$ and $N_9$ do not.
\item \textbf{Worldvolume fields.} $\omega^{(0)}_{\rm EL}=\omega_0$ and $\omega^{(1)}_{\rm EL}=2\pi w$, so that $\mathcal K^{(1)}_{\rm EL}=\mathcal K_1$ and $\mathcal K^{(2)}_{\rm EL}=2\pi\,\mathcal K_2$.
\end{itemize}
With this translation, the kinetic term (4.1) of \cite{Eyras:1999at} is the Lorentzian form of \eqref{eq:KK8DBIq} at $\lambda=1$, with the sign of the $\mathcal K_1\mathcal K_1$ term flipped by the change to mostly-plus signature. Every term of their Wess-Zumino action (4.6) acquires the same factor $(2\pi)^{-7}\cdot(2\pi)^8=2\pi$. Once its last term, in $(\mathcal K^{(2)})^4$, is given the factor $2^{-6}$ noted in \cite{Sato:2000mw}, it becomes $2\pi\int L_8$ with all seventeen terms of \eqref{eq:L8}, once its brackets are expanded, and their coefficients. For example,
\begin{equation}\label{eq:ELexample}
\begin{gathered}
-\frac1{2\pi}(i_kN^{(9)})^{\rm EL}\to2\pi\,\iota_kN_9\,,\\
(i_kN^{(7)})^{\rm EL}\wedge\Big[d\omega^{(1)}+\frac1{2\pi}\big(i_kC^{(3)}+i_kB^{(2)}\wedge C^{(1)}\big)\Big]^{\rm EL}\\
\to2\pi\,\iota_kN_7\wedge\big(dw-\iota_kC_3-\iota_kB_2\wedge C^h_1\big)\,.
\end{gathered}
\end{equation}
Five of the seventeen coefficients agree by the definition of $N_7$, $N_8$ and $N_9$. The other twelve are fixed by the reduction, and their agreement is the test.

\subsection{The coupling in the $\xi$-frame}\label{kk:xiframe}
With the action of the hanging KK8 at hand, we now find the operator that it gives. It is the part of the action linear in $w_1$, similar to the part of the M9 action linear in $\hat b$ in section~\ref{kk:check11}. We proceed in three steps. We first show that this part is \eqref{eq:KK8coupling}. We then relate its two terms to the Page charge $\mathcal Q_{\xi'}$ by \eqref{eq:KK8Y}, which gives their integrals \eqref{eq:matchKK8}. Finally we compute the charge that the operator measures, first on a D0 and then on the D2 bubble.

\paragraph{The terms linear in $w_1$.}
For the hanging KK8, $\mathcal K_2=\tfrac12dw_1-\iota_kC_3-\mathcal K_1\wedge C^h_1$, and the terms of \eqref{eq:KK8WZ} linear in $w_1$ are
\begin{equation}\label{eq:kk-X6}
4\pi\,dw_1\wedge X_6\,,\qquad X_6=\iota_kN_7+\iota_kB_6\wedge\mathcal K_1+\iota_kC_5\wedge\iota_kC_3\,.
\end{equation}
The reduction of the M9 coupling gives them as $4\pi\int w_1\wedge dX_6$, which differs from $4\pi\int dw_1\wedge X_6$ by a term on the fixed arcs, where $X_6$ does not vanish.

The other terms of \eqref{eq:L8} do not contribute at linear order in $A^{\xi'}$. After integrating by parts, the terms of higher order in $w_1$ contain $w_1\wedge dw_1$, which vanishes since $w_1$ is flat along $\gamma^1$. The integration by parts also gives boundary terms at the two ends of $\gamma^1$. These contain the components of $w_1$ along the boundary, which vanish by the Dirichlet condition $w_1|_{\partial\gamma^1}=0$ of section~\ref{sec:KK8}. The other terms linear in $w_1$ come from the terms of \eqref{eq:L8} with $C^h_3$, with $B^h$ and with $(\mathcal K_2)^4$. Since $\mathcal K_1\wedge\mathcal K_1=0$, each of them contains at least two factors of $C_3$. Similarly, the term $\iota_kC_5\wedge\iota_kC_3$ of \eqref{eq:kk-X6} contains one factor of $C_5$ and one of $C_3$. In our gauge $C_3$ and $C_5$ vanish on the background, so each factor is at least linear in $A^{\xi'}$, and all of these terms start at order $(A^{\xi'})^2$.

To bring $w_1\wedge dX_6$ to the form \eqref{eq:KK8coupling}, we write $dX_6$ in terms of the field strengths of $\iota_kN_7$ and $B_6$, which are \cite{Eyras:1998hn}
\begin{equation}\label{eq:N7H7}
\mathcal N_7=d(\iota_kN_7)+\iota_kB_6\wedge\iota_kH_3+\dots\,,\qquad H_7=dB_6+C_1\wedge G_6-\tfrac12C_3\wedge dC_3\,.
\end{equation}
From \eqref{eq:kk-X6},
\begin{equation}\label{eq:kk-dX6a}
dX_6=d(\iota_kN_7)+d(\iota_kB_6)\wedge\mathcal K_1-\iota_kB_6\wedge d\mathcal K_1+d\big(\iota_kC_5\wedge\iota_kC_3\big).
\end{equation}
The last term starts at order $(A^{\xi'})^2$. Away from the KK6 endpoints, \eqref{eq:KK6condition} gives $d\mathcal K_1=-\iota_kH_3$. Since $B_6$ is invariant under $k$, $d\iota_k=-\iota_kd$ on it, and \eqref{eq:N7H7} gives
\begin{equation}\label{eq:dB6}
d(\iota_kB_6)=-\iota_k\big(H_7-C_1\wedge G_6\big)-\tfrac12\iota_k\big(C_3\wedge dC_3\big)\,,
\end{equation}
whose last term also starts at order $(A^{\xi'})^2$. The term $-\iota_kB_6\wedge d\mathcal K_1=\iota_kB_6\wedge\iota_kH_3$ of \eqref{eq:kk-dX6a} combines with $d(\iota_kN_7)$ into $\mathcal N_7$. At linear order in $A^{\xi'}$ we therefore have
\begin{equation}\label{eq:kk-dX6}
dX_6=\mathcal N_7-\iota_k\big(H_7-C_1\wedge G_6\big)\wedge\mathcal K_1\,.
\end{equation}
With $2\pi\int_{\gamma^1}w_1=\alpha'$ of \eqref{eq:kk-bhat}, the reduction of the M9 coupling is
\begin{equation}\label{eq:kk-coupling}
S_{\rm WZ}\supset4\pi\!\int_{W_8}w_1\wedge dX_6=2\alpha'\!\int_{M^5\times D_e}\Big[\mathcal N_7-\iota_k\big(H_7-C_1\wedge G_6\big)\wedge\mathcal K_1\Big],
\end{equation}
which is \eqref{eq:KK8coupling}.

\paragraph{The reduction of $\mathcal Q_{\xi'}$ along $\xi$.}
It remains to integrate the two terms of \eqref{eq:kk-coupling} over $D_e$. We do this by relating them to the Komar and flux terms of the Page charge $\mathcal Q_{\xi'}$, whose integrals over $S^4$ are already known from \eqref{eq:match11}. We first reduce $\mathcal Q_{\xi'}$ along $\xi$. On $M^3$, $\xi'$ projects to $2k$, and \eqref{eq:C3red} gives
\begin{equation}\label{eq:xiprimeflat}
g_{11}(\xi',\cdot)=2e^{-2\Phi/3}g_{10}(k,\cdot)+2e^{4\Phi/3}\,(\iota_kC_1)\,D\phi\,.
\end{equation}
We start with the Komar term, and keep only the terms with a leg along $D\phi$, since the others do not contribute to the integral over $S^4$. The Hodge dual of a 2-form $\omega$ on the 10d base is $\star_{11}\omega=-e^{-4\Phi/3}\star_{10}\omega\wedge D\phi$, similar to section~\ref{kk:check11}. The second term of \eqref{eq:xiprimeflat} then gives $-2(\iota_kC_1)\,G_8\wedge D\phi/2\pi$, by the same computation as in \eqref{eq:Komardual}, and the first gives
\begin{equation}\label{eq:K8def}
\frac{\star_{11}d\big(2e^{-2\Phi/3}k^\flat\big)}{(2\pi)^8}=-\frac{2\,e^{-2\Phi}}{(2\pi)^8}\star_{10}\big(dk^\flat-\tfrac23\,d\Phi\wedge k^\flat\big)\wedge D\phi=-2\,\mathcal K_8\wedge\frac{D\phi}{2\pi}\,,
\end{equation}
with $\mathcal K_8$ of \eqref{eq:K8komar}. Adding the two,
\begin{equation}\label{eq:KxiprimeY}
\mathcal K_{\xi'}\supset-2\,Y^{\rm EH}_8\wedge\frac{D\phi}{2\pi}\,,\qquad Y^{\rm EH}_8=\mathcal K_8+(\iota_kC_1)\,G_8\,.
\end{equation}
We next turn to the flux term. With $\iota_\xi C_3^{11}=-B_2$,
\begin{equation}\label{eq:izxiprime}
\iota_{\xi'}C^{11}_3=2\,\iota_kC_3+2\,\iota_kB_2\wedge C_1-\frac1\pi\,\iota_kB_2\wedge D\phi\,.
\end{equation}
With $G^{11}_7$ of \eqref{eq:C3red}, the terms with one $D\phi$ are $-2\,Y^{\rm flux}_8\wedge D\phi/2\pi$, where
\begin{equation}\label{eq:Yfluxgen}
Y^{\rm flux}_8=\iota_kB_2\wedge\big(H_7-C_1\wedge G_6\big)-\iota_kC_3\wedge G_6\,.
\end{equation}
The last term starts at order $(A^{\xi'})^2$, since the background $C_3$ and $G_6$ vanish. In the gauge of \eqref{eq:kdata} the background $C_1$, $B_2$ and $H_3$ all have a leg along $d\beta$. Hence $H_3\wedge C_1=0$, which is why $C_3$ can be set to zero, and $B_2\wedge C_1=0$. Contracting the latter with $k$ gives $\iota_kB_2\wedge C_1=-(\iota_kC_1)\,B_2$, and $Y^{\rm flux}_8$ takes the form in \eqref{eq:KK8Y}. The integration over the $\xi$-orbits then gives
\begin{equation}\label{eq:QxiprimeY}
\int_{S^4}\mathcal Q_{\xi'}=2\int_{M^3}\big(Y^{\rm EH}_8+Y^{\rm flux}_8\big)\,.
\end{equation}

\paragraph{The two terms of the coupling.}
The first term of \eqref{eq:kk-coupling} is $\mathcal N_7=\iota_kY^{\rm EH}_8$ by \eqref{eq:FN7}. The second term is $\iota_kY^{\rm flux}_8$ at linear order in $A^{\xi'}$. To see this, we use that $\mathcal K_1=\iota_kB_2$ on the background, for the value of $c$ given below \eqref{eq:K1sol}, and that $(\iota_kC_1)\,B_2=C_1\wedge\iota_kB_2$ since $B_2\wedge C_1=0$. Then
\begin{equation}\label{eq:kk-iYflux}
\begin{aligned}
\iota_kY^{\rm flux}_8&=-\iota_kH_7\wedge\mathcal K_1+(\iota_kC_1)\,G_6\wedge\mathcal K_1-C_1\wedge\iota_kG_6\wedge\mathcal K_1\\
&=-\iota_k\big(H_7-C_1\wedge G_6\big)\wedge\mathcal K_1\,.
\end{aligned}
\end{equation}
This is \eqref{eq:KK8Y}. The integrals over $D_e$ now follow from \eqref{eq:Deorient}, \eqref{eq:QxiprimeY} and \eqref{eq:match11},
\begin{equation}\label{eq:KK8integrals}
\begin{aligned}
\int_{D_e}\mathcal N_7&=\int_{M^3}Y^{\rm EH}_8=\frac12\int_{S^4}\mathcal K_{\xi'}=\frac12\,\tau^{\xi'}_{\rm EH}\star_7F^{\xi'}\,,\\
-\int_{D_e}\iota_k\big(H_7-C_1\wedge G_6\big)\wedge\mathcal K_1&=\int_{M^3}Y^{\rm flux}_8=\frac12\int_{S^4}\iota_{\xi'}C_3\wedge G_7=\frac12\,\tau^{\xi'}_{\rm flux}\star_7F^{\xi'}\,,
\end{aligned}
\end{equation}
which is \eqref{eq:matchKK8}. The coupling \eqref{eq:kk-coupling} is therefore $\alpha'\,\tau^{\xi'}\int_{M^5}\star_7F^{\xi'}$, which gives the symmetry operator \eqref{eq:Uop} for $\zeta=\xi'$.

\paragraph{The position of the KK6s.}
The integral of the flux term in \eqref{eq:KK8integrals} assumes that the KK6s end at the poles. In general their position is encoded in $\mathcal K_1$, and we now compare the poles with two cases in which the KK6s are spread along the fixed arcs. With $\mathcal K_\alpha$ the component of $\mathcal K_1$ along $d\cos\alpha$, the flux term is proportional to $\int d\mu\,d\cos\alpha\,\mu\,\mathcal K_\alpha$, since at linear order $\iota_k(H_7-C_1\wedge G_6)$ is proportional to $\star_7F^{\xi'}\wedge\mu\,d\mu$ on $D_e$. The three choices of $\mathcal K_1$ below all obey $d\mathcal K_1=-\iota_kH_3$ away from the KK6s.
\begin{center}
\small
\begin{tabular}{@{}lcc@{}}
\toprule
$\mathcal K_1$ & KK6s & $\int d\mu\,d\cos\alpha\,\mu\,\mathcal K_\alpha$\\
\midrule
$\tfrac{3N}8\big(c+\mu-\tfrac13\mu^3\big)\,d\cos\alpha$ & at the poles & $\tfrac{2N}5$\\\addlinespace
$-\tfrac{3N}8(1-\mu^2)\cos\alpha\,d\mu$ & $\tfrac N2$ spread along each fixed arc & $0$\\\addlinespace
$\tfrac N4(1-\cos\alpha)\,d\mu+\tfrac N8\,\mu(1-\mu^2)\,d\cos\alpha$ & $N$ spread along the arc $\alpha=\pi$ & $\tfrac N{15}$\\
\bottomrule
\end{tabular}
\end{center}
The first is the background \eqref{eq:kdata} used in \eqref{eq:KK8integrals}, so $\tfrac{2N}5$ corresponds to $\tau^{\xi'}_{\rm flux}$. It does not depend on $c$, and therefore not on the number $\nu'$ of KK6s at the north pole. The other two do not give $\tau^{\xi'}_{\rm flux}$, so with these KK6s the KK8 would not reproduce \eqref{eq:Uop}. This agrees with section~\ref{sec:KK8}, where supersymmetry places the KK6s at the poles.

\paragraph{The shares of the IIA fields.}
Appendix~\ref{app:tau} compares the two terms of the D8 coupling with the contributions of the IIA fields to $\tau^\xi$. We now find the same contributions to $\tau^{\xi'}$. In 11d the metric gives $\tau^{\xi'}_{\rm EH}=\tfrac25\tau^{\xi'}$ and $G_4^{11}$ gives $\tau^{\xi'}_{\rm flux}=\tfrac35\tau^{\xi'}$. The reduction along $\xi$ divides each of these in two. The part of $\xi'$ along $\xi$ gives the $C_1$ share and the horizontal part gives the share of the IIA metric. By \eqref{eq:xiprimeflat} their squared norms on the unit $S^4$ are
\begin{equation}\label{eq:xiprimesplit}
|\xi'_\parallel|^2=(n\cdot e)^2(1-\mu^2)\,,\qquad |\xi'_\perp|^2=\big(1-(n\cdot e)^2\big)(1-\mu^2)\,.
\end{equation}
Similarly, the part of $\omega_{12}-\omega_{34}$ with a leg along $\xi$ gives the $H_3$ share and the rest gives the $C_3$ share. Their squared norms on the unit $S^4$ are
\begin{equation}\label{eq:omegaprimesplit}
|\omega_\parallel|^2=\frac{(n\cdot e)^2+\mu^2\big(1-(n\cdot e)^2\big)}{16\pi^2}\,,\qquad |\omega_\perp|^2=\frac{1-(n\cdot e)^2+\mu^2(n\cdot e)^2}{16\pi^2}\,.
\end{equation}
The averages over $S^4$ are $\langle(n\cdot e)^2\rangle=\tfrac13$ and $\langle\mu^2\rangle=\tfrac15$, and they are independent. The metric part therefore divides as $2:1$ between the IIA metric and $C_1$, and the flux part as $7:11$ between $H_3$ and $C_3$. The norms for $\xi$ follow by setting $n\cdot e=1$ in both equations. The metric part then comes from $C_1$ alone, and the flux part divides as $1:\langle\mu^2\rangle=5:1$ between $H_3$ and $C_3$. As fractions of $\tau^\xi=\tau^{\xi'}$, the shares are
\begin{center}
\small
\begin{tabular}{@{}lcccc@{}}
\toprule
 & Metric & $C_1$ & $H_3$ & $C_3$\\
\midrule
$\xi$ & $0$ & $\tfrac25$ & $\tfrac12$ & $\tfrac1{10}$\\
$\xi'$ & $\tfrac4{15}$ & $\tfrac2{15}$ & $\tfrac7{30}$ & $\tfrac{11}{30}$\\
\bottomrule
\end{tabular}
\end{center}
The first two columns add to $\tau_{\rm EH}$ and the last two to $\tau_{\rm flux}$. For $\xi'$ these totals are the two integrals of \eqref{eq:KK8integrals}. The two terms of $Y^{\rm EH}_8$ in \eqref{eq:KK8Y} give $\tfrac4{15}$ and $\tfrac2{15}$ of $\tau^{\xi'}$, which are the metric and $C_1$ shares. The two terms of $Y^{\rm flux}_8$ give $\tfrac25$ and $\tfrac15$ by direct integration, which match the $H_3$ and $C_3$ shares only in total. Similarly, the single term $\cF_{\rm D8}\wedge G_6$ of the D8 gives the sum of the $H_3$ and $C_3$ shares of $\tau^\xi$.

\paragraph{The charge of a D0.}
We now find the charge that the operator measures, and start with a D0, which contributes to the first term of the coupling. By \eqref{eq:KK8Bianchi} the source of $\mathcal N_7$ is the current $j_{P_k}$ of momentum along $k$. In 11d this is the momentum along the lift $\hat k=\tfrac12\xi'$ of $k$. We split $\hat k$ into a horizontal part $k^{\rm hor}$ and a part along $\xi$,
\begin{equation}\label{eq:khatsplit}
\hat k=k^{\rm hor}+(\iota_kC_1)\,\xi\,.
\end{equation}
The momentum along $\xi$ is the D0 charge, so $j_{P_k}$ contains the Berry term $(\iota_kC_1)\,j_{\rm D0}$ in addition to the momentum along $k^{\rm hor}$. A static D0 of charge $q$ at fiber position $m$ has only the Berry term, and contributes $q\,\iota_kC_1(m)=\tfrac q2\,m\cdot e$.

\paragraph{The charge of a D2.}
For an extended probe the charge is \eqref{eq:KK8probe}. To derive it, we start from the $\xi'$-frame. There a D2 with worldvolume flux $\mathcal F'_{\rm D2}$ on a surface $\Sigma^2$ in $S^4/S^1_{\xi'}$ is measured similarly to \eqref{eq:measurefamily}, with $\hat{\mathcal K}$ of \eqref{eq:kk-Khat} in place of $\cF_{\rm D8}$,
\begin{equation}\label{eq:cprime}
q_{e}=\tfrac12c'\,,\qquad c'=\int_{\Sigma^2}\big(\mathcal F'_{\rm D2}-\hat{\mathcal K}\big)\,.
\end{equation}
The D2 lifts to an M2, and $\int\mathcal F'_{\rm D2}$ is its kinetic momentum along $\xi'$, similar to the flux $\int\mathcal F_{\rm D2}$ of the $\xi$-frame, which is its kinetic momentum along $\xi$. By \eqref{eq:khatsplit}, $\xi'=2\hat k$ has the part $2(\iota_kC_1)\,\xi$ along $\xi$ and the horizontal part $2k^{\rm hor}$. These give the first two terms of \eqref{eq:KK8probe}. The third comes from $\hat{\mathcal K}$, which on the background and in the gauge of \eqref{eq:kdata} is
\begin{equation}\label{eq:xiprimehor}
\hat{\mathcal K}=\mathcal K_1\wedge\frac{d\phi}{\pi}\,.
\end{equation}
In \eqref{eq:KK8probe}, $P^{\rm wv}_k$ is the kinetic momentum of the M2 along $k^{\rm hor}$, which in 10d is the momentum along $k$ of the worldvolume fields of the static D2. Each of the three terms is gauge-invariant.

\paragraph{The D2 bubble centered at $m=e$.}
We now evaluate the three terms of \eqref{eq:KK8probe} on the D2 bubble. We first take the family of section~\ref{sec:myers} centered at $m=e$, with $r=q/N$, for which the charge should be $\tfrac q2$. The M2 lies on $|z_2|^2+\mu^2=r^2$ at fixed $z_1$ and rotates along $J_{12}$. Its kinetic momentum along $J_{34}$ vanishes, so $\int\mathcal F'_{\rm D2}=\int\mathcal F_{\rm D2}=q(1-r^2)$ by \eqref{eq:giantsplit}, and the first two terms of \eqref{eq:KK8probe} add to $\tfrac q2(1-r^2)$. The density of $\mathcal F_{\rm D2}$ is uniform on the 2-sphere, on which $\cos\alpha=(1-2r^2+\mu^2)/(1-\mu^2)$, so the first term is $\tfrac q2(1-r^2)\langle n\cdot e\rangle$. Since the area of the 2-sphere is uniform in $\mu$,
\begin{equation}\label{eq:nebubble}
\langle n\cdot e\rangle=\frac1{2r}\int_{-r}^{r}\frac{1-2r^2+\mu^2}{1-\mu^2}\,d\mu=-1+\frac{2(1-r^2)}{r}\,\mathrm{artanh}\,r\,.
\end{equation}
In the third term, $\Sigma^2/S^1_{e}$ is the curve $\cos\alpha=(1-2r^2+\mu^2)/(1-\mu^2)$ in $D_{e}$, with $-r\le\mu\le r$, oriented so that $\int_{\Sigma^2}X_2=\int_{\Sigma^2/S^1_{e}}\iota_kX_2$. The bubble region $V^3$ of appendix~\ref{app:bubble} has $\partial V^3=\Sigma^2$ and is oriented opposite to $M^3$. Then \eqref{eq:Deorient} and $d\iota_k=-\iota_kd$ give $\Sigma^2/S^1_{e}=-\partial(V^3/S^1_{e})$, which runs from $\mu=r$ to $\mu=-r$. The third term is therefore $+\tfrac12\int\mathcal K_1$ along the curve in the direction of increasing $\mu$. Only the odd part of $g$ in \eqref{eq:K1sol} contributes, and
\begin{equation}\label{eq:K1bubble}
\int\mathcal K_1=\frac N2(1-r^2)\int_{-r}^{r}\frac{\mu^2(3-\mu^2)}{(1-\mu^2)^2}\,d\mu=Nr^3
\end{equation}
for every $\nu'$. With $Nr=q$, the three terms add to
\begin{equation}\label{eq:KK8bubble}
q_{e}=\tfrac q2(1-r^2)\langle n\cdot e\rangle+\tfrac q2(1-r^2)\big(1-\langle n\cdot e\rangle\big)+\tfrac q2\,r^2=\frac q2\,,
\end{equation}
which is \eqref{eq:KK8bubblemain} for $m=e$. At $r=0$, where $\langle n\cdot e\rangle=1$, the first term carries all of $q_e$, and the other two terms take over along the family. The family centered at $m=-e$ is its image under the Weyl element of $\mathrm{SU}(2)_R$, which maps $T_{e}$ to $-T_{e}$, so every term changes sign.

At the F1 end, $r\to1$, the curve runs along $\alpha=\pi$ except at the two poles. It crosses from $\alpha=0$ to $\alpha=\pi$ at $\mu=-1$, where $\mathcal K_1=-\tfrac{N-\nu'}2d\cos\alpha$, and back at $\mu=+1$, where $\mathcal K_1=\tfrac{\nu'}2d\cos\alpha$. The first two terms vanish, and the third is $\tfrac{N-\nu'}2+\tfrac{\nu'}2$, which comes from the poles, where the F1 ends and $\mathcal K_1$ is singular.

\paragraph{The D2 bubble centered at a general $m$.}
For the family centered at a general $m$ the third term is $\tfrac12Nr^3\,m\cdot e$, as we now show. The third term is $-\tfrac12\int_{\Sigma^2}\hat{\mathcal K}$ in \eqref{eq:cprime}. Since $V^3$ avoids the poles for $r<1$, $d\hat{\mathcal K}=\iota_{\xi'}G_4$ on it, and the third term is $-\tfrac12\int_{B^3}\iota_{\xi'}G_4$, where $B^3=\{|z_2|^2+\mu^2\le r^2\}$ at fixed $\arg z_1$ is a section of $V^3$ bounded by the M2. For fixed $B^3$ this is linear in the Killing vector. Since $B^3$ is invariant under the $\mathrm{SO}(3)$ that rotates $(z_2,y^5)$, it is proportional to $\langle J_{12},\cdot\,\rangle$. The family at $m=g\cdot e$, with $g\in\mathrm{SU}(2)_R$, has the ball $gB^3$, so its third term is proportional to
\begin{equation}\label{eq:thirdgeneral}
\langle gJ_{12}g^{-1},\xi'\rangle=\tfrac12(m\cdot e)\,\langle\xi',\xi'\rangle\,,
\end{equation}
by $J_{12}=\tfrac12(\xi+\xi')$, $[g,\xi]=0$ and $\langle\xi,\xi'\rangle=0$. Its F1 end gives $q_e=\tfrac N2\,m\cdot e$ of \eqref{eq:KK8F1}.

\paragraph{Probes through the poles.}
The term with $j_{\rm KK6}$ in \eqref{eq:KK8sources} is localized at the poles of $M^3$, so it matters only for probes that pass through them. The F1 Wilson line at $n_P=-m$ is such a probe. For $m=\pm e$ it is an F1 also in the $\xi'$-frame and lies on a fixed arc. Its charge then follows from the tube argument of section~\ref{sec:D8}, which is the limit $r\to1$ taken above. For any other $m$, its plane $P$ is not a complex line with respect to $\xi'$, so in the $\xi'$-frame it is a maximal D2 through both poles. It is then treated similarly to the meridian D2 of section~\ref{sec:D8}, for which the Freed-Witten D6s are displaced slightly off the poles. In this case it is not an eigenstate of $Q_e$.

\paragraph{Comparison with the D8 of the $\xi'$-frame.}
As a final check, we compare with the $\xi'$-frame. There the probes centered at $m=e$ are measured by a D8 through \eqref{eq:measurefamily}, with $q_{\rm DBI}=q(1-r^2)$ and $q_{\rm WZ}=qr^2$, since the family centered at $m=e$ rotates in a plane that is a complex line for both $\xi$ and $\xi'$. In \eqref{eq:KK8bubble} the first two terms add to $\tfrac12q_{\rm DBI}$ and the third is $\tfrac12q_{\rm WZ}$. The KK8 therefore reproduces both shares of the D8, with the factor $\tfrac12$ of \eqref{eq:cprime}. The DBI share is divided into two terms in the $\xi$-frame because $\xi'$ has a part along $\xi$ and a horizontal part.

\subsection{Comparison with Eyras, Janssen, and Lozano}\label{kk:EJL}
To relate the coupling of the KK8 to the Page charge, we wrote $dX_6$ in terms of the field strengths $\mathcal N_7$ and $H_7$ of \eqref{eq:N7H7}. We took these from \cite{Eyras:1998hn} and did not derive them from the M9. The result \eqref{eq:kk-dX6} depends on two of their coefficients, that of $C_1\wedge G_6$ in $H_7$ and that of $\iota_kB_6\wedge\iota_kH_3$ in $\mathcal N_7$. We now check that gauge invariance in IIA fixes both. In our conventions, the gauge transformations \cite[(B.1)]{Eyras:1998hn} are
\begin{equation}\label{eq:EJLgauge}
\begin{aligned}
\delta C_1&=d\Lambda_0\,,\qquad \delta B_2=d\Lambda_1\,,\qquad \delta C_3=d\Lambda_2+\Lambda_0H_3\,,\qquad \delta C_5=d\Lambda_4+H_3\wedge\Lambda_2\,,\\
\delta B_6&=d\tilde\Lambda_5-\tfrac12d\Lambda_2\wedge C_3+d\Lambda_0\wedge C_5-\tfrac12\Lambda_0H_3\wedge C_3\,,
\end{aligned}
\end{equation}
and $G_4=dC_3+H_3\wedge C_1$ and $G_6=dC_5+H_3\wedge C_3$ are invariant.

We start with $H_7$ and leave the coefficient of $C_1\wedge G_6$ free. Under $\Lambda_0$,
\begin{equation}\label{eq:EJLfields}
H_7=dB_6+a\,C_1\wedge G_6-\tfrac12C_3\wedge dC_3\,,\qquad \delta H_7=(a-1)\,d\Lambda_0\wedge G_6\,,
\end{equation}
so $a=1$. We could still add the invariant terms $H_3\wedge G_4$ and $G_2\wedge G_2\wedge H_3$ to $H_7$, but they vanish at linear order in $A^{\xi'}$ because they would need five legs on $M^3$.

We next turn to $\mathcal N_7$. Under $\tilde\Lambda_5$, \cite[(B.2)]{Eyras:1998hn} gives $\delta(\iota_kN_7)=d(\iota_k\tilde\Lambda_5)\wedge\iota_kB_2$. With $d(\iota_kB_2)=-\iota_kH_3$ and $\delta(\iota_kB_6)=-d(\iota_k\tilde\Lambda_5)$,
\begin{equation}\label{eq:EJLN7}
\mathcal N_7=d(\iota_kN_7)+b\,\iota_kB_6\wedge\iota_kH_3+\dots\,,\qquad \delta\mathcal N_7=(1-b)\,d(\iota_k\tilde\Lambda_5)\wedge\iota_kH_3\,,
\end{equation}
so $b=1$. The omitted terms are at least quadratic in $C_3$ and $C_5$. The same transformation also tests the relative coefficient of the first two terms of $X_6$ in \eqref{eq:kk-X6}. With $\mathcal K_1=d\omega_0+\iota_kB_2$,
\begin{equation}\label{eq:EJLX6}
\delta X_6=d(\iota_k\tilde\Lambda_5)\wedge\iota_kB_2-d(\iota_k\tilde\Lambda_5)\wedge\mathcal K_1=-d(\iota_k\tilde\Lambda_5)\wedge d\omega_0\,,
\end{equation}
which is closed, so $dX_6$ is invariant.

Gauge invariance does not fix the term $(\iota_kC_1)\,G_8$ of $Y^{\rm EH}_8$. Since $\iota_kC_1$ is invariant under $k$-invariant gauge transformations, this term is invariant by itself, and its coefficient is fixed only by the reduction.

%=====================================================================

\section{Bianchi identities for the fused D8-KK8}\label{app:fusion}
In section~\ref{sec:fusion} we fused the D8 with the KK8. Where the regions that they enclose overlap, both masses are nonzero, and the overlap is described by the massive 11d supergravity of \cite{Meessen:1998qm} with two commuting Killing vectors $k_n$, where $n=1,2$, and the matrix $Q={\rm diag}(m_1,m_2)$ of \cite[(4.26)]{Meessen:1998qm}. The D8 has $k_1=\xi$ and mass $m_1$, and the KK8 has $k_2=\xi'$ and mass $m_2$. By itself, the D8 needs attached D6s and the KK8 needs attached KK6s. We now show that, on the background, the fused brane needs no other objects.

We show this with the Bianchi identities, in which the attached objects appear as sources. The sources of the D6s are proportional to $m_1$ and those of the KK6s to $m_2$. An object that is needed only when both masses are present would appear as a term proportional to $m_1m_2$. We therefore derive the Bianchi identities with both masses and show that these terms vanish on the background.

We write $Y_n\equiv i_{k_n} C^{11}_3$, with $i$ the plain interior product, and take $\mathcal L_{k_n} C^{11}_3=0$.

\paragraph{The four-form.}
We start with the four-form, whose field strength is
\begin{equation}\label{eq:MOG}
 G^{11}_4=dC^{11}_3-\frac12\sum_{n=1}^2m_n\,Y_n\wedge Y_n\,.
\end{equation}
Reducing along $\xi$, $Y_1=-B_2/2\pi$ by \eqref{eq:C3red}. For $m_1=0$, the reduction gives the massive IIA supergravity with Killing vector $k$ whose mass is sourced by the KK8 \cite{Eyras:1999at}.

To find its Bianchi identity, we use $dY_n=-i_{k_n}dC^{11}_3$. By \eqref{eq:MOG},
\begin{equation}\label{eq:MOidC}
i_{k_n}dC^{11}_3=i_{k_n}G^{11}_4+\sum_{p\neq n}m_p\,(i_{k_n}i_{k_p}C^{11}_3)\wedge Y_p\,,
\end{equation}
where the term with $p=n$ is absent since $i_{k_n}Y_n=0$. This gives
\begin{equation}\label{eq:MOdG}
d G^{11}_4=\sum_{n=1}^2m_n\,Y_n\wedge i_{k_n} G^{11}_4+\sum_{\substack{n,p=1\\n\neq p}}^2m_nm_p\,Y_n\wedge(i_{k_n}i_{k_p} C^{11}_3)\wedge Y_p\,.
\end{equation}
The last sum has two terms, which are equal and opposite, since $i_{k_1}i_{k_2}=-i_{k_2}i_{k_1}$ and the $Y_n$ are even forms, so
\begin{equation}\label{eq:MOBianchiG}
d G^{11}_4=m_1\,Y_1\wedge i_\xi G^{11}_4+m_2\,Y_2\wedge i_{\xi'} G^{11}_4\,.
\end{equation}
There is no term proportional to $m_1m_2$, so the four-form does not require additional objects.

\paragraph{The Kaluza-Klein field strengths.}
We next turn to the Kaluza-Klein field strengths, $F^{(n)}=dA^{(n)}-m_nY_n+\dots$ for $n=1,2$, which contain the masses through the torsion \cite[(4.31)]{Meessen:1998qm}. We write $(\xi)$ and $(\xi')$ for the labels $(1)$ and $(2)$. With $dY_n=-i_{k_n}dC^{11}_3$ and \eqref{eq:MOidC},
\begin{equation}\label{eq:MOBianchiF}
dF^{(\xi)}\supset m_1\,i_\xi G^{11}_4+m_1m_2\,(i_\xi i_{\xi'} C^{11}_3)\wedge Y_2\,,\qquad dF^{(\xi')}\supset m_2\,i_{\xi'} G^{11}_4+m_1m_2\,(i_{\xi'}i_\xi C^{11}_3)\wedge Y_1\,.
\end{equation}
Here terms proportional to $m_1m_2$ do appear.

We first check that the other terms are the sources that each brane has by itself. For the D8, we take $A^{(\xi)}=2\pi C_1$ and $i_\xi G^{11}_4=H_3/2\pi$, both from \eqref{eq:C3red}. Then
\begin{equation}\label{eq:MOm1}
F^{(\xi)}=2\pi\,dC_1+\frac{m_1}{2\pi}\,B_2\,,\qquad dF^{(\xi)}\supset\frac{m_1}{2\pi}\,H_3\,.
\end{equation}
For $m_1=-(2\pi)^2G_0$ this is $F^{(\xi)}=2\pi G_2$, with $G_2=dC_1-G_0B_2$ of section~\ref{sec:FWD6} and $dG_2=-H_3G_0$ of section~\ref{sec:bgD6}. With this value $-\tfrac12m_1Y_1\wedge Y_1=\tfrac12G_0B_2\wedge B_2$, which is the Romans term of $G_4$. On the background, $i_\xi G^{11}_4=N\,i_\xi V_4$. Up to orientation, the integral of $i_\xi V_4$ over $S^4/S^1_\xi$ is $1/2\pi$, so the source $m_1N\,i_\xi V_4$ gives $G_0N$ KK monopoles with Taub-NUT direction $\xi$, which are the Freed-Witten D6s of the D8. Similarly, for $m_2=-(2\pi)^2G_0'$, $m_2\,i_{\xi'} G^{11}_4$ gives the $G_0'N$ KK6s attached to the KK8 of section~\ref{sec:KK8}.

\paragraph{The terms proportional to $m_1m_2$ on the background.}
It remains to evaluate the terms proportional to $m_1m_2$ in \eqref{eq:MOBianchiF} on the background, for which we need $C^{11}_3$ and its contractions. Let $\psi_1$ and $\psi_2$ be the phases of $z_1$ and $z_2$, so that $\xi=\partial_{\psi_1}+\partial_{\psi_2}$ and $\xi'=\partial_{\psi_1}-\partial_{\psi_2}$. The other two coordinates of $S^4$ can be taken to be $|z_1|$ and $y^5$. Since $V_4$ is proportional to the volume form of $S^4$, it has one leg along $d\psi_1$ and one along $d\psi_2$, and we can choose the gauge
\begin{equation}\label{eq:MOCbg}
C^{11}_3=a\wedge d\psi_1\wedge d\psi_2\,,
\end{equation}
where $a$ is a 1-form in the coordinates $|z_1|$ and $y^5$. For example, the gauge of appendix~\ref{app:giant} has $a\propto\rho^3\sin\vartheta\,d\vartheta$, with $|z_2|=\rho\sin\vartheta$ and $y^5=\rho\cos\vartheta$. The contractions are
\begin{equation}\label{eq:MOcontr}
Y_1=a\wedge(d\psi_1-d\psi_2)\,,\qquad Y_2=-a\wedge(d\psi_1+d\psi_2)\,,\qquad i_\xi i_{\xi'}C^{11}_3=-i_{\xi'}i_\xi C^{11}_3=2a\,.
\end{equation}
Each of them contains $a$, so the terms proportional to $m_1m_2$ contain $a\wedge a=0$,
\begin{equation}\label{eq:MOcross}
\begin{aligned}
(i_\xi i_{\xi'}C^{11}_3)\wedge Y_2&=-2\,a\wedge a\wedge(d\psi_1+d\psi_2)=0\,,\\
(i_{\xi'}i_\xi C^{11}_3)\wedge Y_1&=-2\,a\wedge a\wedge(d\psi_1-d\psi_2)=0\,.
\end{aligned}
\end{equation}
The terms omitted in $F^{(n)}$ do not change this. In the torsion each mass multiplies a contraction of $C^{11}_3$, so any wedge product proportional to $m_1m_2$ contains two such contractions and therefore $a\wedge a$. For the same reason $Y_1\wedge Y_1=Y_2\wedge Y_2=0$, so \eqref{eq:MOG} gives $G^{11}_4=dC^{11}_3=NV_4$ also when both masses are present. We could add to \eqref{eq:MOCbg} terms $b_1\wedge d\psi_1+b_2\wedge d\psi_2$, with $b_1$ and $b_2$ 2-forms in $|z_1|$ and $y^5$. They do not change these results, since any form of degree three or higher in two coordinates vanishes.

The Bianchi identities \eqref{eq:MOBianchiF} on the background are therefore
\begin{equation}\label{eq:MOresult}
dF^{(\xi)}\supset m_1N\,i_\xi V_4\,,\qquad dF^{(\xi')}\supset m_2N\,i_{\xi'}V_4\,.
\end{equation}
The first source does not depend on $m_2$ and the second does not depend on $m_1$. The first gives the $G_0N$ D6s that the D8 has without the KK8, and the second gives the $G_0'N$ KK6s that the KK8 has without the D8. Attached M2s that extend along $\mathrm{AdS}_7$ would be sources of $G_7$ with some but not all of their legs along $\mathrm{AdS}_7$. The background fields have either none or all seven, so there are no such sources. The fused D8-KK8 therefore has the attached objects of the two branes and no others.

\paragraph{Range of validity.}
The argument above holds for the background, away from $z_1=0$ and $z_2=0$, where a circle shrinks and the Kaluza-Klein ansatz of \cite{Meessen:1998qm} breaks down. At linear order in $A^\xi$ or $A^{\xi'}$, $C^{11}_3$ acquires legs along $\mathrm{AdS}_7$ (see \eqref{eq:xipieces}), and the terms proportional to $m_1m_2$ are then generically nonzero. We have not computed them. They do not change \eqref{eq:D8KK8fusion}, since the two topological operators can be moved apart until their massive regions no longer overlap.

%=====================================================================

\bibliographystyle{JHEP}
\bibliography{references}

\end{document}